\documentclass[a4paper,12pt]{article}
\usepackage{times,amsmath,amssymb,cite}
\usepackage[T1]{fontenc} 
\usepackage{graphicx}
\usepackage{xspace}
\usepackage{color}
\usepackage{url}
\usepackage{hyperref}   
\providecommand{\texorpdfstring}[2]{#1} 
\usepackage{minted}
\usepackage{float}
\usepackage[a4paper,margin=1in]{geometry}
\usepackage{placeins}

\newcommand{\FXT}         {\mbox{FXT}\xspace}

\newcommand{\XeW}          {\mbox{Xe+W}\xspace}

\newcommand{\agev}[1]{#1A GeV}

\newcommand{\snn}          {\ensuremath{\sqrt{s_{\mathrm{NN}}}}\xspace}
\newcommand{\pT}           {\ensuremath{p_{\rm T}}\xspace}
\newcommand{\mT}           {\ensuremath{m_{\rm T}}\xspace}

\newcommand{\ycms}         {\ensuremath{y_{\rm CMS}}\xspace}

\newcommand{\dNdy}         {\ensuremath{\mathrm{d}N\hspace{-1pt}/\hspace{-1pt}\mathrm{d}y}\xspace}

\newcommand{\Npart}        {\ensuremath{N_\mathrm{part}}\xspace}
\newcommand{\Ncoll}        {\ensuremath{N_\mathrm{coll}}\xspace}
\newcommand{\dEdx}         {\ensuremath{\textrm{d}E\hspace{-1pt}/\hspace{-1pt}\textrm{d}x}\xspace}

\newcommand{\vn}           {\ensuremath{v_{\it{n}}}\xspace}

\newcommand{\nineH}        {$\sqrt{s}~=~0.9$~Te\kern-.1emV\xspace}
\newcommand{\seven}        {$\sqrt{s}~=~7$~Te\kern-.1emV\xspace}
\newcommand{\twoH}         {$\sqrt{s}~=~0.2$~Te\kern-.1emV\xspace}
\newcommand{\twonine}  {$\sqrt{s_\mathrm{NN}}~=~2.87$~Ge\kern-.1emV\xspace}
\newcommand{\twosevensix}  {$\sqrt{s}~=~2.76$~Te\kern-.1emV\xspace}
\newcommand{\five}         {$\sqrt{s}~=~5.02$~Te\kern-.1emV\xspace}
\newcommand{\twosevensixnn}{$\sqrt{s_{\mathrm{NN}}}~=~2.76$~Te\kern-.1emV\xspace}
\newcommand{\fivenn}       {$\sqrt{s_{\mathrm{NN}}}~=~5.02$~Te\kern-.1emV\xspace}

\newcommand{\GeVc}         {Ge\kern-.1emV/$c$\xspace}
\newcommand{\GeVcsq}       {Ge\kern-.1emV/$c^2$\xspace}
\newcommand{\MeVc}         {Me\kern-.1emV/$c$\xspace}
\newcommand{\MeVcc}        {Me\kern-.1emV/$c^2$\xspace}
\newcommand{\TeV}          {Te\kern-.1emV\xspace}
\newcommand{\GeV}          {Ge\kern-.1emV\xspace}
\newcommand{\MeV}          {Me\kern-.1emV\xspace}
\newcommand{\GeVmass}      {Ge\kern-.2emV/$c^2$\xspace}
\newcommand{\MeVmass}      {Me\kern-.2emV/$c^2$\xspace}

\newcommand{\MPD}          {\rm{MPD}\xspace}
\newcommand{\FFD}          {\rm{FFD}\xspace}
\newcommand{\FHCAL}        {\rm{FHCAL}\xspace}
\newcommand{\TOF}          {\rm{TOF}\xspace}
\newcommand{\TPC}          {\rm{TPC}\xspace}
\newcommand{\ECAL}          {\rm{ECAL}\xspace}
\newcommand{\mpdroot}          {\rm{MpdRoot}\xspace}

\newcommand{\pim}          {\ensuremath{\pi^{-}}\xspace}

\newcommand{\kap}          {\ensuremath{\rm{K}^{+}}\xspace}
\newcommand{\kam}          {\ensuremath{\rm{K}^{-}}\xspace}

\newcommand{\lmb}          {\ensuremath{\Lambda}\xspace}

\newcommand{\het}         {\ensuremath{^3\mathrm{He}}\xspace}

\newcommand{\mub}         {\ensuremath{\mu_\mathrm{B}}} 
\newcommand{\sigmatpc}    {\sigma_\mathrm{TPC}}
\newcommand{\sigmatof}    {\sigma_\mathrm{TOF}}

\usepackage{authblk}

\author[22]{R.~Abdulin}
\author[1]{V.~Abgaryan}
\author[19]{R.~Adhikary}
\author[16,19]{K.G.~Afanaciev}
\author[19]{S.V.~Afanaciev}
\author[19]{G.~Agakishiev}
\author[19]{E.I.~Alexandrov}
\author[19]{I.N.~Alexandrov}
\author[17]{M. Alvarado}
\author[19]{D.I.~Andreev}
% ...

\affil[1]{A.I.~Alikhanyan National Lab of Armenia, Yerevan, ARMENIA}
% ...
\affil[16]{Institute of Power Engineering of the National Academy of Sciences of Belarus, Minsk, BELARUS}
\affil[17]{Instituto de Ciencias Nucleares, Universidad Nacional Autónoma de México, Mexico City, MEXICO}
% ...
\affil[19]{Joint Institute for Nuclear Research, Dubna, RUSSIA}
% ...
\affil[22]{Petersburg Nuclear Physics Institute named by B.P. Konstantinov of NRC "Kurchatov Institute", Gatchina, RUSSIA}
% ...

\title{\MPD physics performance studies in the fixed-target \XeW collisions at \twonine}
\date{December 2026}

\begin{document}
\maketitle

\abstract{This paper presents a comprehensive study of the physics performance of the Multi-Purpose Detector (MPD) at the NICA complex,
operating in the fixed-target mode. While the \MPD is primarily designed for collider experiments at $\snn=4-11$~GeV, the fixed-target mode extends its research potential, allowing for the investigation of dense baryonic matter in ion collisions at lower center-of-mass energies of $\snn=2.4-3.5$~GeV, albeit in a different rapidity range. The energy-dependent efficiency of the detector in event triggering, its performance in particle reconstruction and identification, momentum resolution, and geometric acceptance are evaluated.
The \MPD capabilities for measuring a wide range of physics observables in \XeW collisions at \twonine are presented, including the reconstruction of identified charged light  hadrons ($\pi^{\pm}$, K$^{\pm}$, p), short-lived resonances ($\rho(770)^{0}$, K$^{*}$(892)$^{0,\pm}$, $\phi(1020)$, $\Sigma(1385)^{\pm}$), weakly decaying strange mesons (K$_{s}^{0}$) and hyperons ($\Lambda$, $\Xi^{-}$). Furthermore, the efficiencies in identifying light nuclei ($d$, \het) and reconstructing neutral mesons ($\pi^{0}$, $\eta$) via their decay into photons are evaluated. Results for the measurement of collective flow (\(v_1, v_2\)) and hyperon global polarization are also evaluated and discussed.
The results demonstrate that the \MPD in the fixed-target configuration provides sufficient trigger efficiency, good geometrical acceptance and high-precision particle identification, making it a powerful tool for  providing insights into the QCD phase diagram at high net-baryon density.}

\section{Introduction}

The physics program at the Nuclotron-based Ion Collider fAcility (NICA) complex at the Joint Institute for Nuclear Research (JINR, Dubna) is dedicated to the detailed exploration of the QCD phase diagram in the region of maximum net-baryon density \cite{NICA_WhitePaper_2016}. Unlike experiments at the LHC \cite{ALICE:2022wpn} and high-energy RHIC \cite{PHENIX:2004vcz,STAR:2005gfr}, which focus on high temperatures, NICA operates in the energy range of $\snn=2.4$---11~\GeV, a region of the QCD phase diagram where models predict a first-order phase transition and the existence of a Critical End-Point (CEP) \cite{Stephanov:2024xkn}.
The core objectives of the program include searching for signals of deconfinement and chiral symmetry restoration, as well as investigating the equation of state of superdense nuclear matter, which is directly relevant to astrophysics and in particular to neutron stars. These studies are performed using the BM@N fixed-target experiment \cite{Afanasiev:2023opv} and the
\MPD collider experiment \cite{MPD:2025jzd},
currently under commissioning, which provide high-precision measurements of identified hadron and light nuclei production, collective flow and femtoscopic correlations, global polarization signals and electromagnetic probes. These measurements enable the reconstruction of the dynamics of the expansion of the system and the determination of the hadronic phase lifetime, offering unique insights into the transport coefficients and the degree of thermalization under extreme conditions. Specific emphasis is placed on analysing event-by-event correlations and fluctuations of conserved charges, which serve as direct indicators of the proximity of the system to the QCD Critical End-Point and help to pin down the transition from a deconfined state to a resonance-dominated gas \cite{Stephanov1999Event}. The program further incorporates a detailed investigation of dilepton and strange hadron production, which serve as direct probes for studying chiral symmetry restoration mechanisms and thermal radiation from the dense medium \cite{Rapp2000Chiral,Koch:1986ud}. Additionally, the study of hypernuclei and multi-strange baryon production provides a unique window into hyperon-nucleon interactions, which are fundamental to understanding the stability limits of compact astrophysical objects and the internal structure of neutron stars \cite{Vidana2018Hyperons}.

\begin{figure*}[h]
\centering
\includegraphics[width=0.6\linewidth]{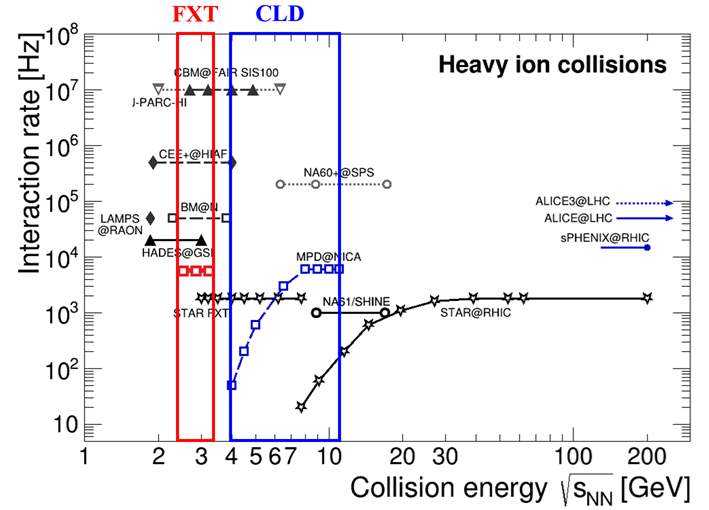}
\caption{Collision energy and event rate for various heavy-ion experiments. The red and blue boxes show the energy ranges covered by the \MPD experiment in the collider (CLD) and the fixed-target (FXT) configurations.
}
\label{fig:fig01}
\end{figure*}

The \MPD detector is designed to study heavy-ion beam collisions in the NICA collider. In this configuration, the energy range covered by the \MPD is $\snn=4$--11~GeV, and the collision rate depends on the luminosity of the NICA collider, as shown in Figure~\ref{fig:fig01}  \cite{Senger:2021tlg}.
At a nominal luminosity of $10^{27} \rm{cm}^{-2}\rm{s}^{-1}$ for heavy-ion beams, the event rate is $\sim 7$~kHz at maximum collision energy. The event rate rapidly decreases to less than 100 Hz at the lowest energy. In the initial phase of the collider operation, it is expected that a beam of xenon ($^{124}$Xe) will be injected and circulated in the rings. The kinetic energy of the beam can vary over a wide range from $T = 0.5$ to \agev{4.5}.
The collider design luminosity is expected to be achieved within a few years after the start of regular operation. During the initial phase, the maximum injection energy into the NICA collider will be limited to $T =$ \agev{2.5} due to constraints of the Nuclotron fast extraction system. Consequently, the luminosity will be limited to $10^{25} \rm{cm}^{-2}\rm{s}^{-1}$, corresponding to a maximum event rate of approximately 50 Hz. This early operational period will allow for the commissioning of the \MPD detector systems and the initiation of data taking at lower energies, providing a baseline for subsequent high-luminosity studies of dense baryonic matter at the full design parameters.

The \MPD physics program is significantly extended through the implementation of a fixed-target  (FXT) mode. For this purpose, a thin wire-target made of tungsten (W) with a diameter of $\sim 100~\mu$m will be installed in one of the beam pipes shifted by $\sim 1.5$~cm from the center line and located close to the edge of the central barrel of the \MPD experiment. In this configuration, the energy range of the \MPD experiment is extended to $\snn=2.4$--3.5~GeV, while the event rate remains potentially high, limited only by the  \MPD DAQ system, as shown in Figure~\ref{fig:fig01}, where the expected luminosity parameters are compared to other experiments. Another important consequence is a shift in the rapidity coverage of the detector, which depends on both the target location and beam energy. The \FXT mode is particularly effective for overcoming the luminosity constraints of the early collider phase, enabling the collection of large data samples required for the precise study of rare probes at high net-baryon densities. Furthermore, the fixed-target mode enables direct cross-checks between the \MPD and BM@N experiments by studying identical collision systems at the same energies.

The \FXT mode of the \MPD experiment at NICA, utilizing asymmetric \XeW collisions, occupies a competitive niche in the global heavy-ion physics landscape by providing an important bridge between different energy regimes. In particular, MPD-FXT connects the lower-energy domains of FOPI~\cite{FOPI:2011aa,FOPI:2004aa} and HADES~\cite{HADES2009Detector} with the higher-energy reach of the STAR-FXT~\cite{Chen:2024aom} program. While the study of symmetric nuclear collisions is generally easier for interpreting experimental results due to simpler geometric scaling and cleaner baseline models, asymmetric systems like \XeW are also vital. They are essential because they largely decouple the initial-state spatial eccentricities from the impact parameter, offering high sensitivity to initial-state geometry fluctuations and allowing the isolation of subtle effects in higher-order anisotropic flow harmonics $(v_{n}$) that may remain obscured in symmetric configurations. Furthermore, the penetration of a lighter projectile into a heavier target creates a highly pronounced, asymmetric longitudinal gradient in temperature and baryon chemical potential, offering a strict test for transport models and equations of state. From an instrumental standpoint, the \MPD central barrel in the \FXT mode preserves sufficient mid-rapidity coverage while opening up access to large negative rapidities. This extended acceptance is crucial for validating 3D hydrodynamic models through the measurement of longitudinal flow decorrelation and asymmetric baryon stopping. Consequently, the energy range covered by this mode is of significant scientific interest, providing essential overlap and complementarity with the HADES, STAR-FXT and future CBM~\cite{Agarwal:2023otg}
experimental programs.

In this paper, we analyse the performance and capabilities of the \MPD experimental setup operating in the fixed-target mode. Particular emphasis is placed on evaluating the trigger system efficiency and the  acceptance of the detector in terms of transverse momentum and rapidity, which are essential for measuring a broad range of observables, including the production of light identified hadrons, light nuclei, and their angular correlations.

\section{\MPD operation in the fixed-target configuration}

\begin{figure*}[b!]
\centering
\includegraphics[width=0.6\linewidth]{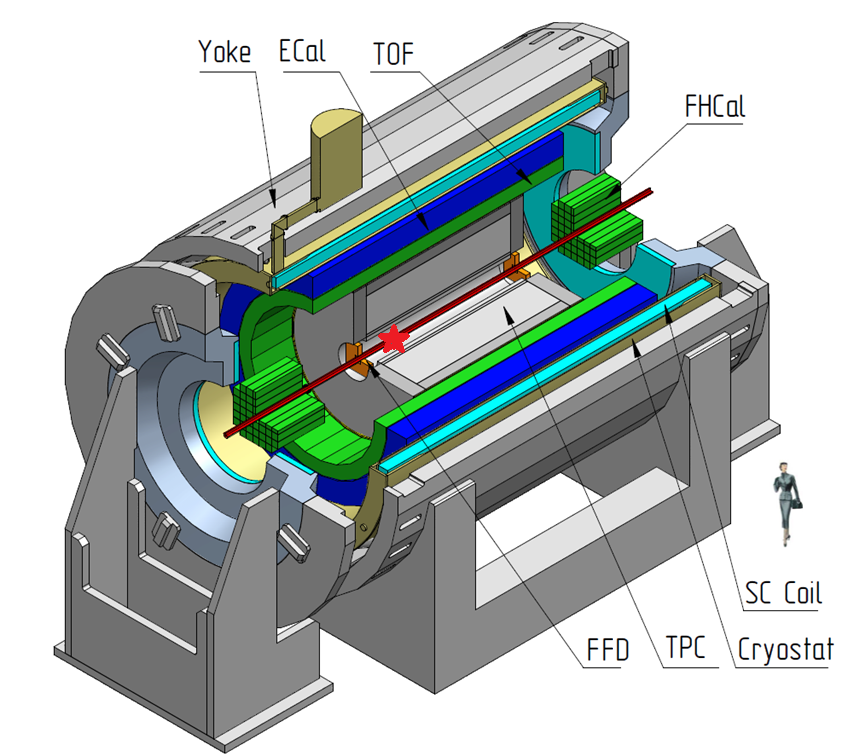}
\caption{Schematic view of the \MPD detector. The central barrel subsystems from inside to outside: \TPC ($|\eta| < 1.6$); \TOF and \ECAL ($|\eta| < 1.4$). The forward subsystems: \FFD ($2.9 < |\eta| < 3.3$) and \FHCAL ($2 < |\eta| < 5$). The red star schematically indicates the position of the internal target, see text for details.}
\label{fig:fig01b}
\end{figure*}

The \MPD detector was designed to reconstruct and identify charged and neutral particles at midrapidity in a high track-density environment.
A comprehensive description of its components is provided in~\cite{MPD:2022qhn}. The general layout of the \MPD experiment is shown in Figure~\ref{fig:fig01b}. Its central barrel is embedded into a superconducting solenoid with a nominal uniform magnetic field of 0.5 T. The primary tracking detector is a large-volume Time Projection Chamber (\TPC), operating with an Ar+CH$_{4}$ (90\%/10\%) gas mixture. It provides a charged particle momentum resolution of $\sim 2$\% at $\pT\sim0.3$~\GeVc, degrading towards lower and higher momenta and an ionization loss energy resolution of 7--8\%.
The \MPD setup also includes the Time-of-Flight (\TOF) subsystem, based on multi-gap resistive plate chambers (MRPC), which provides a time resolution better than 85 ps. This allows for $\pi^\pm$/K$^\pm$ separation up to 1.5 \GeVc and K$^\pm$/p separation up to 3 \GeVc. Neutral particles are measured by the electromagnetic calorimeter (\ECAL), which also contributes to the electron identification at intermediate and high momenta. A critical component of the setup is the Fast Forward Detector (\FFD), composed of two identical parts located at a distance of 140 cm on both sides of the nominal collision vertex. Each \FFD consists of 80 Cherenkov radiators and microchannel plate photomultipliers surrounding the beam pipe; each counter has a time resolution of $\sim 50$~ps. The \FFD provides the high-precision start signal (T$_{0}$) for the \TOF system with a resolution better than 50 ps, while also serving as the primary tool for fast luminosity monitoring and collision triggering.  The forward hadron calorimeter (\FHCAL) is a lead-scintillator detector designed to measure the energy of spectator fragments at forward rapidities. Similar to the \FFD,  the \FHCAL is composed of two parts located on both sides of the nominal interaction point at a distance of 300~cm.
Each \FHCAL is assembled from 44 modules with transverse dimensions of $15 \times 15$~cm$^{2}$ and a time resolution of $\sim 1$~ns. It serves for triggering and event-by-event determination of the collision reaction plane orientation and centrality.

The following strategy has been adopted for the \MPD in the fixed-target configuration. A thin wire with a diameter of 100~$\mu$m made of tungsten will be installed in the beam pipe. In the initial stage, the choice of the target material is determined mostly by its high mechanical strength rather than by the physics interest. Later, the tungsten wire may be replaced with a gold wire of the same physical dimension, which in contrast to tungsten has a homogenous isotopic composition. The results and qualitative estimates obtained for the tungsten target will remain valid for the gold one. Due to the design limitations of the beam pipe, the target wire can be installed at $\pm$85~cm from the nominal interaction point of the \MPD setup along the beam direction. In this study, we assumed that the target tungsten wire is installed at z = -85 cm, shifted upward from the center line of the beam pipe by 1.5~cm specifically to enable simultaneous operation in both collider and fixed-target modes without  any physical intervention or adjustment to the system.

The performance of the \MPD experiment and its trigger system for heavy-ion collisions in the collider mode has been studied before~\cite{MPD:2025jzd}. However, the \FXT mode of operation is a new option for the \MPD, and additional studies are required to understand the capabilities of the detector. The basic performance parameters of the \MPD detector, such as high-resolution primary vertex reconstruction, good momentum resolution, and particle identification via ionization energy loss measurements in the \TPC and time-of-flight in the \TOF subsystems remain largely the same as in the collider mode. These characteristics are detailed in~\cite{MPD:2022qhn}. However, in the fixed-target mode, the tracks exhibit greater inclination in the  longitudinal direction and larger total momentum at similar transverse momentum values, which causes a degradation of the particle identification in the detector. This also increases the effective amount of material along the particle path. Furthermore, due to the shift in the interaction vertex position, the electromagnetic calorimeter with projective geometry loses its projective properties.

Collisions of the Xe-beam with the W-target were simulated using DCM-QGSM-SMM~\cite{Baznat:2019iom}, UrQMD v.3.4  (mean-field)~\cite{Bleicher:1999xi,Bass:1998ca} and PHQMD~\cite{Aichelin:2019tnk} event generators at three different kinetic energies of the Xe-beam $T = 0.5$, 2.5 and \agev{4}, corresponding to center-of-mass collision energies $\snn = 2.11$, 2.87 and 3.32 GeV and center-of-mass rapidity $\ycms\footnote{Since our calculations are normalized per nucleon-nucleon pair, the \ycms rapidity used throughout this paper technically represents the equal-velocity rapidity. We retain the notation \ycms to maintain consistency with established conventions in the field.} = 0.5$, 0.99 and 1.17, respectively. The DCM-QGSM-SMM event generator was used to study the performance of the forward trigger detectors, where realistic simulation of fragment production in the forward direction is crucial. The UrQMD and PHQMD generators were used to estimate the performance of the central barrel detectors for
registration of light identified hadrons and nuclei. The generated particles were tracked through the detector materials using Geant4~\cite{ALLISON2016186}. The response of the detector subsystems and global tracking were performed using the \mpdroot code \cite{mpdroot}, which is the official software framework of the \MPD collaboration.

\subsection{MPD trigger efficiency}
\begin{figure*}[b!]
\centering
\includegraphics[width=0.31\linewidth]{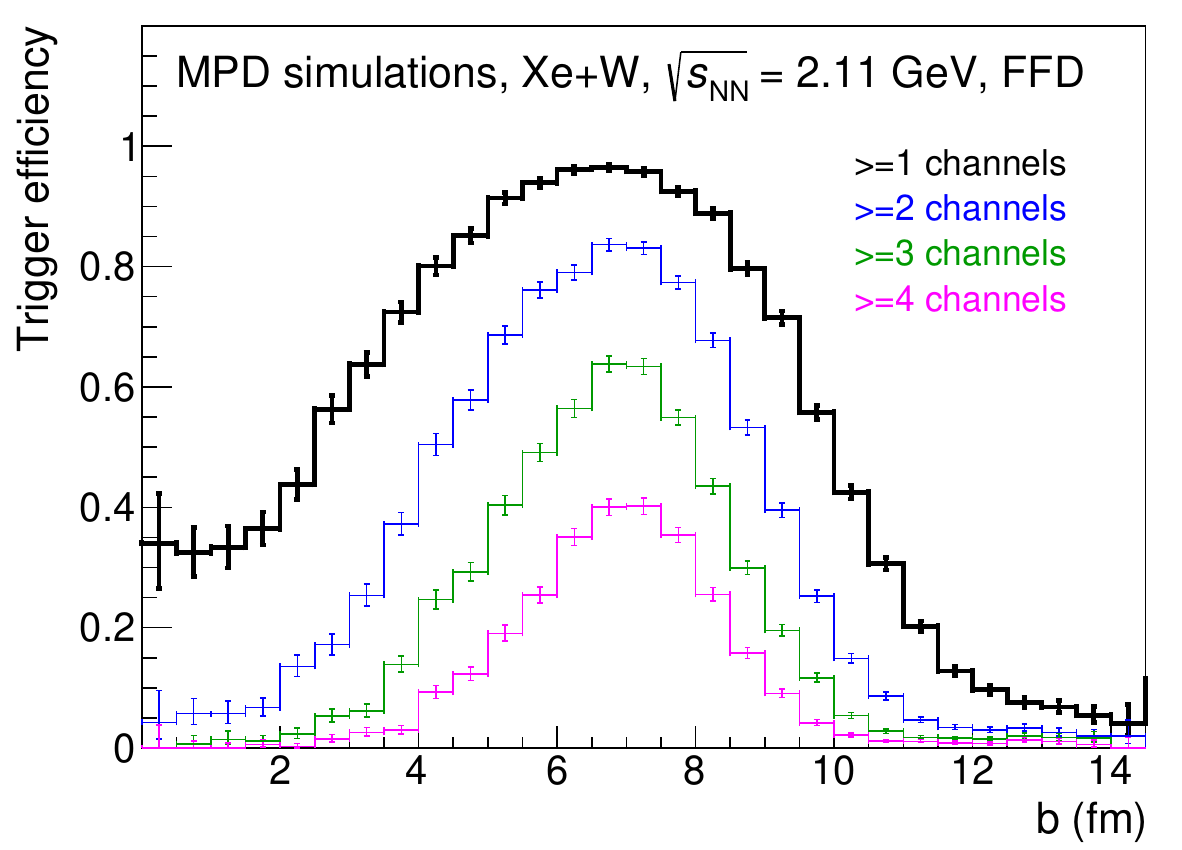}
\includegraphics[width=0.31\linewidth]{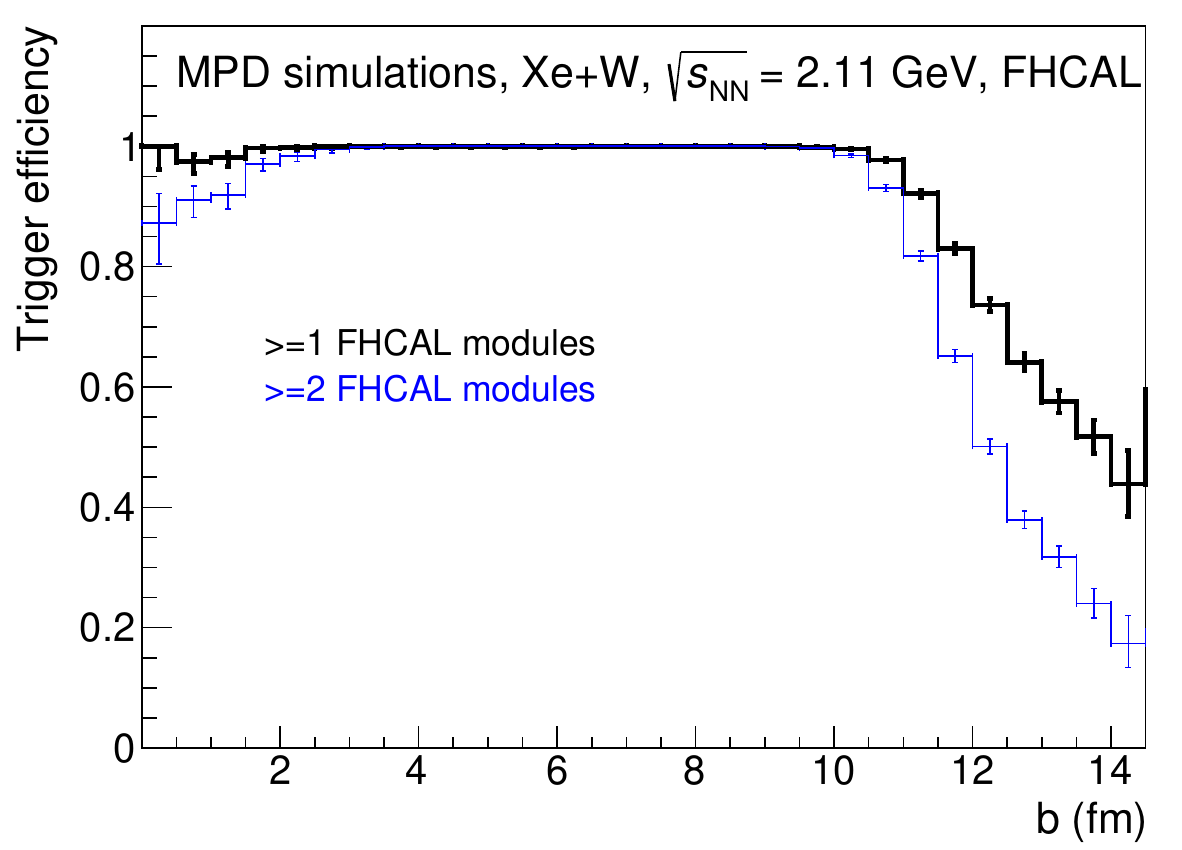}
\includegraphics[width=0.31\linewidth]{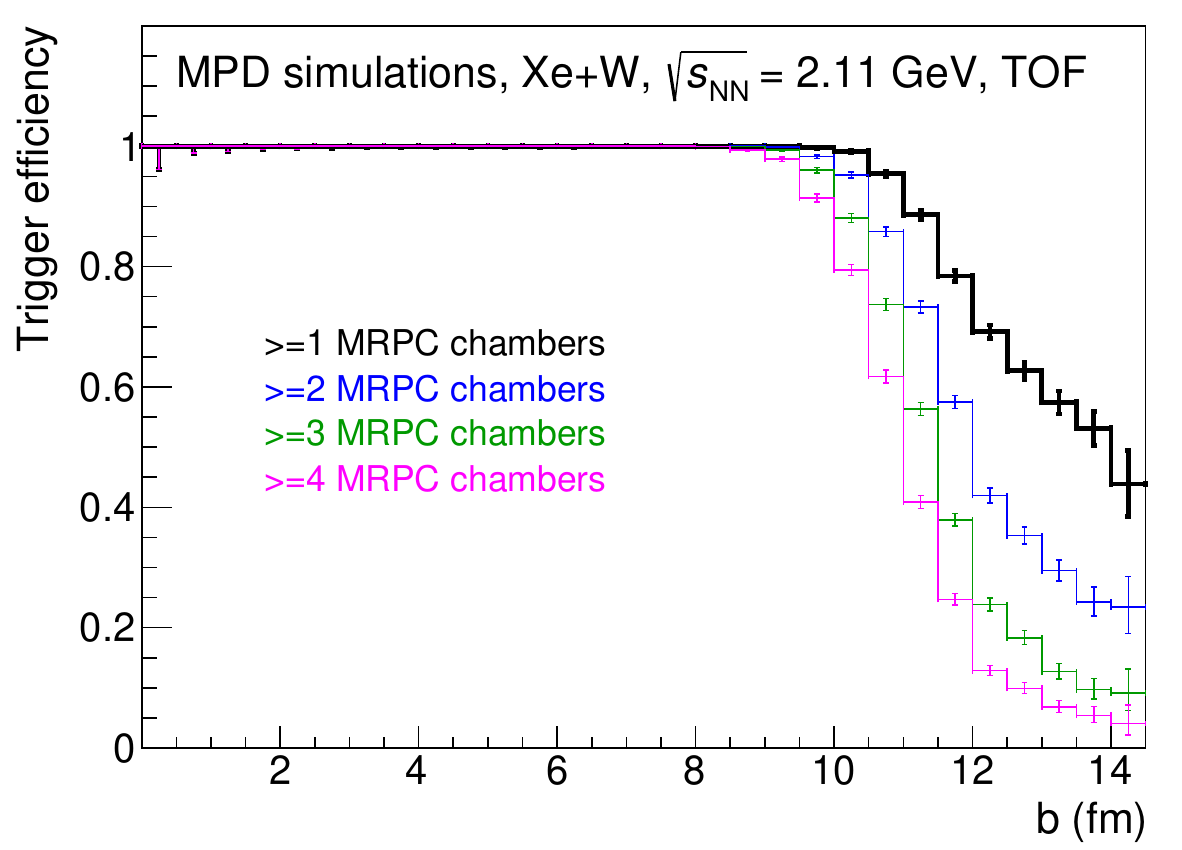}\\
\includegraphics[width=0.31\linewidth]{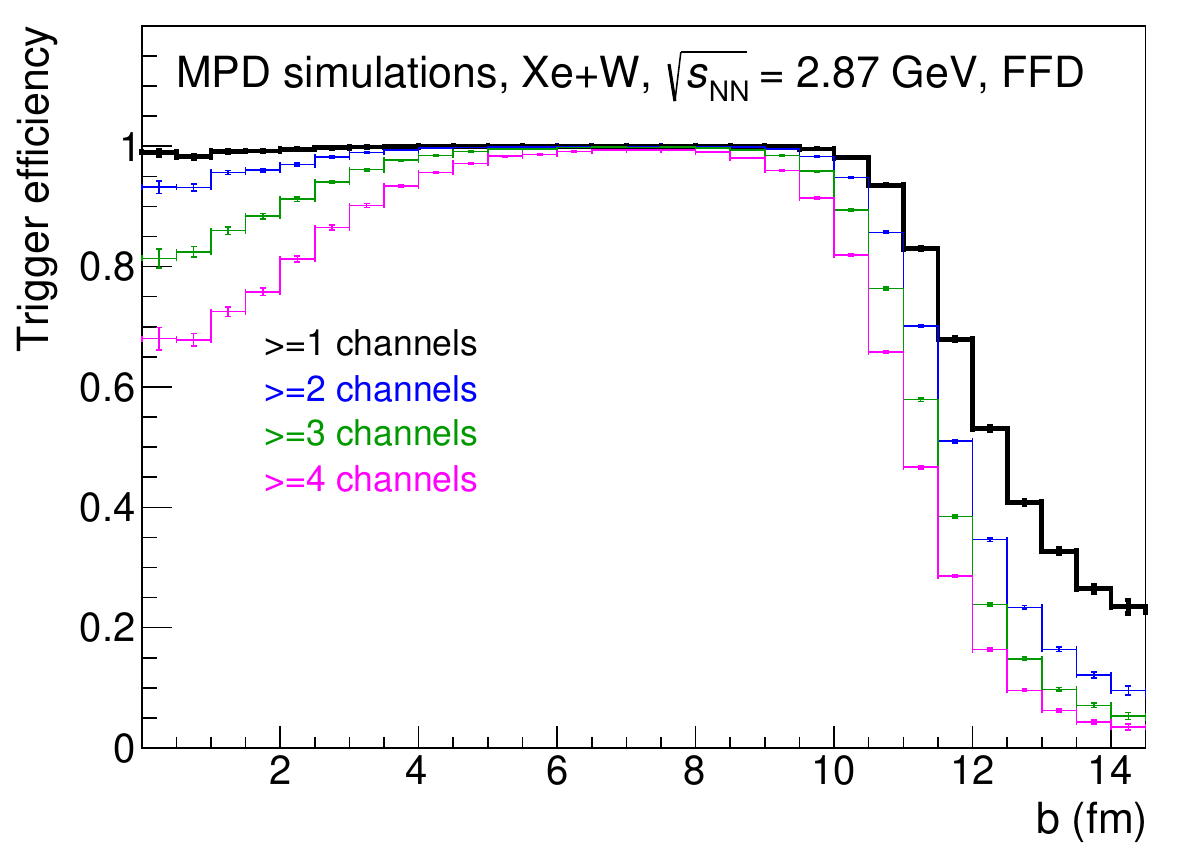}
\includegraphics[width=0.31\linewidth]{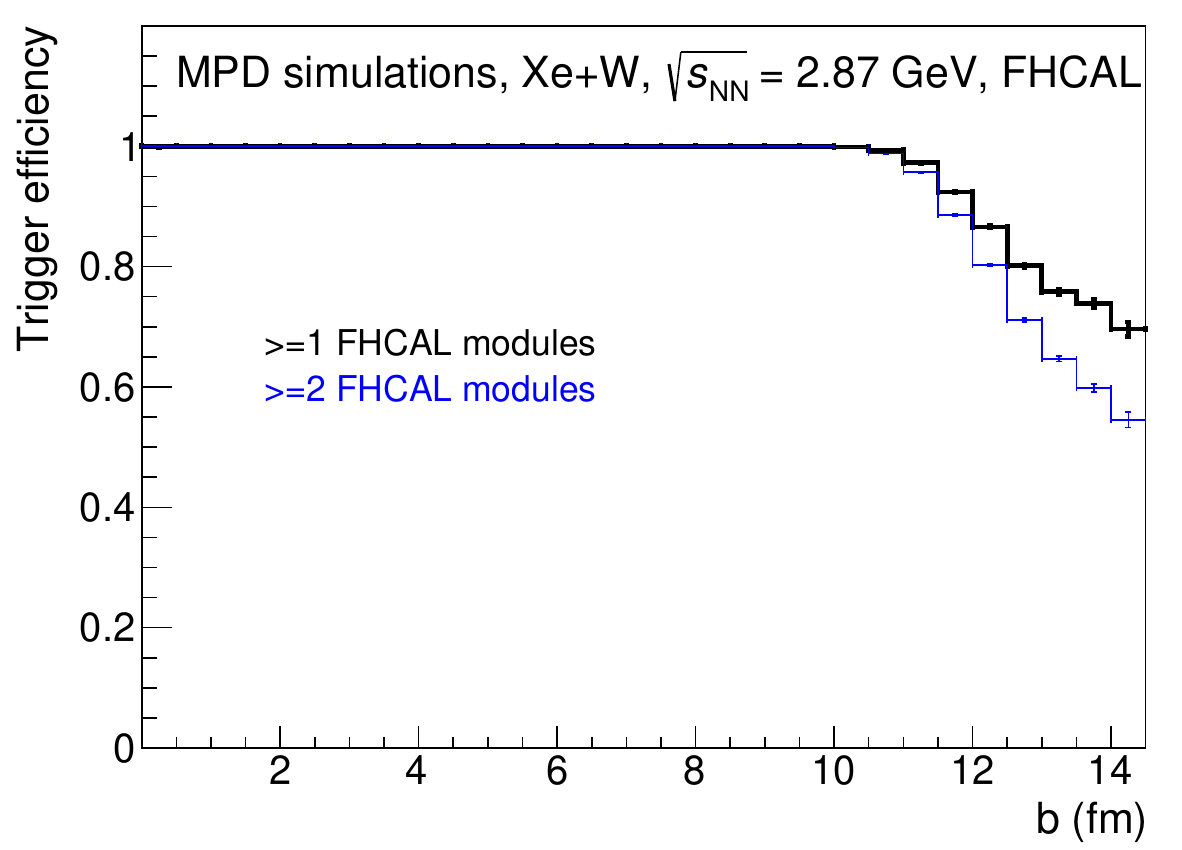}
\includegraphics[width=0.31\linewidth]{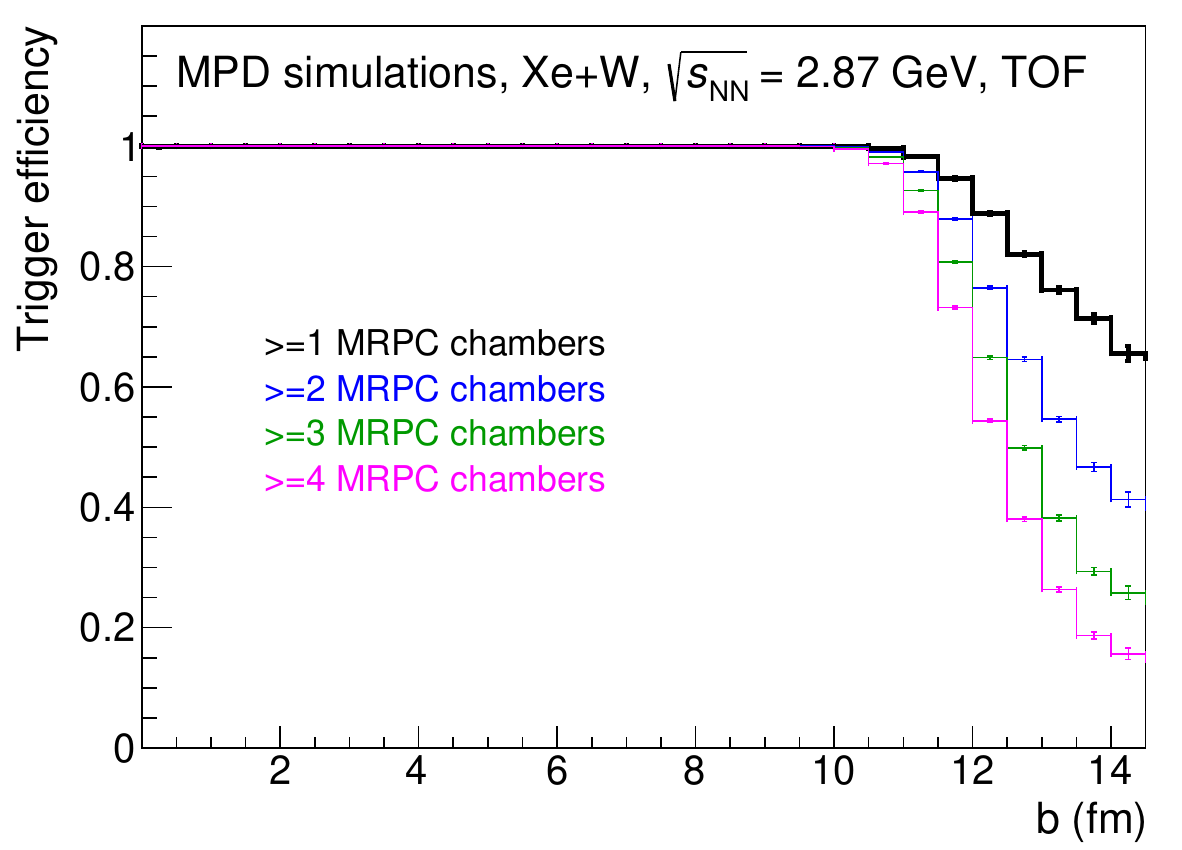}\\
\includegraphics[width=0.31\linewidth]{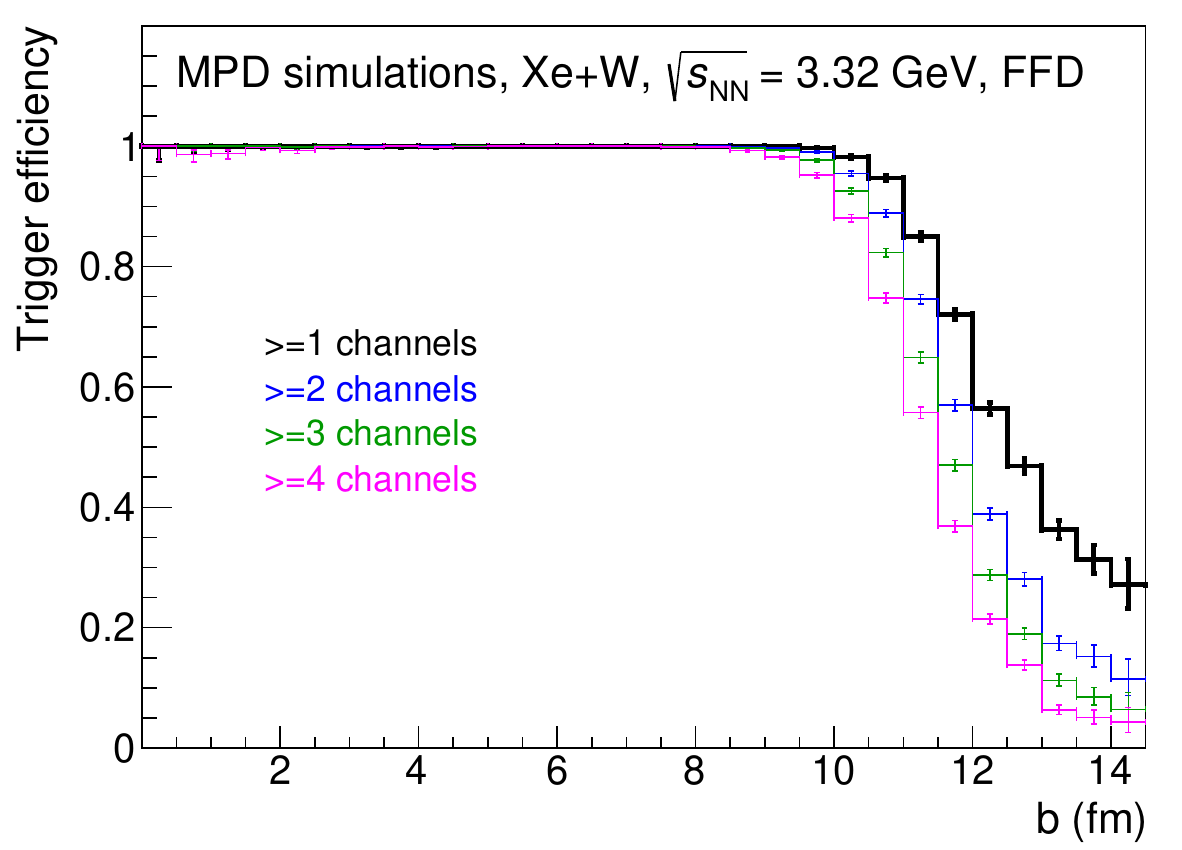}
\includegraphics[width=0.31\linewidth]{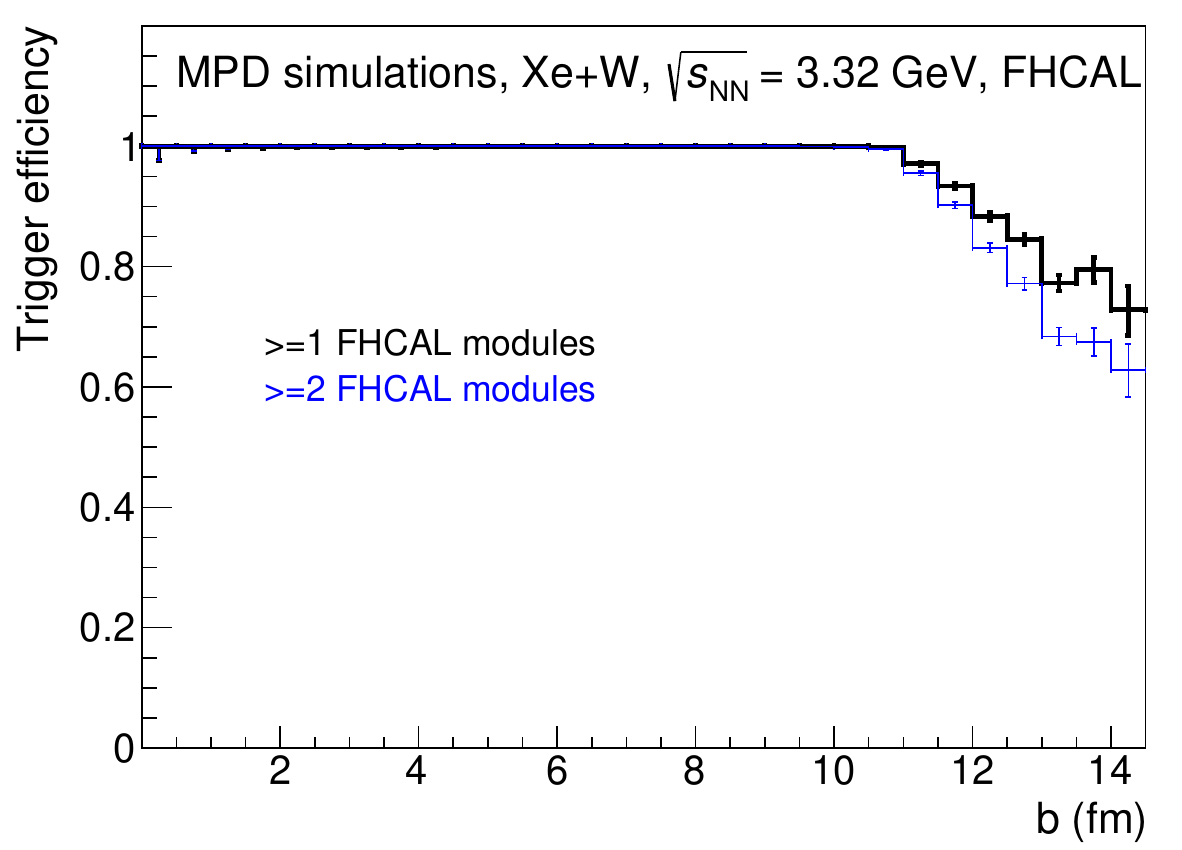}
\includegraphics[width=0.31\linewidth]{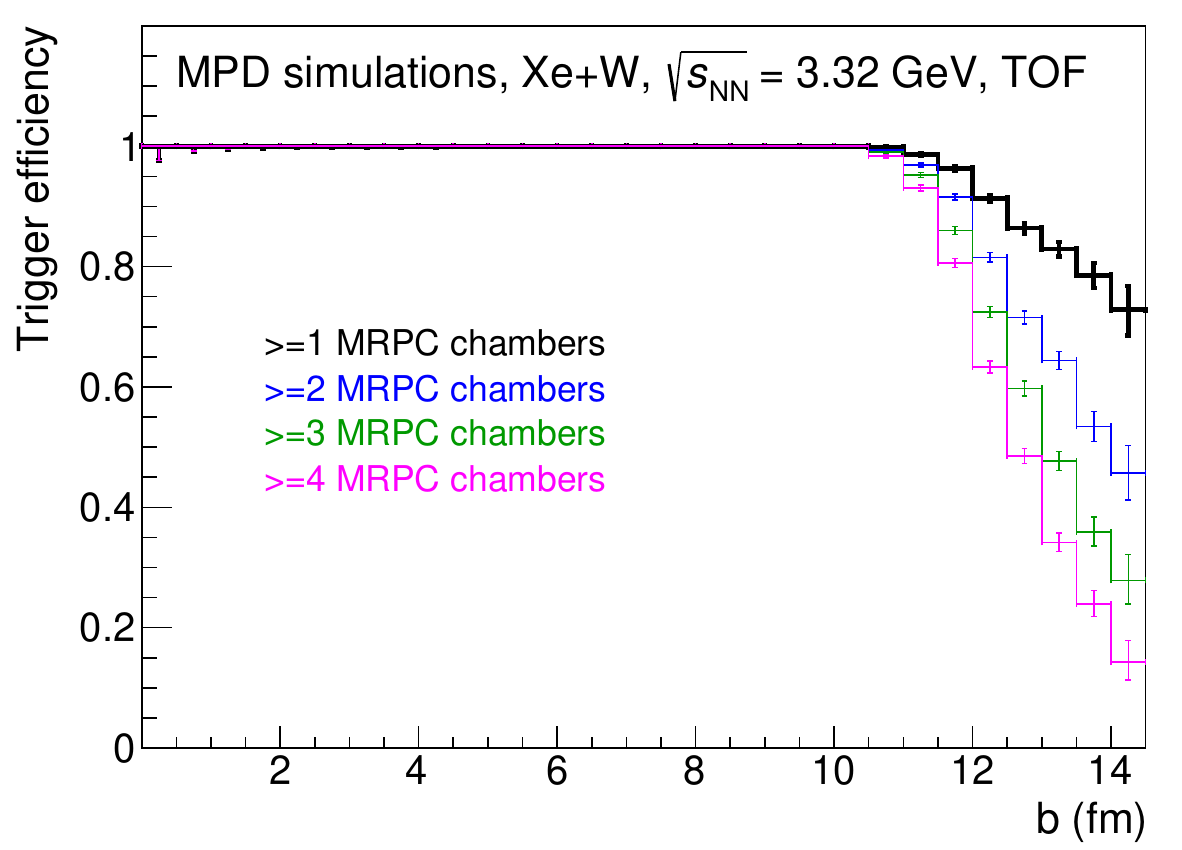}
\caption{Trigger efficiencies estimated for the \FFD (left), \FHCAL (middle) and \TOF (right) as a function of the impact parameter. Efficiencies are shown for three Xe-beam kinetic energies $T$ = \agev{0.5} (top), \agev{2.5} (middle) and \agev{4} (bottom). Different curves represent different thresholds on the number of fired channels, see text for details.}
\label{fig:fig02}
\end{figure*}

Operation of the \MPD in the fixed-target  configuration requires a robust and effective heavy-ion trigger system.
The trigger system of the \MPD uses signals from three subsystems: \FFD, \FHCAL and \TOF.  Only the \FFD and \FHCAL, located in the direction of the incident beam, detect the high flux of forward-going particles produced in heavy-ion collisions in the \FXT mode.
This prevents the online measurement of the collision time as well as the reconstruction of the event vertex coordinates as the time difference of signals in the two parts of the \FFD.
The \FFD and \FHCAL are able to trace the clock corresponding to the arrival of the beam bunch, although the bunch length ($\sim2$~m) limits the effective vertex resolution. Data taking without tight selections on the reconstructed vertex coordinate (wire location) may be prone to collecting background events from beam-gas and beam-pipe interactions. The \TOF subsystem generates a fast trigger signal for each of the 280 MRPC chambers hit by at least one charged particle.
The \TOF detects particles produced at central rapidity and is sensitive to events even with small multiplicity.
The \TOF subsystem cannot provide online timing information for the trigger system but can be used to confirm the trigger signals coming from the \FFD and/or \FHCAL.
The real situation with beam background and detector noise is not yet known.
To be prepared for different beam background and detector noise conditions, the trigger efficiencies for the \FFD, \FHCAL and the \TOF subsystems are estimated for different thresholds on the number of fired channels.

Figure~\ref{fig:fig02} shows the trigger efficiency calculated for the \FFD, \FHCAL and \TOF detectors as a function of impact parameter for Xe+W collisions at Xe-beam kinetic energies $T$ = 0.5, 2.5 and \agev{4} simulated using the DCM-QGSM-SMM event generator. The trigger efficiencies are shown for different thresholds on the number of fired channels for each subsystem. The best performance of the trigger system is achieved for heavy-ion collisions at highest energies.
The trigger performance at $T$ = \agev{4} looks very promising, and the inefficiency of the trigger system can be easily corrected for in the physics analyses.
The trigger efficiency of the \FFD, which is considered as the main trigger detector, is worse at intermediate energy $T$ = \agev{2.5}.
However, with extra studies based on \FHCAL and/or \TOF triggered events, the inefficiency of the \FFD can be reliably estimated.
The trigger performance of the \FFD\ at the lowest energy $T$ = \agev{0.5} is unacceptable for physics analysis, and the trigger inefficiency cannot be corrected with a reasonable degree of uncertainty. The trigger system may fire on $\sim40\%$ of central collisions, but the collected data sets will be useful only for technical performance studies. To minimize the contribution of electromagnetic events (electromagnetic dissociation of nuclei and dielectron pair production) to the collected data sets and suppress background events, the \FFD and \FHCAL trigger signals should be considered in coincidence with \TOF signals above a specified threshold. Given the high efficiency of \TOF, this should not significantly affect the overall trigger efficiency.

\subsection{MPD central barrel acceptance}

\begin{figure*}[b!]
\centering
\includegraphics[width=0.32\linewidth]{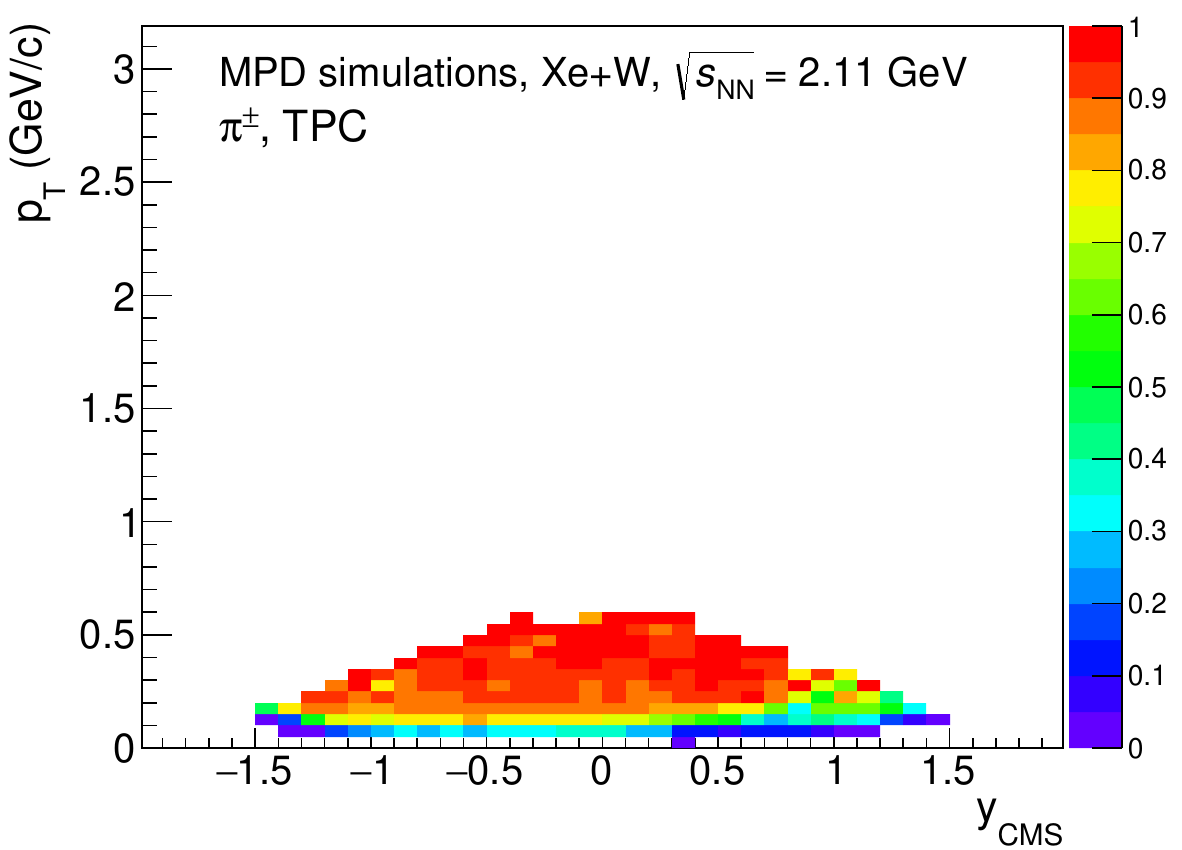}
\includegraphics[width=0.32\linewidth]{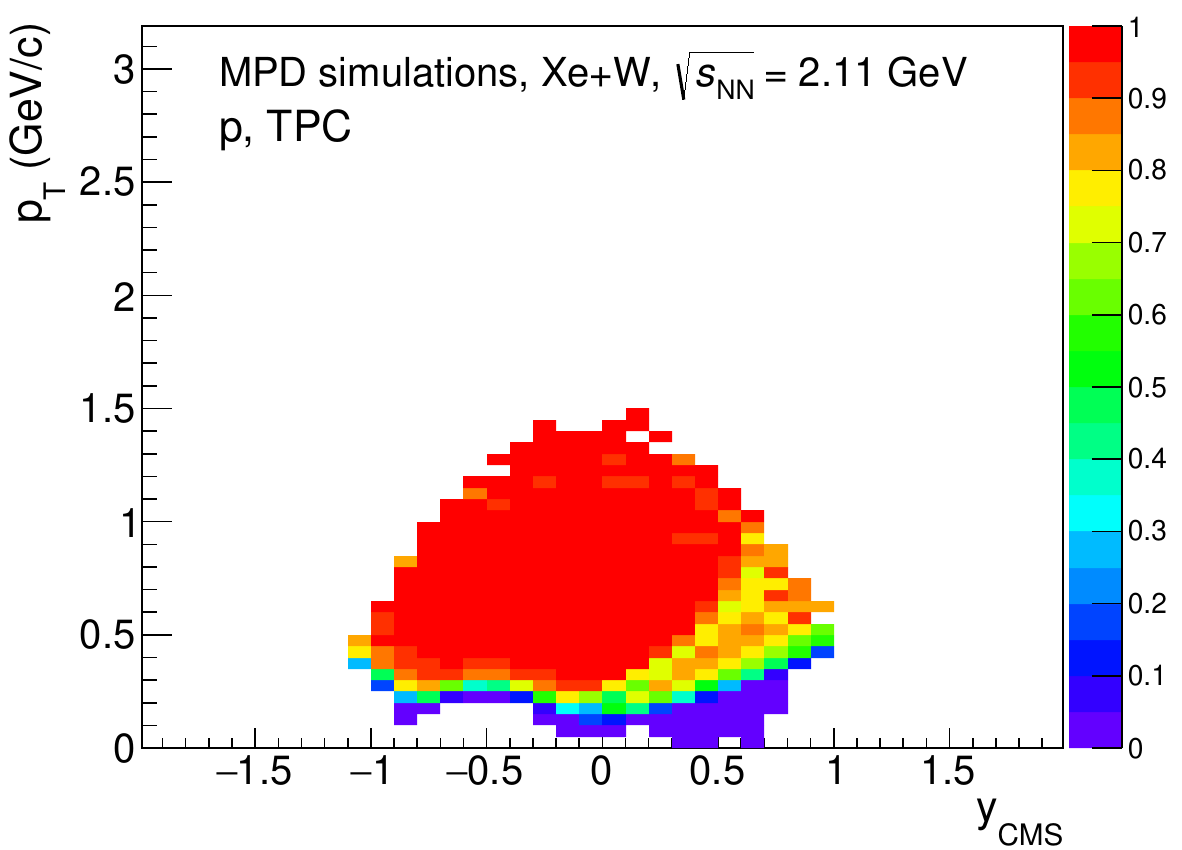}
\includegraphics[width=0.32\linewidth]{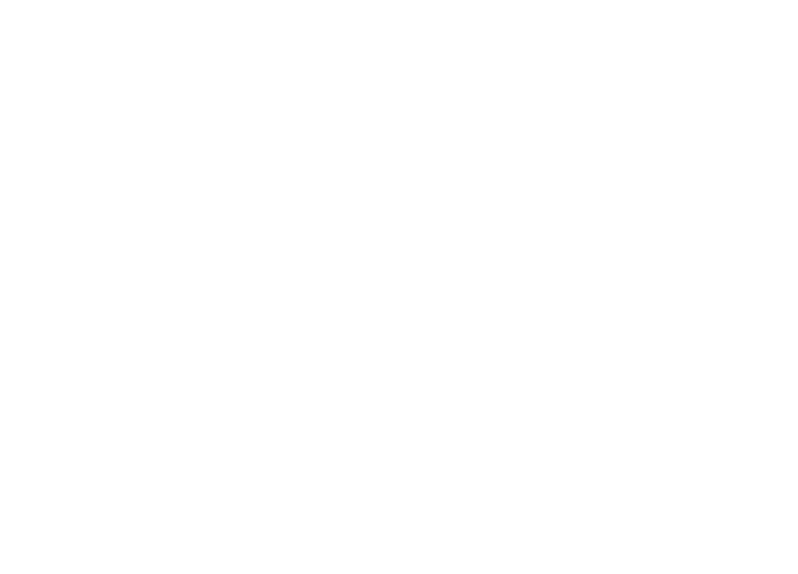}\\
\includegraphics[width=0.32\linewidth]{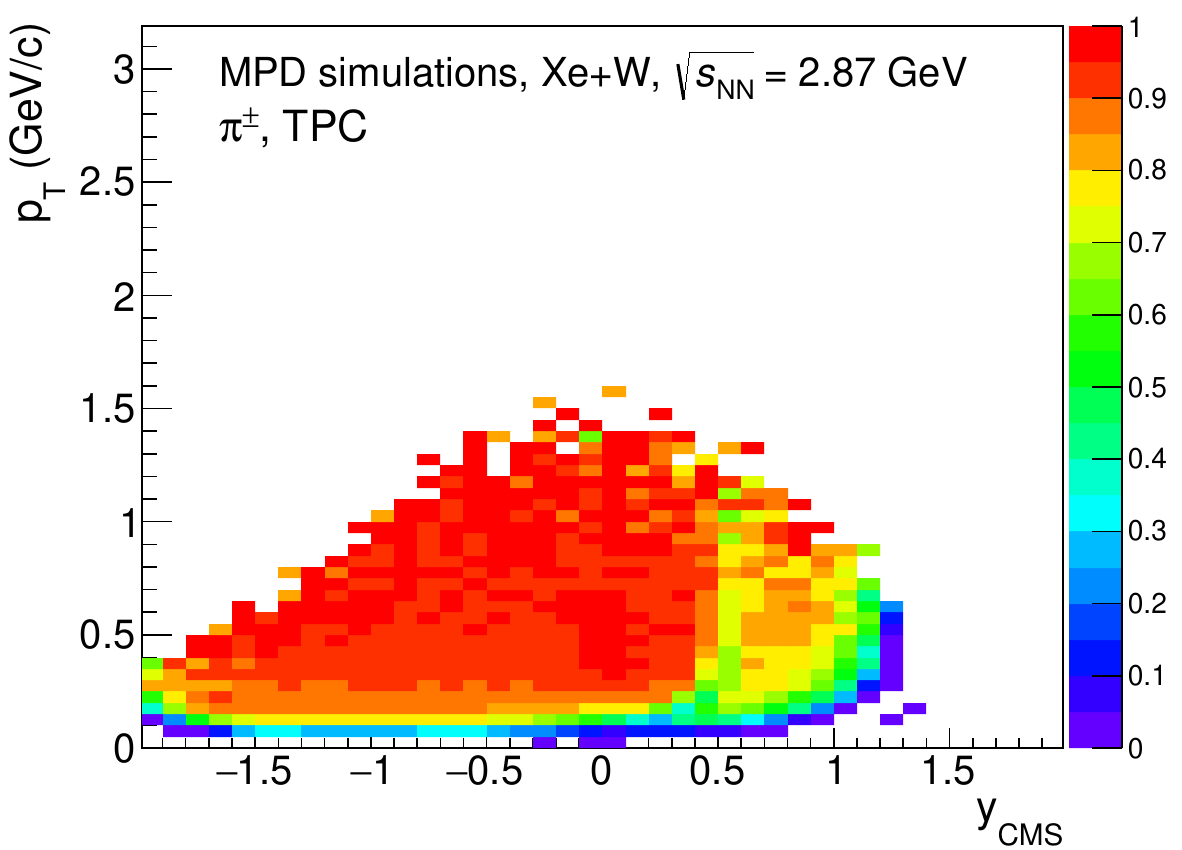}
\includegraphics[width=0.32\linewidth]{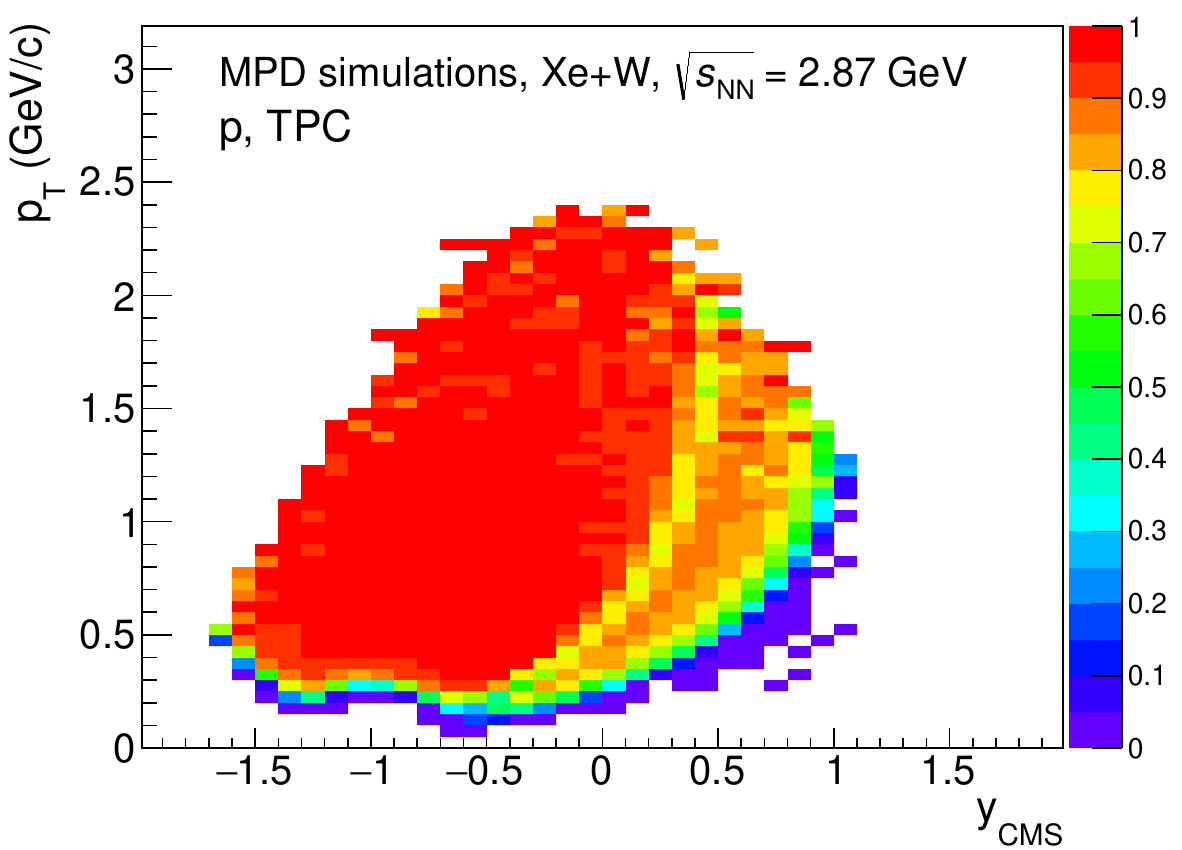}
\includegraphics[width=0.32\linewidth]{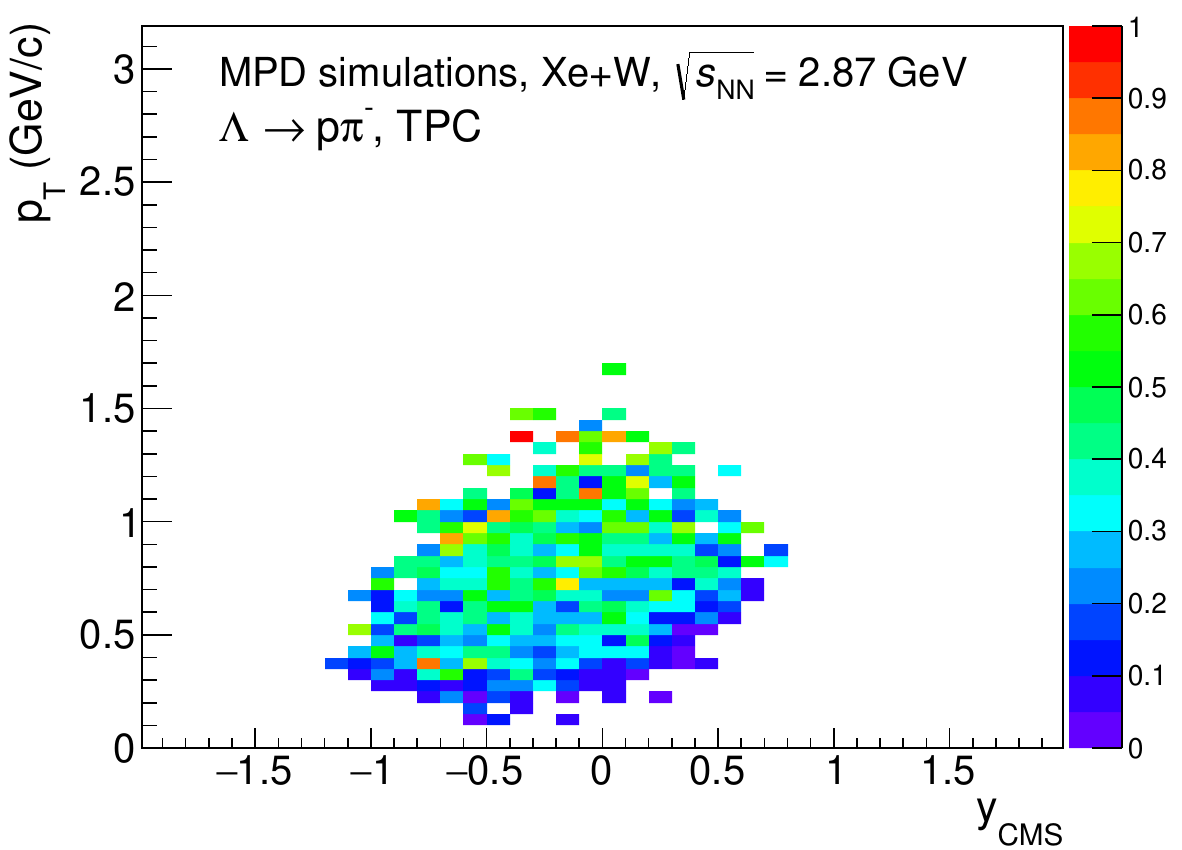}\\
\includegraphics[width=0.32\linewidth]{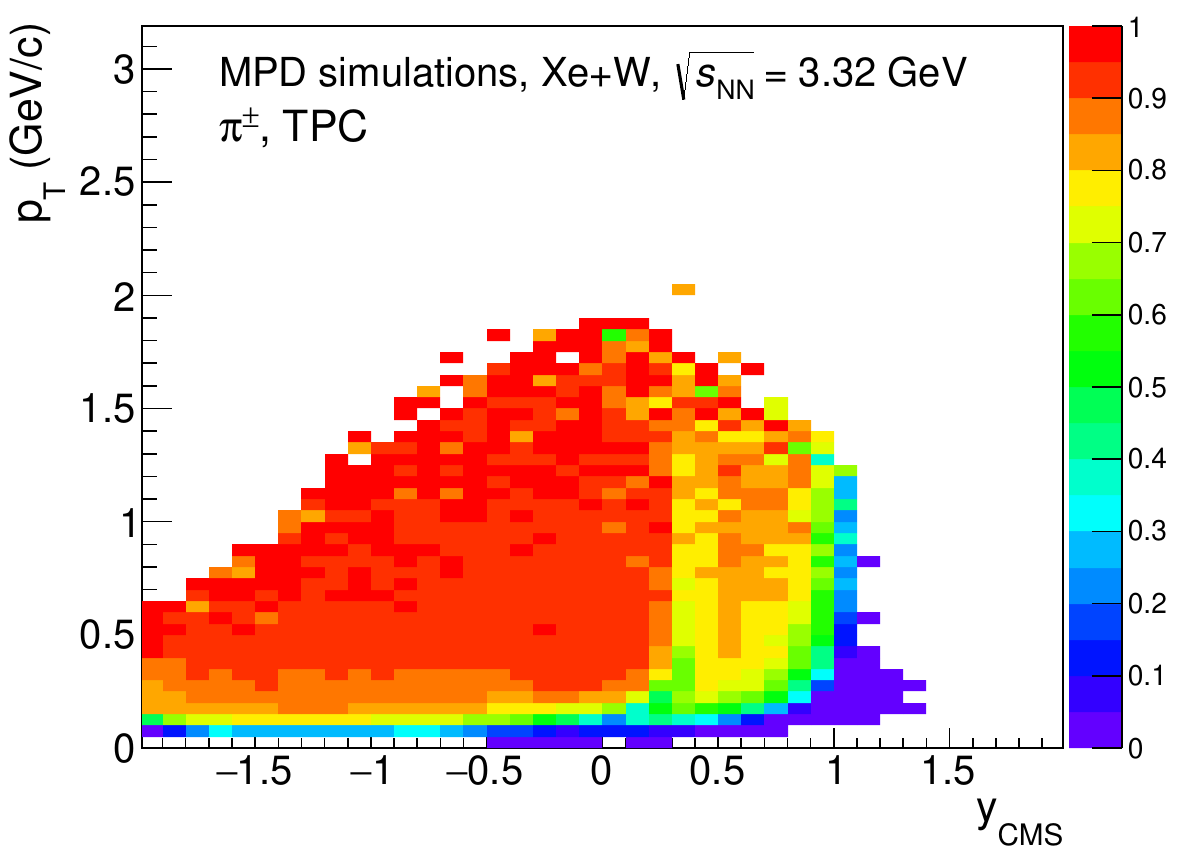}
\includegraphics[width=0.32\linewidth]{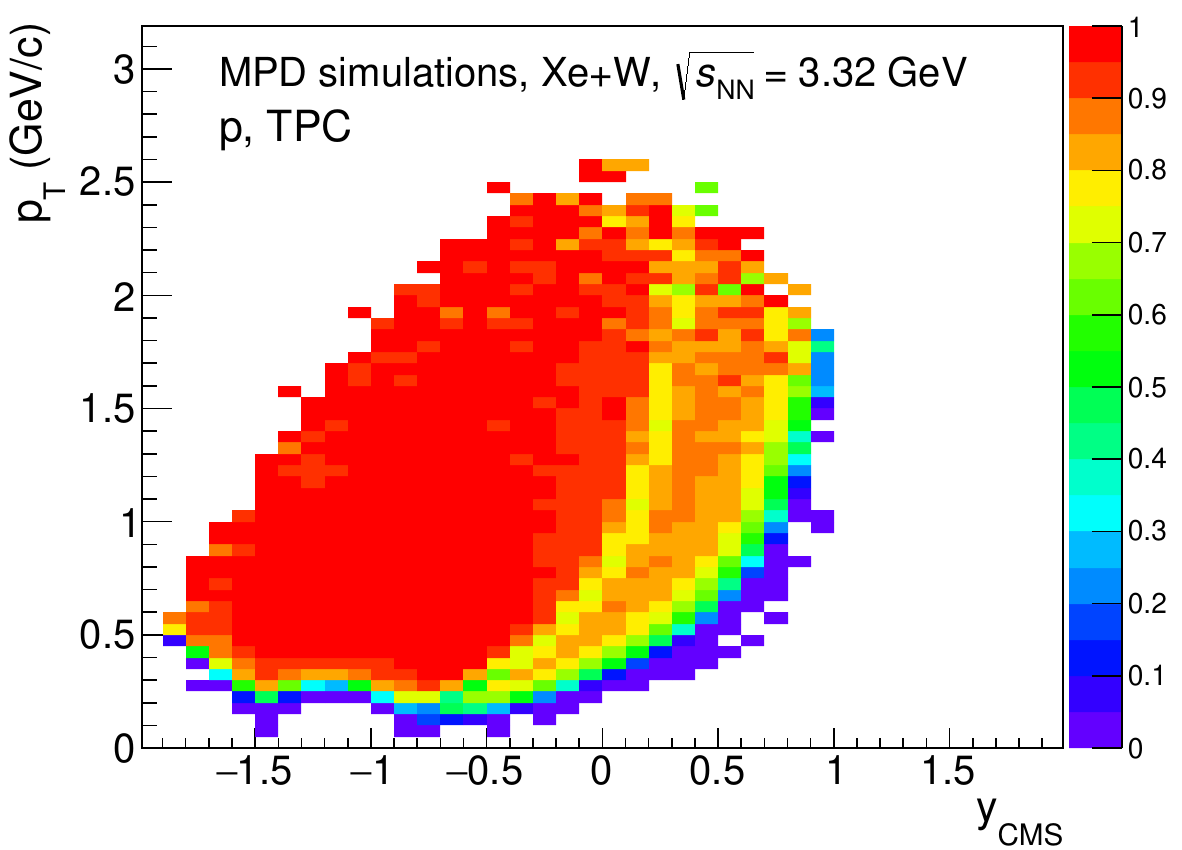}
\includegraphics[width=0.32\linewidth]{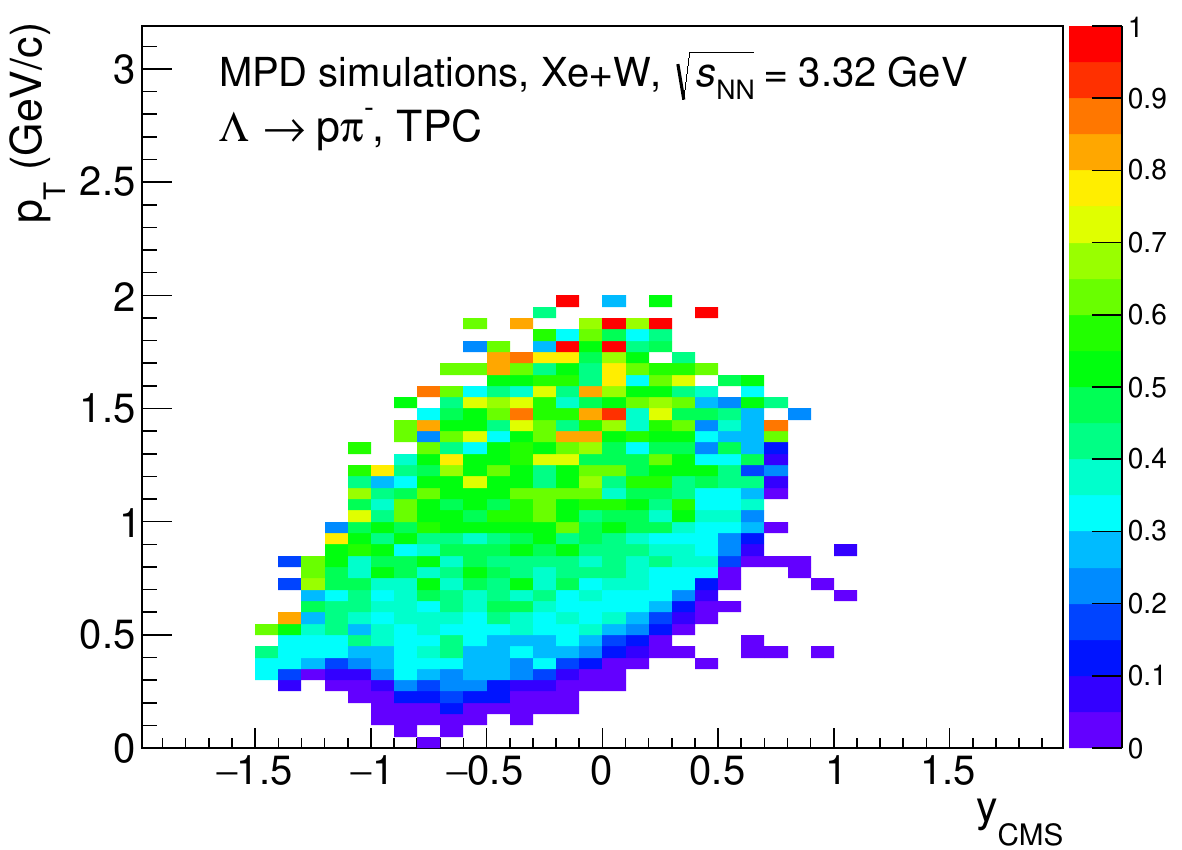}
\caption{Reconstruction efficiency for $\pi^{\pm}$  (left), p (middle) and $\Lambda$-hyperons (right) as a function of particle transverse momentum and rapidity in the center-of-mass system when particle reconstruction requires information only from the \TPC. The results are shown for three Xe-beam kinetic energies $T$ = \agev{0.5} (top), \agev{2.5} (center) and \agev{4} (bottom). At a lower energy of $T$ = \agev{0.5}, $\Lambda$ hyperons with a mass of $1.115$ \GeVcsq are not produced.}
\label{fig:fig03}
\end{figure*}

\begin{figure*}[t]
\centering
\includegraphics[width=0.32\linewidth]{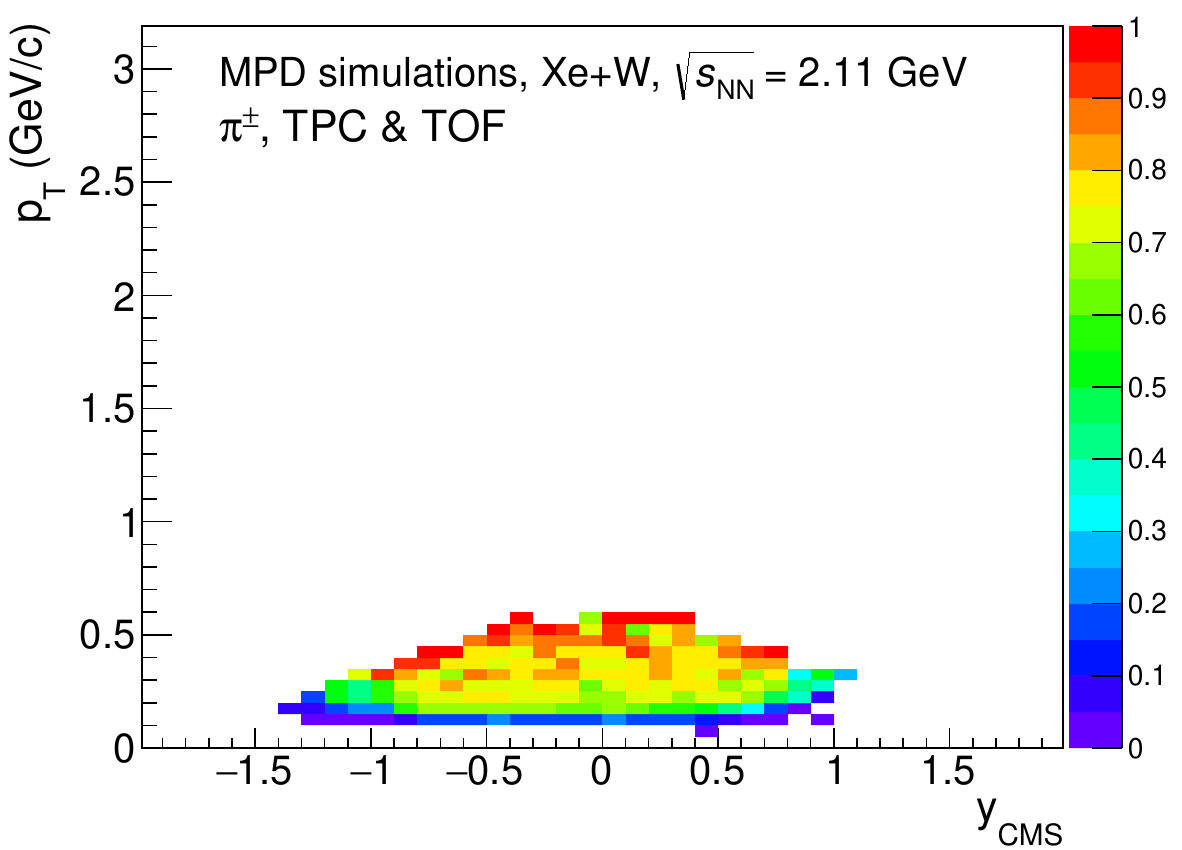}
\includegraphics[width=0.32\linewidth]{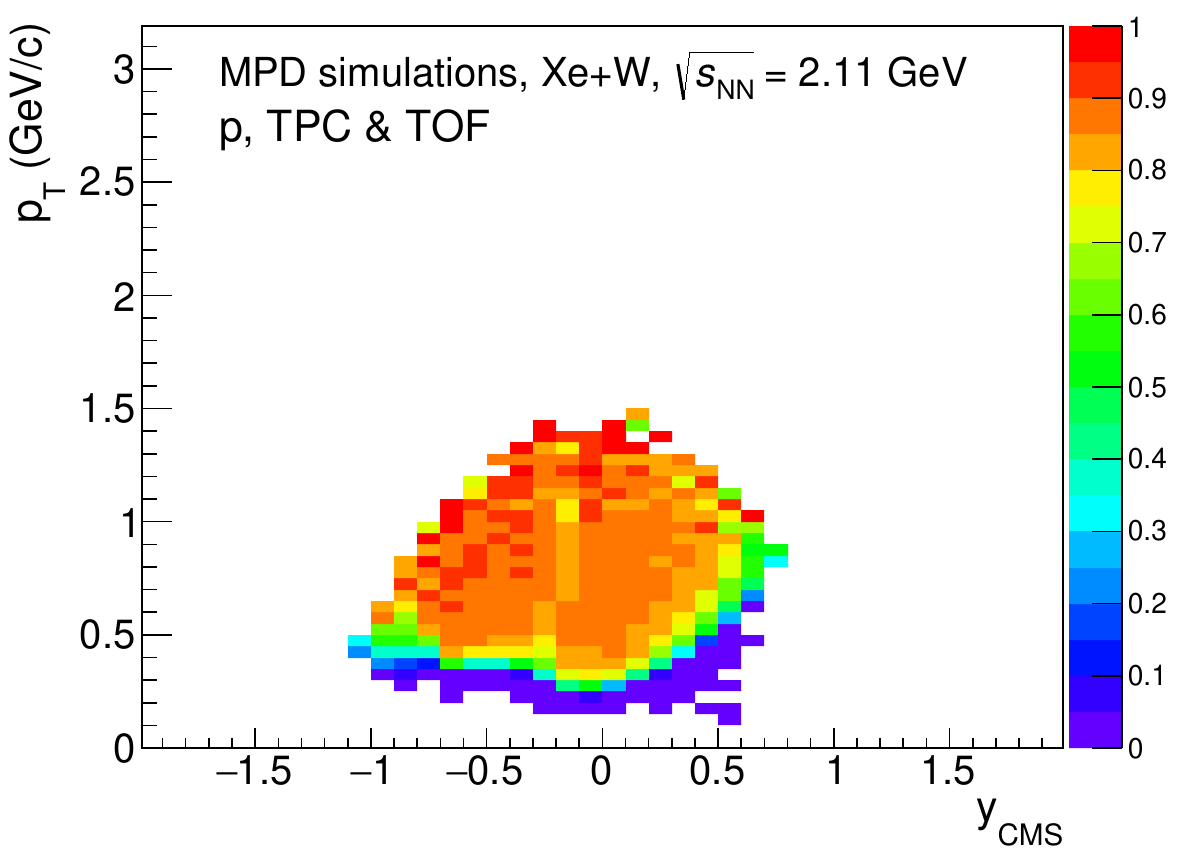}
\includegraphics[width=0.32\linewidth]{DetectorFigs/Blank.png}\\
\includegraphics[width=0.32\linewidth]{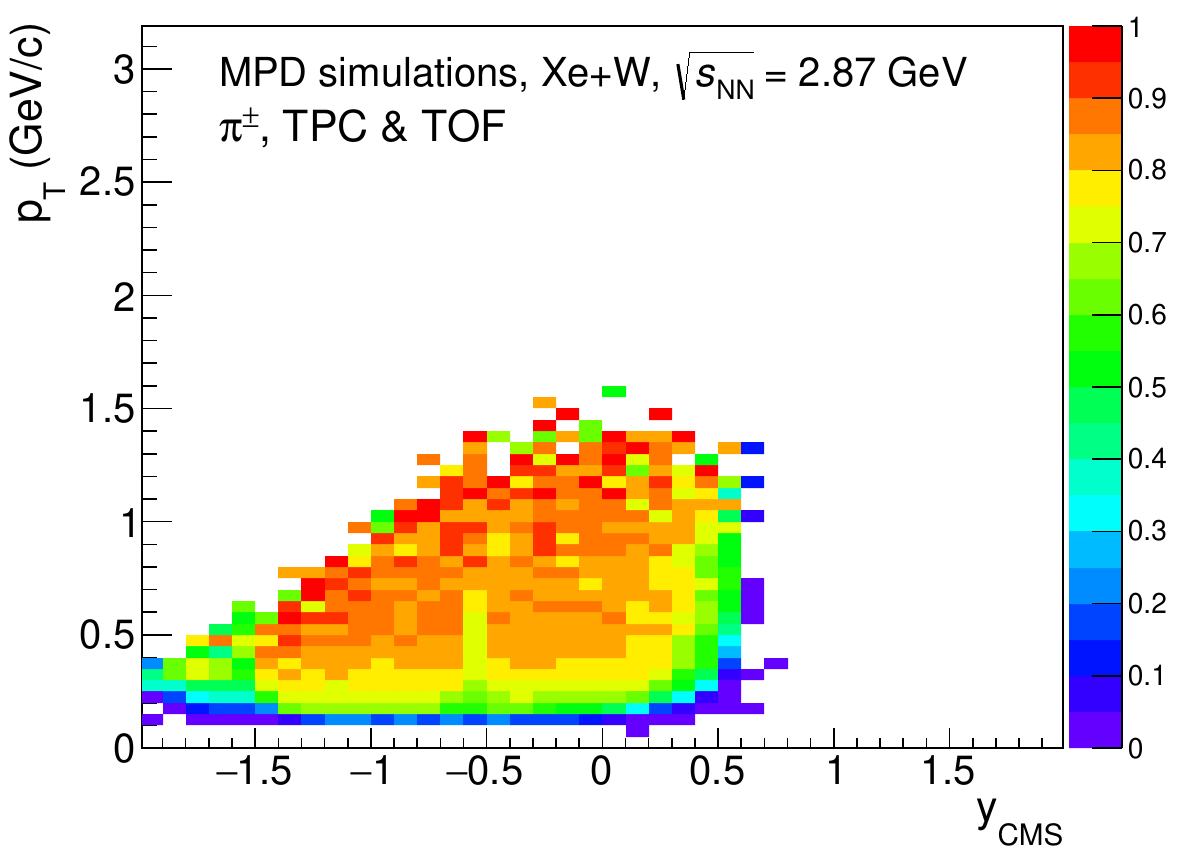}
\includegraphics[width=0.32\linewidth]{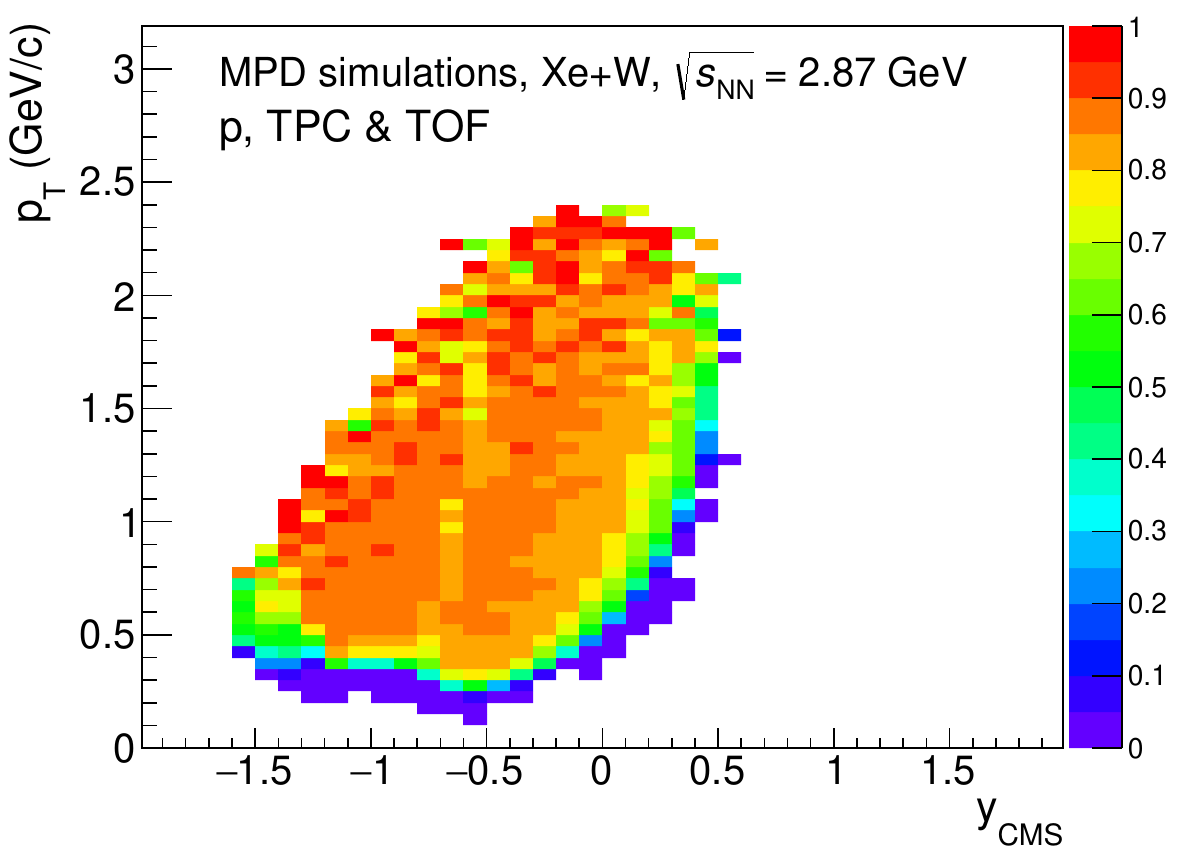}
\includegraphics[width=0.32\linewidth]{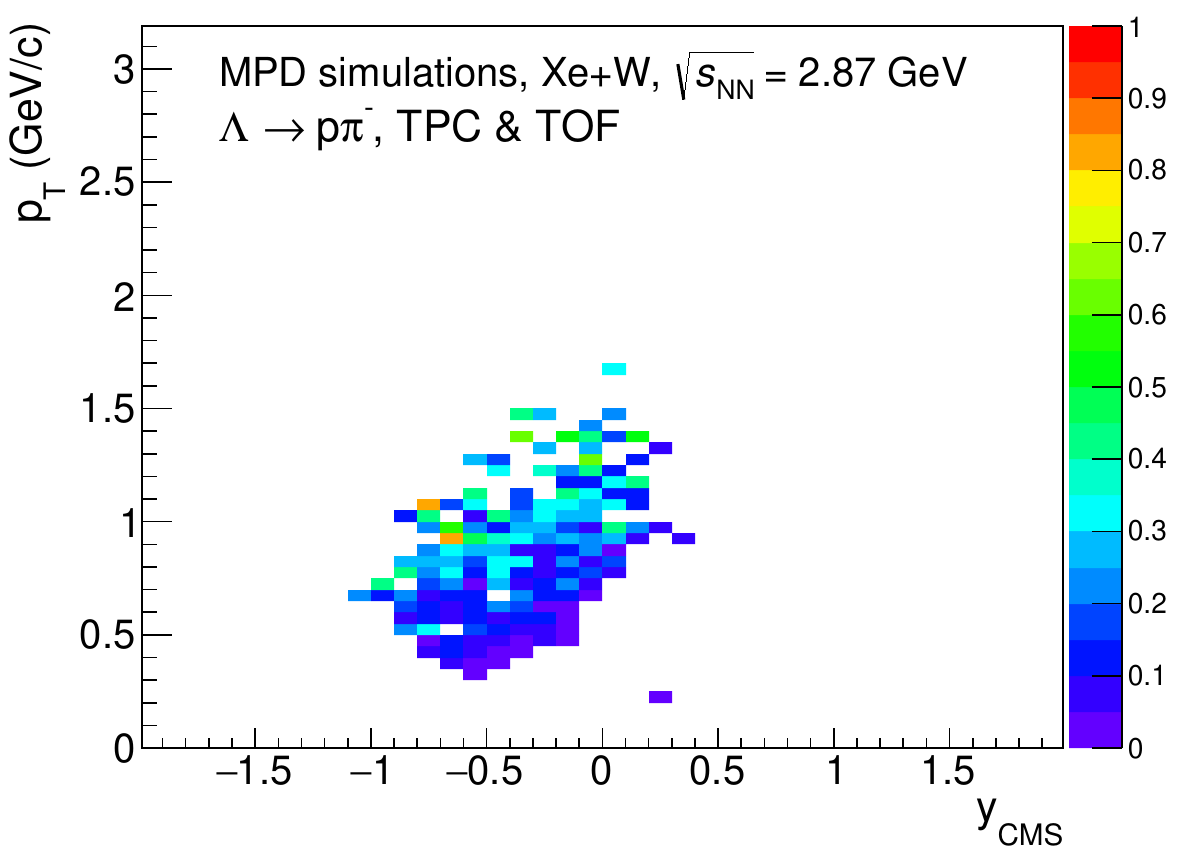}\\
\includegraphics[width=0.32\linewidth]{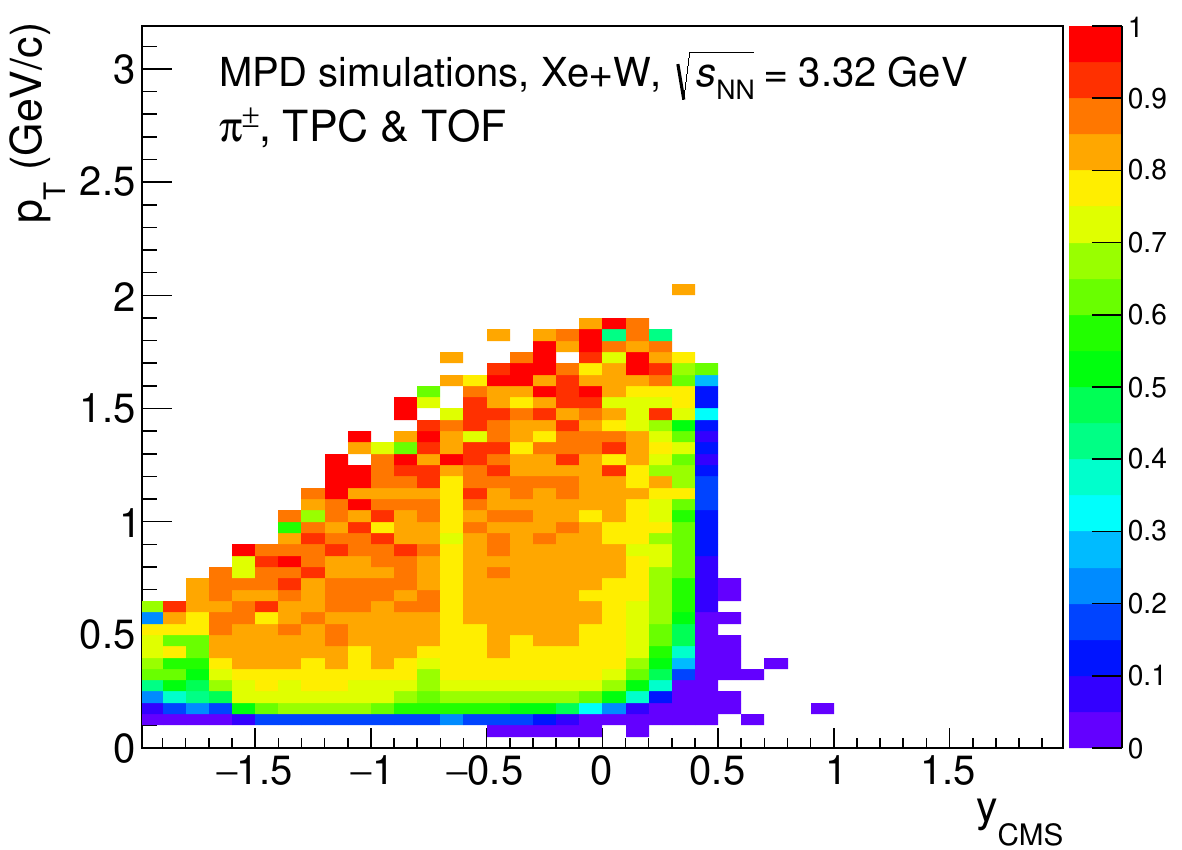}
\includegraphics[width=0.32\linewidth]{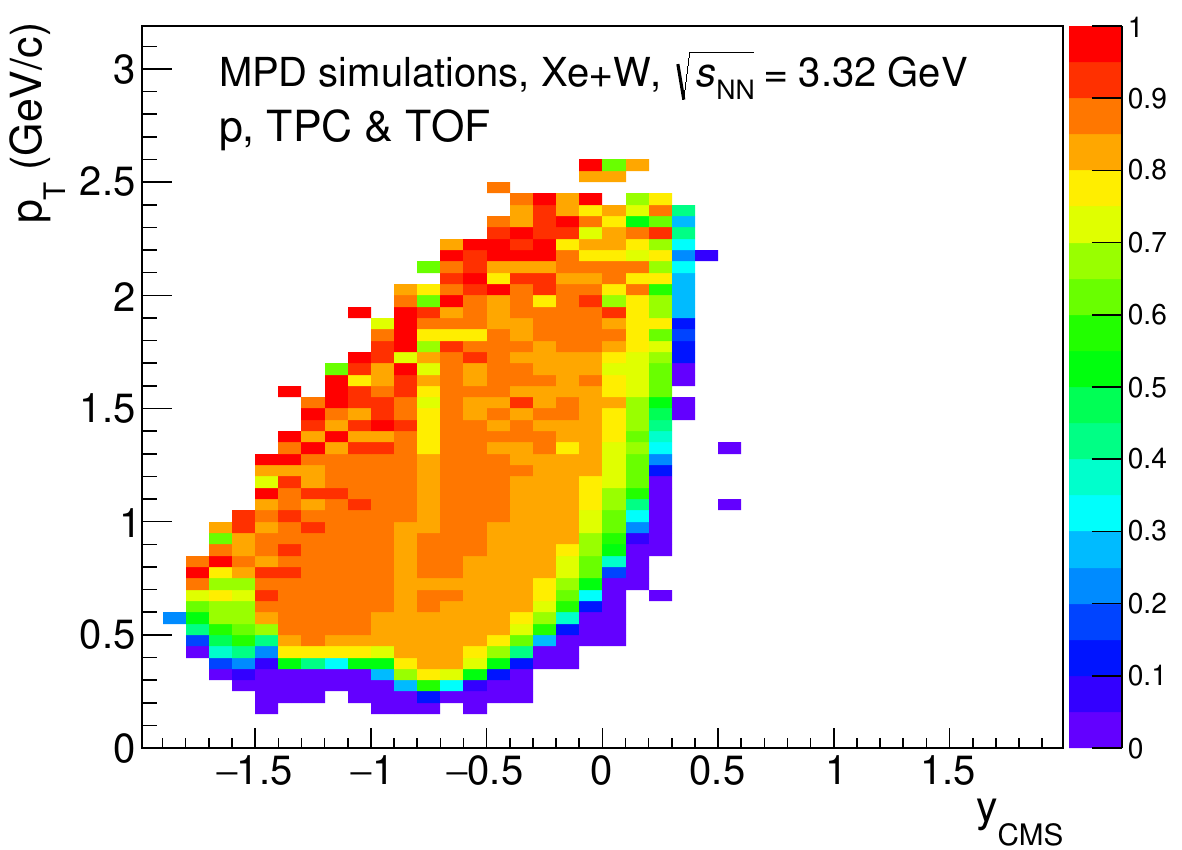}
\includegraphics[width=0.32\linewidth]{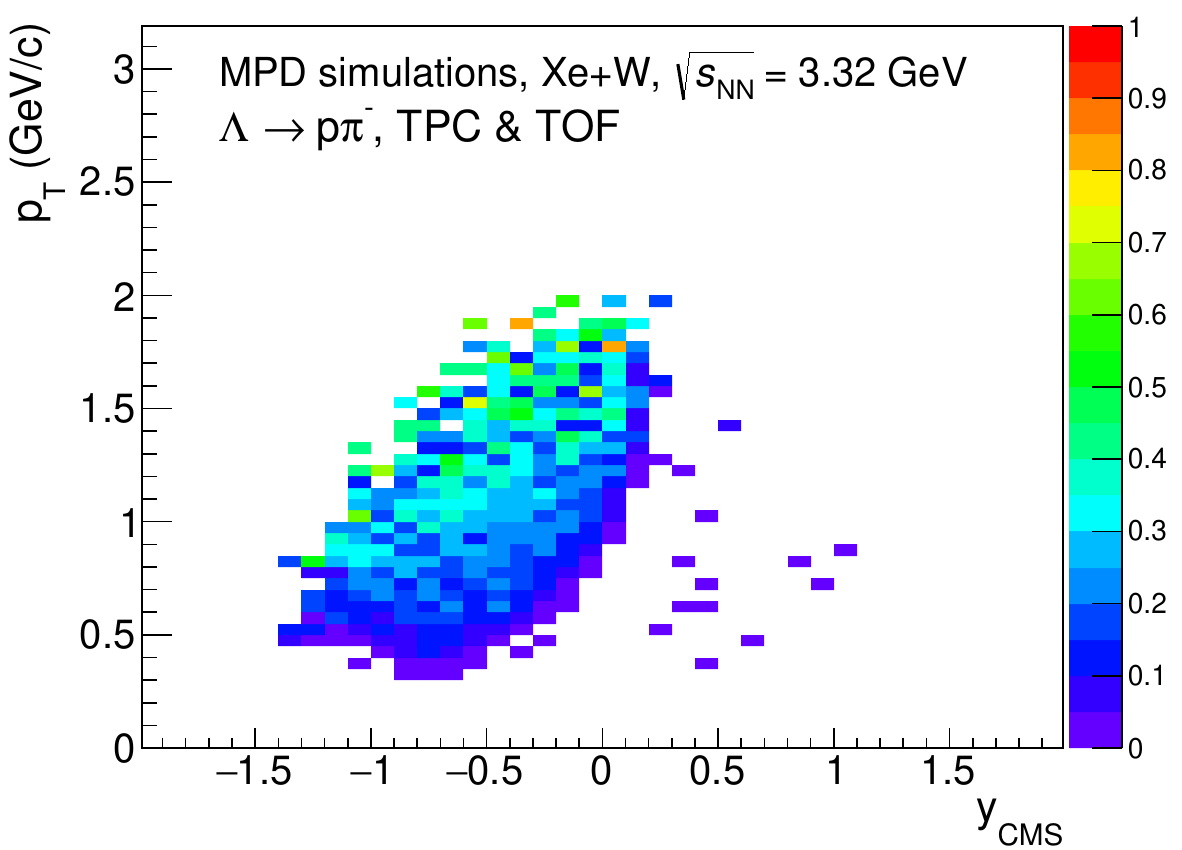}
\caption{Reconstruction efficiency for $\pi^{\pm}$  (left), p (middle) and $\Lambda$-hyperons (right) as a function of particle transverse momentum and rapidity in the center-of-mass system when particle reconstruction requires information from the \TPC and \TOF. The results are shown for three Xe-beam kinetic energies $T$ = \agev{0.5} (top), \agev{2.5} (center) and \agev{4} (bottom). At a lower energy of $T$ = \agev{0.5}, $\Lambda$ hyperons with a mass of $1.115$  \GeVcsq are not produced.}
\label{fig:fig04}
\end{figure*}

Due to the shift of the center-of-mass rapidity in the  \FXT mode,
the central barrel acceptance may be insufficient for detecting particles produced at midrapidity. The midrapidity region is of utmost interest because it provides access to the highest baryon density combined with significant energy density, which is crucial for exploring the phase diagram of QCD. For numerical estimates, the reconstruction efficiency for various identified particles was evaluated using very loose selections for tracks in the \TPC and \TOF subsystems: more than 10 hits in the \TPC, primary tracks matched to the event vertex within 2~cm.  Figure~\ref{fig:fig03} shows the reconstruction efficiency estimated for charged pions, protons and neutral $\Lambda$-hyperons in the case when tracks are reconstructed and identified in the \TPC.
Figure~\ref{fig:fig04} shows similar results for the case when tracks are required to be matched and identified in the \TOF within $3\sigma$.
Similar results were also obtained for other hadrons, such as $\rm{K}^{\pm}$, $\rm{K}_{s}^{0}$, $\rm{K}^{*}(892)^{0}$, $\varphi(1020)$, $\Sigma(1385)^{\pm}$, etc. The general conclusion from these studies is that the acceptance of the central barrel shifts towards negative rapidity at higher beam energies. While at the lowest beam energy $T$ = \agev{0.5}, the central barrel provides full momentum coverage for light and heavy hadrons at $|\ycms|< 0.5$, at higher energies $T$ = 2.5 and \agev{4} the estimated efficiency becomes asymmetric with respect to $\ycms$ = 0.   The effect is more pronounced when track matching to the \TOF is required.  For example, at an energy of $T$ = \agev{4}, measurements for protons with \TPC and \TOF will be limited in momentum for positive rapidity. Measurements in the full momentum range at midrapidity are still possible, but only in the asymmetric rapidity range $-0.5 < \ycms < 0$.

\subsection{Optimal beam energy}
As can be seen from the presented results, the requirements for maximum efficiency of the trigger system and maximum acceptance of the central barrel of the experimental setup are somewhat contradictory. Higher trigger system efficiency is achieved at higher interaction energies, which is obviously related to the higher multiplicity of produced particles. At the same time, wider coverage of the central barrel in terms of transverse momentum and center-of-mass rapidity favours lower interaction energies.
Based on the expected capabilities of the NICA accelerator complex in the first phase of operation, the estimated parameters of the trigger system, and the acceptance of the \MPD experimental setup, the most suitable beam energy for collisions with a fixed target is $T$ = \agev{2.5}. This determines the choice of the configuration for which the performance of the \MPD experiment is evaluated in detail in the following sections.

\section{Global event characterization}
Global event characterization in heavy-ion collisions is essential for correlating the initial interaction geometry with the final-state particle observables.
Event centrality is used to classify collisions based on their impact parameter ($b$), ranging from the ``central'' ($b$ $\sim$ 0) to the ``peripheral'' ($b$ close to the sum of radii of colliding nuclei) collisions. Experimentally, the event centrality is typically determined by measuring the multiplicity of particles at midrapidity or the energy deposited at forward rapidity in hadron calorimeters.
Complementing this, events can be characterized by the event plane, which represents the estimated orientation of the reaction plane,  the collision's symmetry plane.
Since the overlap region of two nuclei is azimuthally asymmetric and approximately elliptic, this creates pressure gradients that drive collective flow.
By correlating the angular particle distributions with the event plane, one can study the anisotropy of particle emission and preferred particle spin orientation. In this section, we discuss the event centrality and event plane determination for the fixed-target \XeW collisions at \twonine using signals measured in the central barrel and forward detectors of the \MPD.

\subsection{Determination of event centrality using the \TPC}
\label{subsec:centrality}
In relativistic heavy-ion collisions, the measurement of centrality via the multiplicity of charged particles at midrapidity relies on the monotonic correlation between the impact parameter and particle production, where a smaller impact parameter leads to a greater number of participant nucleons and higher energy density. For the initial stage of the \MPD project, the centrality estimation is based on midrapidity multiplicity measured in the \TPC. A primary advantage of this approach  is the narrow correlation width between the multiplicity and the impact parameter, combined with the fact that the \TPC is optimized for maximum tracking efficiency at midrapidity. However, this method faces significant drawbacks, most notably the auto-correlation bias that arises when the same particles are used both to define centrality and to analyse physical observables. Nevertheless, even without invoking alternative techniques \cite{MPD:2022qhn}, the multiplicity-based centrality provides sufficient precision for the current analyses described in the paper.

\begin{figure}[ht]
\centering
\includegraphics[width=0.7\linewidth]{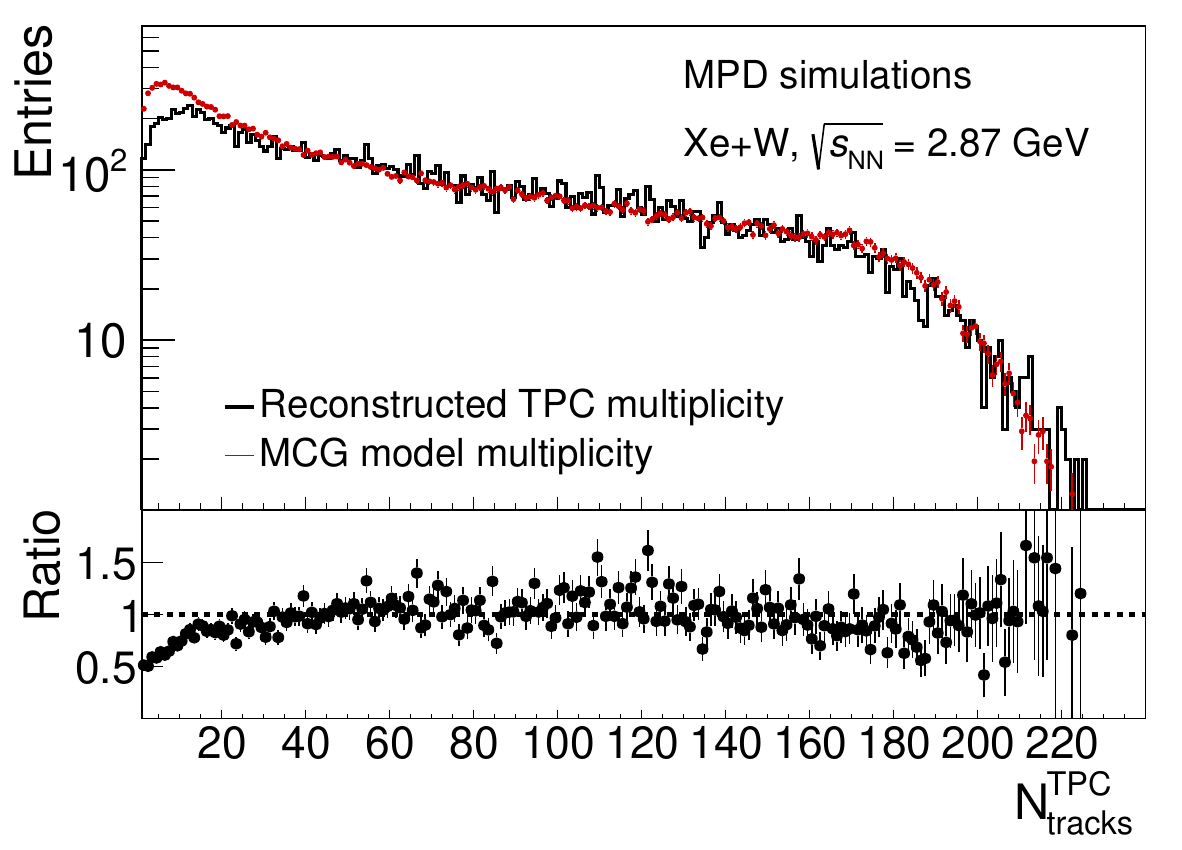}
\caption{Charged-particle multiplicity distributions for \XeW collisions at \snn = 2.87~GeV, comparing measured \TPC data (black) and MCG simulations (red). The events were generated using UrQMD and reconstructed within the \mpdroot framework. The bottom part of the figure shows the ratio of the reconstructed and MCG simulated multiplicity distributions.\label{fig:mcg}}
\end{figure}

To study the centrality, events generated with the UrQMD event generator were used, with the impact parameter ranging from 0 to 16 fm. The events were subsequently processed through \mpdroot. Following the event reconstruction in \mpdroot, a selection criterion was applied requiring the reconstructed vertex to be within 2~cm of the nominal target position along the beam axis.
To satisfy the minimal trigger conditions, events are required to fire at least one tower in the forward hadron calorimeter \FHCAL. The track reconstruction utilizes relatively loose selection criteria: the number of \TPC hits $N_\mathrm{hits}^\mathrm{TPC} > 24$, transverse momentum $\pT > 0.1$~\GeVc, matching to the primary vertex within 2~cm, and pseudorapidity $|\eta_\mathrm{CMS}| < 1.0$, where $\eta_\mathrm{CMS} = \eta_\mathrm{LAB} - 0.99$. Each track is corrected for the \TPC reconstruction efficiency, calculated as a function of track pseudorapidity and transverse momentum.
The representative track multiplicity distribution reconstructed in the \TPC is shown by black markers in Figure~\ref{fig:mcg}.
Event centrality is defined as a percentile of the total multiplicity distribution with a maximum value of $91\%$ corresponding to the combined efficiency of the trigger selection and the requirement of at least one reconstructed \TPC track in the event. Consequently, the reconstructed centrality distribution is flat between 0 and 91\%.

To establish a link between the geometric parameters of a heavy-ion collision and experimental observables, the Glauber Monte Carlo (MCG) model~\cite{Loizides:2014vua} is conventionally coupled with a statistical model of particle production.
The total multiplicity is assumed to be defined by the linear combination of the number of participating nucleons ($\Npart$) and the number of binary collisions ($\Ncoll$), that is the total number of ``ancestors'' or particle-producing sources, can be expressed as
\begin{equation}
N_\mathrm{a} = f\Npart + (1-f)\Ncoll,
\end{equation}
where $f$ is a parameter that determines the relative strength of the two contributions. To account for statistical fluctuations in particle production from a single source, the  distribution is convolved with a Negative Binomial Distribution (NBD). The probability of producing particles in the collision is given by
\begin{equation}
P(n) = \sum_{N_\mathrm{a}} P_\mathrm{Glauber}(N_\mathrm{a}) \times \mathrm{NBD}(\mu, k, N_\mathrm{a}),
\end{equation}
where $\mu$ represents the average multiplicity per ancestor, and $k$  is the parameter governing the width of the distribution. The input parameters of the Glauber model include the nucleon-nucleon cross-section, the nuclear skin thickness and radius of the Woods-Saxon distributions. The parameters of the model ($\mu, k, f$) are determined by performing a fit of the generated to the reconstructed (measured) multiplicity distribution. The fit is performed in the high-multiplicity region ($N_\mathrm{tracks}^\mathrm{TPC} > 20$)  to minimize the influence of trigger inefficiencies in peripheral events. Once the best-fit parameters are obtained, the full distribution is used to determine the total hadronic cross-section,
to divide the data into centrality classes (percentiles of the total cross-section), to calculate the mean values of $\langle \Npart \rangle$ and $\langle \Ncoll \rangle$ for each event class and to estimate the trigger efficiency as a ratio of the generated to reconstructed multiplicity distributions.

The distribution shown by red markers in Figure~\ref{fig:mcg} illustrates the results of this procedure, showing good agreement between the measured and MCG-simulated multiplicity distributions in the fit range. The extracted fit parameters are $f = 0.98$, $\mu = 0.7$, and $k = 86$ with $\chi^2/\text{NDF} = 1.2$. The bottom panel displays the ratio of these distributions, providing an estimate of the trigger efficiency as a function of the event multiplicity. This yields a weighted average efficiency of $\sim 92\%$, well in agreement with the anticipated efficiency of $91\%$.

Table~\ref{MCGRefs} presents the average values of the impact parameter, the number of participants $\langle \Npart \rangle$ and the number of binary collisions $\langle \Ncoll \rangle$, as estimated using the MCG model for \XeW collisions at \twonine. These quantities are categorized across various centrality intervals, providing a quantitative description of the initial-state geometry for this specific collision system. Such parameters are essential for normalizing experimental observables and understanding the scaling behaviour of particle production in the high-density regime.
However, the values listed in Table~\ref{MCGRefs} should be interpreted with caution. At low collision energies, the standard Glauber approach has limited applicability because it neglects pronounced nucleon stopping, which significantly alters the collision dynamics.

\begin{table}[H]
\centering
\caption{The impact parameter, $\langle \Npart \rangle$ and  $\langle \Ncoll \rangle$ estimated using the MCG model for \XeW collisions at \twonine.}
\begin{tabular}{c|c|c|c|c|c|c}
 \hline
 Centrality, \%& $\langle b \rangle$, fm & RMS, fm & $\langle \Npart \rangle$ & RMS & $\langle \Ncoll \rangle$ & RMS \\
\hline
0-10&2.70&1.04&236.00&22.92&436.58&61.32\\
10-20&4.70&0.76&181.71&21.73&312.88&54.89\\
20-30&6.11&0.63&137.78&17.78&218.56&42.57\\
30-40&7.20&0.60&103.93&15.45&151.57&33.71\\
40-50&8.21&0.59&75.39&12.86&99.82&25.66\\
50-60&9.12&0.61&52.74&10.61&62.71&18.65\\
60-70&9.96&0.64&35.22&8.53&37.26&12.97\\
70-80&10.72&0.66&22.13&6.53&20.78&8.43\\
80-90&11.38&0.65&12.89&4.89&10.80&5.30\\
\end{tabular}\label{MCGRefs}
\end{table}

\subsection{Event plane determination}
\label{eplane}
\begin{figure*}[b!]
\centering
\includegraphics[width=0.4\linewidth]{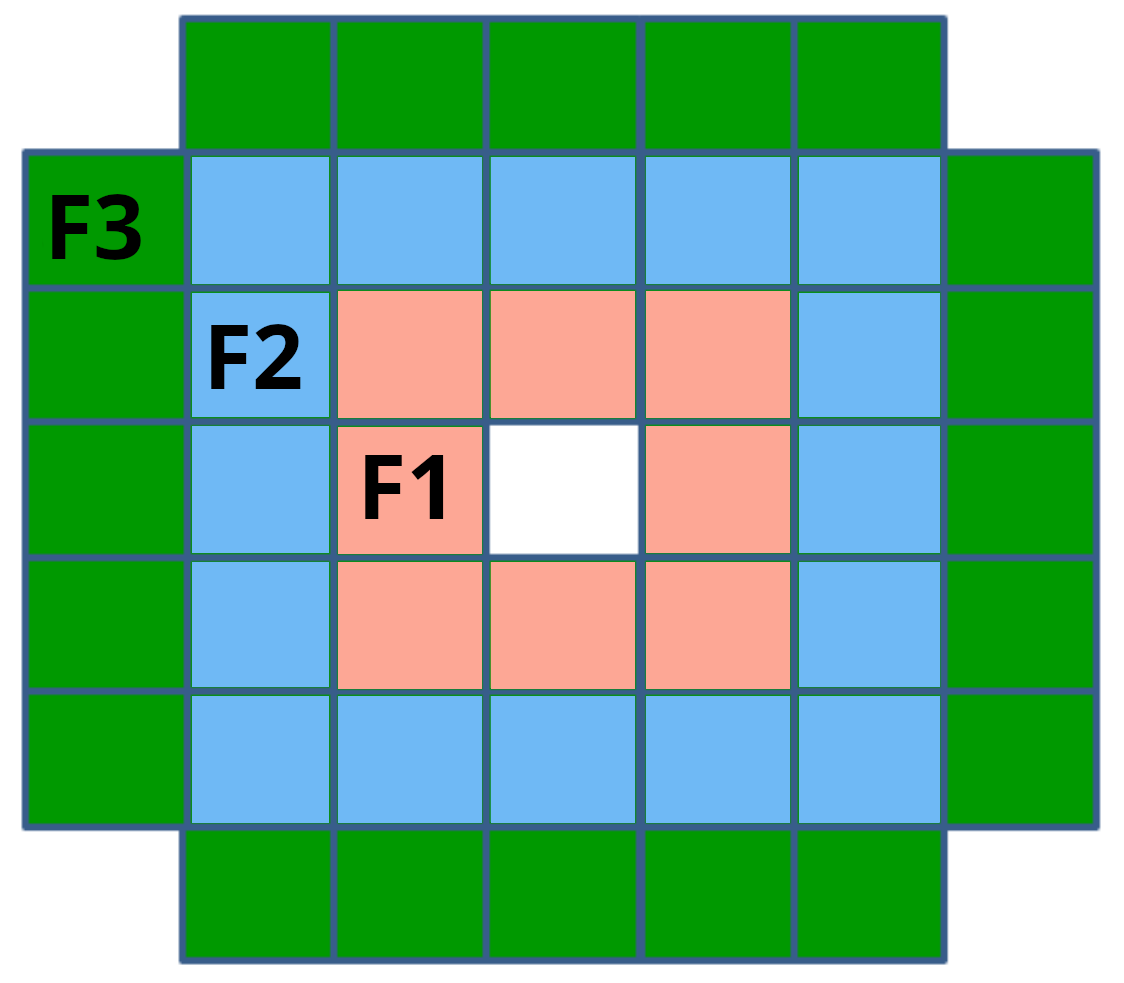}
\caption{Schematic azimuthal view of the \FHCAL modules grouped into 3 sub-events F1-F3. \label{fig:mpd-fhcal-ep}}
\end{figure*}

\begin{figure*}[t]
\centering
\includegraphics[width=0.32\linewidth]{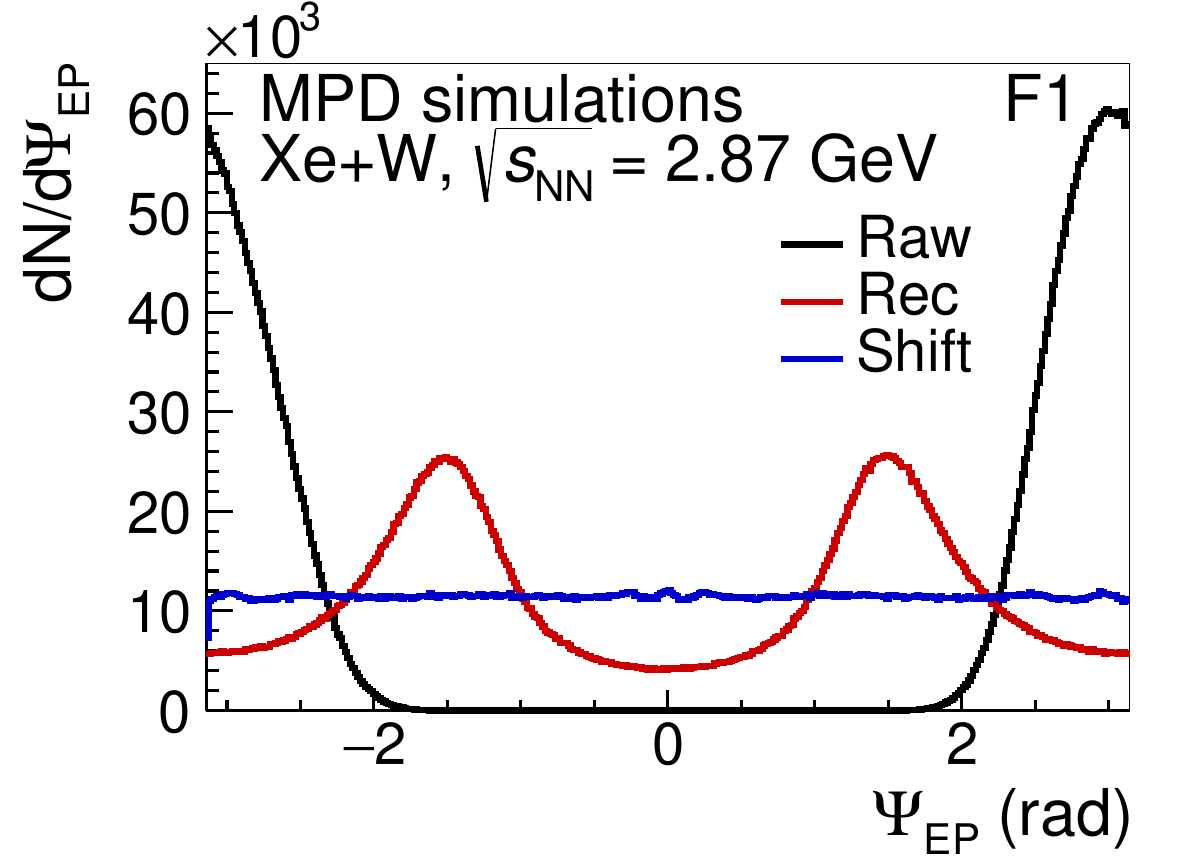}
\includegraphics[width=0.32\linewidth]{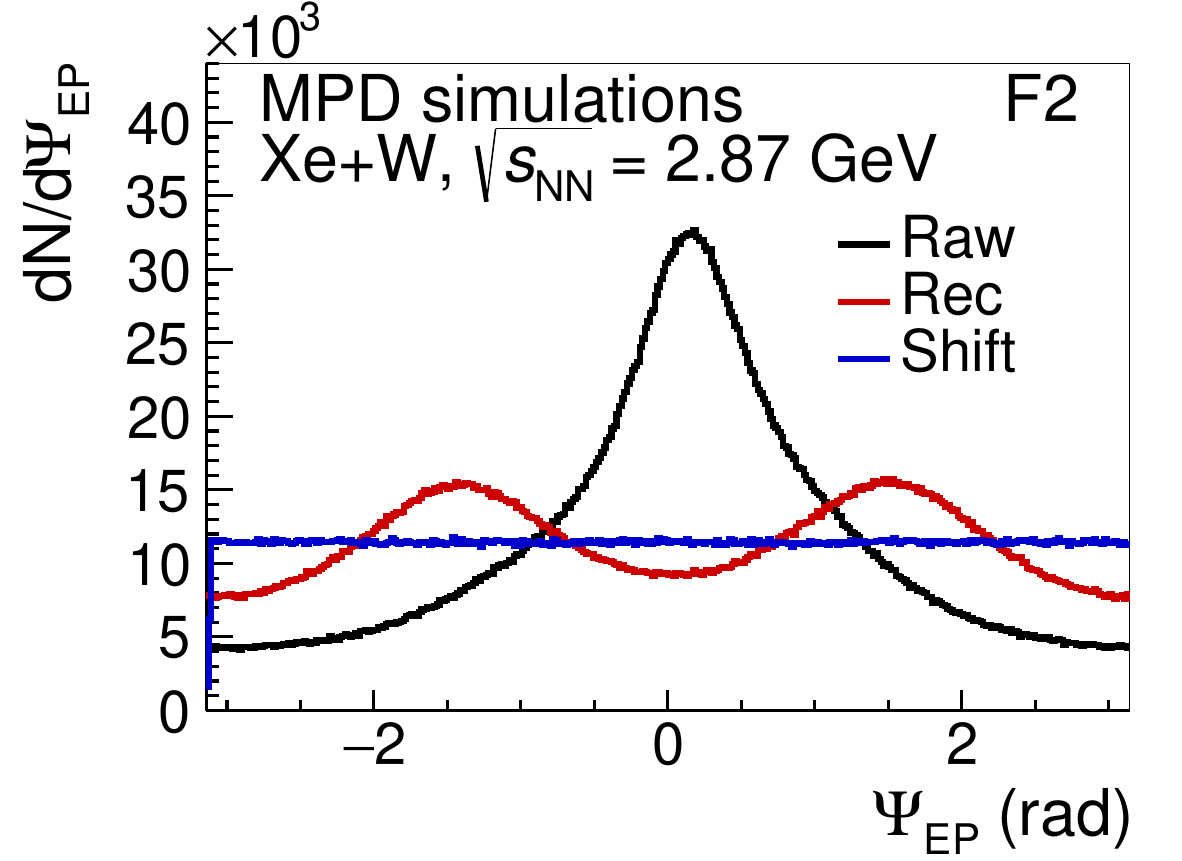}
\includegraphics[width=0.32\linewidth]{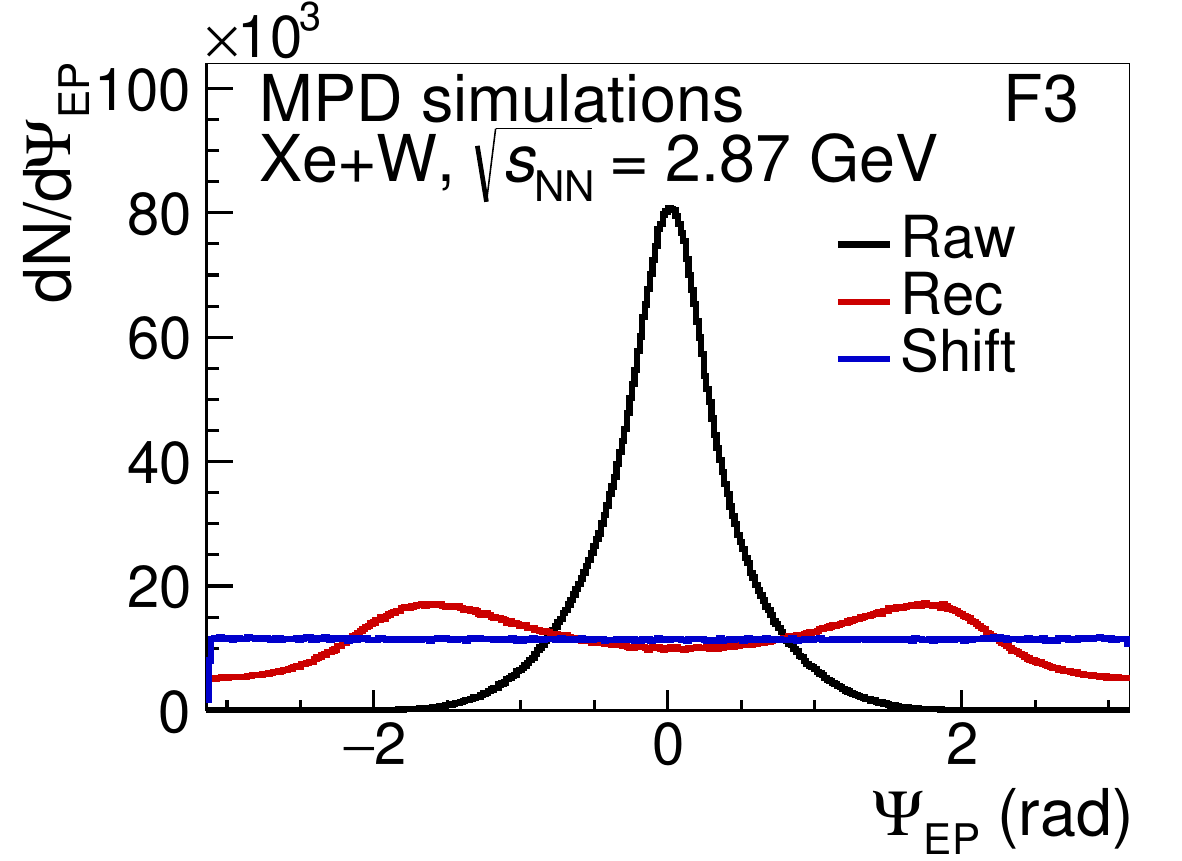}
\caption{Event plane angle ($\Psi_\mathrm{EP}$) distributions for the sub-events comprising the inner (left), middle (middle), and outer (right) rings of the \FHCAL\ detector. Black lines show the resulting distributions without any corrections for detector's azimuthal non-uniformity. Red and blue lines show results after ``recentering'' and ``recentering + shift'' corrections, respectively \cite{poskanzer,voloshin}.\label{fig:mpd-ep}}
\end{figure*}

\begin{figure*}[b]
\centering
\includegraphics[width=0.32\linewidth]{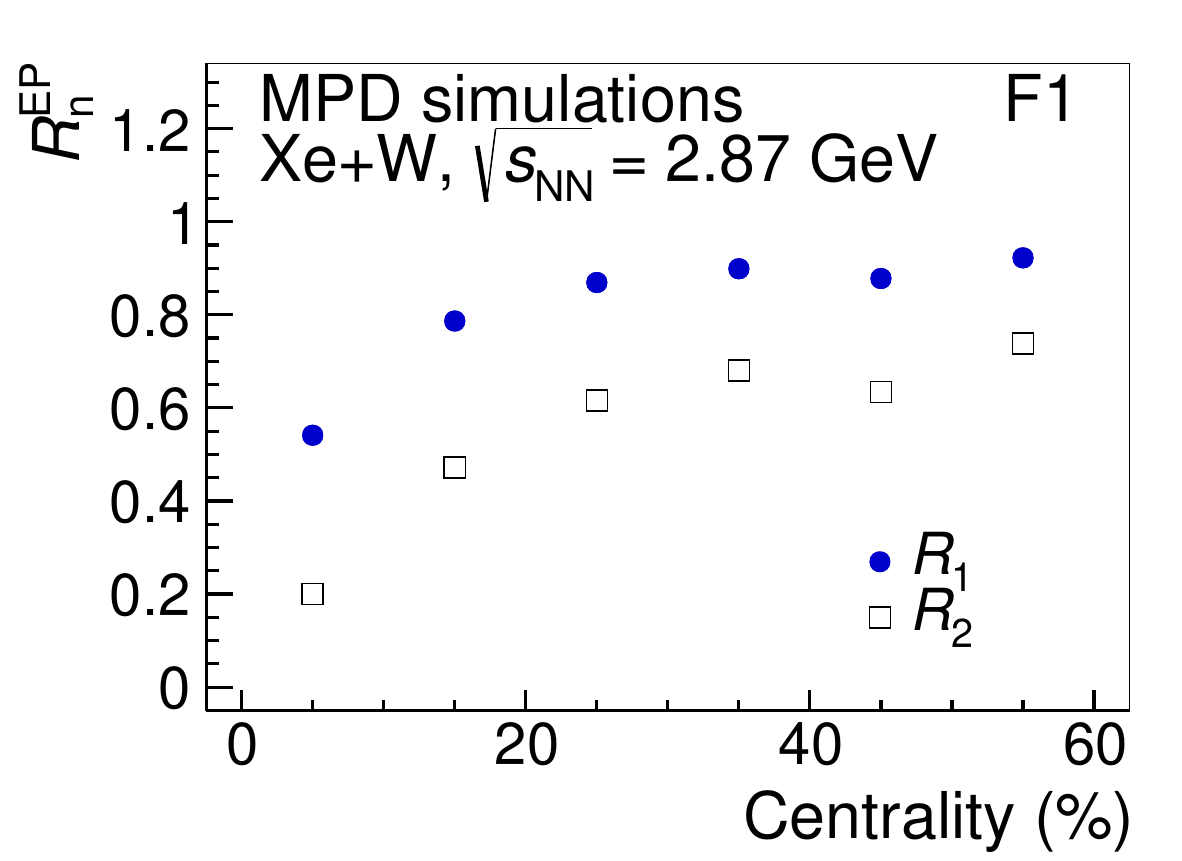}
\includegraphics[width=0.32\linewidth]{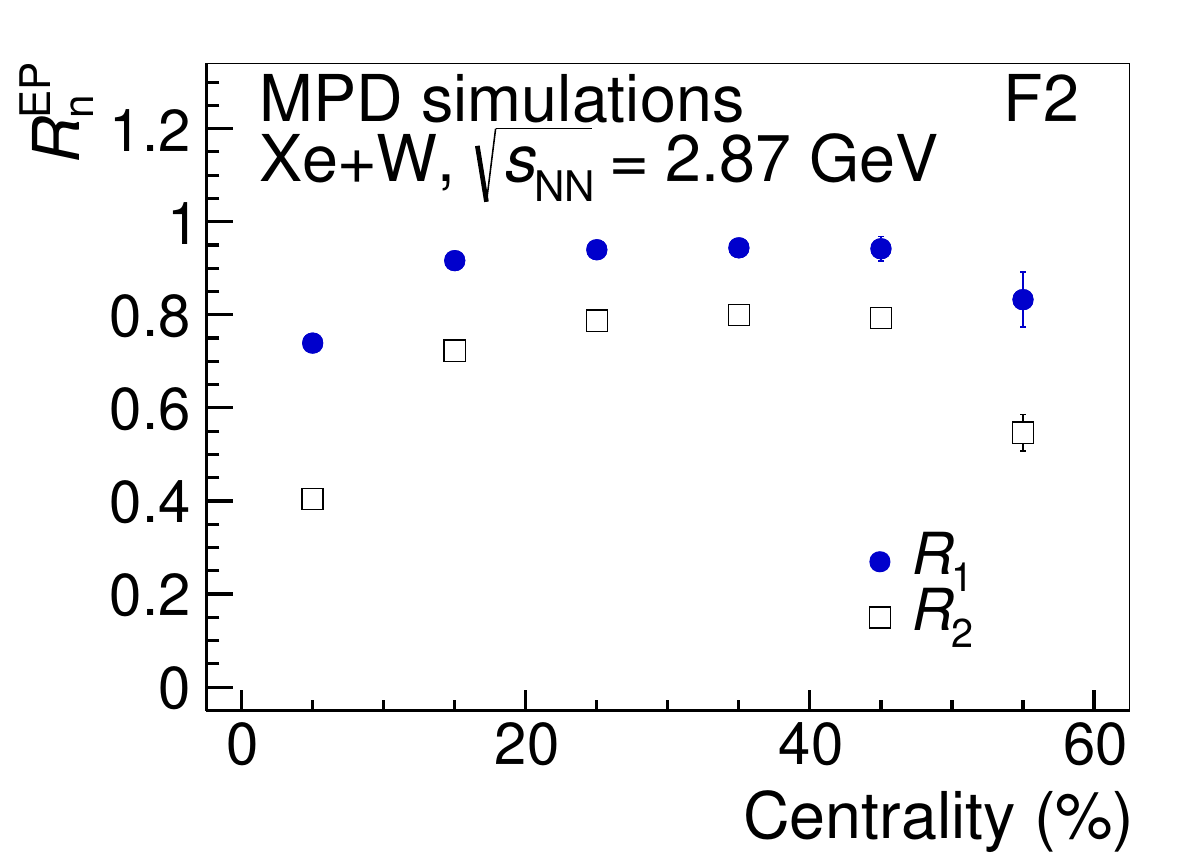}
\includegraphics[width=0.32\linewidth]{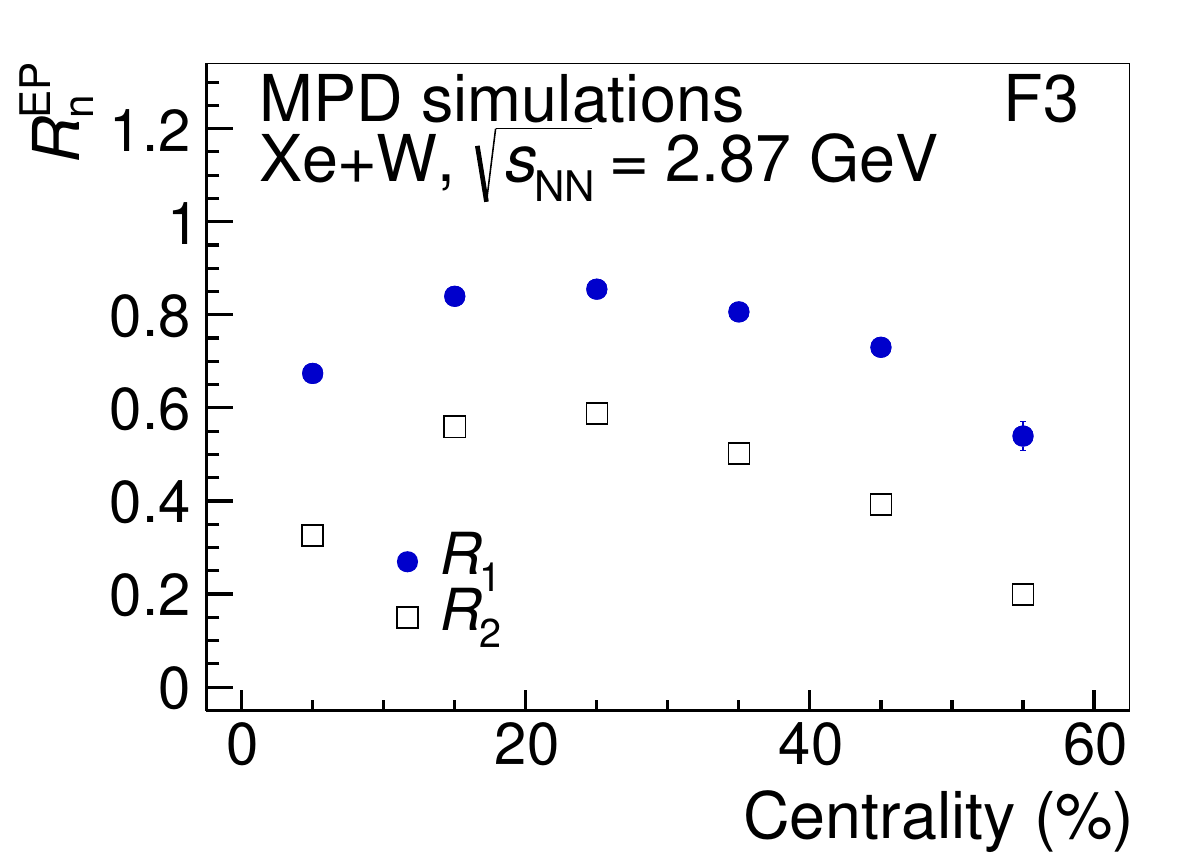}
\caption{Centrality dependence of the event plane resolution
factors ($R^\mathrm{EP}_\mathrm{n}$) for the sub-events F1--F3 of the \FHCAL\ detector.\label{fig:mpd-res-ep}}
\end{figure*}

In addition to centrality determination, which serves as a proxy for the impact parameter (or more precisely, its magnitude), the event plane orientation can be measured, providing an estimate of the reaction plane defined by the impact parameter vector $b$ and the beam axis $z$.
The first harmonic
event plane $\Psi_\mathrm{EP}$ reconstructed from the \FHCAL is used as a proxy of the reaction plane, since the \FHCAL provides good forward rapidity ($2 < \eta < 5$) coverage.
The \FHCAL modules can be grouped into three sub-events (F1--F3), as illustrated in Figure~\ref{fig:mpd-fhcal-ep}.
For each sub-event the event plane angle $\Psi_\mathrm{EP}$ can be defined using the flow vector $Q_1=(Q_\mathrm{EP,\it{x}}, Q_\mathrm{EP,\it{y}})$ \cite{parfenov1,parfenov2,parfenov3}\\
\begin{equation}
Q_\mathrm{EP,\it{x}} = \sum\limits_\mathrm{\it{i}} E_\mathrm{\it{i}} \cos \varphi_\mathrm{\it{i}},\ Q_\mathrm{EP,\it{y}} = \sum\limits_\mathrm{\it{i}} E_\mathrm{\it{i}} \sin \varphi_\mathrm{\it{i}},\ \Psi_\mathrm{EP} = \tan^{-1}\frac{Q_\mathrm{EP,\it{y}}}{Q_\mathrm{EP,\it{x}}},
\end{equation}
where $E_\mathrm{\it{i}}$ and $\varphi_\mathrm{\it{i}}$ are the energy deposited in the $\it{i}$-th module and its azimuthal angle, respectively. The summation runs over all \FHCAL modules in each sub-event.
Because the $Q_1$-vectors used for event plane measurements are derived from energy depositions in the \FHCAL modules, which may not have uniform azimuthal acceptance, specific consecutive corrections for such non-uniformity are required: recentering and shift (or flattening) \cite{poskanzer,voloshin,qntool}.
The recentering correction removes detector-induced azimuthal anisotropies by subtracting the mean values of flow vector components ($Q$-vectors) calculated over an event ensemble, ensuring that the event-averaged flow vector vanishes.
The shift correction, also referred to as the flattening correction~ \cite{poskanzer}, is applied to suppress the contribution to the event plane angle from azimuthal anisotropies induced by the detector. These detector-induced biases, which can manifest as higher harmonics in the distribution of the event plane angle, are removed by applying an event-by-event shift that renders the final distribution isotropic.
The resulting distributions of the event plane angle $\Psi_\mathrm{EP}$ for each \FHCAL sub-event are shown in Figure~\ref{fig:mpd-ep}. The black lines represent the distributions obtained without any corrections for the azimuthal non-uniformity of the detector. The red and blue lines show the results after recentering and shift corrections, respectively. It is evident that a uniform distribution of the event plane angle is achieved only after applying both the recentering and shift corrections \cite{poskanzer,voloshin}.\\
%
%
The resolution factors of the EP $R_{n}^{\mathrm{EP}}$ are estimated using three-sub-event method~\cite{poskanzer}. Figure~\ref{fig:mpd-res-ep} shows the centrality dependence of the event plane resolution factors $R^\mathrm{EP}_{n}$ for the three sub-events
comprising the inner (left), middle (middle), and outer (right) rings of the \FHCAL\ detector depicted in  Figure~\ref{fig:mpd-fhcal-ep}.
%
%

\section{Light hadron production}
\label{sec:LightHadron}
The measurement of differential and integrated yields of identified $\pi^{\pm}$,
K$^{\pm}$ and p in heavy-ion collisions at center-of-mass energies of a few GeV per nucleon pair
is of fundamental importance for characterizing the properties of compressed baryonic matter. Differential transverse-momentum and rapidity spectra are critical for extracting the  radial flow velocity and the kinetic freeze-out temperature, reflecting the collective expansion and pressure gradients developed during the collision \cite{Schnedermann1993Thermal}. The integrated yields enable the determination of chemical freeze-out temperature and the baryochemical potential ($\mub$) within the framework of statistical hadronization models \cite{Andronic2006Thermal}.
The K/$\pi$ ratio is a particularly sensitive indicator of enhancement of strangeness production due to onset of deconfinement \cite{Gazdzicki1999Onset} and serves as a key observable to probe variations in medium properties near the kinematic threshold for strangeness production \cite{Fuchs2006Kaons, Sturm2001Evidence}.
Similarly, the p/$\pi$ ratio reflects the baryon-to-meson balance and is strongly affected by the high net-baryon density characteristic of this energy regime \cite{Bumnedpan:2022lma}.
Measuring proton yields in heavy-ion collisions at NICA energies is also crucial for the search for the Critical End Point, as protons serve as an experimental proxy for net-baryon number fluctuations. Near the CEP, these fluctuations are predicted to diverge significantly, making event-by-event proton multiplicity distributions a highly sensitive probe for the predicted phase transition \cite{Stephanov:2008qz}.
Altogether, such systematic measurements provide the necessary baseline for identifying potential phase transitions and locating the QCD critical point through systematic studies of particle production and fluctuations.

A feasibility study of identified hadron production in the \MPD was performed for \XeW collisions at \twonine using the events simulated with the UrQMD generator. Charged particle tracks are reconstructed in the \TPC. To select tracks with good momentum and specific ionization energy loss (\dEdx) resolution and to reject split tracks, the number of \TPC points associated with the track is required to be larger than 24 (out of a maximum 53). Only tracks matched to the primary vertex within 2${\sigma_\mathrm{PV}}$ are selected to reject secondary tracks. The values of the matching variable $\sigma_\mathrm{PV}$ are pre-parametrized as a function of event centrality ($c$), particle transverse momentum ($\pT$) and pseudorapidity ($\eta$) for inclusive tracks $\sigma_\mathrm{PV} = \sigma_\mathrm{PV}(c, \pT, \eta)$. The identification of charged pions, kaons, and protons is
achieved through the complementary use of the \TPC and the \TOF detectors.
At low momenta, particles are identified via the \TPC by measuring their \dEdx in the gas medium, where the separation is most effective. As the momentum increases, the \dEdx bands for different particle species begin to overlap in the \TPC  and the  \TOF detector becomes essential, providing particle identification based on the velocity ($\beta$) derived from the flight time \cite{MPD:2022qhn}. The differential production spectra of charged hadrons are measured using two distinct methodologies, characterized by their use of \TPC and \TOF detectors and their respective treatment of the background.

\textbf{Method 1}. The particle identification analysis is performed separately for the \TPC and \TOF detectors to take advantage of their specific acceptance and resolution. This approach ensures maximum momentum coverage in the low-\pT region, which is essential for minimizing systematic uncertainties during the extraction of integrated yields and high purity of the measured signals.
Particle identification procedure utilizes the n-$\sigma$ parametrization of the specific ionization energy loss bands in the \TPC and particle velocity ($\beta$) bands in the \TOF observed for the charged pions, kaons and protons. In the \TPC-based analysis, particles are identified if their measured \dEdx values are within $2\sigmatpc(p)$ of the signals expected for a given species. If tracks are matched to the \TOF detector, their measured velocities are additionally required to be consistent with the expected values within $2  \sigmatof(p)$. In the \TOF-based analysis, all tracks are required to be matched to the \TOF and fall within the $2\sigmatpc(p)$ for \dEdx and $2\sigmatof(p)$ for $\beta$. The \TPC and \TOF-based spectra are restricted to the momentum ranges where particle contamination remains below 5\% of the measured yields. The contamination arises from the overlap of particle identification bands in the detectors and the presence of secondary particles. The latter is particularly significant for proton spectra at low \pT, which are contaminated by knock-out protons produced by the interaction of primary particles with the detector material (spallation).

The raw yields $N_\mathrm{raw}$ for charged pions, kaons, and protons, extracted in various transverse momentum intervals, are corrected for reconstruction efficiency. The total correction factor is defined as the product of geometric acceptance ($A$) and detector efficiency ($\epsilon$), calculated as:
$A \times \epsilon = N_\mathrm{raw}/N_\mathrm{gen}$,
where $N_\mathrm{gen}$ represents the number of generated primary particles of a given species. The reconstruction efficiencies for both the \TPC and \TOF are \pT-dependent and typically reach values of several tens of percent.

\begin{figure*}[t!]
\centering
\includegraphics[width=0.48\textwidth]{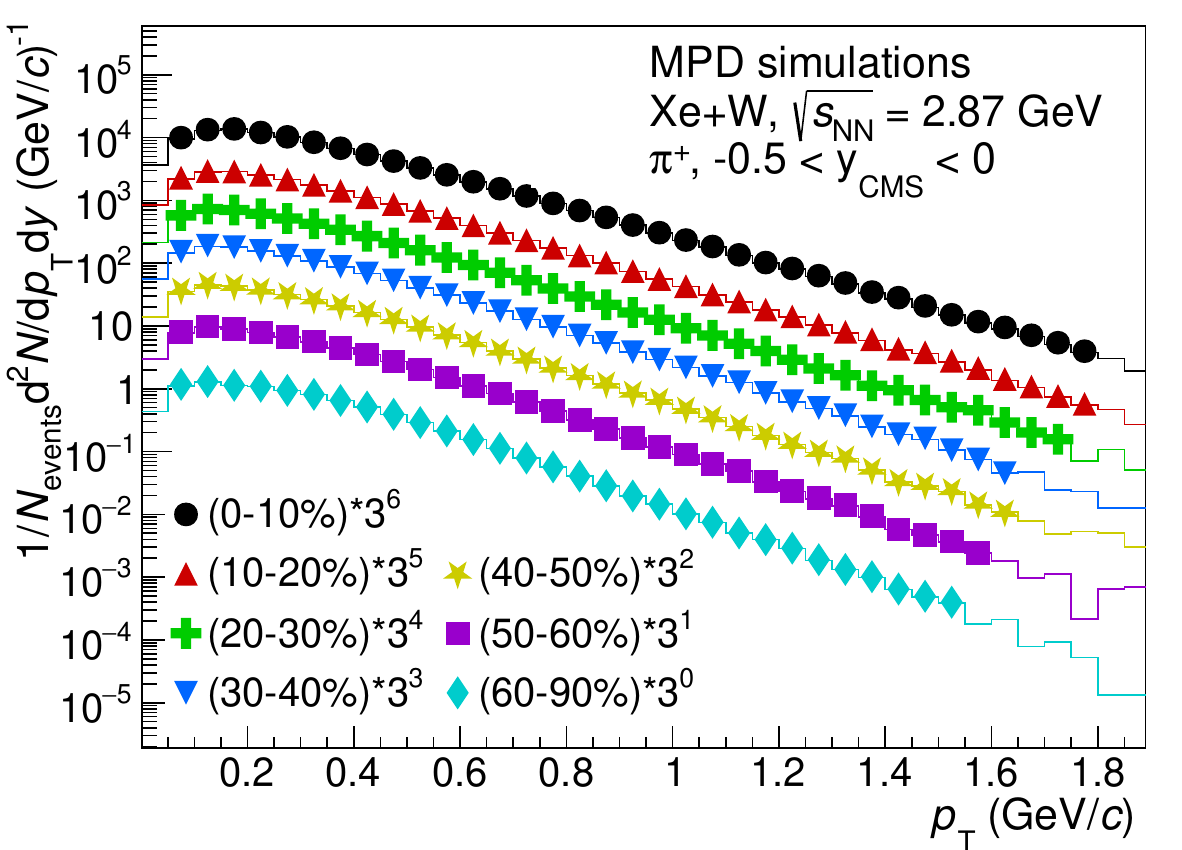}
\hfill
\includegraphics[width=0.48\textwidth]{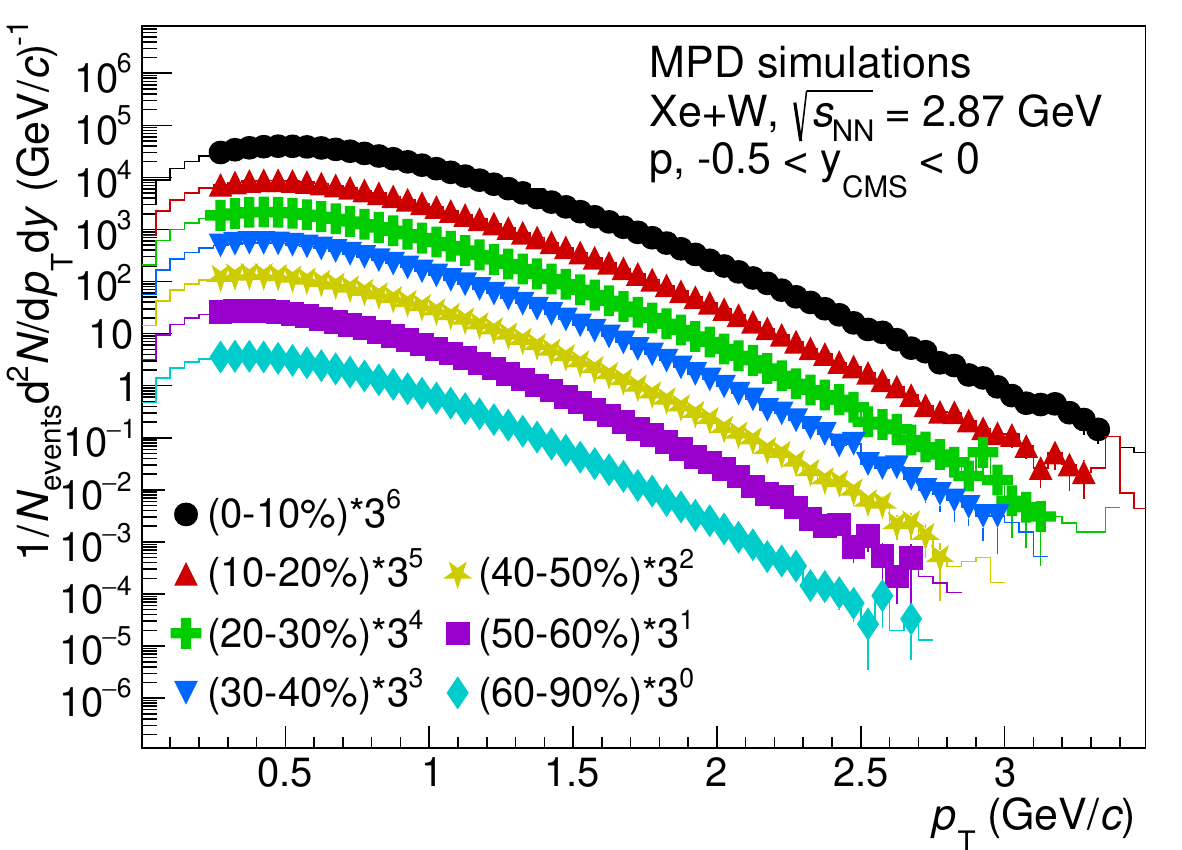}
\includegraphics[width=0.48\textwidth]{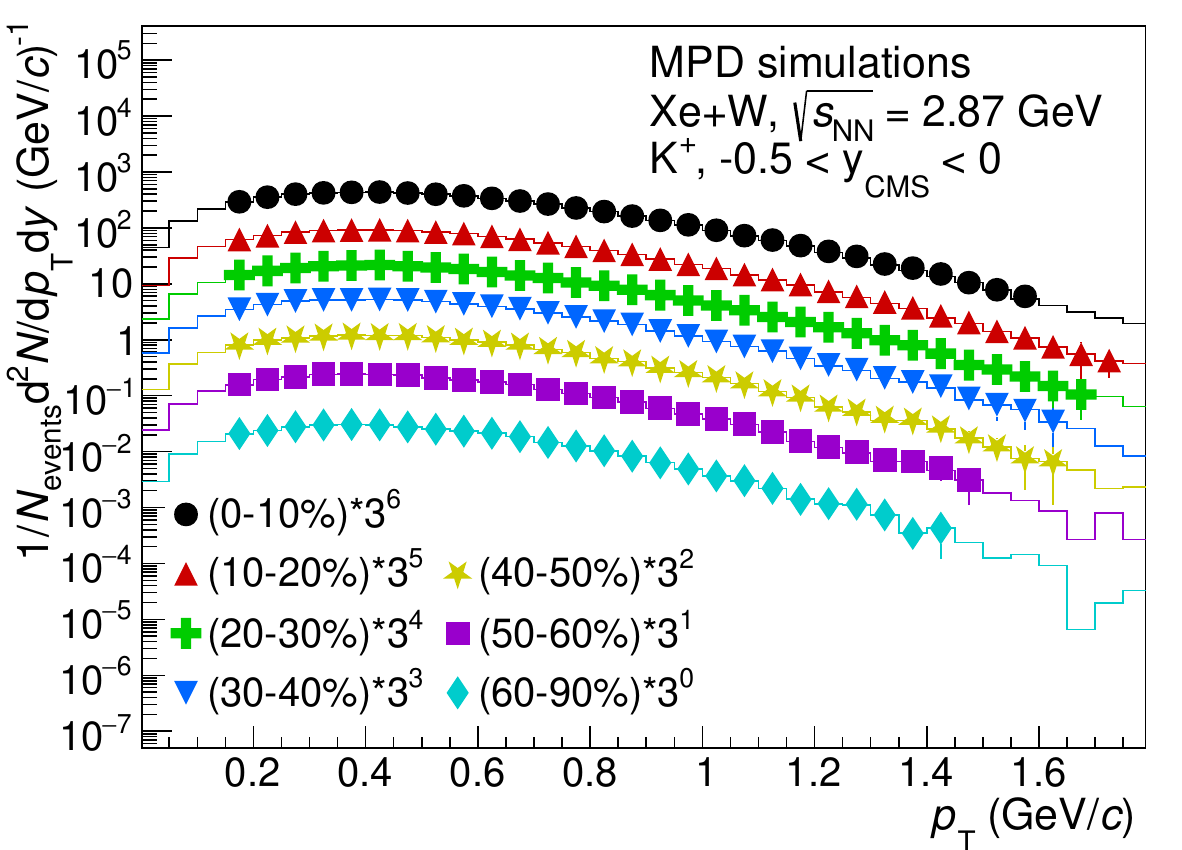}
\hfill
\includegraphics[width=0.48\textwidth]{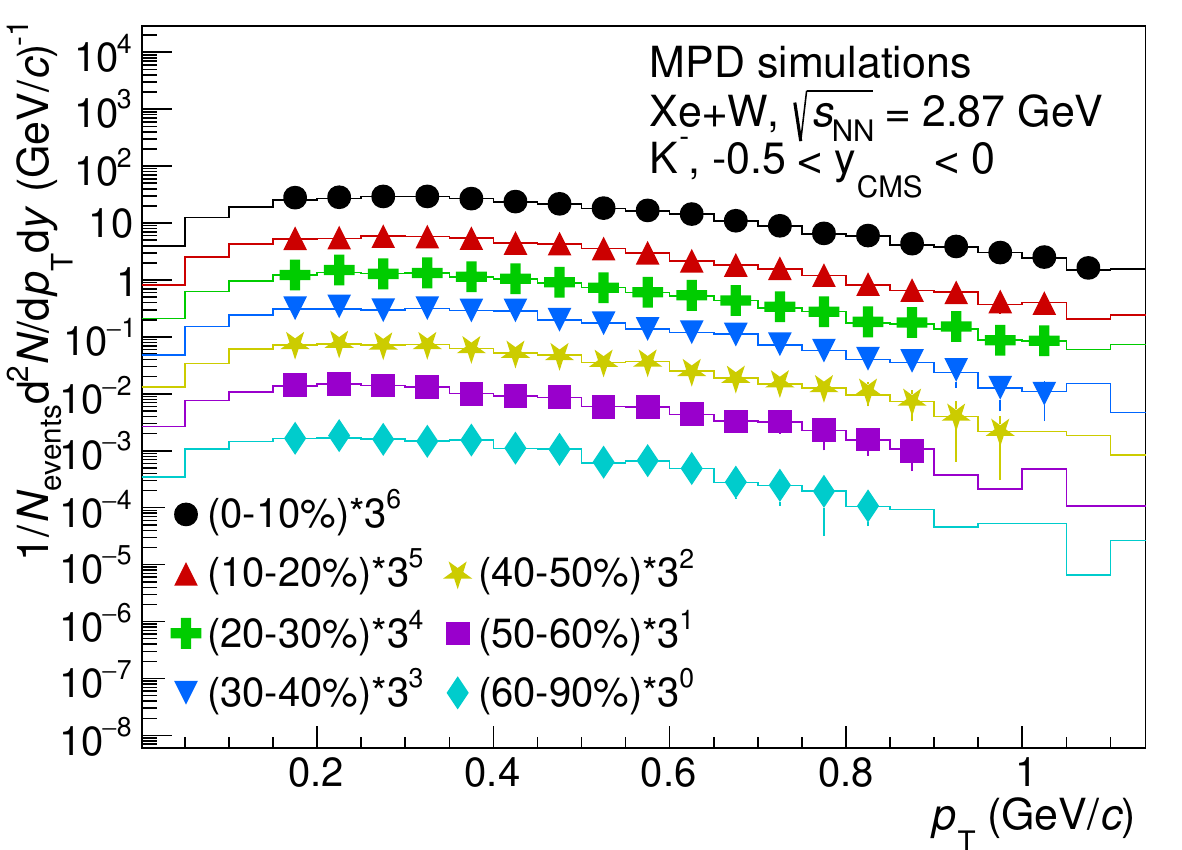}
\hfill
\caption{The reconstructed (markers) and generated (histograms) transverse-momentum spectra for $\pi^{+}$, p, $\kap$ and $\kam$ for midrapidity ($-0.5 < \ycms < 0$) \XeW collisions at \twonine in different centrality intervals scaled by a factor for clarity. \label{fig:PiKP_ap2}}
\end{figure*}
To obtain the full momentum coverage, the individual spectra from the \TPC and \TOF-based analyses are merged into a single unified spectrum.
The transition point between the spectra is determined by minimizing statistical uncertainties.
Typically, this occurs at $\pT \sim 0.5$ \GeVc for pions, 0.25~\GeVc for kaons and 0.7 \GeVc for protons. Examples of the combined reconstructed spectra reconstructed for charged pions, kaons and protons at midrapidity ($-0.5 < \ycms < 0$) are shown in Figure~\ref{fig:PiKP_ap2}, where markers represent reconstructed signals and histograms denote the true generated spectra. Similar distributions are also obtained for other rapidity intervals down to $\ycms \sim -1.3$.
The reconstructed transverse-momentum spectra at midrapidity cover the momentum ranges that correspond to the production of over 95\% of the total  $\pi^{\pm}$ yields, 93\% (85\%) of K$^{+}$ (K$^{-}$) and 85\% of protons, providing a robust basis for extracting the total integrated yields and studying the thermal properties of the produced matter using the Blast-Wave fits. The measured spectra are not corrected for feed-down contributions originating from the weak decays of heavier hadrons.

\textbf{Method 2}.
The method utilizes a more integrated approach employing a Bayesian analysis that requires a simultaneous signal in both the \TPC and \TOF for every track. By combining the likelihoods from \dEdx and time-of-flight measurements with a priori particle concentrations (priors), this method provides a self-consistent probability for each particle species. These priors represent the relative abundance of each particle type in a given momentum interval and are typically determined through an iterative process. Initially, flat or model-based priors are assumed, and the resulting particle yields are used to update the priors for the next iteration until the system converges.  This Bayesian approach naturally handles regions where the particle identification response of individual detectors overlaps or becomes ambiguous, resulting in significantly higher purity and a more robust treatment of systematic uncertainties. However, this gain in precision comes at the cost of sacrificing the ability to measure the softest part of the production spectra, which remains accessible only through standalone \TPC measurements.
Furthermore, in this study, the measurement ranges are not limited by the requirement of a high purity threshold. Instead, it is assumed that the purity of the extracted spectra are determined and accounted for through subsequent corrections. Consequently, this approach carries a potential drawback in the form of larger systematic uncertainties associated with the determination and evaluation of these contamination corrections.

Particle identification of charged hadrons is performed using the combined response of the \TPC and the \TOF detectors. The procedure combines two complementary observables: the specific energy loss \dEdx in the \TPC gas mixture, and the squared mass $m^{2}$, obtained from the track momentum and the particle velocity $\beta$ determined from the \TOF measurement. In a Bayesian particle identification approach, a particle is assigned a specific identity by maximizing the posterior probability, which combines detector likelihoods with prior knowledge of particle abundances. The process starts by calculating the likelihood for each particle hypothesis based on the \TPC and \TOF, then multiplies this by a prior probability representing the expected frequency of that particle species in the collision. By selecting the identity with the highest resulting posterior probability, the method effectively accounts for the fact that some particles are naturally more common than others, significantly reducing misidentification rates compared to using raw detector signals alone.

The hadron yields obtained after the particle identification selection are corrected for the full reconstruction efficiency of the \MPD detector as it is done in Method 1. These corrections include the \TPC tracking efficiency, geometrical acceptance, losses due to \TOF matching requirement, particle misidentification and secondary particles contamination. The latter comprises secondary interactions in the detector material as well as feed-down contributions from weak decays of strange hadrons, which are especially relevant for the proton production. The corrected spectra are determined in several centrality intervals and bins of rapidity.

\begin{figure}[t!]
    \centering
    \includegraphics[width=0.49\textwidth]{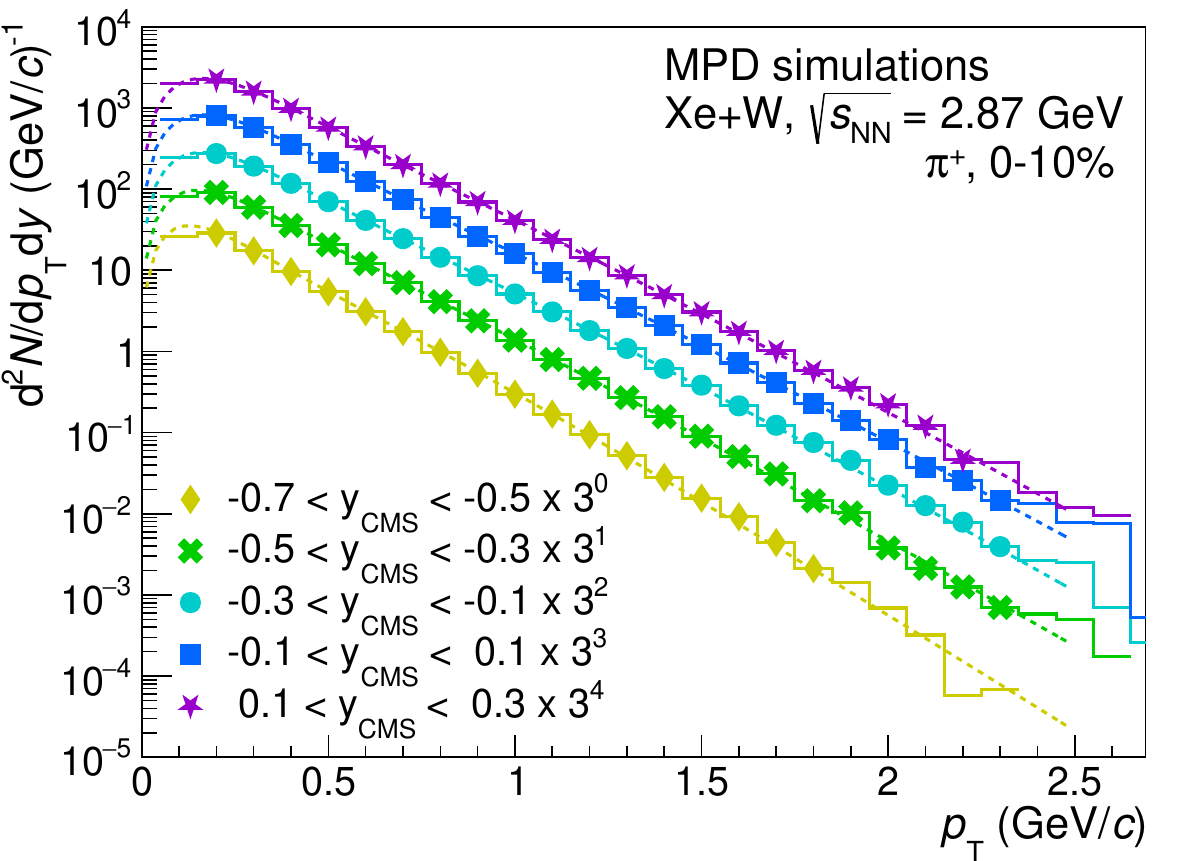}
    \includegraphics[width=0.49\textwidth]{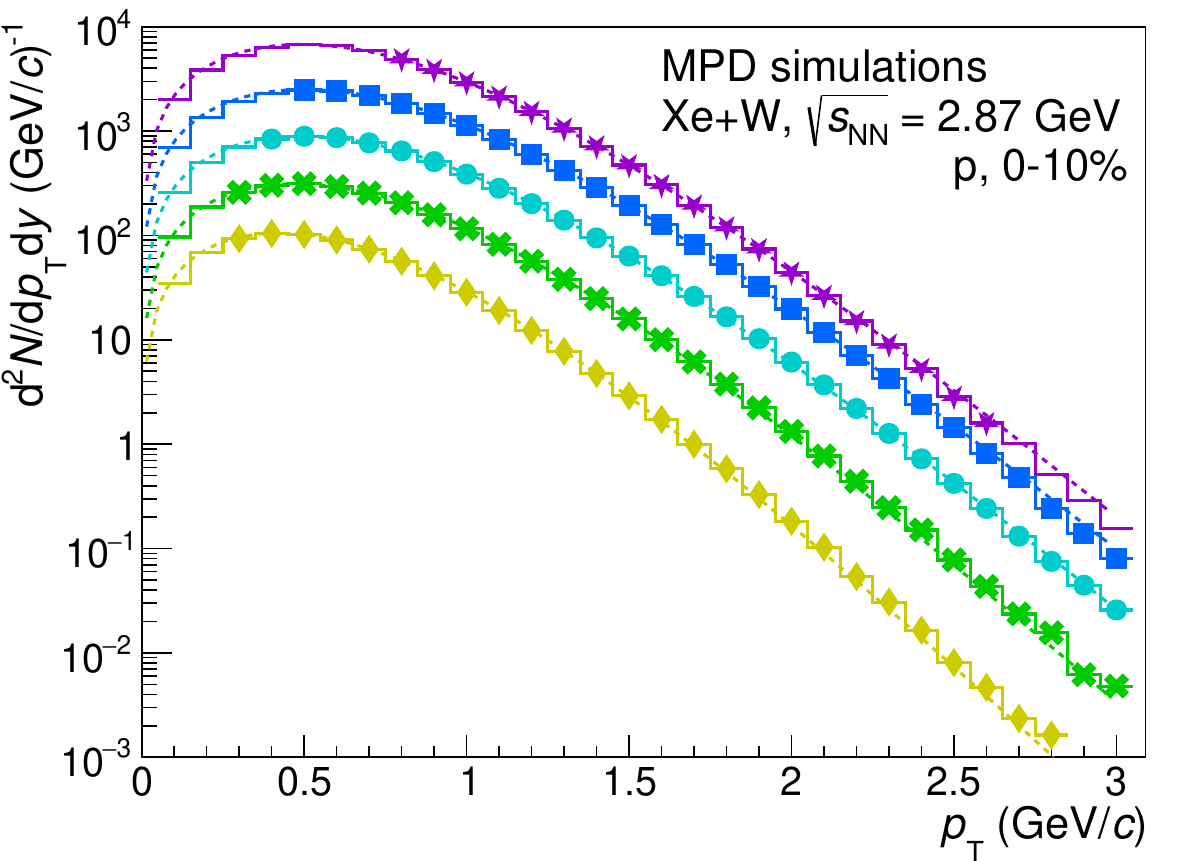}\\
    \includegraphics[width=0.49\textwidth]{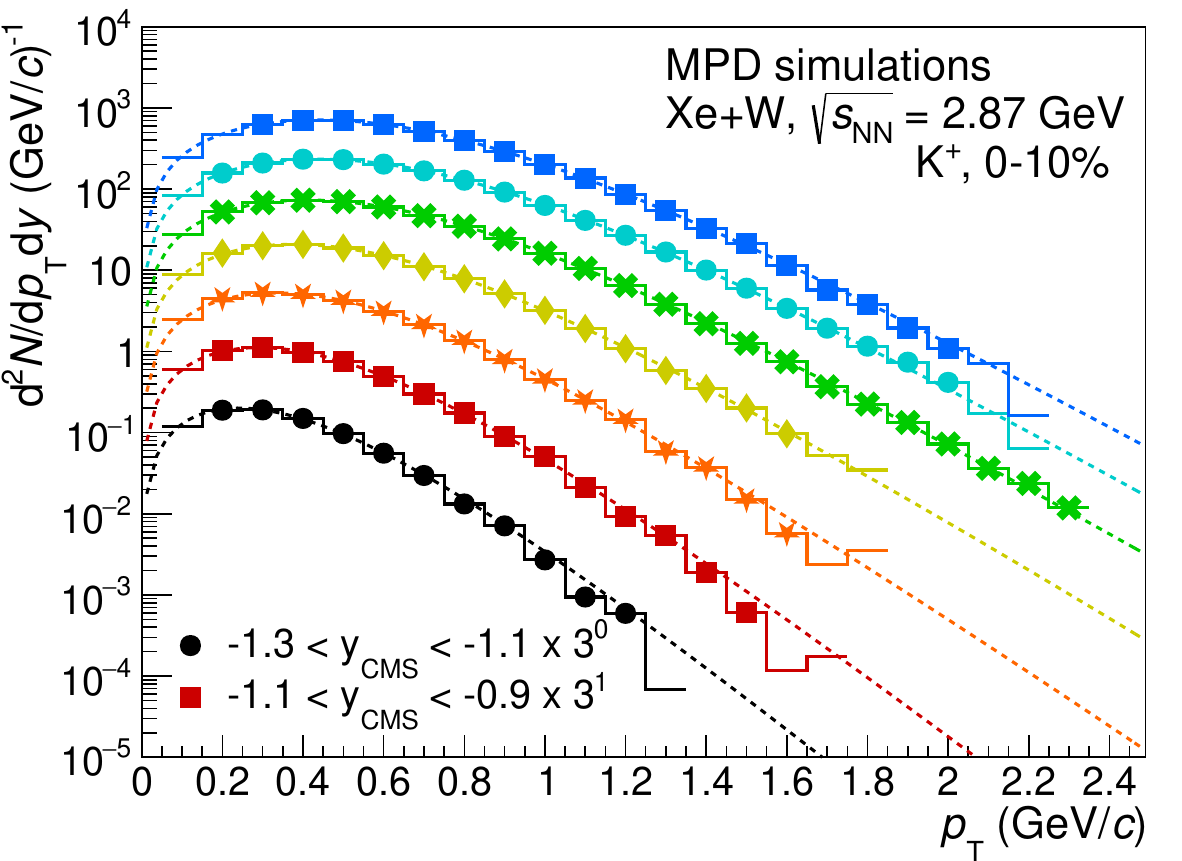}
    \includegraphics[width=0.49\textwidth]{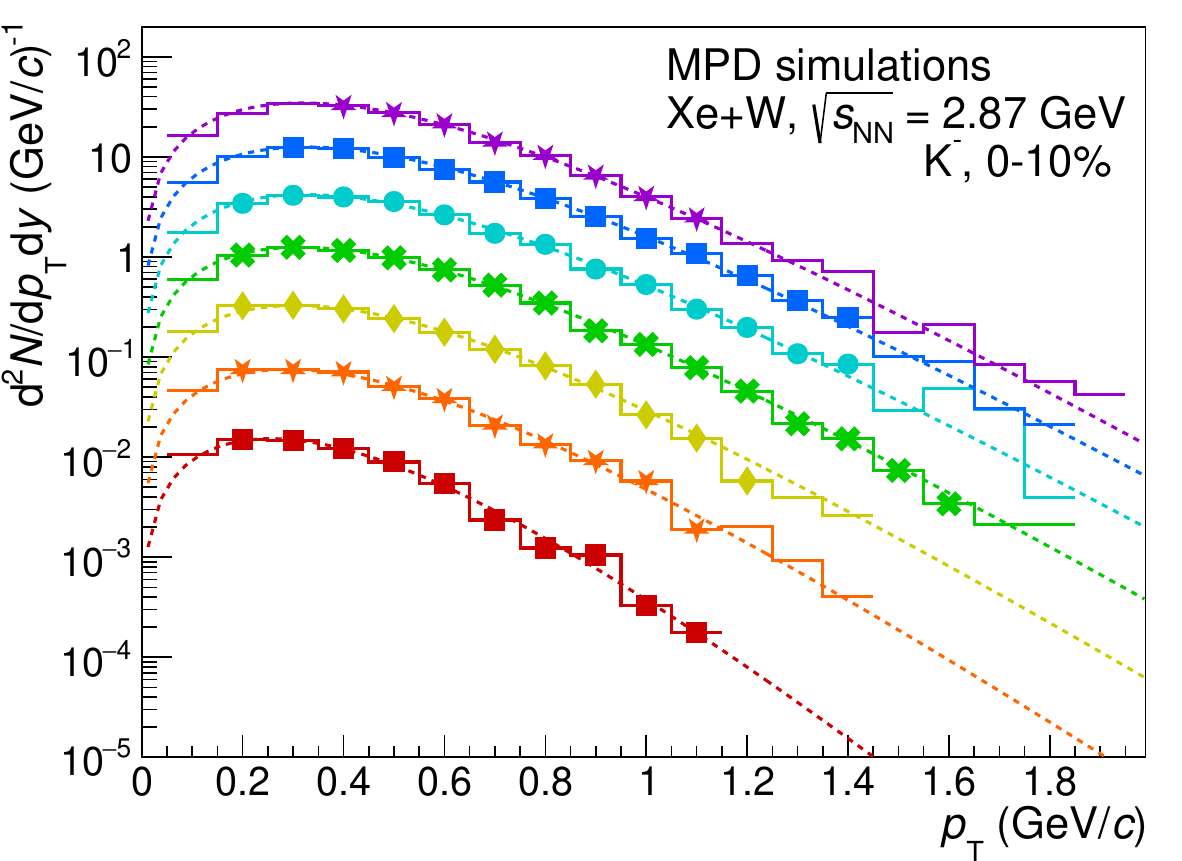}
    \caption{The reconstructed (markers) and generated (histograms) transverse-momentum spectra for $\pi^{+}$, p, $\kap$ and $\kam$ for 0-10\% central \XeW collisions at \twonine in different rapidity intervals scaled by a factor for clarity. Fits are represented by the dashed lines, see text for detail.}
    \label{fig:lhSpec}
\end{figure}

The final reconstructed transverse-momentum spectra, corrected for the overall reconstruction efficiency, are shown in Figure~\ref{fig:lhSpec}. The fractions of the reconstructed yields at midrapidity amount to $74\%$ for $\pi^\pm$, $85\%$ for $\rm{K}^+$, $77\%$ for $\rm{K}^-$, and $68\%$ for protons. These numbers differ from those for Method 1 not only due to the requirement for the \TOF matching, but also due to a narrower rapidity window chosen for the analysis.

To measure total yields, the reconstructed spectra should be extrapolated into the unmeasured kinematic region. For this purpose, several parametrizations were employed depending on the particle species: a sum of two Blast-Wave functions for pions, a thermal exponential function for $\rm{K}^-$, and the Blast-Wave model \cite{Schnedermann1993Thermal} for $\rm{K}^+$ and protons. Examples of fits to the reconstructed production spectra of charged pions, kaons, and protons are shown in the same figure.

\begin{figure}[h]
    \centering
    \includegraphics[width=0.49\textwidth]{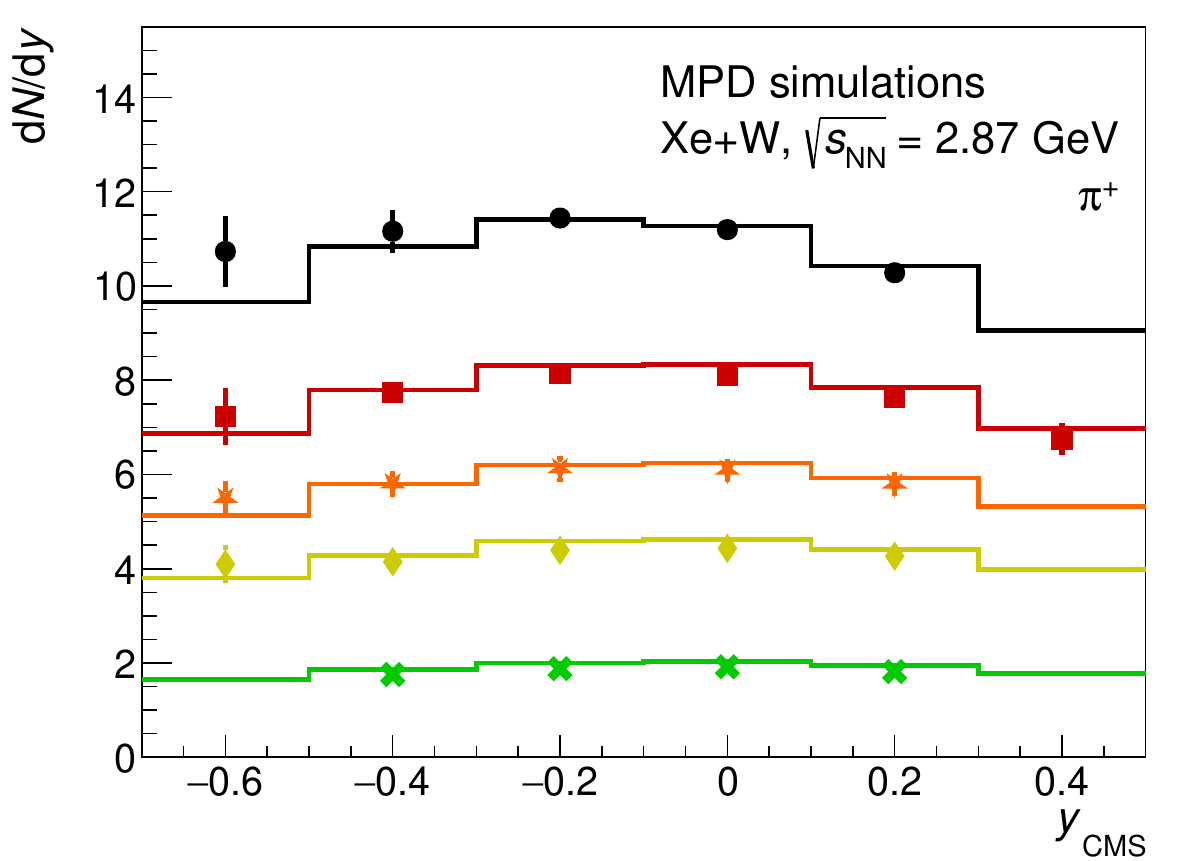}
    \includegraphics[width=0.49\textwidth]{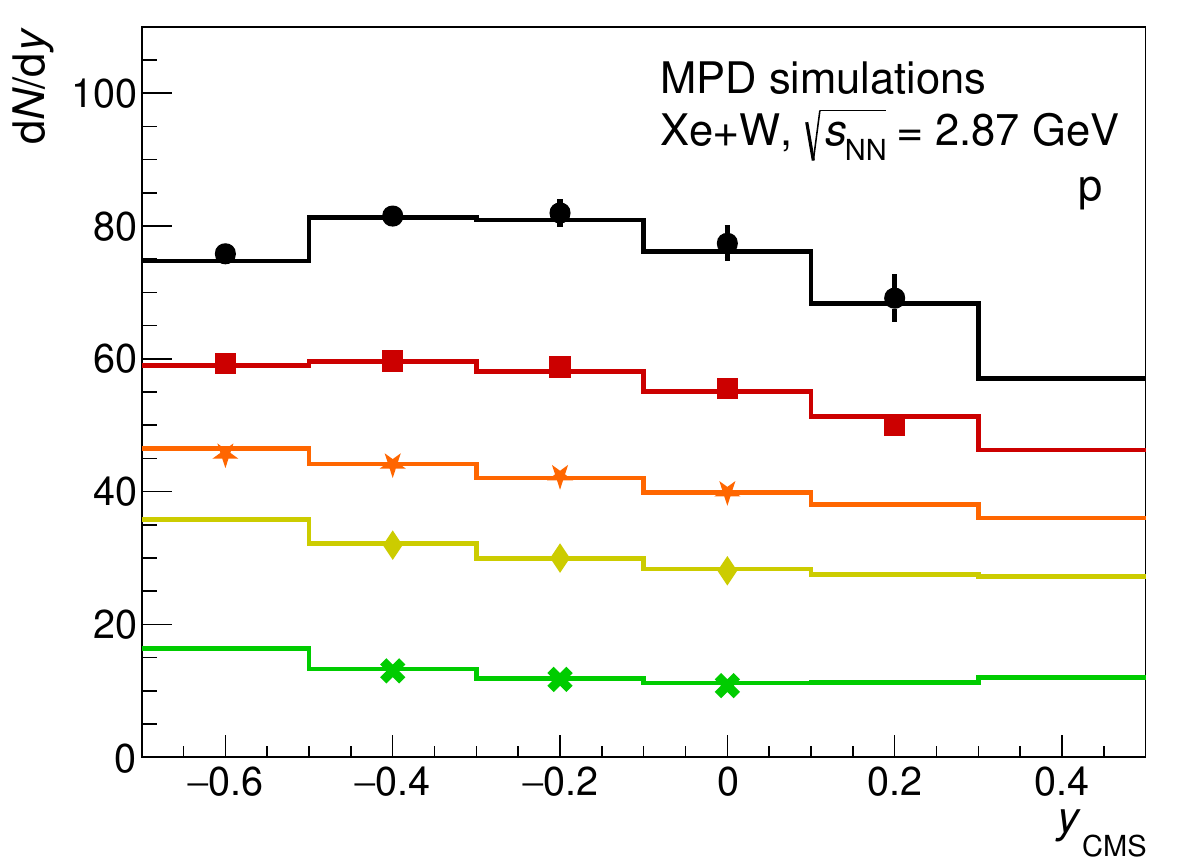}\\
    \includegraphics[width=0.49\textwidth]{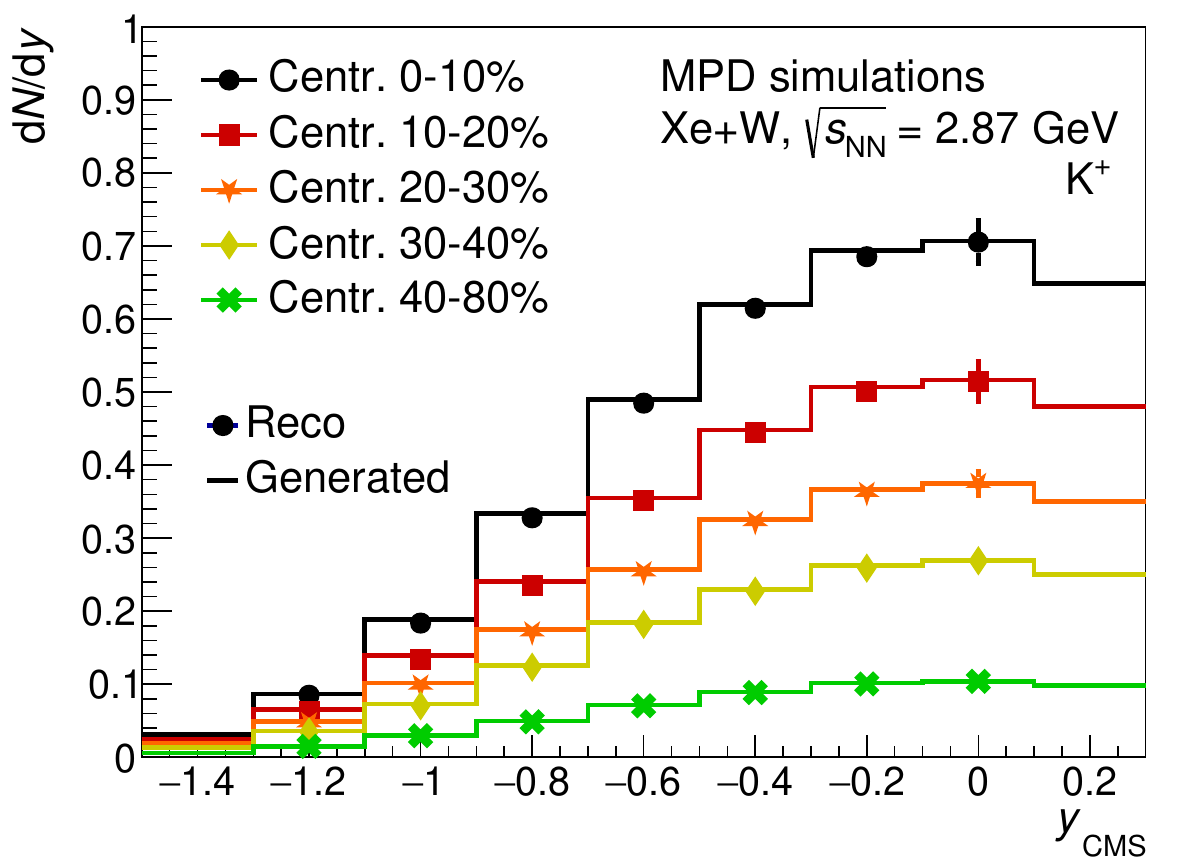}
    \includegraphics[width=0.49\textwidth]{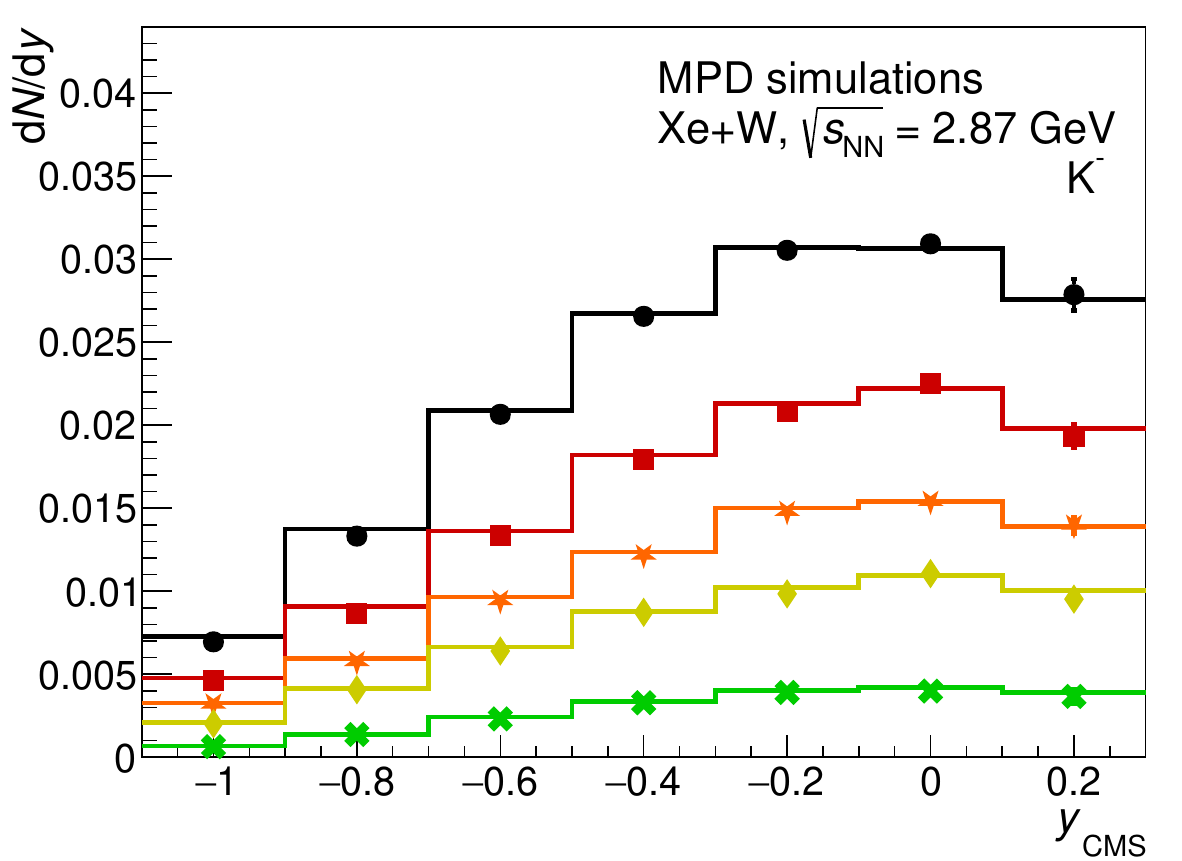}
    \caption{The reconstructed (markers) and generated (histograms) integrated yields of  $\pi^{+}$, p, $\kap$ and $\kam$ in different centrality intervals.}
    \label{fig:lh_dNdy}
\end{figure}

The rapidity distributions, \dNdy, for the individual particle species shown in Figure~\ref{fig:lh_dNdy} are obtained by integrating the measured transverse-momentum spectra (see Figure ~\ref{fig:lhSpec}) and adding the contribution from the extrapolation function integrated over the unmeasured regions. The uncertainties shown for the rapidity density spectra include both statistical errors and systematic uncertainties associated with the extrapolation to the low- and high-\pT regions. The latter were estimated from the differences between the \dNdy yields obtained using two extrapolation procedures for each particle species. In the first procedure, the functions previously used to extrapolate the transverse-momentum spectra in Figure~\ref{fig:lhSpec} were applied. In the second procedure, alternative parameterizations were used: a sum of two thermal functions for $\pi^{\pm}$, thermal function with a term linear on \pT for $\rm{K}^+$ and protons, and a Blast-Wave model for $\rm{K}^-$.

%


In summary, this study explores two distinct methodological approaches for measuring the production spectra of charged pions, kaons, and protons using \TPC and \TOF data. The first method, based on independent measurements in the \TPC and in the \TPC + \TOF and subsequent merging, maximizes the transverse momentum coverage by including the softest part of the spectra accessible only via standalone \TPC. The second method utilizes a Bayesian analysis, simultaneously requiring \TPC and \TOF signals. It enhances the identification consistency in the overlapping region at the cost of the low-\pT reach. Notably, the measurement ranges in the latter case were not constrained by high-purity requirements, as the analysis relies on subsequent purity corrections, which may lead to larger systematic uncertainties.
In this study, the $\pi^{\pm}$, K$^{\pm}$, and p spectra reconstructed using the two methods are consistent with the generated spectra. Both methods will be employed in real data analysis to provide a comprehensive view of the particle yields. A direct comparison between these two approaches will serve as a cross-check, demonstrating their robustness and relevance in different kinematic regions. Such a dual-method strategy ensures a more reliable determination of the final spectra and a thorough understanding of the associated systematic effects.

\section{Weakly decaying particles}
\label{sec:hyperons}

The systematic measurement of weakly decaying strange hadrons, such as $\rm{K}_{S}^{0}$ mesons, $\Lambda$ hyperons, and multi-strange $\Xi ^{-}$ baryons, plays an important role in relativistic heavy-ion physics at NICA energies.
Strangeness enhancement has long been established as a signature of quark-gluon plasma formation \cite{Rafelski:1982pu,Koch:1986ud}, making
the yields and spectra of these particles serve as highly sensitive indicators of the initial state of the medium and its thermodynamic properties \cite{Sturm2001Evidence,STAR:2021hyx}. Furthermore, because multi-strange particles like the $\Xi ^{-}$ possess small hadronic cross-sections and decouple early from the expanding fireball, they serve as probes of the early, high-density phase of the collision. Simultaneously, the comparison of these diverse strange species allows for a detailed investigation of the strangeness equilibration time, hadronization mechanisms via coalescence or fragmentation, and the subsequent dynamics of the late hadronic stage \cite{STAR:2024znc}.
The measurement of neutral and charged kaon production, expressed as $(\langle \rm{K}^{+} \rangle + \langle \rm{K}^{-} \rangle) / (2\langle \rm{K}^{0}_{S} \rangle)$, can also be of interest for studying isospin-symmetry violation in heavy-ion collisions (see the compilation of recent experimental results on the ratio in Ref.~\cite{NA61:2023isospin}).

To evaluate the performance of the \MPD experiment in measuring the weakly decaying hadrons in the fixed-target mode, a comprehensive analysis has been performed using a data sample of $10^{8}$ minimum bias \XeW collisions at $\snn = 2.87$~GeV, simulated with the UrQMD event generator.

\begin{figure} [t!]
\centering{
  \includegraphics[width=0.49\textwidth]{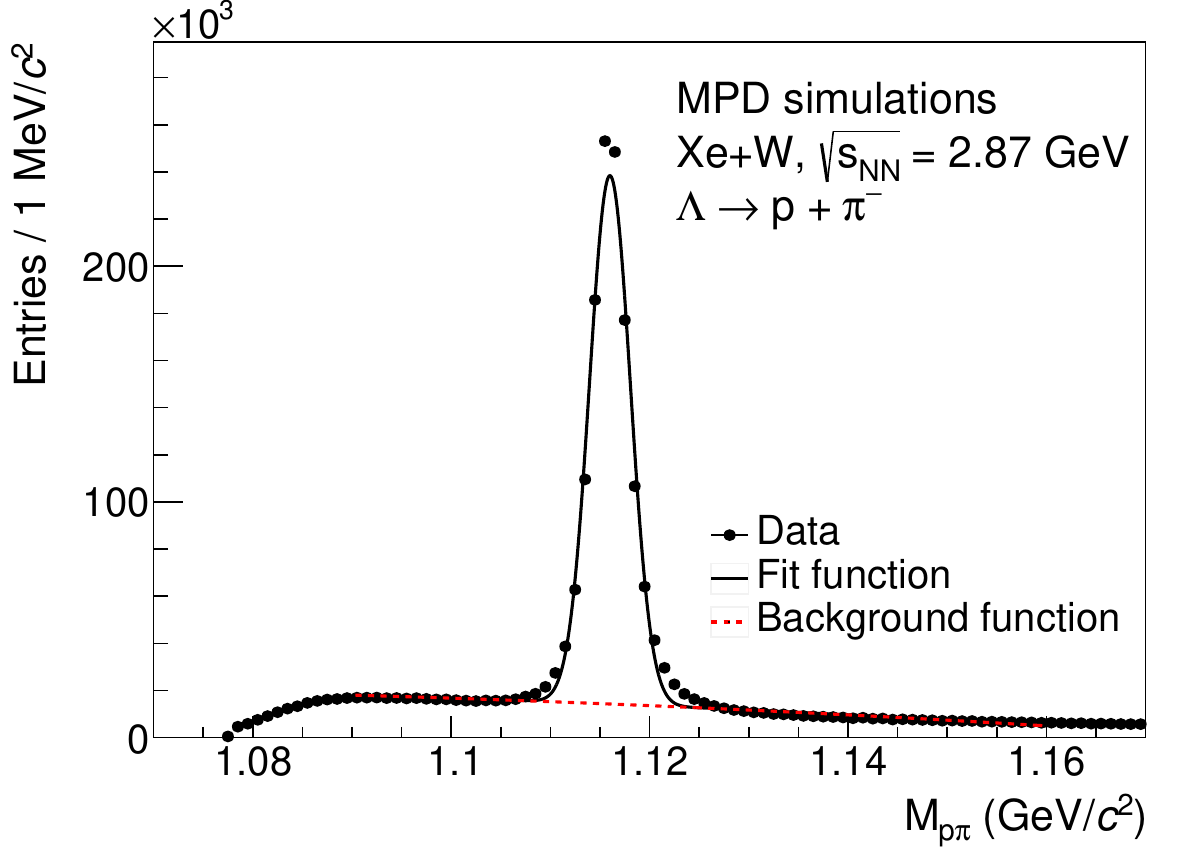}
  \includegraphics[width=0.49\textwidth]{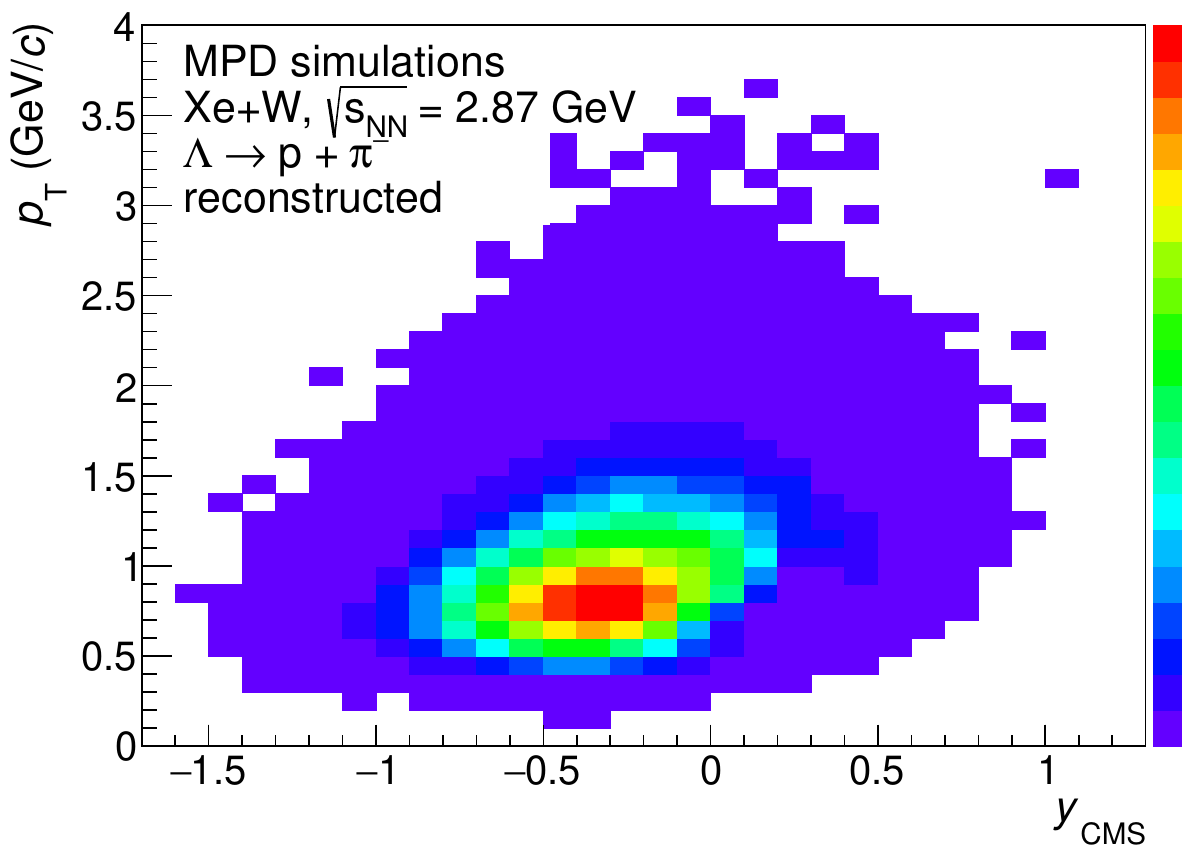}
}
  \caption{
  (left) Invariant mass distribution for $\Lambda \rightarrow \rm{p}$ + $\pi^-$ decays in the \FXT mode fitted to a sum of a Gaussian and a 3-rd degree polynomial functions.
  (right) Phase space for the reconstructed $\Lambda$ hyperons in terms of particle transverse momentum and center-of-mass rapidity. These results refer to minimum bias \XeW collisions at $\snn = 2.87$~GeV.}
\label{fig03}
\end{figure}

The reconstruction procedure, established for the collider mode in ~\cite{MPD:2025jzd}, has been adapted for the fixed-target configuration. Charged particle tracks are reconstructed and identified in the \TPC by the energy loss measurements and in the \TOF by the particle velocity determination. The \TOF particle identification is applied only for the matched tracks. Tracks are required to have at least 10 hits in the \TPC. Charged pions and protons are selected if their measured specific ionization energy loss \dEdx and velocity $\beta$ are consistent with the expected values within  $3\sigma$. The identified particle pairs are combined to reconstruct the decay vertex ($V0$) as the point of the closest approach of the tracks and to calculate their invariant mass. Figure~\ref{fig03} shows the invariant mass distribution obtained by combining proton-pion pairs, where the $\Lambda$ decay signal peak ($S$) sits on top of a modest combinatorial background ($B$). The topological selections were optimized to maximize the $\Lambda \rightarrow $ $\rm{p}$ + $\pi^-$ signal significance ($S/\sqrt{S+B}$) using variables such as the normalized daughter track impact parameter to the primary vertex ($\chi^2_{\pi,p}$),
quality of the secondary vertex reconstruction ($\chi^2_{V0}$), decay length ($d$), and $\Lambda$ pointing angle (PA), i.e. the angle between the vector of momentum of the mother particle and the vector directed from the primary to the secondary vertex. The final selection ($\chi^2_{\pi}/NDF > 11.8$, $\chi^2_p/NDF > 6.0$, $\chi^2_{V0}/NDF < 2.3$,
$d > 3.6$~cm, PA $< 0.04$ radians) yields a clear $\Lambda$ peak centered at 1.116~GeV/$c^2$ with a signal-to-background ratio $S/B = 8.7$ and overall reconstruction efficiency of 2.0\%.
The invariant mass distribution is fitted to a combination of a Gaussian function for the signal and a second degree polynomial function for the background. As is common in reconstructed weak decays, the peak shape deviates from a pure Gaussian, featuring noticeably wider tails as demonstrated in the figure. To extract the signal, the fit is first used to accurately constrain the parameters of the background function; the $\Lambda$ hyperon raw yield is then determined by bin counting within the peak region after subtracting the underlying polynomial function. This approach introduces systematic uncertainties in the extracted yields. These uncertainties are evaluated by employing alternative yield extraction techniques, such as fitting the background only in the sidebands outside the peak region, interpolating this background function under the signal peak, and summing the remaining counts. The contribution of this signal shape mismatch to the systematic uncertainty typically ranges between 1\% and 5\%. The two-dimensional distribution shown in Figures~\ref{fig03} demonstrates the phase space for reconstructed $\Lambda \rightarrow \rm{p}$ + $\pi^-$ decays in terms of particle transverse momentum and center-of-mass rapidity. The detector acceptance for $\Lambda$-hyperons favors the rapidity range $-0.5<\ycms<0.0$.

\begin{figure} [h]
\centering{
  \includegraphics[width=0.49\textwidth]{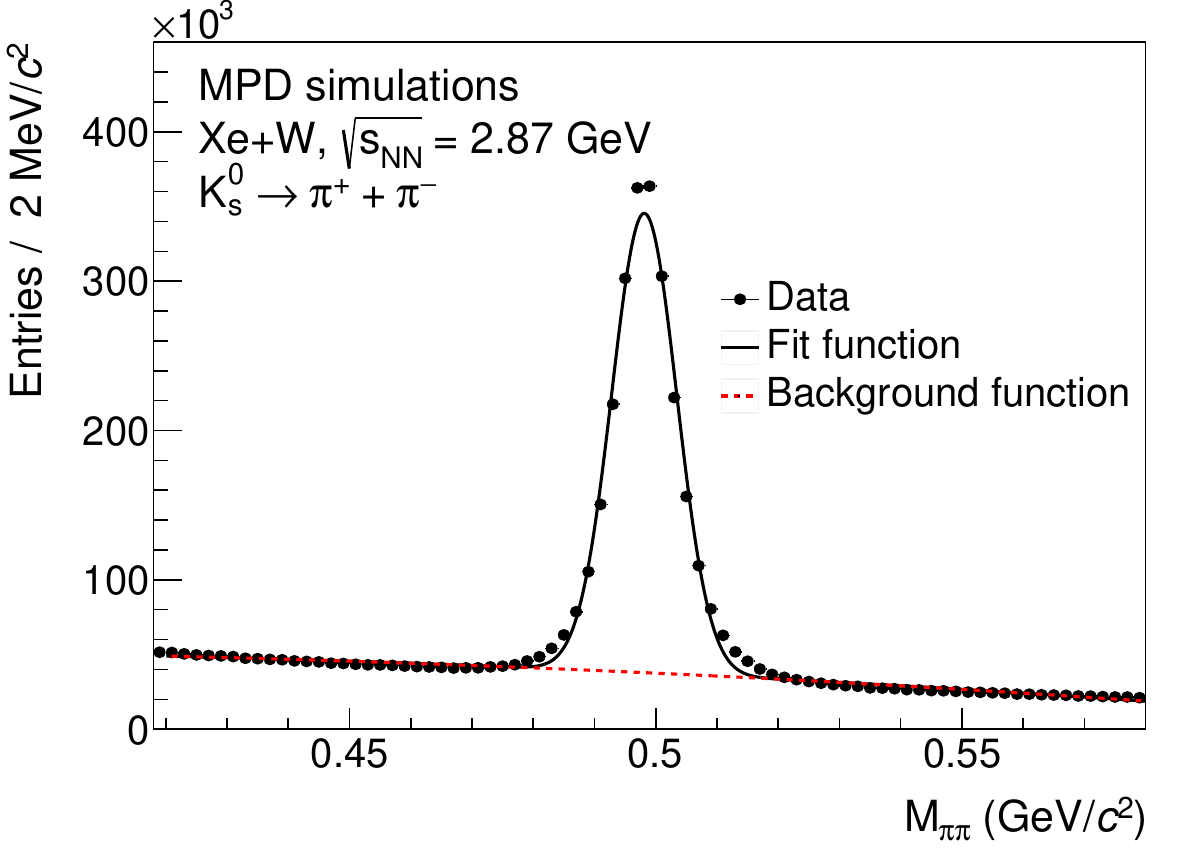}
  \includegraphics[width=0.49\textwidth]{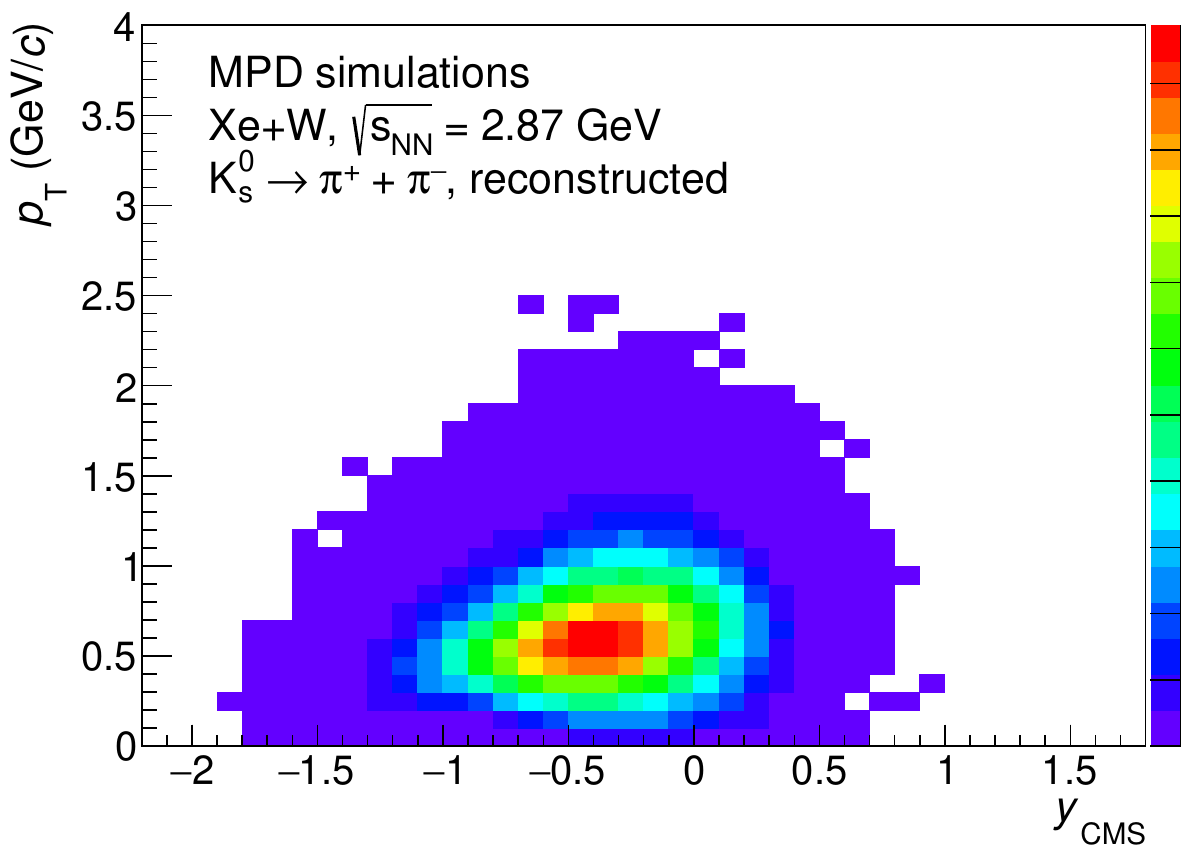}}
 \caption{ (left) Invariant mass distribution for $\rm{K}^0_S\to$ $\pi^+\pi^-$ decays in the \FXT mode.
 (right) Phase space for the reconstructed $\rm{K}^0_S$ mesons in terms of particle transverse momentum and center-of-mass rapidity. These results refer to minimum bias \XeW collisions at $\snn = 2.87$~GeV. }
\label{fig06}
\end{figure}

The neutral kaons were reconstructed through the decay channel $\rm{K}^0_S \to $ $\pi^+ + \pi^-$. Figure~\ref{fig06} presents a typical invariant mass distribution after applying optimized topological selection criteria: $\chi^2_{\pi^+}/NDF > 3.5$, $\chi^2_{\pi^-}/NDF > 4.0$, $\chi^2_{V0}/NDF < 3.4$, $d > 1.1$~cm
 and PA $< 0.16$~radians. These selections yield a clear signal at the nominal $\rm{K}^0_S$ mass of 498~\MeVcc with a signal-to-background ratio of approximately 4.9 and an overall efficiency of 8.7\%. The right panel of Figure~\ref{fig06} demonstrates the occupancy distribution for the  reconstructed $\rm{K}^0_S \to$ $\pi^+ + \pi^-$ decays in terms of the particle transverse momentum and center-of-mass rapidity. As in the case of $\Lambda$ hyperons, the reconstruction efficiency for $\rm{K}^0_S \to$ $\pi^+ + \pi^-$ decays is highest within the rapidity range $-0.5 < \ycms < 0$.

\begin{figure} [t!]
\centering{
  \includegraphics[width=0.49\textwidth]{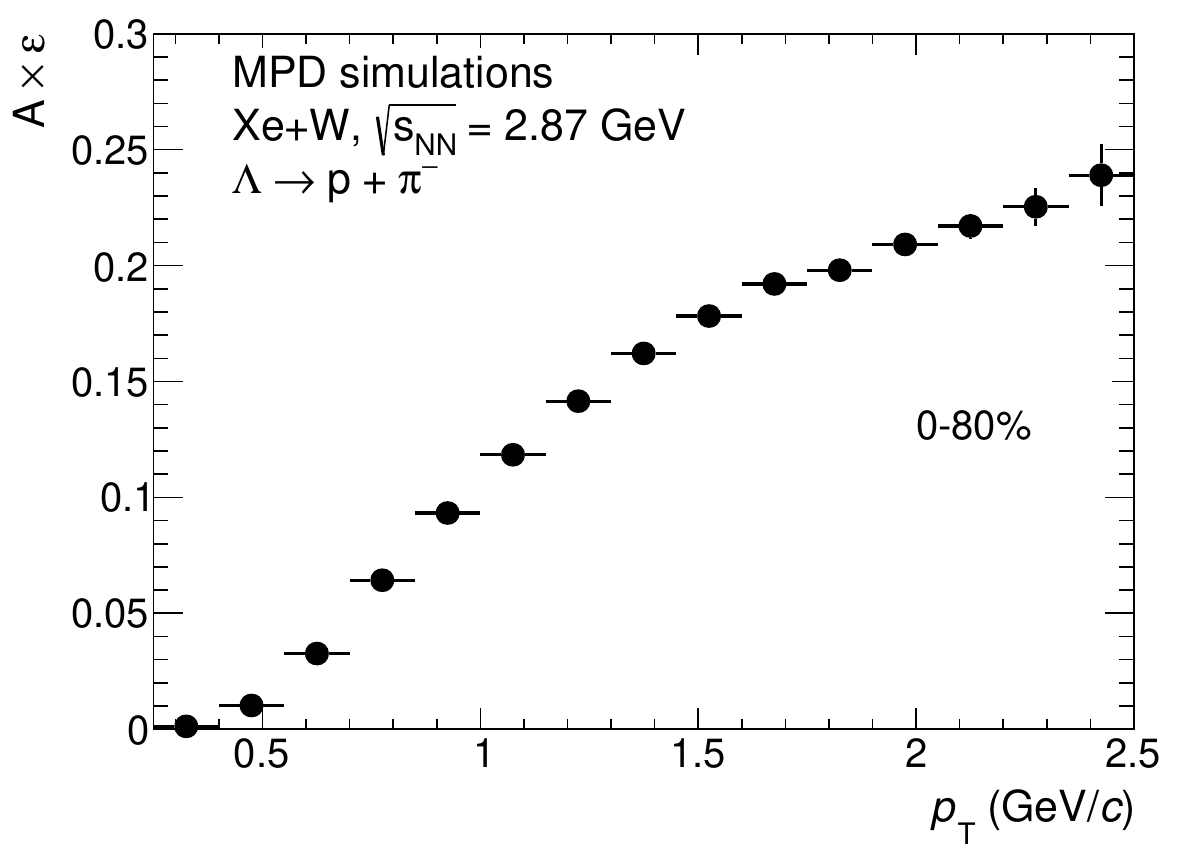}
  \includegraphics[width=0.49\textwidth]{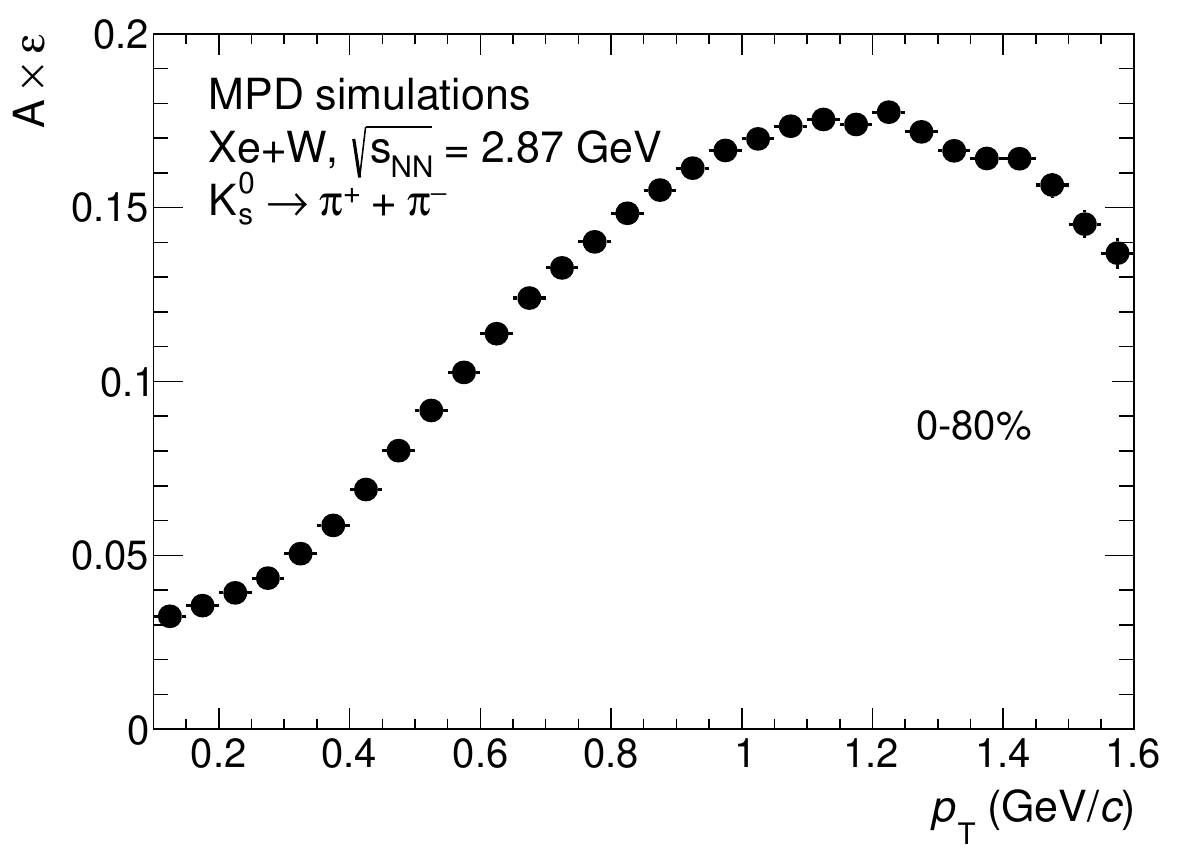}
  }
\caption{
Reconstruction efficiencies for $\Lambda$ hyperons (left) and $\rm{K}^0_S$ mesons (right) at midrapidity ($-0.5 < \ycms < 0$) as a function of particle transverse momentum. These results refer to 0--80\% central \XeW collisions at $\snn = 2.87$~GeV.
}
\label{figEff}
\end{figure}
To obtain the fully corrected particle yields, the raw yields extracted from the invariant mass distributions should be corrected for the reconstruction efficiency.
Figure~\ref{figEff} presents the $\Lambda$ and $\rm{K}^0_S$ reconstruction efficiencies as a function of transverse momentum for the 0--80\% event centrality interval in the FXT mode. The efficiency is defined as the ratio of reconstructed to generated particles in the rapidity range $-0.5 < \ycms < 0$.
The reconstruction efficiencies for $\rm{K}^0_S$ and $\Lambda$ increase with transverse momentum due to the rising efficiency of single-particle reconstruction and better separation between primary and secondary vertices. However, the efficiency for $\rm{K}^0_S$ exhibits a falling trend at higher momentum, which is attributed to a drop in identification efficiency for high-\pT positive pions due to high proton contamination. Additionally, the reconstruction efficiencies demonstrate only a weak dependence on event multiplicity or centrality. Hence, the minimum bias efficiencies were used for all analyzed centrality intervals.

\begin{figure} [h!]
\centering{
  \includegraphics[width=0.49\textwidth]{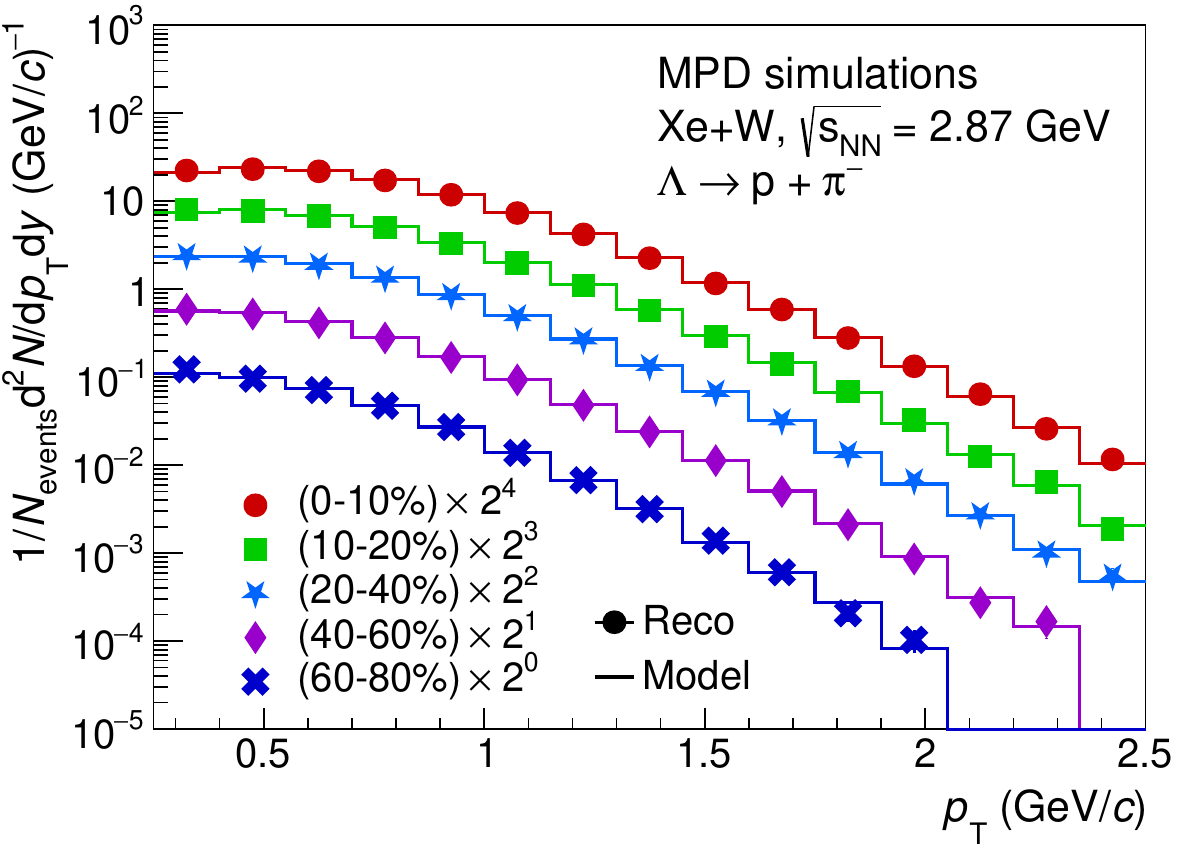}
  \includegraphics[width=0.49\textwidth]{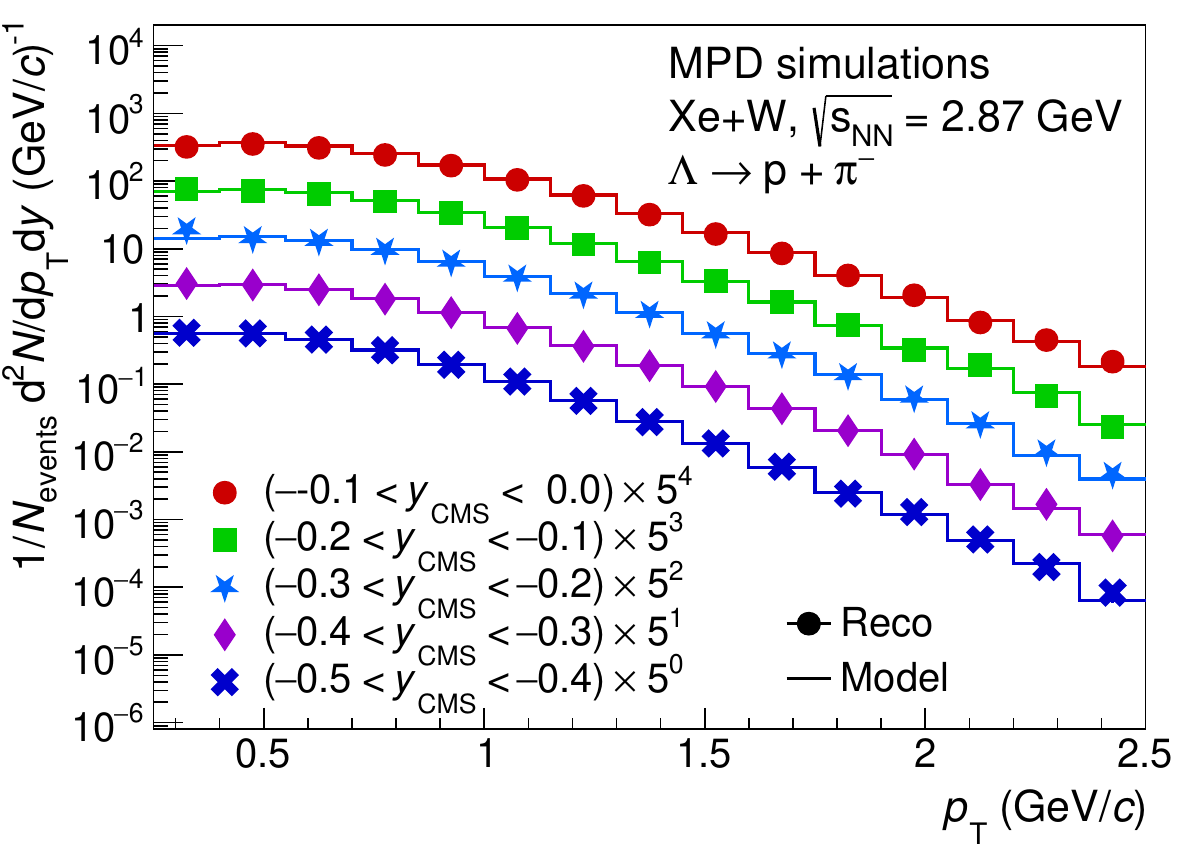}
}
\caption{
(left) Transverse momentum spectra reconstructed for $\Lambda$ hyperons (markers) at midrapidity ($-0.5<\ycms<0$) compared with the generated distributions (histograms) for centrality intervals 0--10\%, 10--20\%, 20--40\%, 40--60\%, 60--80\% scaled by a factor for clarity. (right) Transverse momentum spectra for $\Lambda$ hyperons for several rapidity intervals and collision centrality 0--80\%. These results refer to the fixed-target \XeW collisions at $\snn=2.87$~GeV.
}
\label{fig04}
\end{figure}

\begin{figure} [b!]
\centering{
  \includegraphics[width=0.49\textwidth]{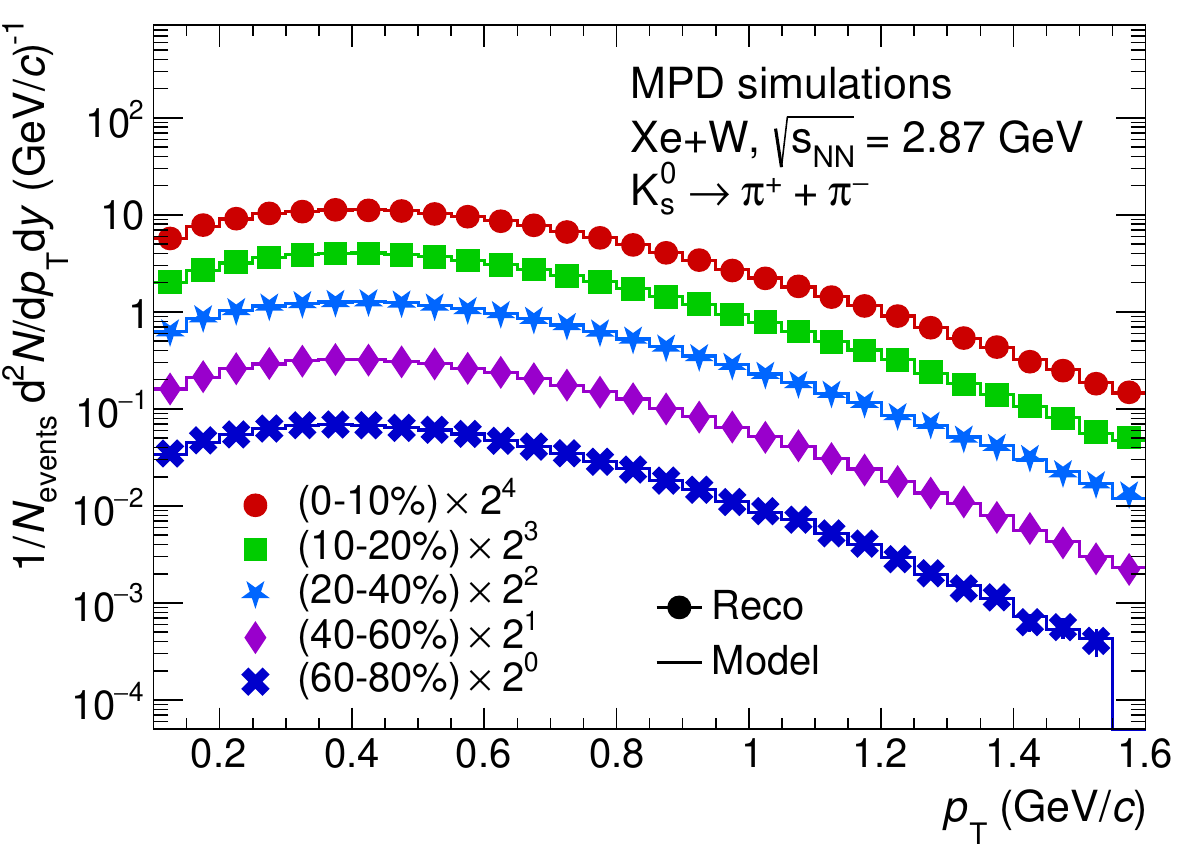}
  \includegraphics[width=0.49\textwidth]{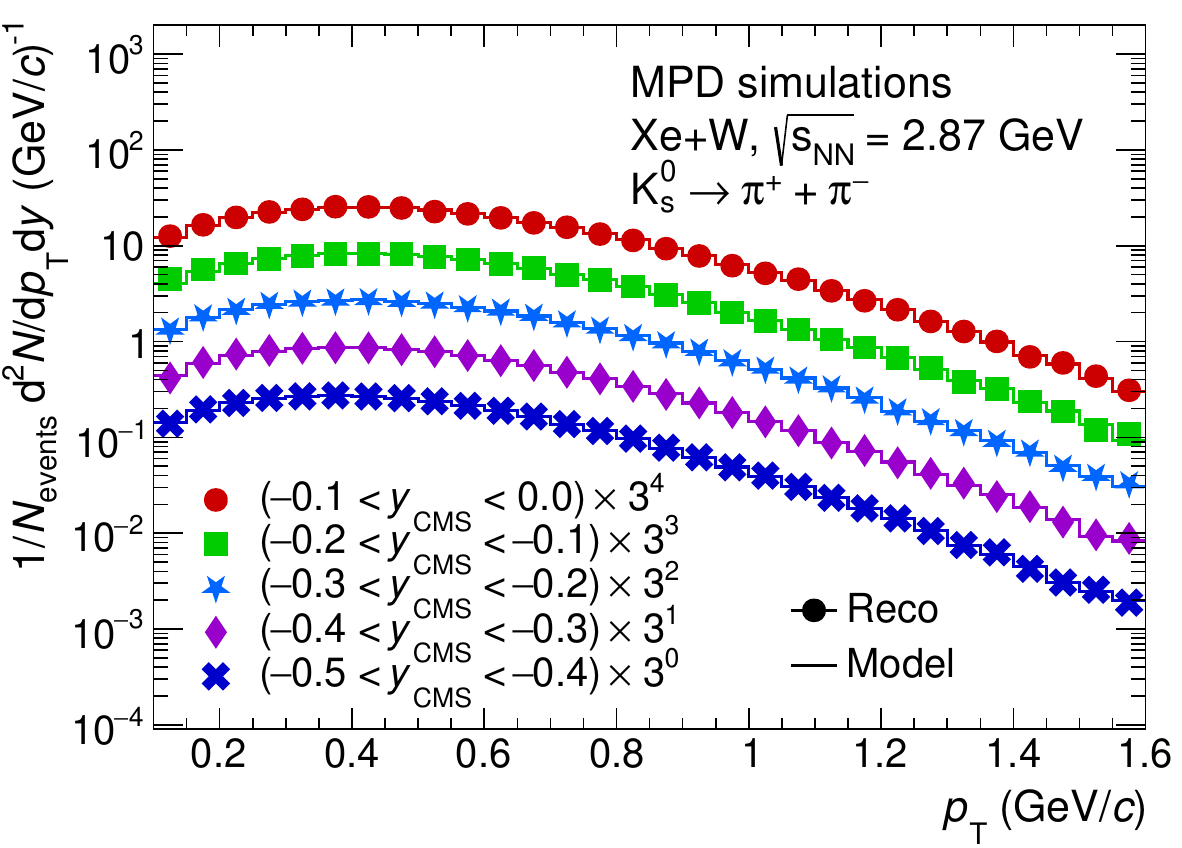}
}
\caption{ (left) Transverse momentum spectra reconstructed for $\rm{K}^0_S$ mesons (markers) at midrapidity ($-0.5<\ycms<0$) compared with the generated distributions (histograms) for centrality intervals 0--10\%, 10--20\%, 20--40\%, 40--60\%, 60--80\% scaled by a factor for clarity. (right) Transverse momentum spectra for $\rm{K}^0_S$ mesons for several rapidity intervals and collision centrality 0--80\%. These results refer to the fixed-target \XeW collisions at $\snn=2.87$~GeV.
}
\label{fig07}
\end{figure}

The fully corrected transverse momentum spectra of reconstructed  $\Lambda$ hyperons and $\rm{K}^0_S$ mesons are presented in Figures~\ref{fig04} and \ref{fig07}, respectively. The left panels of the figures present the reconstructed transverse momentum ($\pT$) spectra in different centrality intervals, while the right panels show the spectra measured in the 0--80\% centrality interval for different rapidity intervals. The reconstructed spectra are compared  with the generated distributions shown with histograms. The reconstructed points show a good agreement with the generated spectra across the entire measured $\pT$-range. This confirms that  both the spectral shapes and the absolute normalizations are well preserved through the reconstruction procedures.
The unmeasured fraction of particle production for $\Lambda$ varies from $\sim$14 to 30\% for the most central and peripheral collisions, respectively. The fraction of the unmeasured signal for $\rm{K}^0_S$ amounts to only~5\%.

\begin{figure} [h!]
\centering{
  \includegraphics[width=0.49\textwidth]{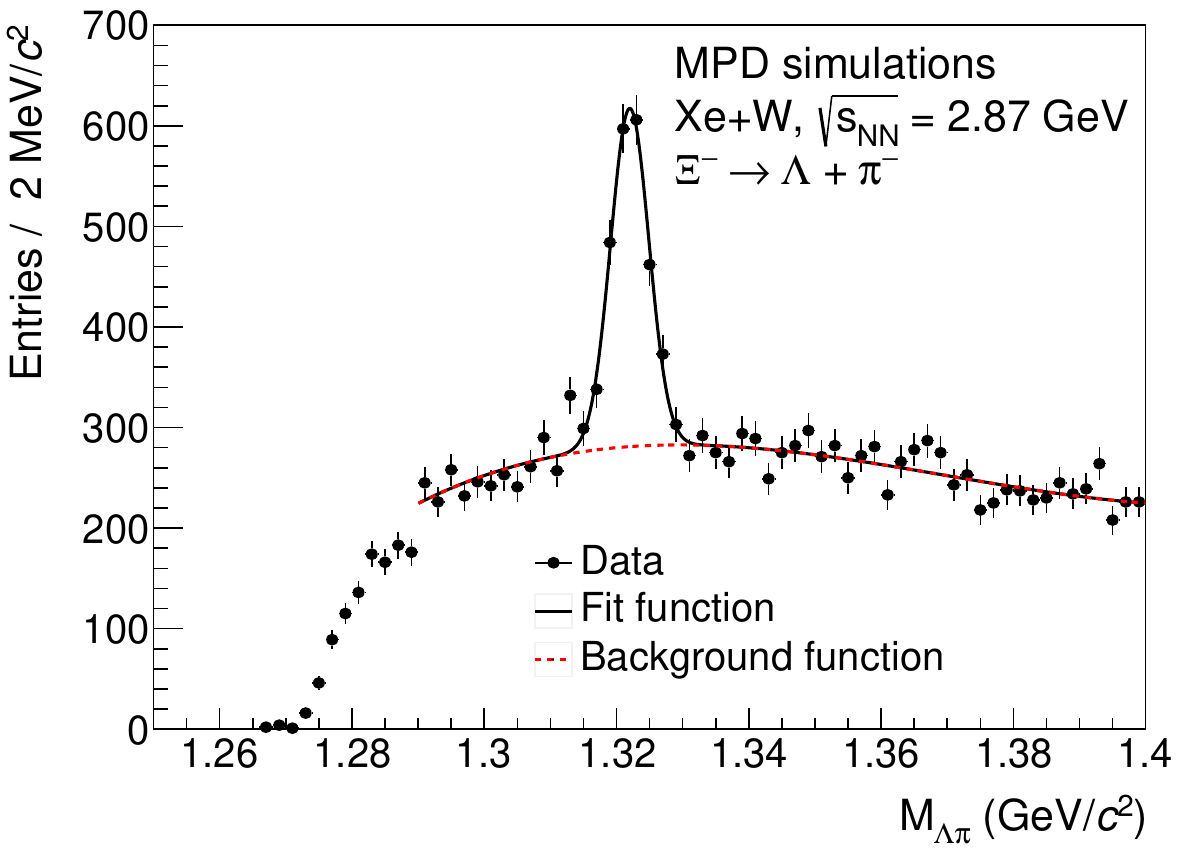}
  \includegraphics[width=0.49\textwidth]{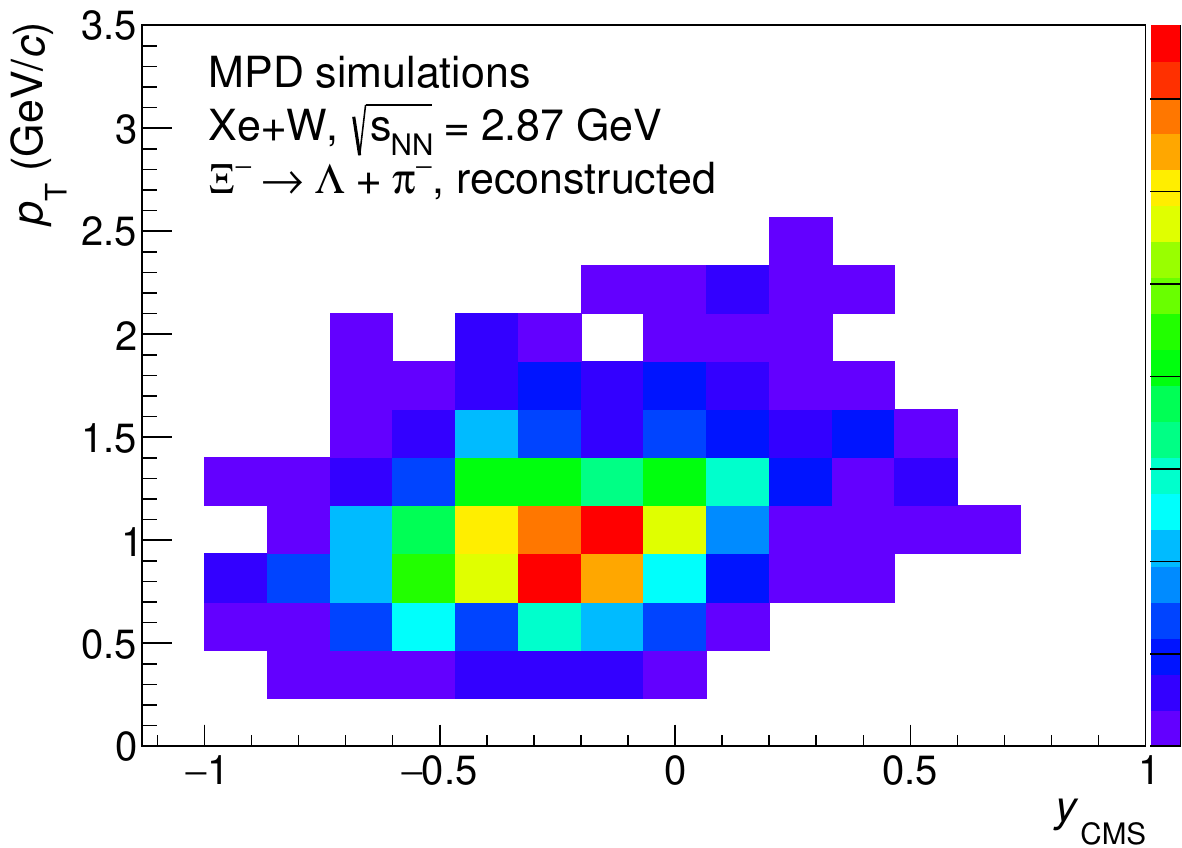}
}
  \caption{
  (left) Invariant mass distribution for $\Xi^- \rightarrow \Lambda + \pi^- (\Lambda \rightarrow \rm{p}$ + $\pi^-)$ decays in the \FXT mode.
  (right) Phase space for the reconstructed $\Xi^-$ hyperons in terms of particle transverse momentum and center-of-mass rapidity. These results refer to \XeW collisions at $\snn=2.87$~GeV.}
\label{fig08}
\end{figure}

\begin{figure} [t!]
\centering{
  \includegraphics[width=0.49\textwidth]{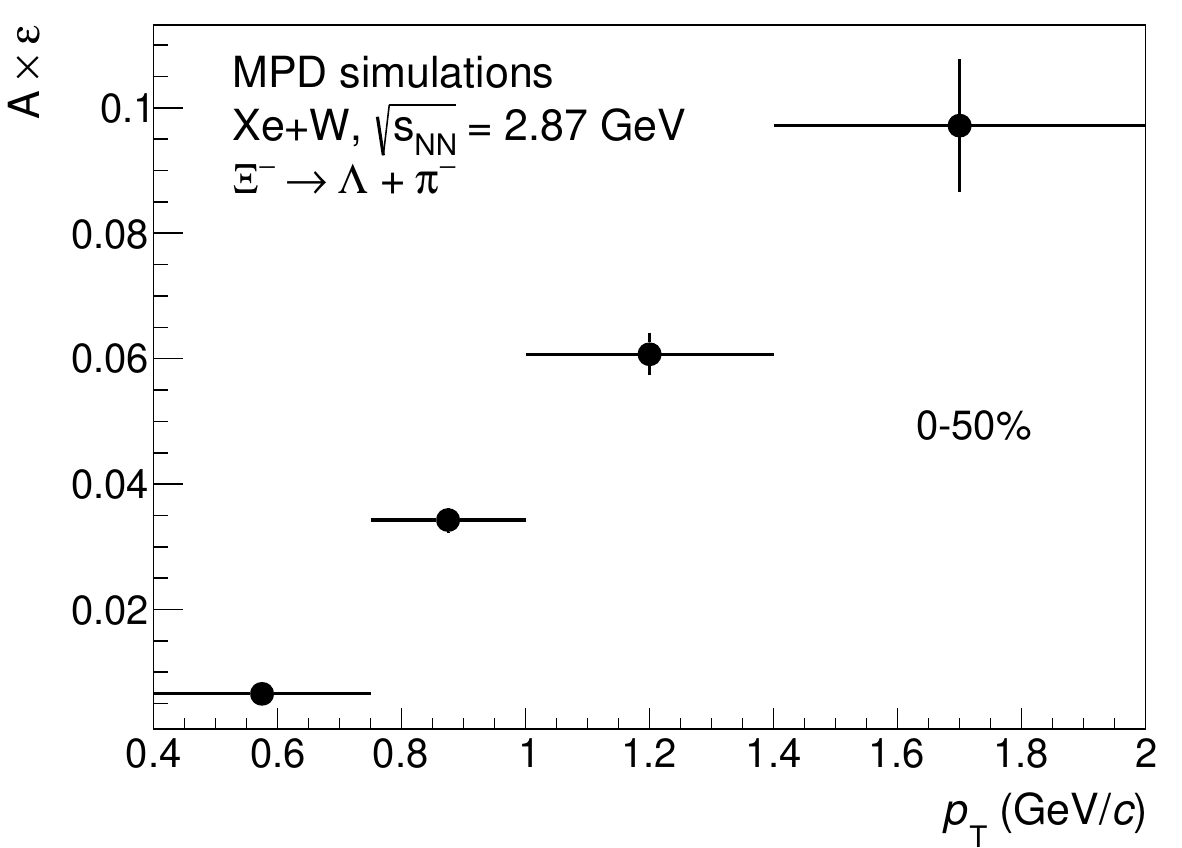}
  \includegraphics[width=0.49\textwidth]{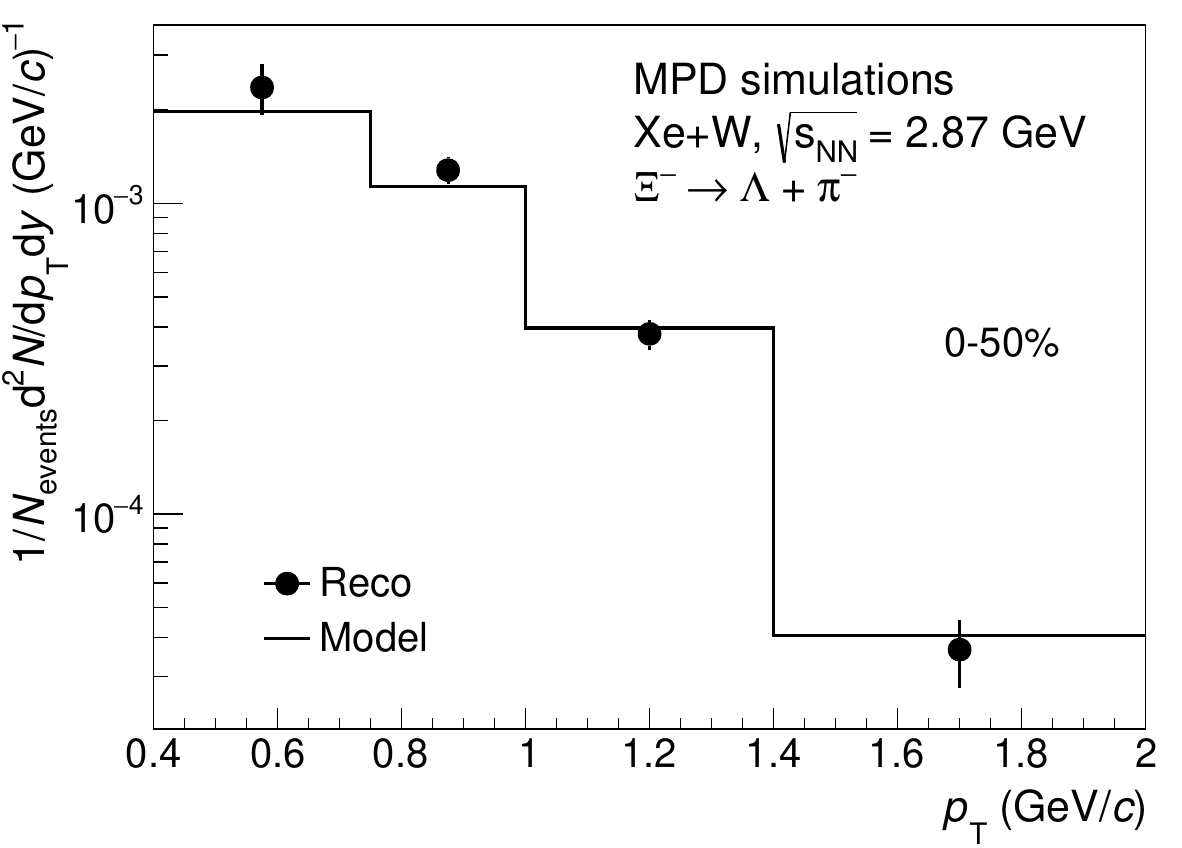}
}
\caption{ (left) Reconstruction efficiency for $\Xi^-$ hyperons at midrapidity ($-0.6<\ycms<0$)  for 0-50\% central \XeW collisions at $\snn=2.87$~GeV. (right) Fully corrected transverse momentum spectrum reconstructed for $\Xi^-$ hyperons (markers) compared with truly generated distribution (histogram).
 }
\label{fig09}
\end{figure}

Reconstruction of rarely produced $\Xi^-$ hyperons is a challenging task at NICA energies. However, our studies demonstrate that the \MPD detector is capable of detecting such particles with reasonable efficiency and sufficiently high purity. Figures~\ref{fig08} and \ref{fig09} present the  invariant mass distributions for reconstructed $\Lambda\pi^-$ pairs, $\ycms - \pT$ phase space, reconstruction efficiency and fully corrected \pT spectrum for 0-50\% central \XeW collisions. Despite the lower signal-to-background ratio and the low statistics inherent to such rare probes, the $\Xi^-$ signal peak is clearly visible in Figure~\ref{fig08} (left panel), and statistically significant, thus providing valuable insight into multi-strange baryon production. However, due to the combination of a low production yield and a limited reconstruction efficiency, the present measurements for $\Xi^-$ hyperons are constrained to minimum-bias collisions at given statistics. A more detailed study of the centrality-dependent production mechanisms for these hyperons remains statistically limited and will require a substantially larger data sample.

\section{Short-lived resonances}
Measuring the production of short-lived resonances in heavy-ion collisions
is crucial for probing the properties of  high (net-baryon) density matter. Since their lifetimes are comparable to that of the fireball, these particles decay within the evolving medium, and their daughter particles subsequently undergo re-scattering. This process competes with the regeneration of the mother particles via hadronic interactions, making them a highly sensitive probe for the properties and duration of the late hadronic phase. By analysing the ratio of yields of resonances to their long-lived counterparts, such as $\rho(770) / \pi$, $\rm{K}^{*}(892)$/K, $\phi(1020)$/K and $\Sigma$(1385)/$\Lambda$ one can extract the duration of the hadronic gas stage and investigate the competing effects of signal loss (re-scattering) and gain (re-generation), providing key insights into the thermalization and expansion dynamics of the system \cite{STAR:2005kxo,ALICE:2015yba,ALICE:2017pgw,ALICE:2019xyr}.

Usually, the analysis of resonances focuses on production of $\rho(770)^{0}$, charged and neutral $\rm{K}^{*}(892)$ and $\phi(1020)$ providing a powerful contrast due to their vastly different lifetimes and interaction cross-sections.
The measurement of $\rho(770)^{0}$ and $\rm{K}^{*}(892)$ is crucial because of their extremely short lifetimes ($\sim 1$~fm/$\it{c}$ and $\sim 4$~fm/$\it{c}$, respectively), that makes these mesons highly susceptible to re-scattering of their decay daughters within the dense baryonic medium. At NICA energies, this suppression is a direct indicator of the density and duration of the late hadronic phase \cite{STAR:2021hyx,STAR:2022sir}. In contrast, the $\phi(1020)$ meson lives significantly longer ($\sim 46$~fm/$\it{c}$) and typically decays outside the high-density region, thus remaining largely unaffected by hadronic re-scattering.
By comparing their yields, specifically through the $\rho(770) / \pi$, $\rm{K}^{*}(892)$/K and $\phi(1020)$/K ratios, one can distinguish between the initial strangeness production and the subsequent effects of the hadronic gas phase, ultimately serving as a "chronometer" to estimate the hadronic phase lifetime and evolution of the system toward kinetic freeze-out. Measurements of other resonances such as $\Sigma(1385)$ or $\Lambda(1520)$ complete the picture and provide more detail.

\begin{figure*}[h!]
\centering
\includegraphics[width=0.48\textwidth]{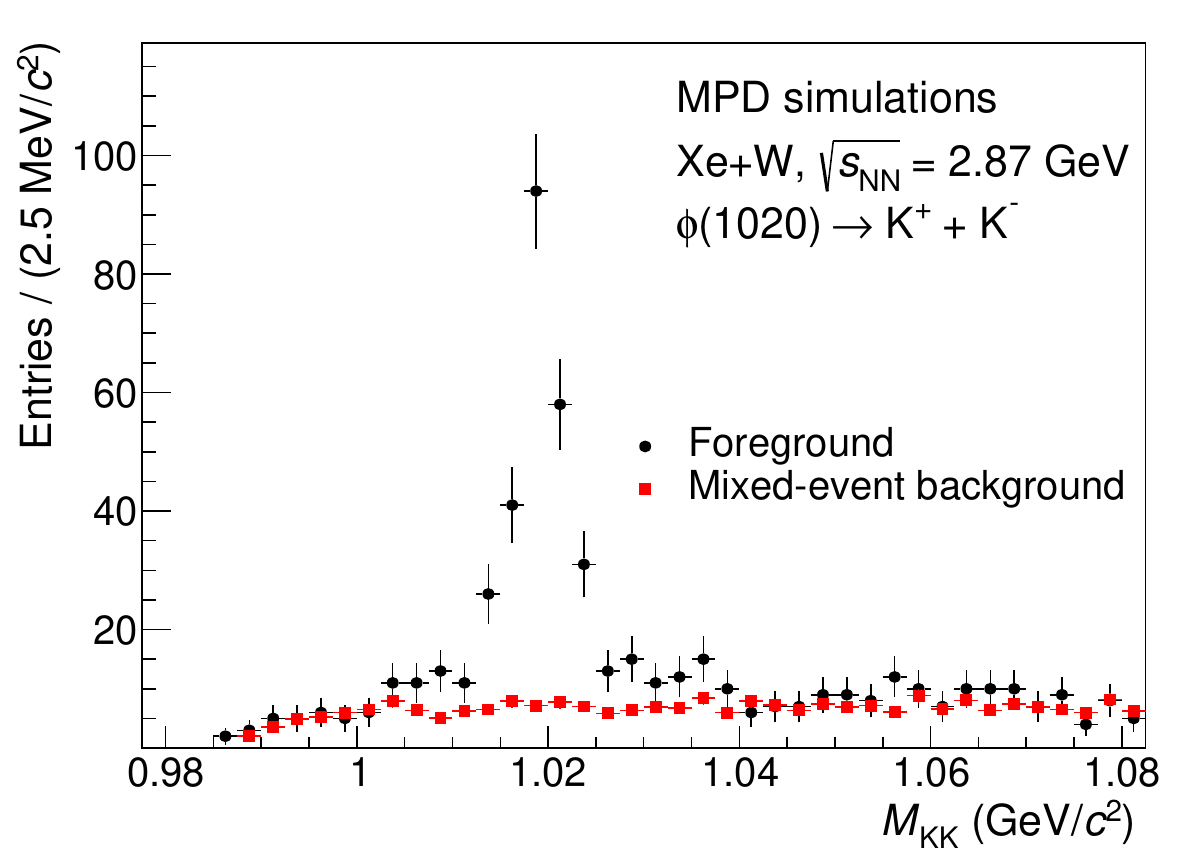}
\hfill
\includegraphics[width=0.48\textwidth]{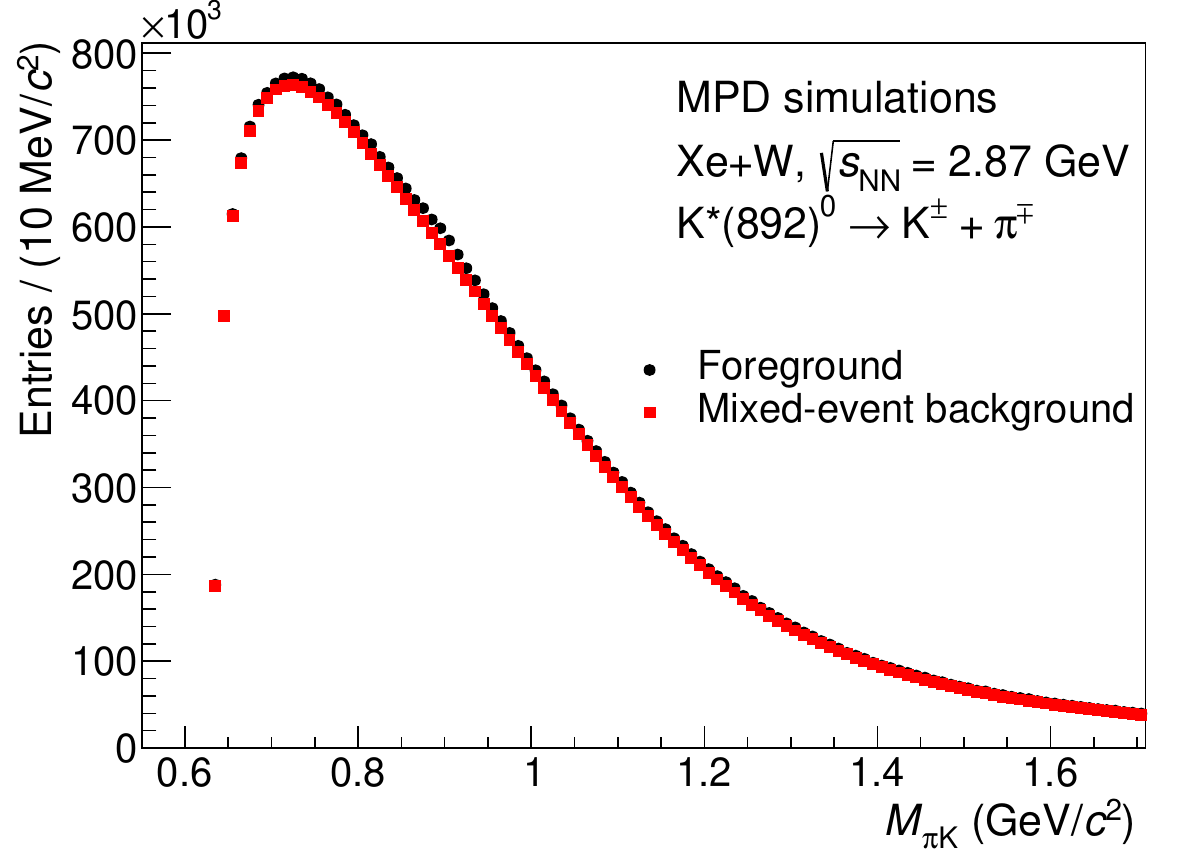}
\includegraphics[width=0.48\textwidth]{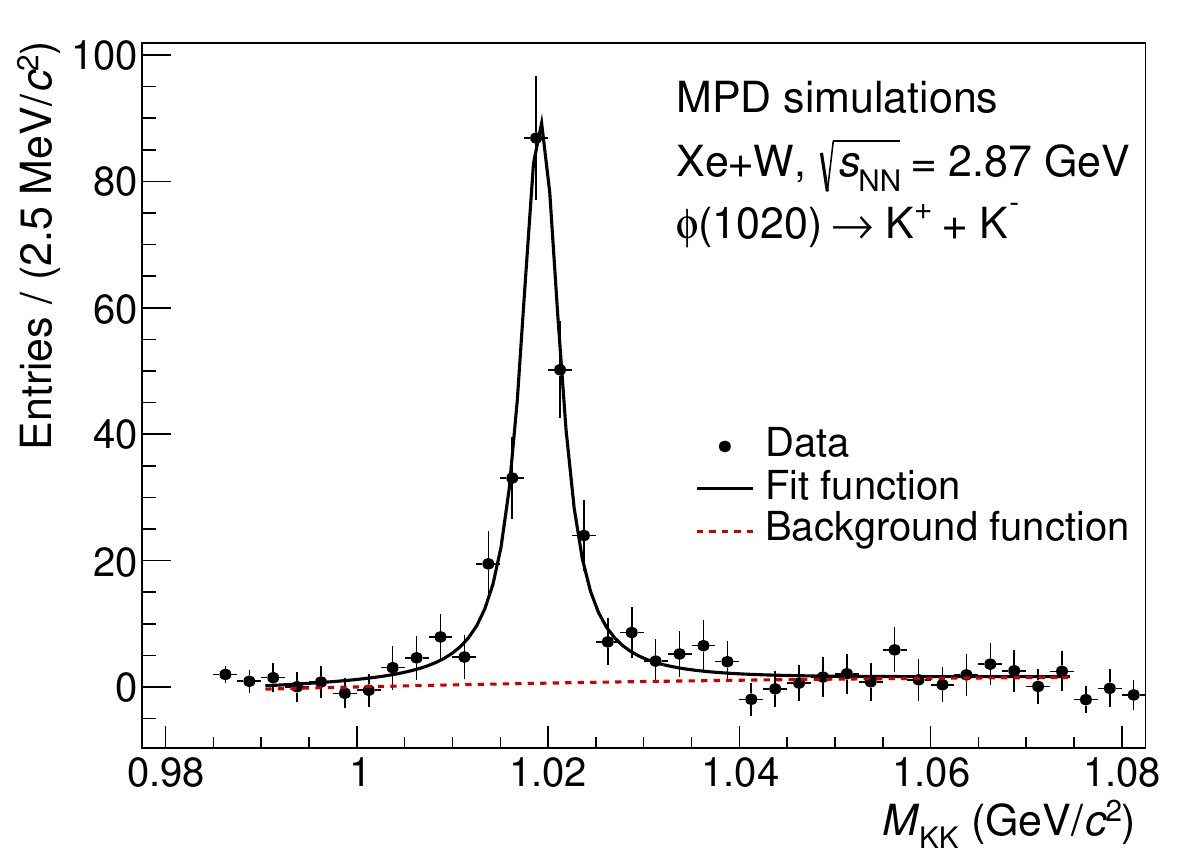}
\hfill
\includegraphics[width=0.48\textwidth]{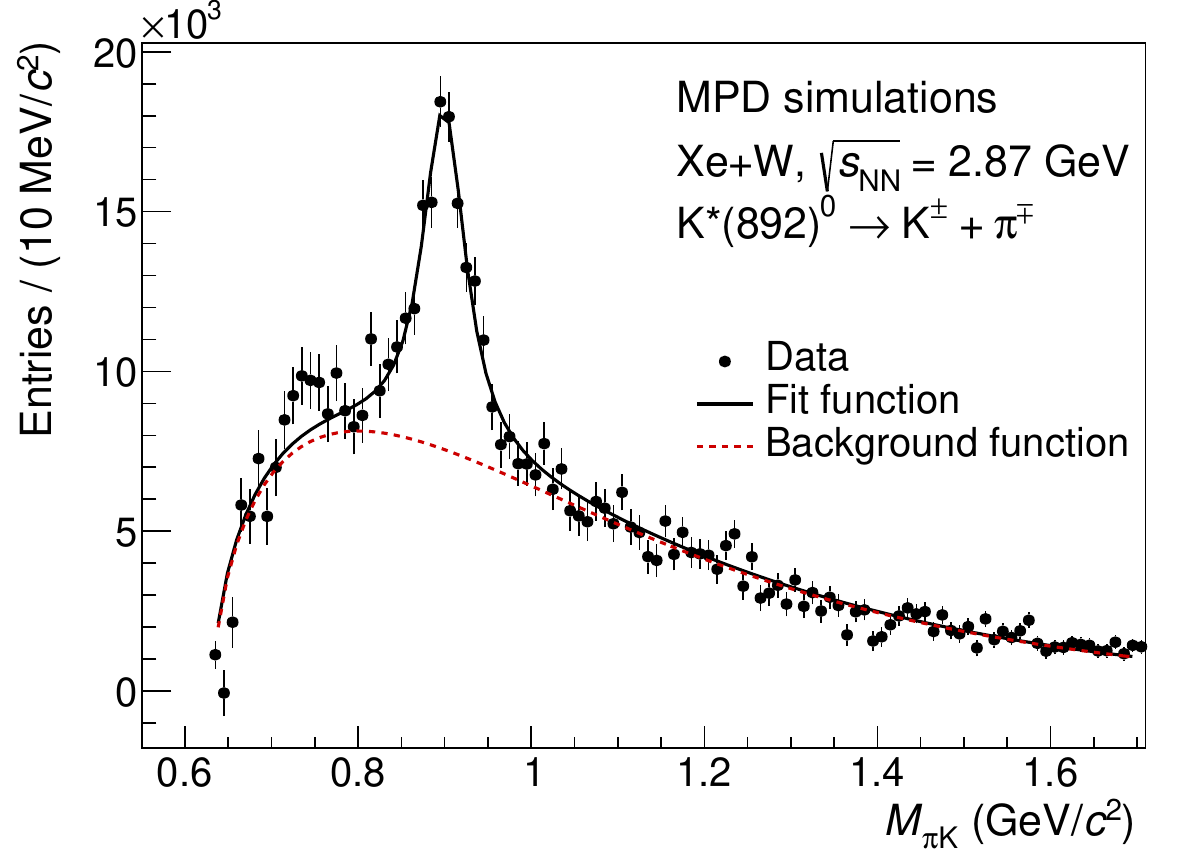}
\caption{The invariant mass distributions for $\kap\kam$ (left) and K$^{\pm}\pi^{\mp}$ (right) pairs accumulated at midrapidity ($-1 < \ycms < 0$) for the same and the mixed events in fixed-target \XeW collisions at \twonine. The bottom panels show the distributions after subtraction of the mixed-event background. The resulting distributions are fitted to a combination of the polynomial and  the Voigtian function. Examples are shown for 0--10\% central \XeW collisions in the transverse momentum interval 0.2--0.4 (0.4--0.6)~\GeVc for $\kap\kam$ (K$^{\pm}\pi^{\mp}$) pairs.\label{fig:MinvReso}}
\end{figure*}

In this analysis, a data sample of $10^{8}$ UrQMD-generated \XeW collisions at $\snn = 2.87$~GeV was used. The $\rho(770)^{0}$, $\rm{K}^{*}(892)^{0}$, $\rm{K}^{*}(892)^{\pm}$, $\phi(1020)$ and $\Sigma(1385)^{\pm}$ resonances are reconstructed via their hadronic decay channels $\rho(770)^{0} \rightarrow \pi^{+} + \pi^{-}$, $\rm{K}^{*}(892)^{0} \rightarrow \kap + $$\pi^{-}$, $\rm{K}^{*}(892)^{\pm} \rightarrow $$\pi^{\pm} + \rm{K}_{s}^{0}$ ($\rm{K}_{s}^{0} \rightarrow$ $\pi^{+} + \pi^{-}$), $\phi(1020) \rightarrow \kap + \kam$ and $\Sigma(1385)^{\pm} \rightarrow \Lambda + \pi^{\pm}$ ($\Lambda \rightarrow \rm{p}$ + $\pi^{-}$) using the invariant mass method.
Since these particles decay almost instantly, detectors only capture their daughter products surviving to the final state.
The \TPC reconstructs and identifies charged particle tracks using energy loss, while the \TOF identifies them using velocity for matched tracks only. The primary charged tracks are required to have at least 24 hits  reconstructed in the \TPC and to match to the primary vertex within 2$\sigma_\mathrm{PV}(\mathrm{c}, \pT, \eta)$. Secondary particles from K$_{s}^{0}$ and $\Lambda$ decays are required to have at least 10 hits in the \TPC.  Only tracks with \pT > 0.1 \GeVc are accepted.  Different selections are used for identification of charged pions and kaons in the \TPC and \TOF. Charged pions are selected if their measured specific ionization energy loss \dEdx and velocity $\beta$ are consistent with the expected values within a $2\sigmatpc(p)$ ($2\sigmatof(p)$). For charged kaons, the identification strategy depends on the availability of \TOF information: tracks without a \TOF signal are identified as kaons if their \dEdx values fall within $2\sigmatpc(p)$
 of the kaon hypothesis while being rejected by the pion and electron hypotheses at a $3\sigmatpc(p)$ level. For tracks with a  \TOF matching, more stringent criteria are applied, requiring a
 consistency for the kaon hypothesis in both \TPC and \TOF within $2\sigmatpc(p)$ ($2\sigmatof(p)$), supplemented by an
 exclusion cut for pions and electrons within $3\sigmatof(p)$ in the \TOF system to minimize particle contamination and correlated combinatorial background in the final invariant mass distributions. The weakly decaying daughter particles (K$_{s}^{0} \rightarrow \pi^{+} + \pi^{-}$, $\Lambda \rightarrow \rm{p}$ + $\pi^{-}$) are reconstructed by using the topological selections described in Section~\ref{sec:hyperons}. Once candidates are identified, the invariant mass spectrum is constructed for all possible pairs, where the resonance appears as a peak on top of a large combinatorial background. To isolate the signal, the background is estimated using the mixed-event technique.
 This technique models the combinatorial background by pairing candidate particles from different events that share similar global properties, such as centrality, primary vertex position, and reaction plane angle. This approach ensures that the resulting mixed distribution preserves the detector acceptance and collective event characteristics while eliminating any true correlations from resonance decays.
 The mixed-event distribution is then normalized to the same-event distribution in the mass range where no signal is expected,
and subtracted to isolate the resonance peak. This method is particularly advantageous for resonance analyses because it provides significantly better statistical precision than the like-sign method, which is limited by the available number of same-charge pairs in an event. The final yield and resonance peak parameters are extracted by fitting the resulting distribution with a Voigtian function \cite{AbramowitzStegun}, accounting for both the
 particle natural line shape and instrumental mass smearing, and a polynomial for the remaining background. The fitting procedure is illustrated for the cases of $\rm{K}^{*}(892)^{0}$ and $\phi(1020)$ in Figure~\ref{fig:MinvReso}. The mass resolution of the detector was evaluated as a function of transverse momentum and collision centrality for each studied decay mode. This resolution was quantified by extracting the width of a Gaussian fit to the distribution of the difference between the generated and reconstructed resonance masses. Such an estimate is critical for accounting for detector-induced broadening when fitting the experimental invariant mass spectra with a Voigtian profile.

\begin{figure*}[b!]
\centering
\includegraphics[width=0.49\textwidth]{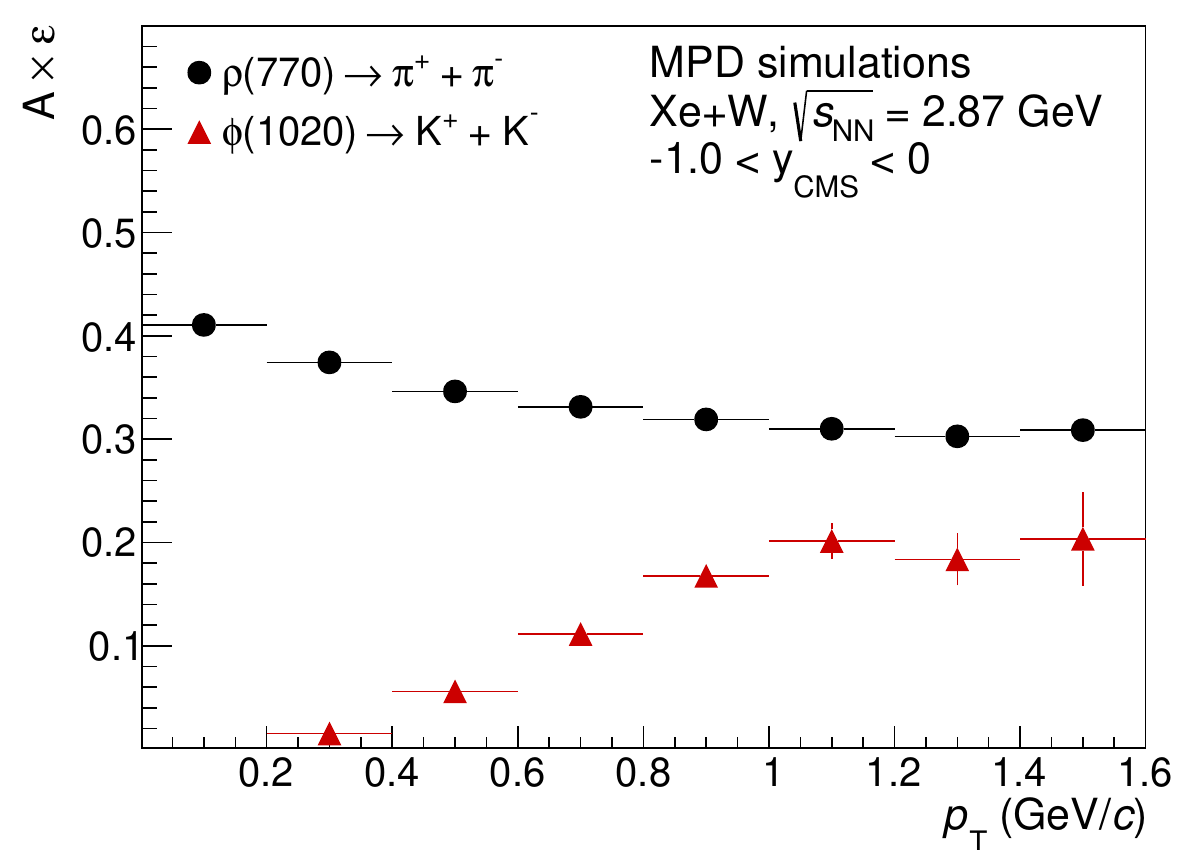}
\hfill
\includegraphics[width=0.49\textwidth]{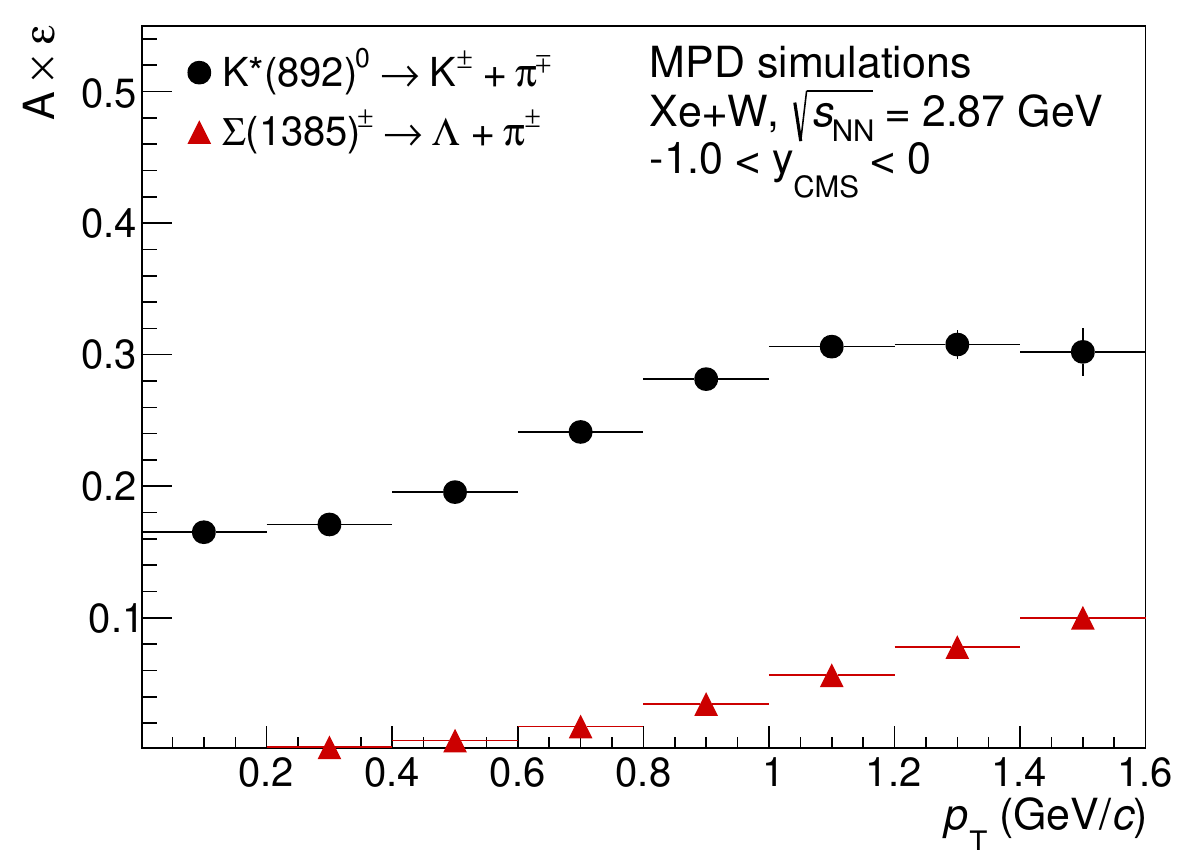}

\caption{Examples of the reconstruction efficiencies evaluated for $\rho(770)^{0}$, $\phi$(1020) (left) and $\rm{K}^{*}(892)^{0}$, $\Sigma(1385)^{\pm}$ (right) resonances at midrapidity ($-1 < \ycms < 0$) as a function of transverse momentum in minimum bias \XeW collisions at \twonine.\label{fig:RecEffReso}}
\end{figure*}
The reconstruction efficiency for resonances at midrapidity within the \MPD setup was determined as the product of acceptance and efficiency, $A \times \epsilon = N_{\rm rec}/N_{\rm gen}$. Here, $N_{\rm rec}$ represents the number of resonances successfully reconstructed in the invariant mass distributions after all event and track selections, while $N_{\rm gen}$ denotes the number of generated resonances in the same rapidity range, accounting for the branching ratios of the specific decay channels. The evaluated efficiencies for the case of $\rho(770)^{0} \rightarrow \pi^{+} + \pi^{-}$, $\phi(1020) \rightarrow \kap + \kam$ and $\rm{K}^{*}(892)^{\pm} \rightarrow $$\pi^{\pm} + \rm{K}_{s}^{0}$, $\Sigma(1385)^{\pm} \rightarrow \Lambda + \pi^{\pm}$  decays are shown in Figure~\ref{fig:RecEffReso} as functions of transverse momentum for minimum bias \XeW collisions at \twonine. Notably, the reconstruction efficiencies are significantly lower for decay channels involving weakly decaying daughters due to the increased number of particles required for reconstruction. While efficiencies tend to decrease in the low-\pT region, most resonances remain measurable down to zero transverse momentum. Furthermore, only a very weak centrality dependence is observed, which justifies the use of a single minimum-bias efficiency for all centrality intervals.

\begin{figure*}[t]
\centering
\includegraphics[width=0.48\textwidth]{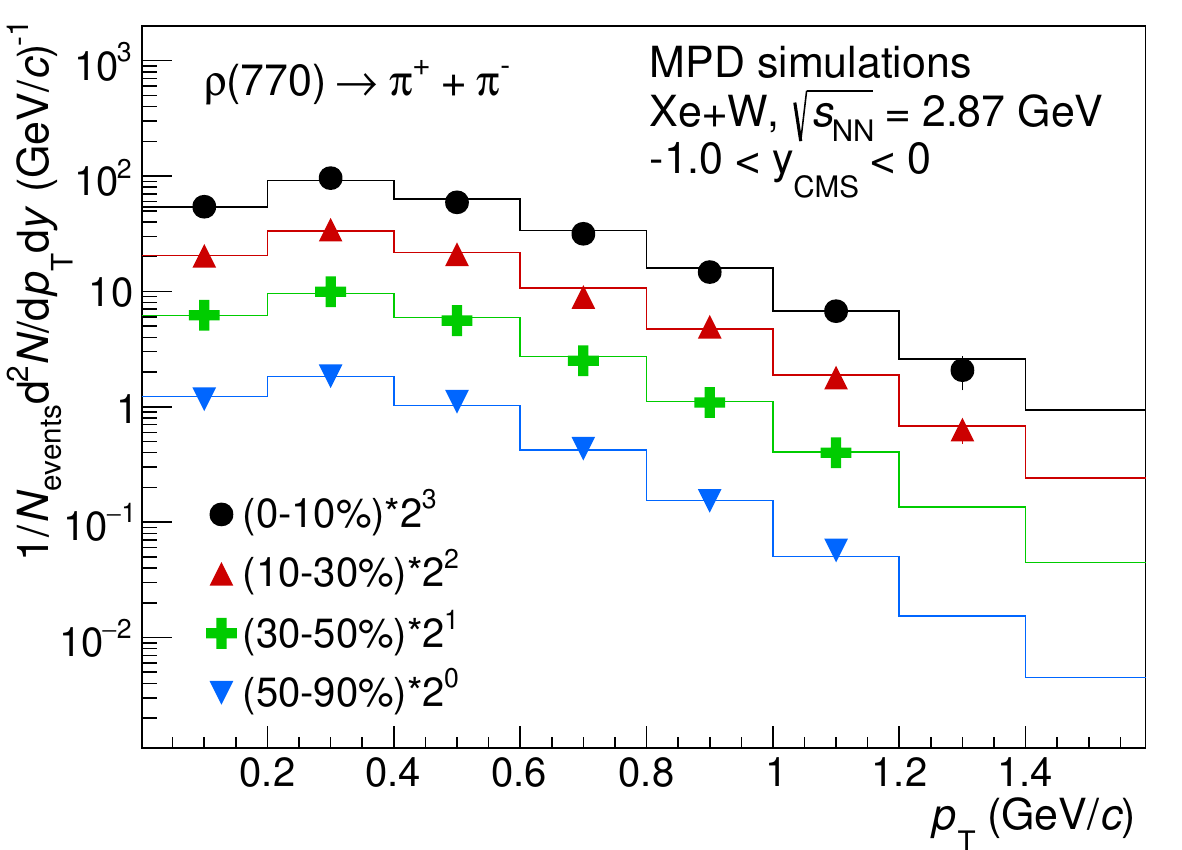}
\includegraphics[width=0.48\textwidth]{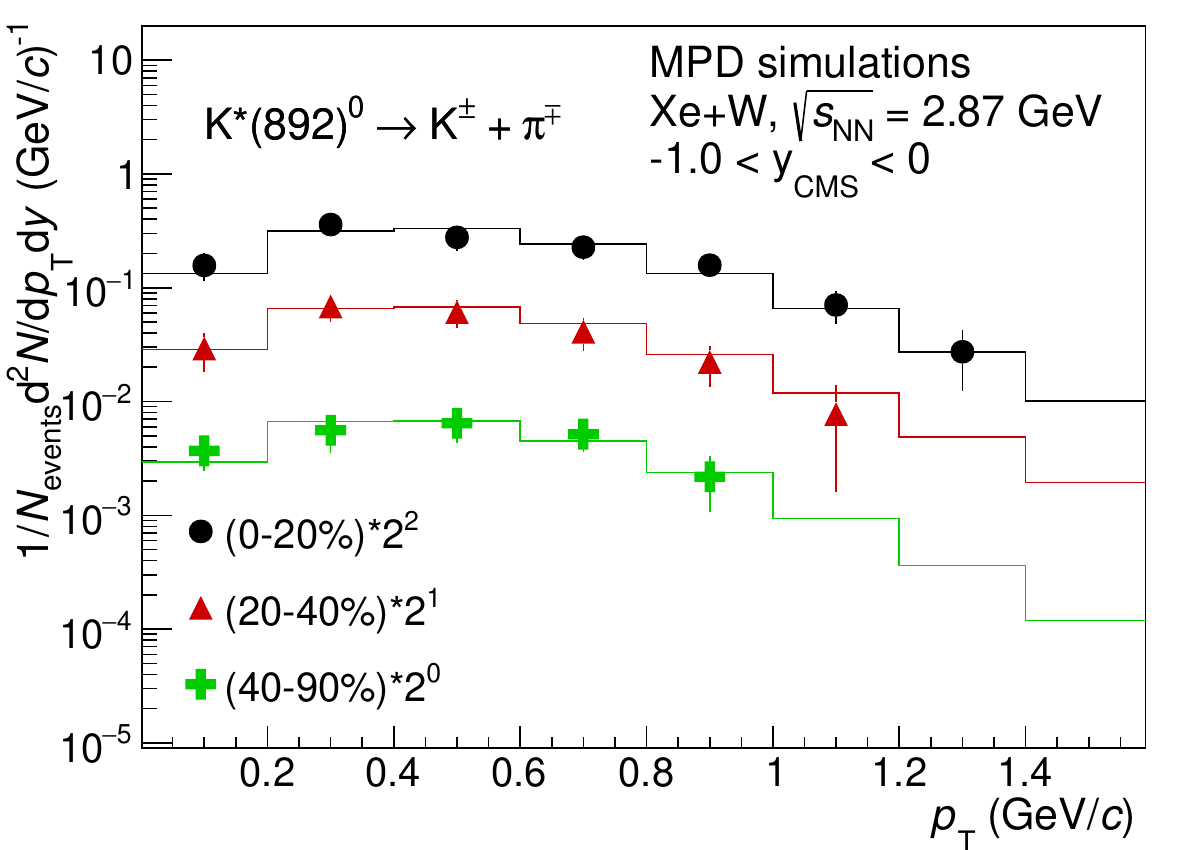}
\includegraphics[width=0.48\textwidth]{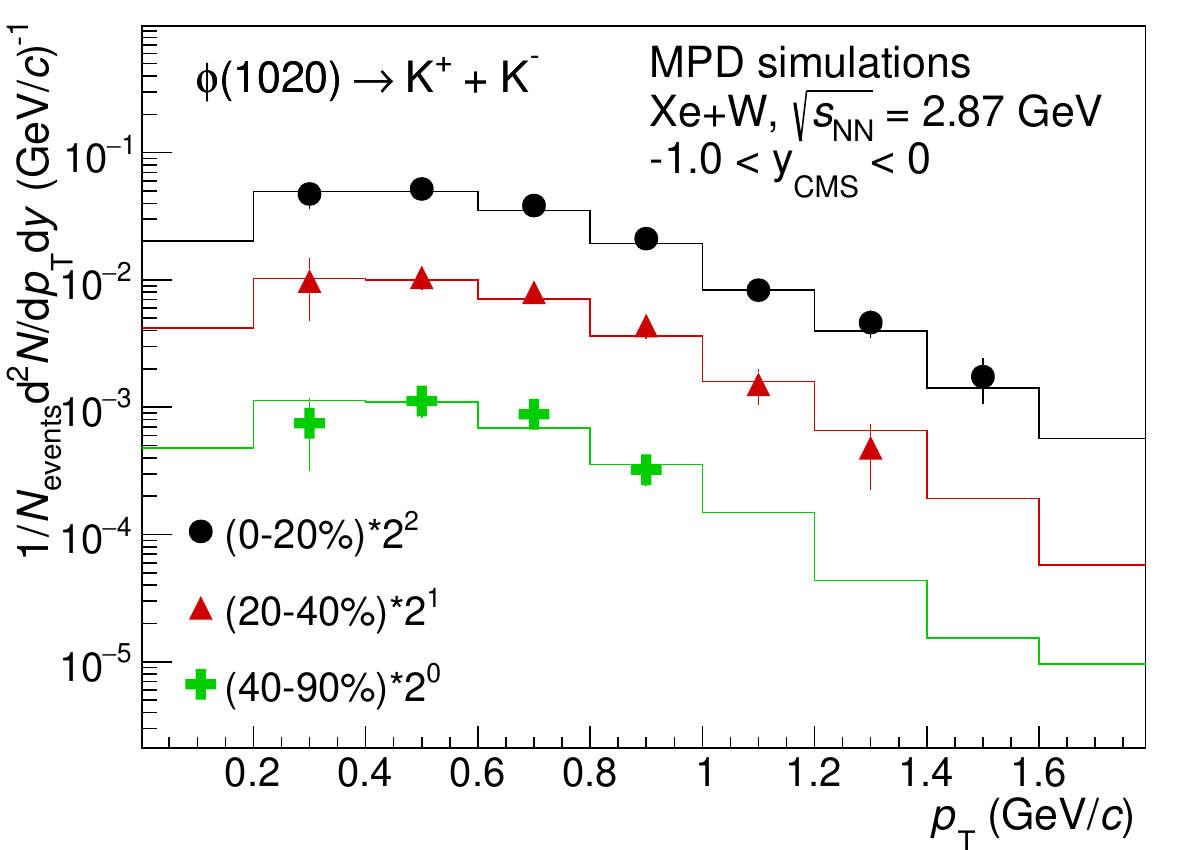}
\includegraphics[width=0.48\textwidth]{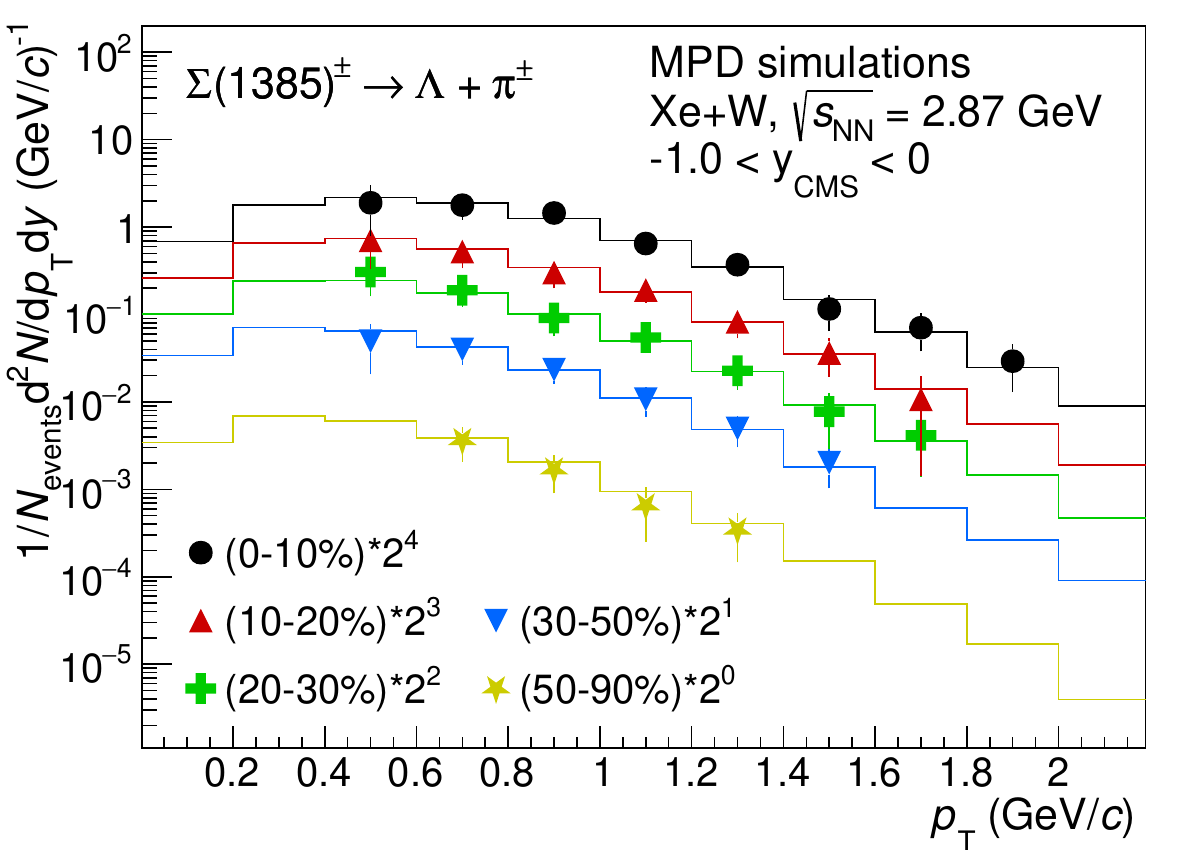}
\caption{The reconstructed (markers) and generated (histograms) transverse momentum spectra for $\rho(770)^{0}$, $\rm{K}^{*}(892)^{0}$, $\phi$(1020) and $\Sigma(1385)^{\pm}$ for fixed-target \XeW collisions at \twonine in different centrality intervals scaled by a factor for clarity.\label{fig:SpectraReso}}
\end{figure*}

The fully corrected transverse momentum spectra for the $\rho(770)^{0}$, $\rm{K}^{*}(892)^{0}$, $\phi$(1020) and $\Sigma(1385)^{\pm}$ resonances are presented in Figure~\ref{fig:SpectraReso} with markers of different colours for various centrality intervals. These reconstructed spectra are compared with the generated distributions, shown as histograms, demonstrating consistency within statistical uncertainties and validating the robustness of the entire analysis chain. To perform a detailed study of resonance production as a function of centrality, a larger dataset of approximately $10^{9}$ fixed-target \XeW collisions at \twonine is required. Notably, most resonances, excluding the $\phi$(1020), can be measured down to zero transverse momentum. This capability is crucial for minimizing systematic uncertainties during the extraction of integrated yields, which are essential for further physical interpretations.

\section{Anisotropic flow measurements}
\label{flow}
In relativistic heavy-ion collisions at $\snn = 2 - 5 $~GeV,
strongly interacting nuclear  matter is produced with a net-baryon density 2–5
times larger than the nuclear saturation density \cite{eos1}.  The density gradients of compressed nuclear matter develop into various forms of anisotropic collective flow \cite{poskanzer,voloshin}, which carry information about the equation of state (EOS) of nuclear matter. The flow is usually quantified by the Fourier coefficients
$\vn = \langle{\cos[n(\varphi - \Psi_\mathrm{EP})]}\rangle$ \cite{poskanzer,voloshin,parfenov1} in the expansion of the particle azimuthal distribution $\mathrm{d}N\hspace{-1pt}/\hspace{-1pt}\mathrm{d}\varphi$ relative to the event plane given by the angle $\Psi_\mathrm{EP}$, see Section~\ref{eplane} for details.
Previous studies have shown that directed ($v_1$) and elliptic ($v_2$) flow are particularly sensitive to the incompressibility of nuclear matter in the high-baryon-density region \cite{eos1}.

In this section, we discuss the anticipated performance of the \MPD for
differential measurements of the directed ($v_1$) and elliptic ($v_2$) flow of protons and
$\pi^{+}$ mesons, based on the analysis of   $10^{8}$ UrQMD-generated \XeW collisions at \twonine.  The protons and $\pi^{+}$ mesons are chosen as the most abundant baryons and mesons, respectively.
Protons and $\pi^{+}$ mesons are identified via measurements of the ionization energy loss (d$E/$d$x$) in the \TPC and the mass-squared ($m^2$) from the \TOF. The signals measured in the \TPC and \TOF for protons and $\pi^{+}$ mesons are required to be within $2\sigmatpc(p)$ and $2\sigmatof(p)$ for a given species. In addition, a $3\sigma$  veto cut is applied to reduce particle contamination to a sub-percent level: particles which are  consistent with the charged pion hypothesis are rejected from the proton sample and vice versa.

%
%
The scalar product method (SP) \cite{parfenov3,mamaev} is applied to extract the directed ($v_1$) and elliptic ($v_2$) flow coefficients for protons and pions. Since the directed flow $v_1$ is dominant at \twonine and does not change sign across the centrality classes ~\cite{STAR2014DirectedFlow}, both $v_1$ and $v_2$ flow harmonics are measured with respect to the first-order event plane from \FHCAL, see
Section~\ref{eplane} for details. Three \FHCAL sub-events (F1--F3), shown in Figure~\ref{fig:mpd-fhcal-ep}, are used as estimators of the event plane. An additional sub-event, denoted as $\mathrm{Tp}$, is constructed from protons identified in the \TPC within the rapidity range $-1<\ycms<-0.6$. This additional sub-event is used exclusively for resolution correction and is chosen to avoid autocorrelations with the particles used for flow measurement. Therefore, the anisotropic flow coefficients $\vn$ of protons and pions are measured by projecting the particle vector $u_{\it{n},\mathrm{j}}=(\cos~n\phi_\mathrm{j}, \sin~n\phi_\mathrm{j})$ on a flow vector of the event $Q_1$ from \FHCAL (scalar product method) \cite{parfenov3}
\begin{align}\label{flow_sp}
v_1 &= \frac{\langle u_1 Q_1^{F2} \rangle}{R_1^\mathrm{SP}\{F2\{Tp\}(F1,F3)\}}, \
 &v_2 = \frac{\langle u_2 Q_1^{F1} Q_1^{F3} \rangle}{R_1^\mathrm{SP}\{F1(Tp,F3)\} R_1^\mathrm{SP}\{F3(Tp,F1)\}},
\end{align}
where  $\langle \dots \rangle$ denotes the average over all particles and events and the resolution correction factors $R_1^\mathrm{SP}$ are defined via pairwise $Q$-vector correlations
\begin{align}\label{resolution_sp}
\!\!\!\!\!\!R_1^\mathrm{SP}\!\{F1(Tp,F3)\}\! &=\!\sqrt{\frac{\langle Q_1^{F1} Q_1^\mathrm{Tp} \rangle \langle Q_1^{F1} Q_1^{F3} \rangle}{\langle Q_1^\mathrm{Tp} Q_1^{F3} \rangle}}, \
& \!\!R_1^\mathrm{SP}\!\{F2\{Tp\}(F1,F3)\} \!=\! \frac{\langle Q_1^{F2} Q_1^\mathrm{Tp} \rangle}{R_1^\mathrm{SP}\{Tp(F1,F3)\}}.
\end{align}
The notation $\{\dots\}$ is symbolic: it specifies the particular combination of sub-events used in the correlation, where the first one is the target sub-event for which the resolution is estimated.

The directed flow $v_1$ obtained using different \FHCAL sub-events can be defined analogously to the Eq. \eqref{resolution_sp}, with the $Q$-vector and $R_1$ replaced by their corresponding values for the respective sub-event.
When constructing the $u$- and $Q$-vectors, we implement a re-weighting procedure to account for the reconstruction and tracking efficiency, which depends on both rapidity and transverse momentum.

%
%
\begin{figure*}[t]
\centering
\includegraphics[width=0.32\linewidth]{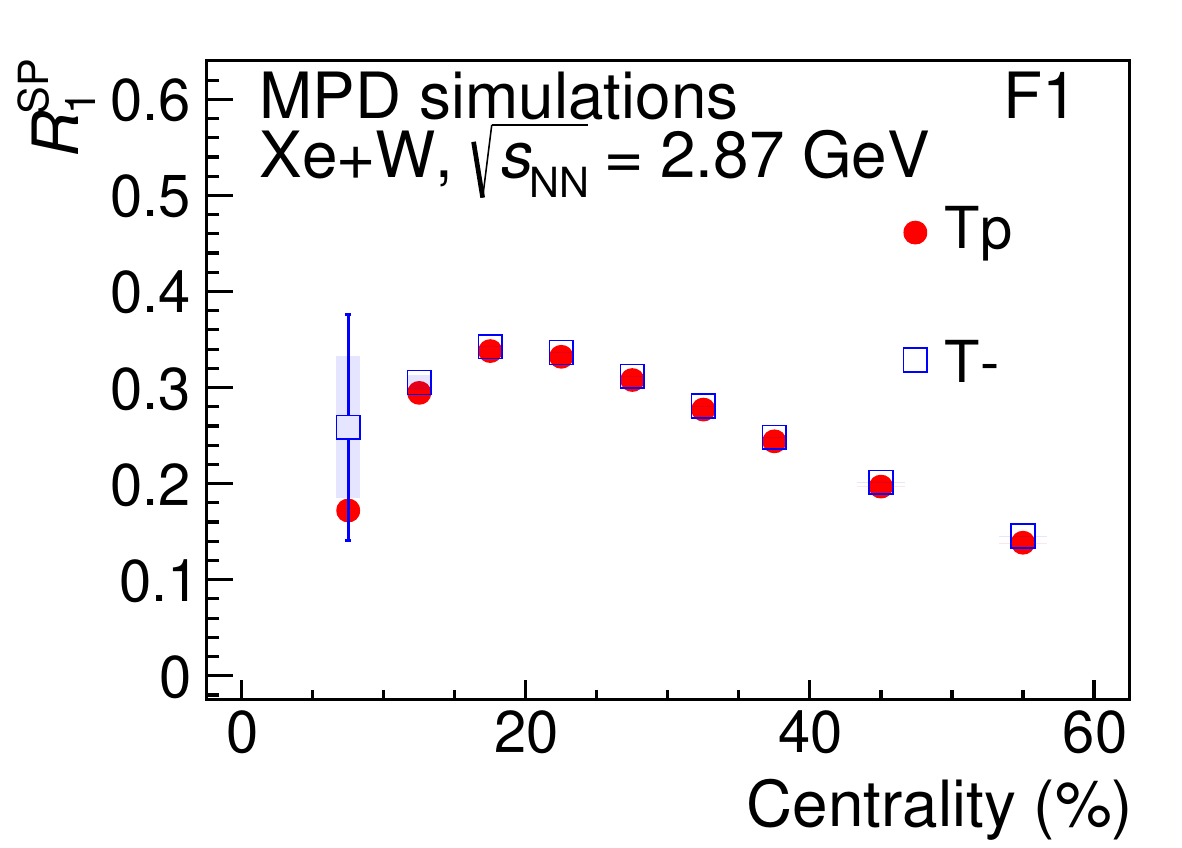}
\includegraphics[width=0.32\linewidth]{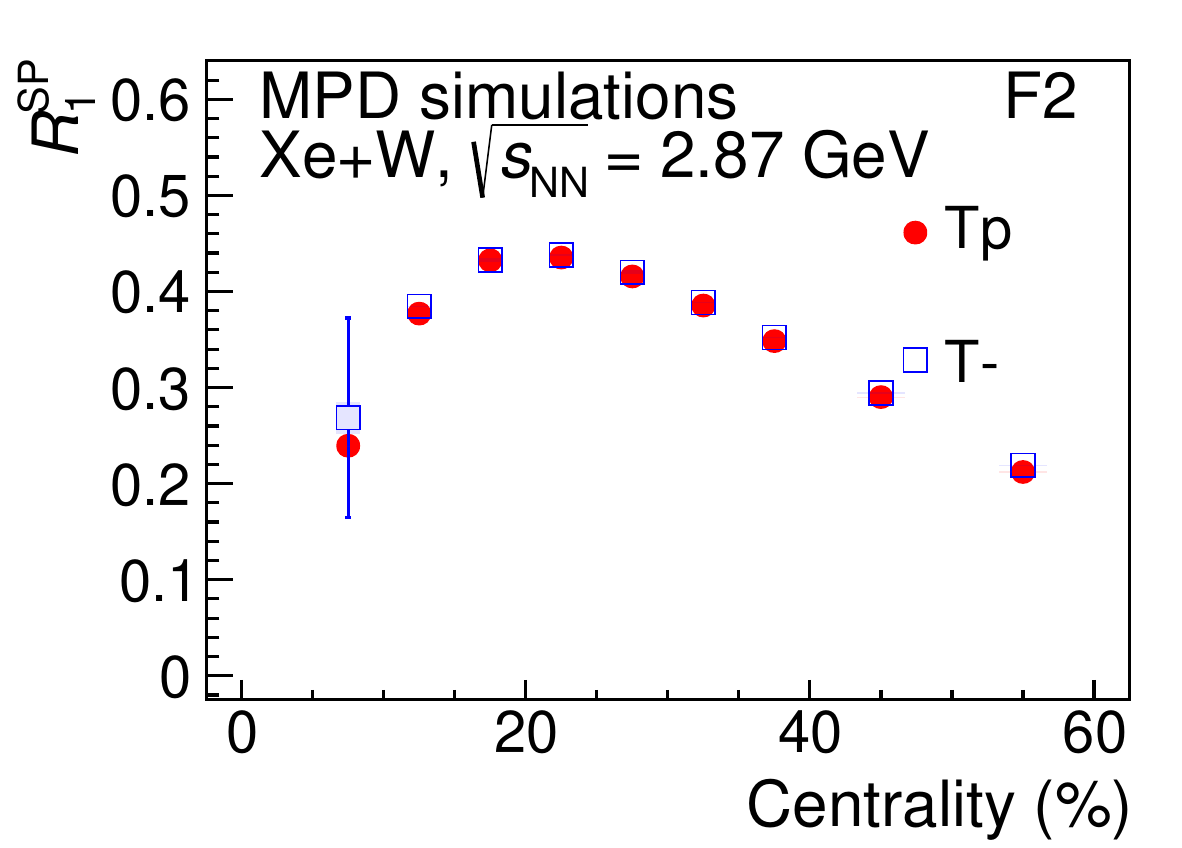}
\includegraphics[width=0.32\linewidth]{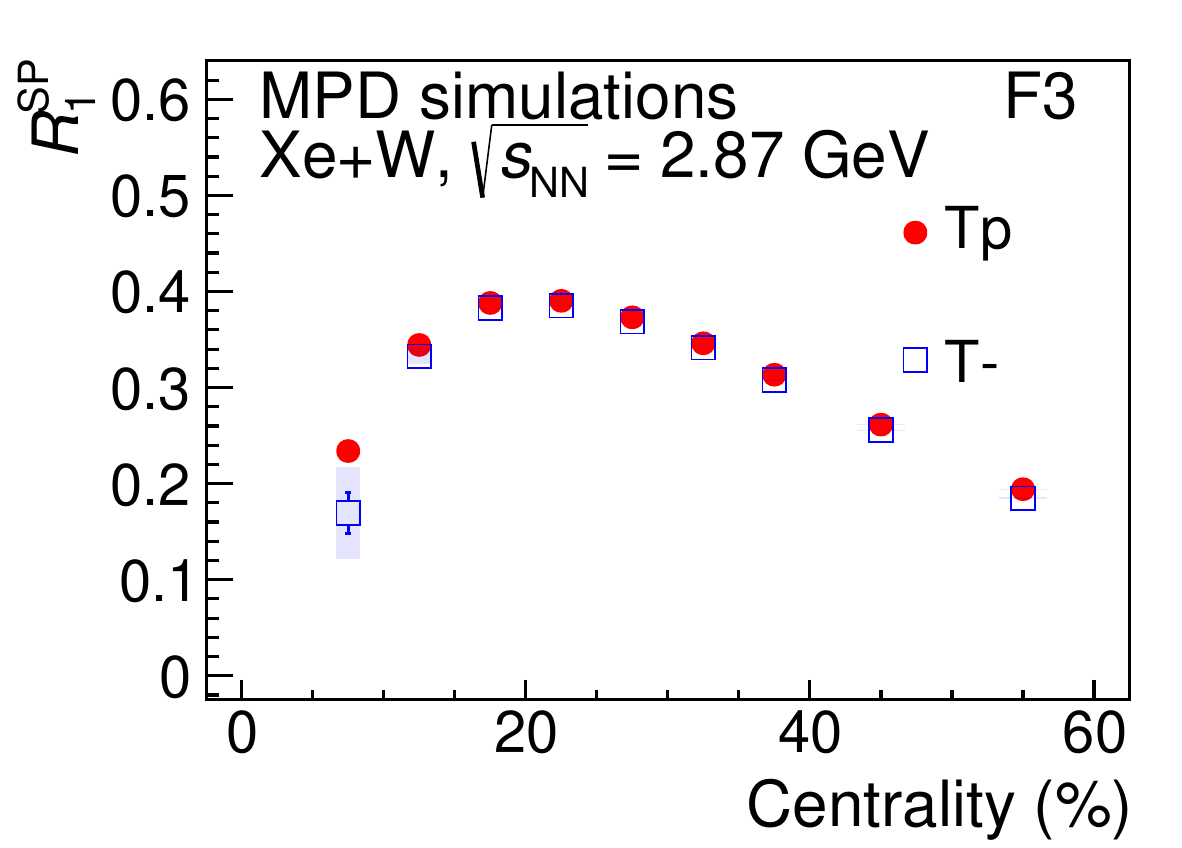}
\caption{Scalar product resolution ($R^\mathrm{SP}_\mathrm{1}$) distributions as functions of centrality for the sub-events comprising the inner (left), middle (middle), and outer (right) rings of the \FHCAL\ detector. Closed markers show the resolution with the additional sub-event taken from the protons in the \TPC while open markers show resolution with the additional sub-event taken from all negatively charged particles in the \TPC.\label{fig:mpd-res-sp}}
\end{figure*}

\begin{figure*}[b!]
\centering
\includegraphics[width=0.48\linewidth]{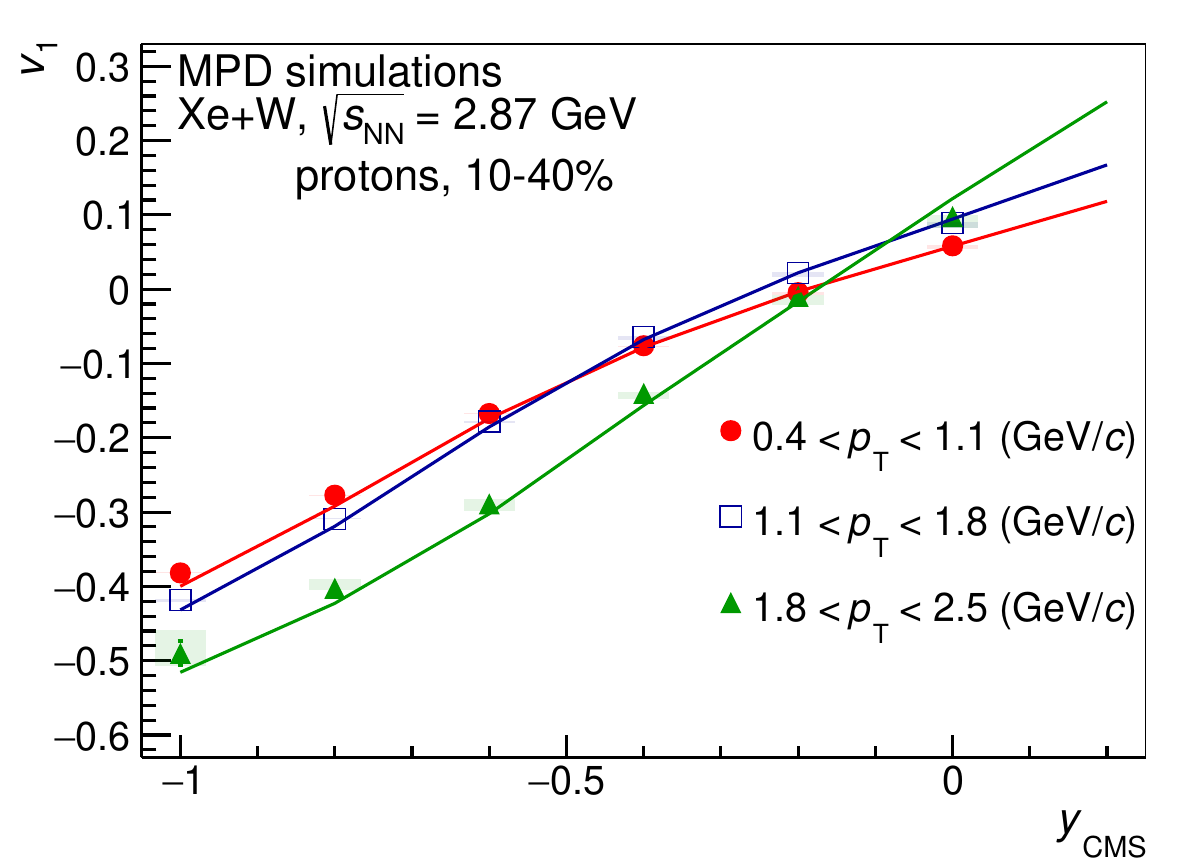}
\includegraphics[width=0.48\linewidth]{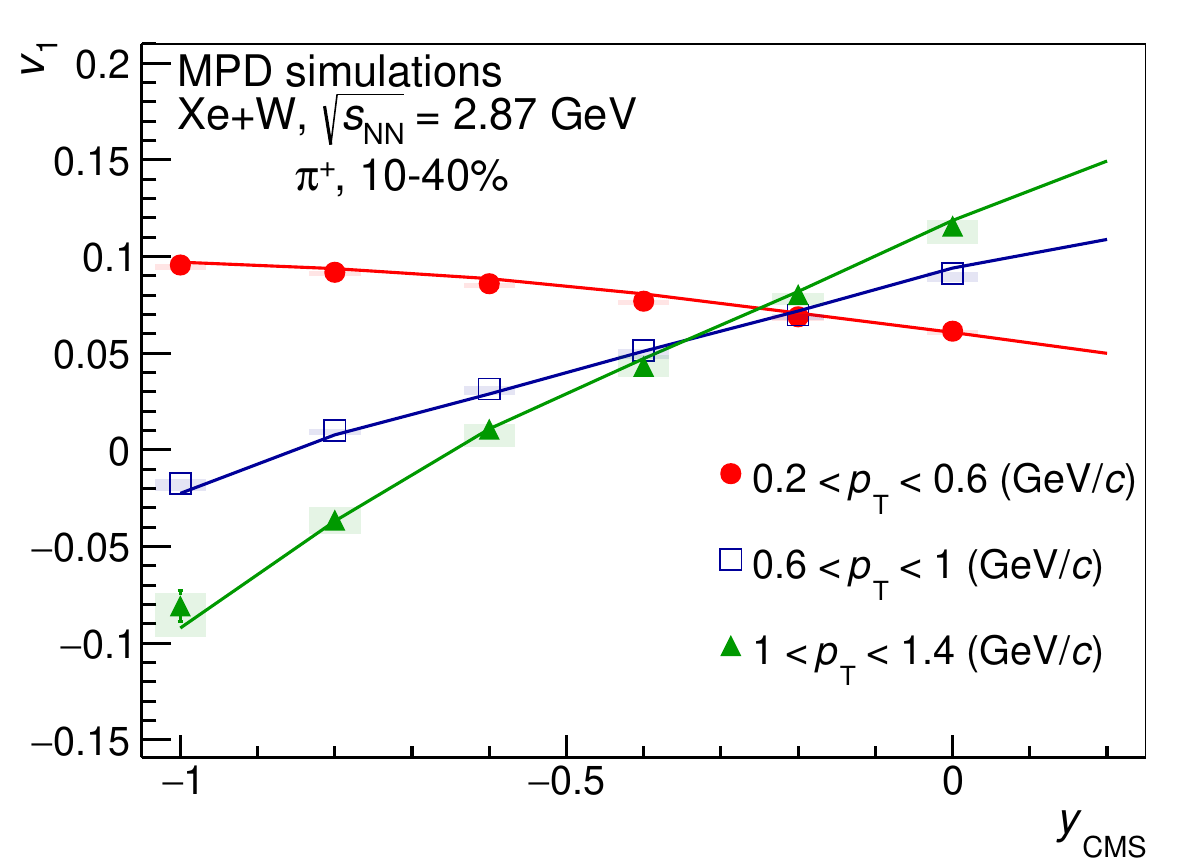}
\includegraphics[width=0.48\linewidth]{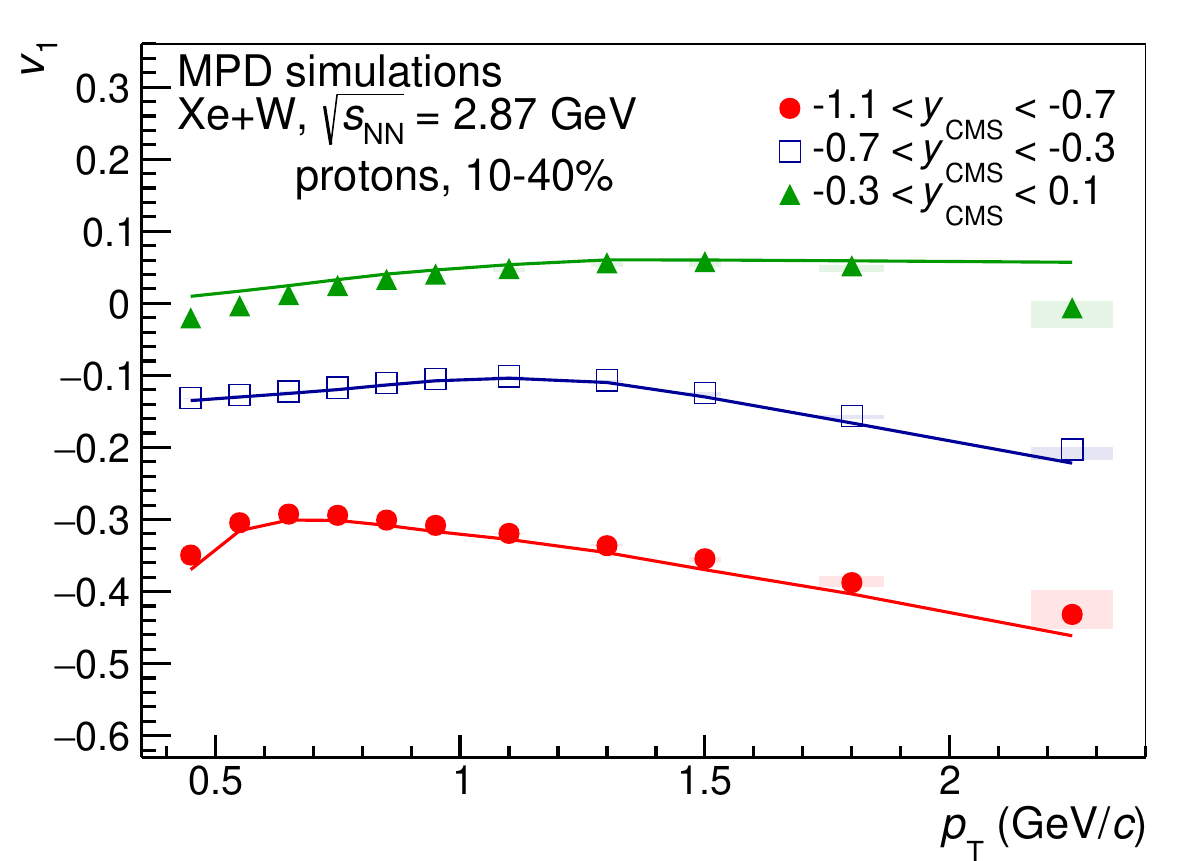}
\includegraphics[width=0.48\linewidth]{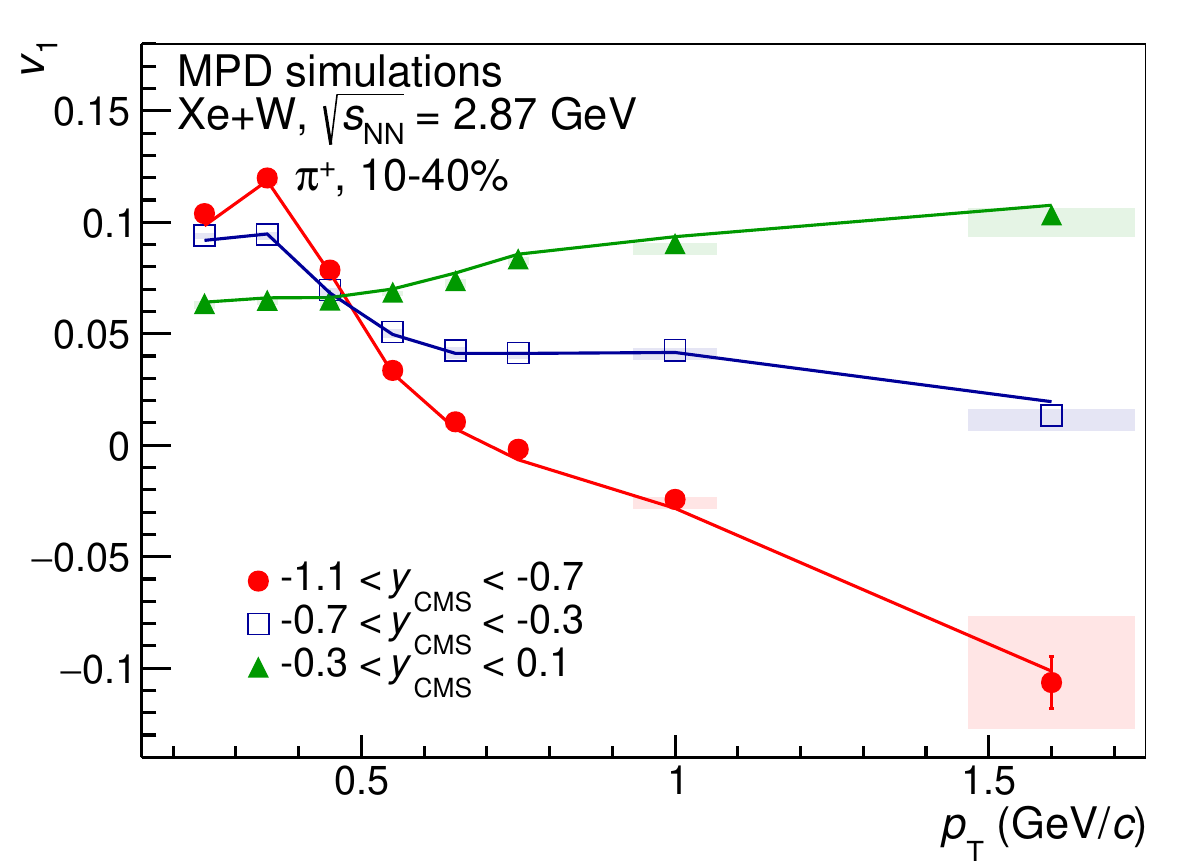}
\caption{Directed flow $v_1$ as a function of rapidity \ycms (top) and transverse momentum \pT (bottom) for protons (left) and $\pi^{+}$ mesons (right) in 10--40\% central \XeW collisions at \twonine. Different colors and markers correspond to distinct intervals of \pT (top) and \ycms (bottom). Filled markers denote results from the
reconstructed data, while the lines represent $v_1$ taken directly from the model. \label{fig:v1-dd}}
\end{figure*}
Figure~\ref{fig:mpd-res-sp} presents the centrality dependence of the resolution correction factor $R^\mathrm{SP}_1$. It is similar to Figure~\ref{fig:mpd-res-ep} where similar resolution correction factors $R^\mathrm{EP}_1$ were shown for the event plane method. However, Figure~\ref{fig:mpd-res-sp} shows $R^\mathrm{SP}_1$ obtained with the scalar product approach described above. The main difference between the EP and SP methods is that the $Q$-vectors are normalized by their magnitude in the EP case. The SP approach accounts for the magnitudes of the $u$- and $Q$-vectors, meaning that the scalar product $R^\mathrm{SP}_1$ effectively becomes the convolution of the event plane $R^\mathrm{EP}_1$ with $v_1$.
In addition to the sub-events discussed above (see Figure~\ref{fig:mpd-fhcal-ep}), Figure~\ref{fig:mpd-res-sp} shows an alternative selection in which negatively charged particles from \TPC are used instead of protons as a sub-event additional to (F1-F3) from \FHCAL. Results from the primary sub-event selection are plotted with closed markers and labeled ``Tp'' in the legend, whereas results obtained with negatively charged particles are shown with open markers and labeled ``T-''. The two sets of sub-event results agree well, indicating that the SP method and the chosen sub-events are not affected by non-flow effects and are therefore well suited for the further flow measurements.
In the following, the difference between the directed flow $v_1$ measured using different sub-events is used as a source of systematic uncertainty.

\begin{figure*}[h]
\centering
\includegraphics[width=0.48\linewidth]{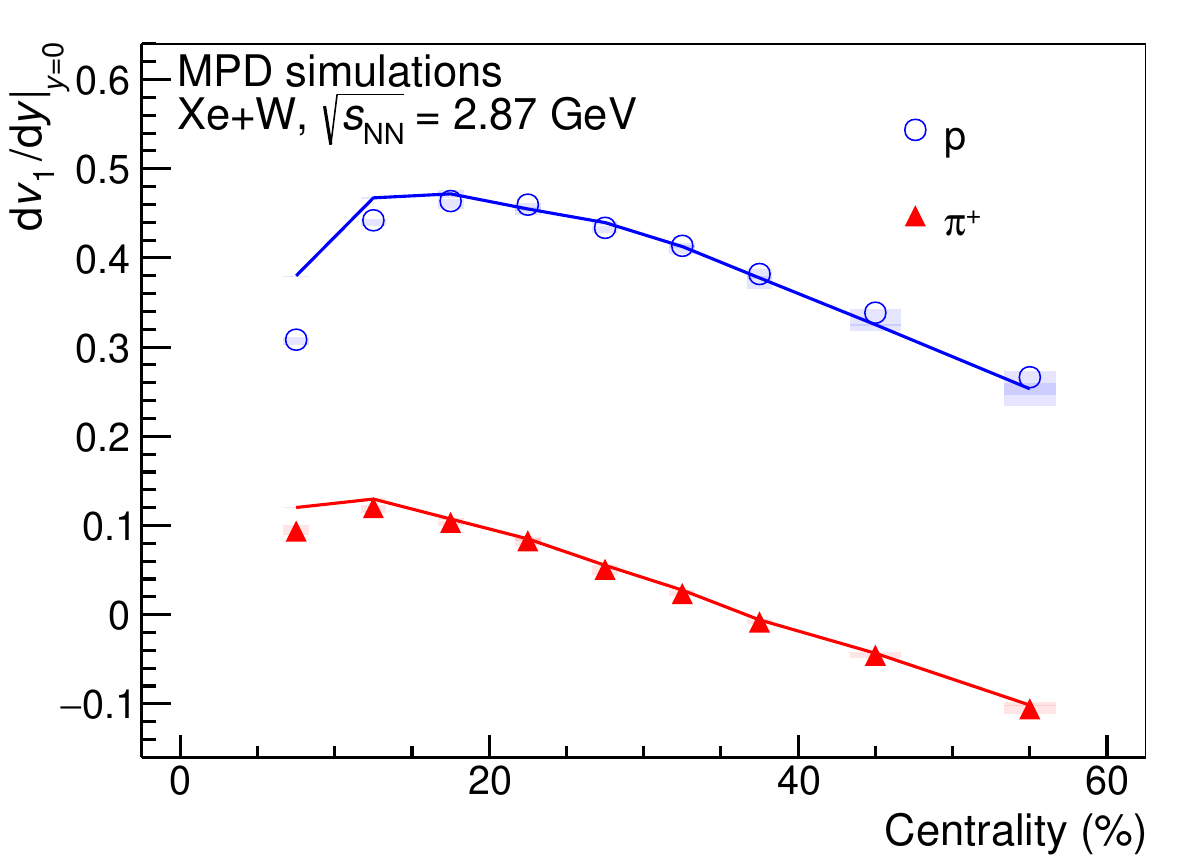}
\includegraphics[width=0.48\linewidth]{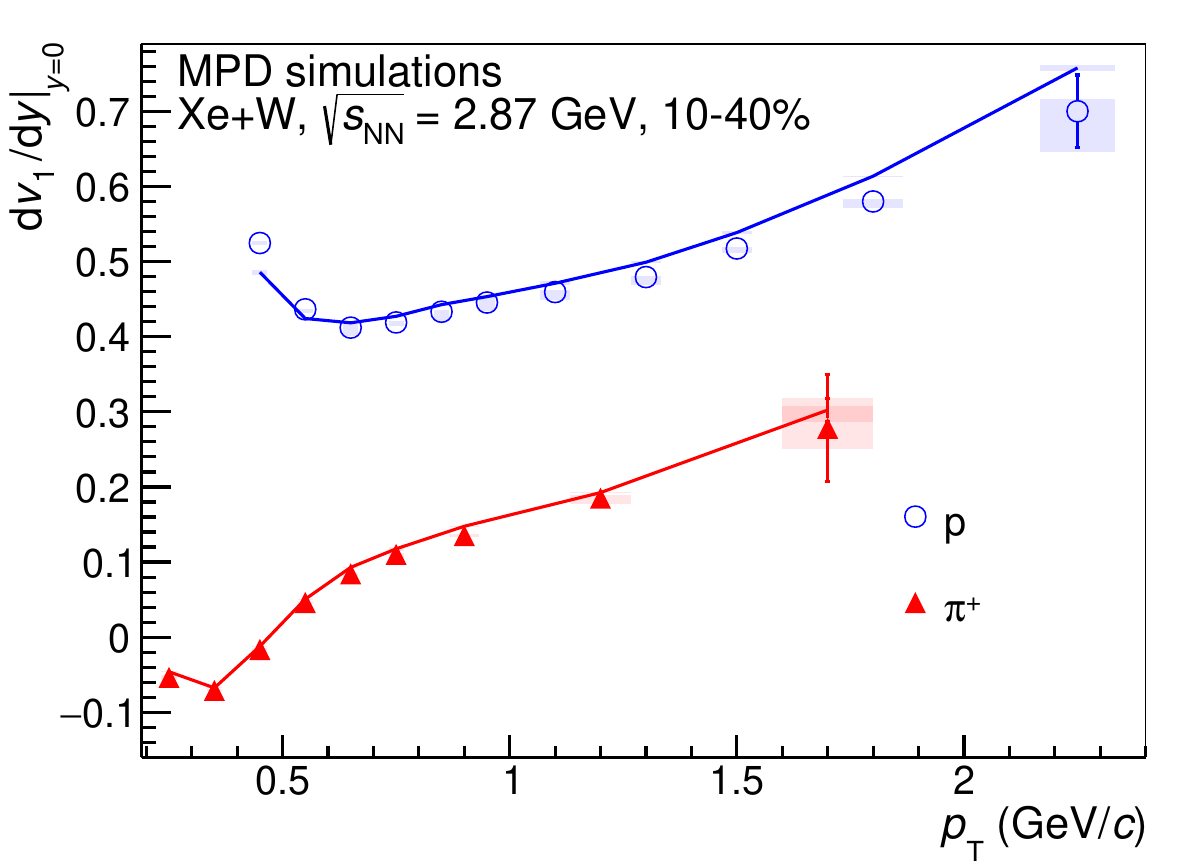}
\caption{Slope of the directed flow $\mathrm{d}v_1/\mathrm{d}y|_{y=0}$ as a function of centrality (left) and transverse momentum \pT (right) for protons (blue) and $\pi^{+}$-mesons (red). Markers show result from the reconstructed data while the lines represent $v_1$ taken from the model directly. For the centrality dependence, the \pT range was chosen as follows:
 $0< p_\mathrm{T} < 1.5$~\GeVc for pions and $0< p_\mathrm{T} < 2.5$~\GeVc for protons. \label{fig:v1-slope}}
\end{figure*}

The directed flow $v_1$ as a function of center-of-mass rapidity \ycms and transverse momentum \pT is shown in Figure~\ref{fig:v1-dd} for protons and $\pi^{+}$ mesons in mid-central Xe+W collisions at \twonine. Markers represent the results from reconstructed data, while the lines show $v_1$ taken directly from the model.
Additionally, Figure~\ref{fig:v1-slope} presents the slope of $v_1$ at midrapidity ($\mathrm{d}v_1/\mathrm{d}y|_{y=0}$) as a function of centrality and transverse momentum \pT.
The filled boxes indicate the systematic uncertainties, estimated from $v_1$ measured using different sub-events and different components of the $u$- and $Q$-vectors.
The agreement between the reconstructed and generated results demonstrates the good performance of the \MPD  in the fixed-target configuration for precise $v_1$ measurements at midrapidity and in backward region.
The observed dependencies of the directed flow reveal a characteristic behaviour, with $v_1$ exhibiting a strong dependence on rapidity. As an odd function of \ycms, the directed flow changes sign in the vicinity of midrapidity. However, due to the inherent asymmetry of the colliding system, the zero-crossing point is not precisely at \ycms$=0$ but is shifted towards negative rapidity. This is a direct consequence of the unequal masses of the projectile and target nuclei, which results in a net baryon transport and a rapidity shift of the overlap area.
%

%


\begin{figure*}[b!]
\centering
\includegraphics[width=0.48\linewidth]{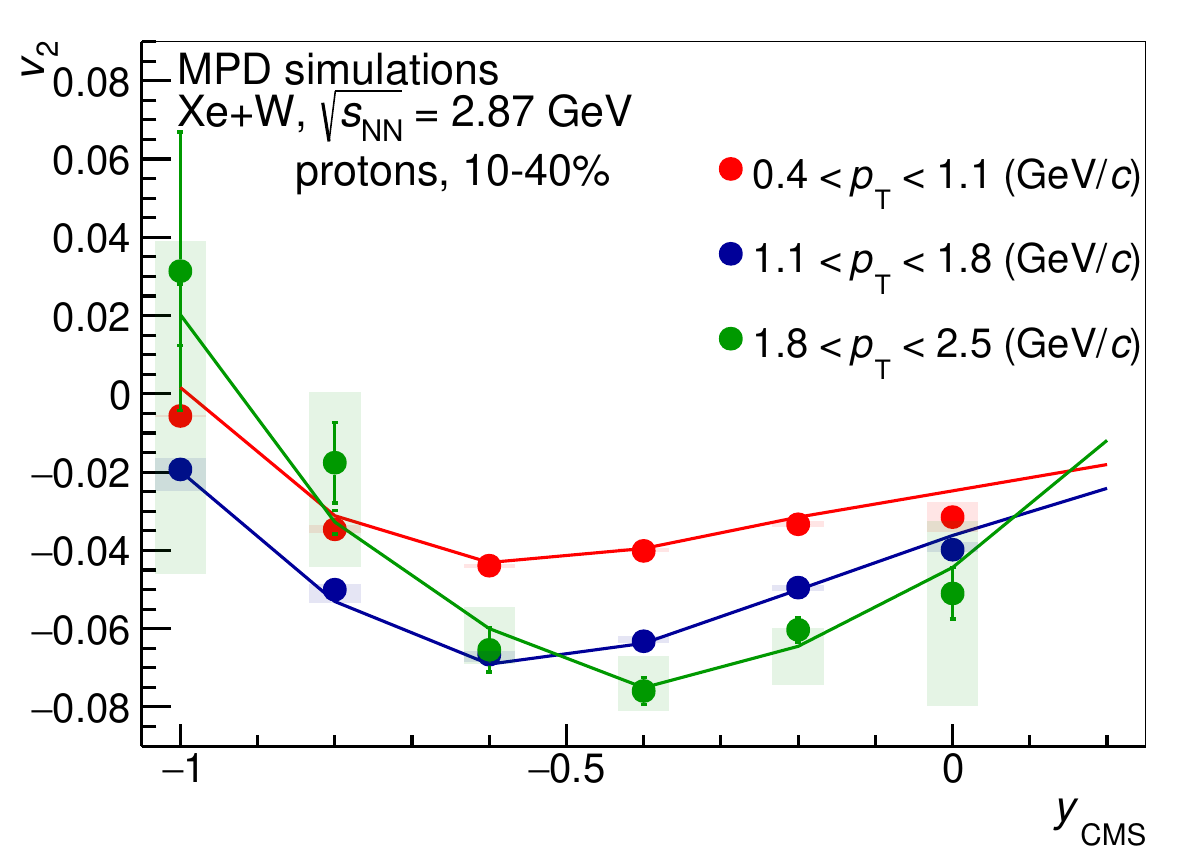}
\includegraphics[width=0.48\linewidth]{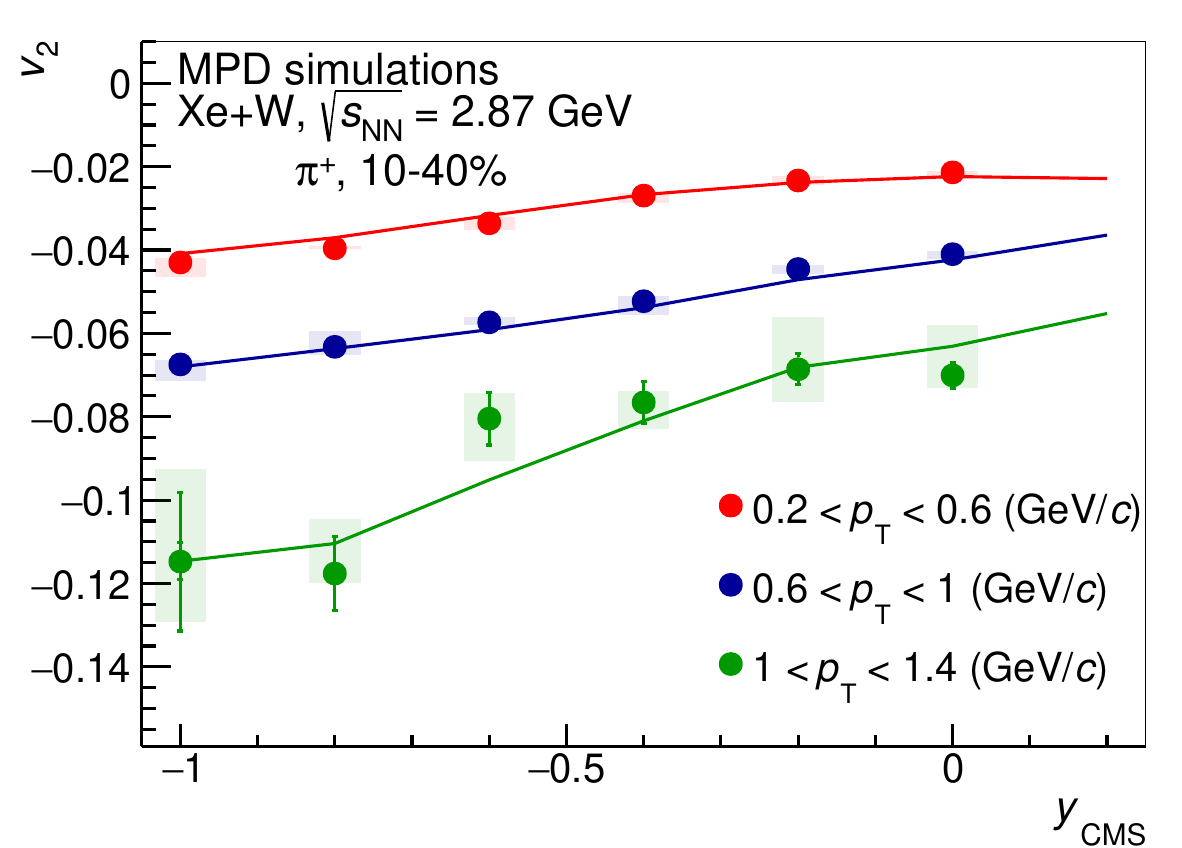}
\includegraphics[width=0.48\linewidth]{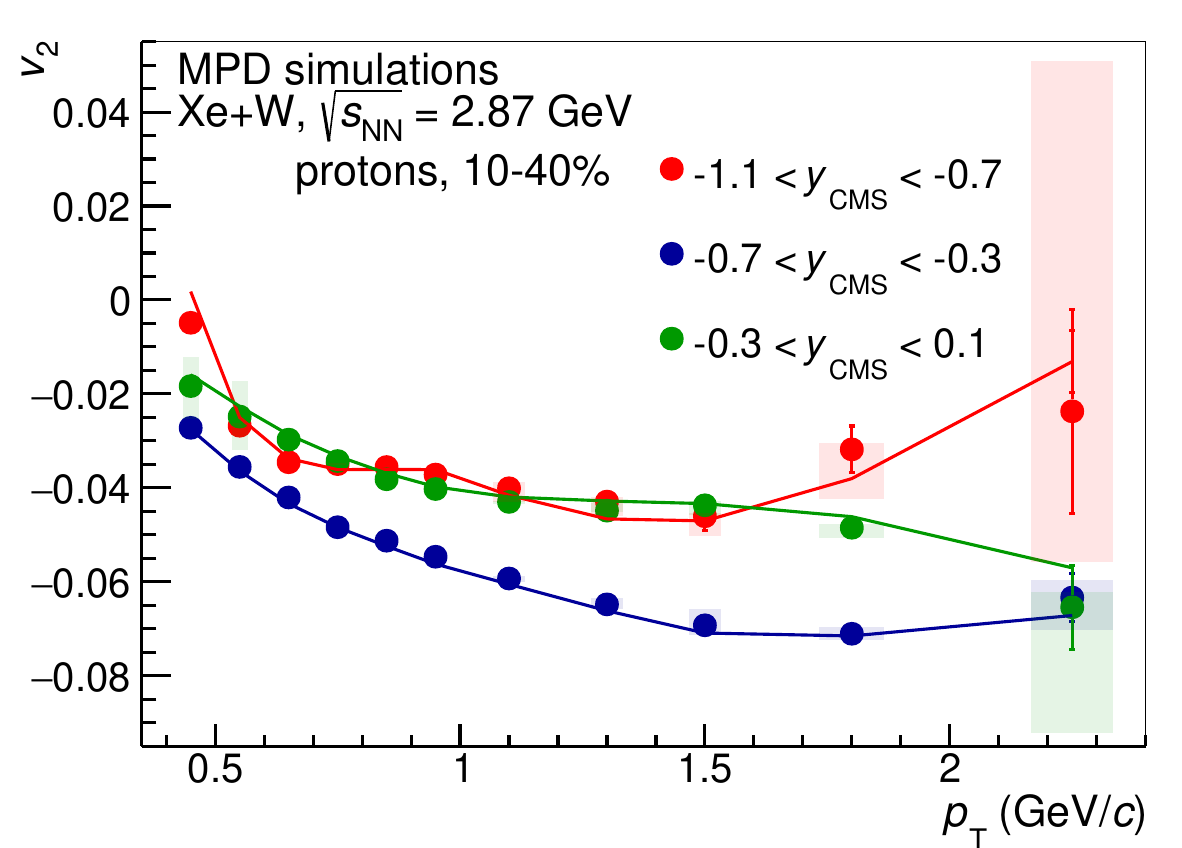}
\includegraphics[width=0.48\linewidth]{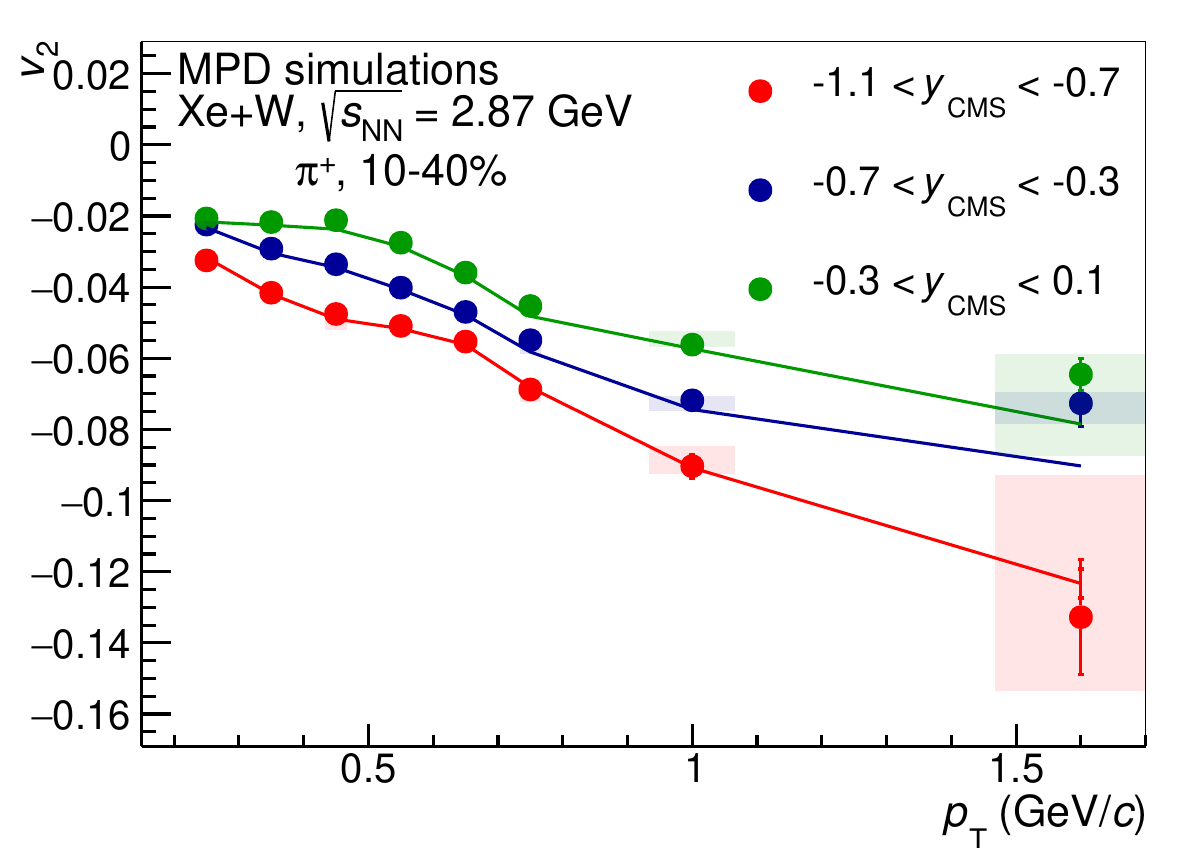}
\caption{Elliptic flow $v_2$ as a function of rapidity \ycms (top) and transverse momentum \pT (bottom) for protons (left) and $\pi^{+}$ mesons (right) in 10--40\% central \XeW collisions at \twonine. Different colors and markers correspond to distinct intervals of \pT (top) and \ycms (bottom). Filled markers denote results from the reconstructed data, while the lines represent $v_1$ taken directly from the model. The filled boxes represent the systematic uncertainty.
\label{fig:v2-dd}}
\end{figure*}

The center-of-mass rapidity \ycms and transverse momentum \pT dependencies of the elliptic flow $v_2$ are shown in Figure~\ref{fig:v2-dd}. Here, the systematic uncertainty originates from $v_2$ measured using different components of the $u$- and $Q$-vectors. Again, a good agreement between the reconstructed and the generated results is observed, indicating that the \MPD in the fixed-target configuration is well suited for $v_2$ measurements.
The elliptic flow $v_2$ is found to be negative throughout the measured phase space. This negative sign is characteristic of the ``squeeze-out'' effect, which is prominent at this low collision energy. In this regime, the high baryon density and pressure gradients developed during the early stage of the collision predominantly push the emitted particles out of the reaction plane, rather than aligning them with it, leading to a negative elliptic flow.


\subsection{Directed flow of \texorpdfstring{$\Lambda$}{Lambda} hyperons}
\label{lambda_flow}

The reconstruction of $\Lambda$ hyperons was performed using the KFParticle \cite{STAR:2023nvo} package based on the Kalman Filter mathematics. It encompasses the entire reconstruction procedure and topological filtering, ultimately providing $\Lambda$ candidate identification and kinematic information. A significant advantage of the KFParticle is its independence from the experimental setup, enabling its use in a unified way across different experiments.

The selection of $\Lambda$ hyperon candidates was guided by the principle of minimizing statistical losses, as the subsequent analyses of collective flow and global polarization are highly sensitive to statistical precision. For the same reason, detailed identification of the daughter protons and pions was not performed and was limited to charge determination, since the KFParticle package is also capable of performing daughter particle selection internally.
The following variables are used to control the quality of the reconstructed hyperons: DCA$_{p/\pi^{-}}$ --- the distance of the closest approach of daughter particles to the primary vertex, $L$/d$L$ --- the decay length divided by its uncertainty, DCA --- the distance between the proton and pion tracks in the secondary vertex, PA --- the pointing angle. The numerical values of the corresponding selections are listed in the Table ~\ref{tab:sel}.

\begin{table}[H]
\centering
\caption{Numerical values of $\Lambda$ candidates selection criteria.}
\begin{tabular}{c|c|c|c|c|c}
 \hline
 DCA$_{p}$, [cm] & DCA$_{\pi^{-}}$, [cm] & DCA, [cm] & $L$, [cm] & $L$/d$L$ & $\cos{PA}$\\
\hline
> 1&> 2&< 2&> 5&> 20&> 0.995\\

\end{tabular}\label{tab:sel}
\end{table}

Directed flow measurements for $\Lambda$ followed the same methodology as for charged hadrons, utilizing the scalar product method with identical symmetry planes and resolution corrections.\\

\begin{figure*}[t]
\centering
\includegraphics[width=0.48\linewidth]{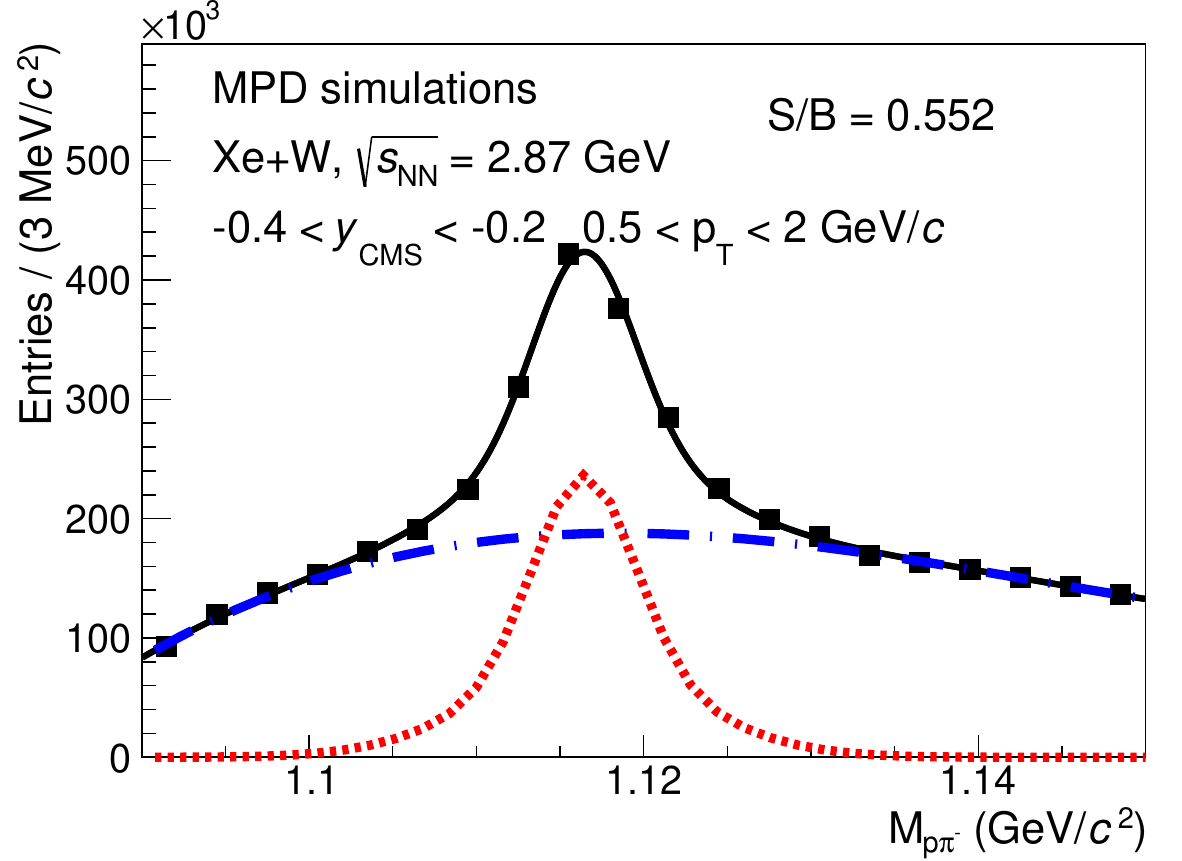}
\includegraphics[width=0.48\linewidth]{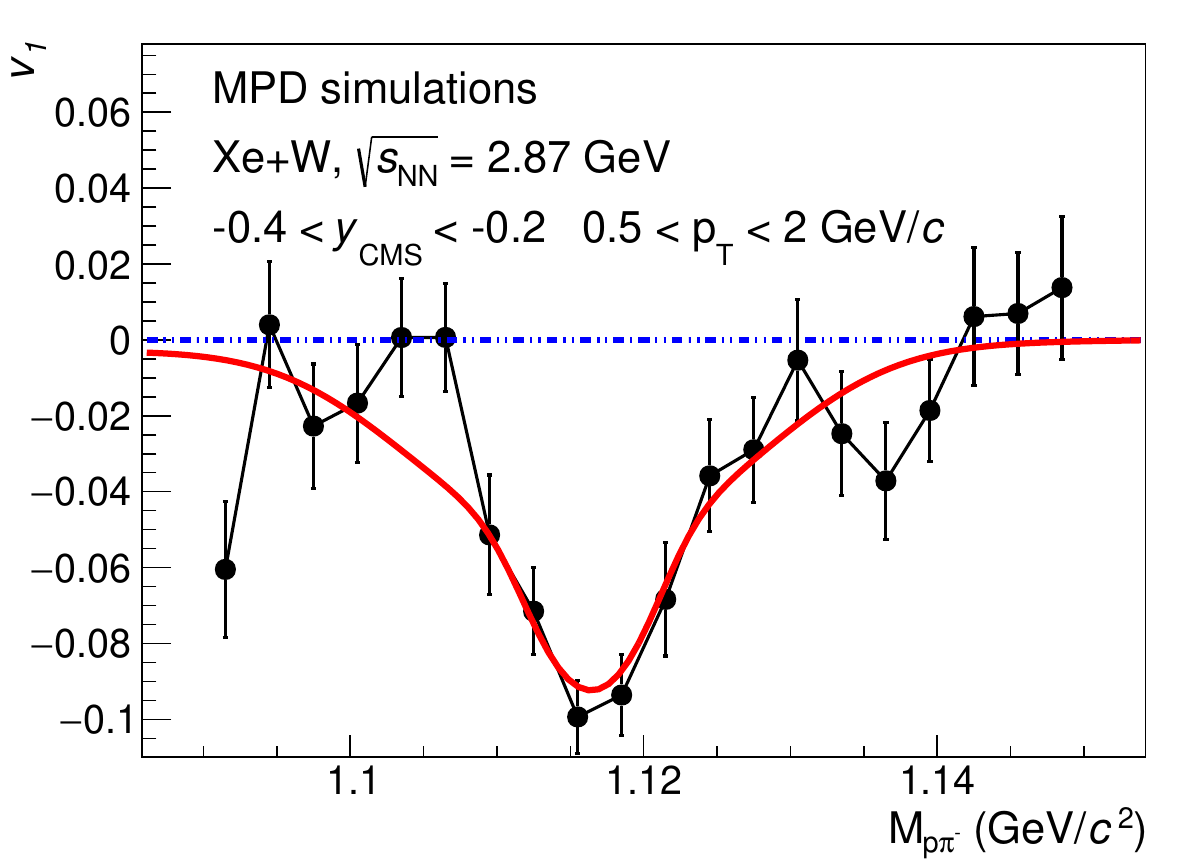}
\caption{The invariant mass ($M_{p\pi}$) distribution (left) and directed flow ($v_1$) as a function of invariant mass (right) of $\Lambda$ hyperons in 10--40\% central \XeW collisions at \twonine and $-0.4<\ycms<-0.2$ rapidity range. The distribution is described by a double Gaussian function for the signal and marked by the red line, and the third-degree polynom for the background with the blue line. The background for directed flow is described by a first-degree polynom with the blue line, while the red line denotes the total fit function.}\label{fig:v1-lamb-inv}
\end{figure*}

The anisotropic flow of decaying particles is extracted via an invariant mass fit method \cite{invfit}, which accounts for the distinct flow contributions of the signal and the combinatorial background. This two-step fitting procedure allows for a reliable extraction of the signal \vn by disentangling it from the background components. First, the invariant mass distribution of the decay products is fitted to extract the signal (S) and background (B) ratios to the total yield (SB) ($N^\mathrm{S}/N^\mathrm{SB}$ and $N^\mathrm{B}/N^\mathrm{SB}$) . Subsequently, the \vn parameter is determined from the fit to the invariant mass distributions using a function  that combines the contributions from the signal and background regions, weighted by their previously determined ratios,
\begin{eqnarray}\label{eq:fitinv}
    \vn^\mathrm{SB}(M_{p\pi^-})= \vn^\mathrm{S}\frac{N^\mathrm{S}(M_{p\pi^-})}{N^\mathrm{SB}(M_{p\pi^-})}+ \vn^\mathrm{B}(M_{p\pi^-})\frac{N^\mathrm{B}(M_{p\pi^-})}{N^\mathrm{SB}(M_{p\pi^-})}.
\end{eqnarray}
Here, $ \vn^\mathrm{SB}$ is the measured flow for all candidates, $ \vn^\mathrm{S}$ and $ \vn^\mathrm{B}$ represent the flow coefficients for signal and background. The latter was  parameterized using a first order polynomial function. An example of this procedure is demonstrated in Figure~\ref{fig:v1-lamb-inv} for directed flow in the dedicated rapidity and transverse momentum intervals.
%

\begin{figure*}[b!]
\centering
\includegraphics[width=0.32\linewidth]{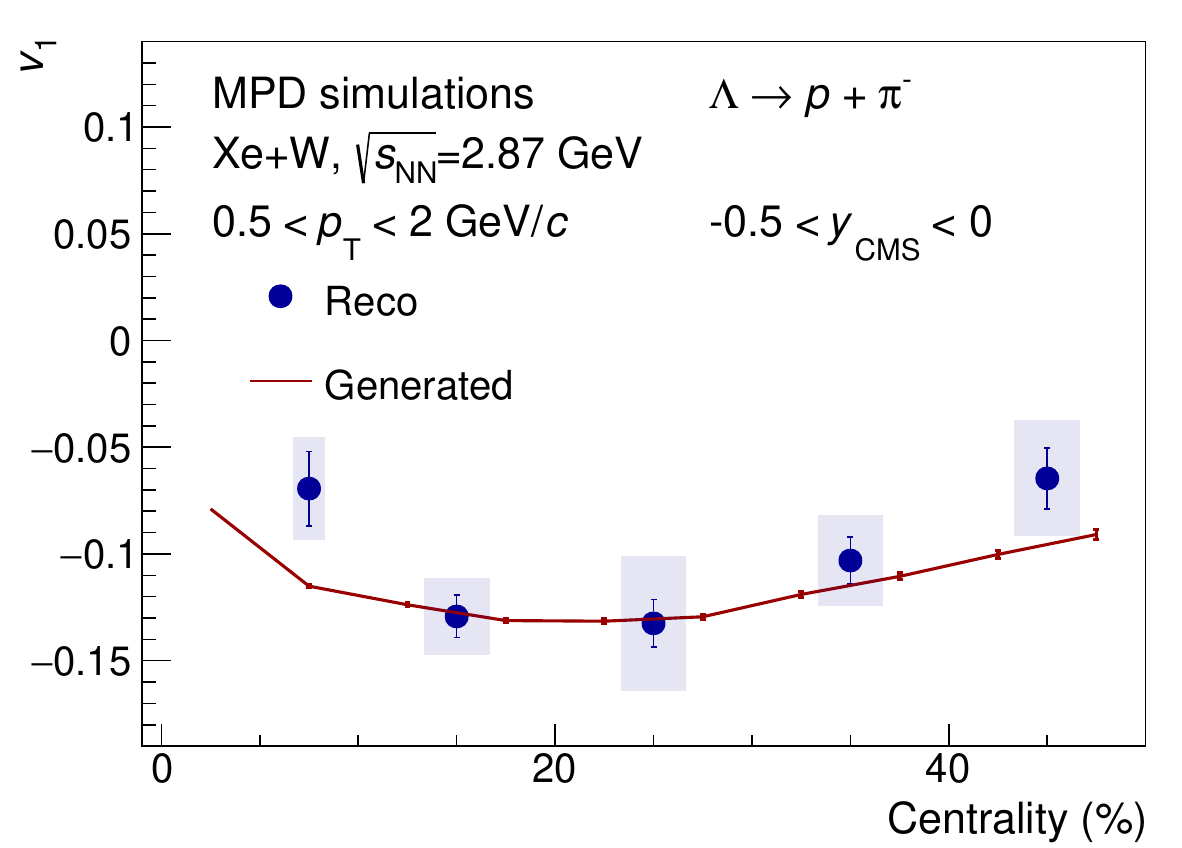}
\includegraphics[width=0.32\linewidth]{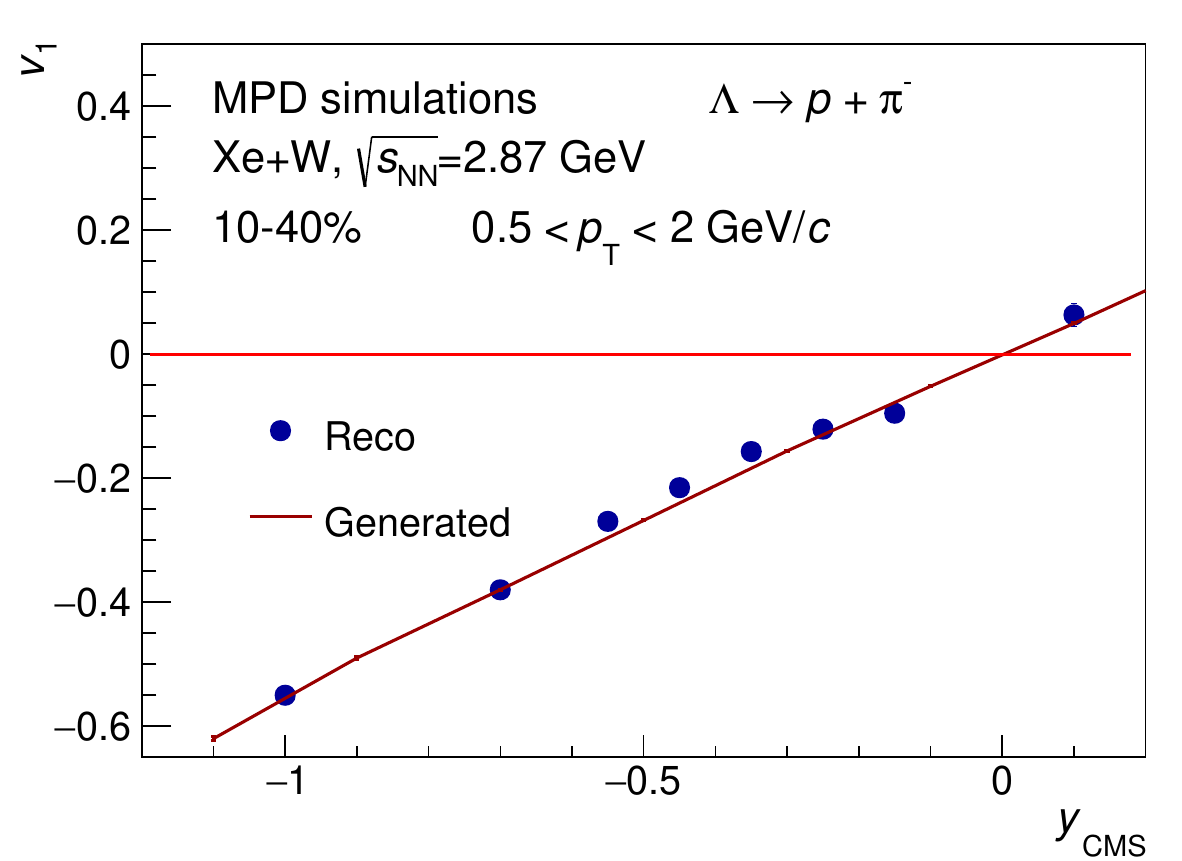}
\includegraphics[width=0.32\linewidth]{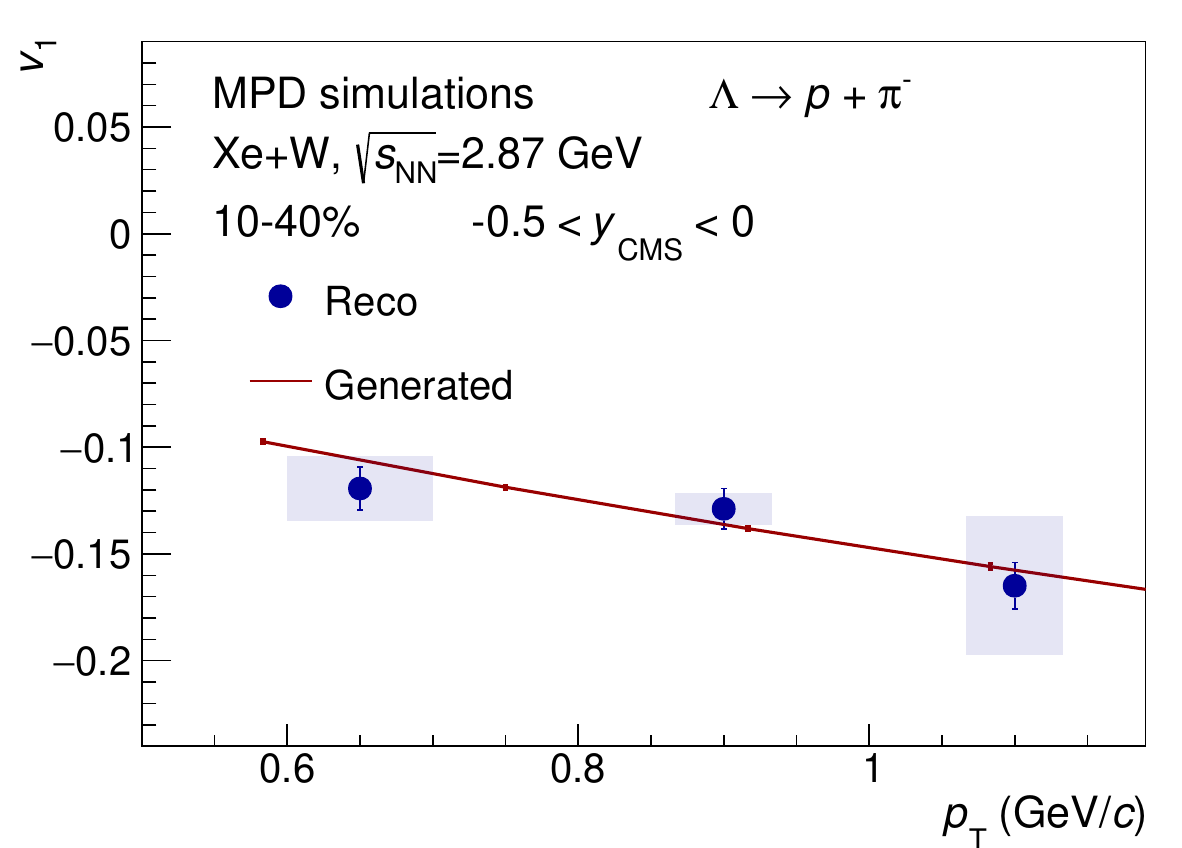}
\caption{Directed flow ($v_1$) of $\Lambda$ hyperons as a function of centrality (left), rapidity (middle) and transverse momentum (right). Filled markers show result from the reconstructed data (``Reco'') while the line represents $v_1$ taken from the model directly (``Generated'').}\label{fig:v1-lamb-total}
\end{figure*}

The directed flow $v_{1}$ of $\Lambda$ hyperons as a function of centrality, center-of-mass rapidity $\ycms$ and transverse momentum \pT is shown in Figure~\ref{fig:v1-lamb-total} for \XeW collisions at \twonine. Markers represent the results from reconstructed data (``Reco'') while the line shows $v_1$ taken directly from the model (``Generated''). The filled boxes represent the systematic uncertainty, where the main source originates from the variations due to usage of  different symmetry planes (F1, F2, F3). The corresponding contributions from variation of the function describing the background flow signal and the fitting interval are negligible. The agreement of the reconstructed signal with model data demonstrates the good performance of the \MPD in the fixed-target configuration for $v_1$ measurements of $\Lambda$ hyperons.

%

\section{Global polarization of \texorpdfstring{$\Lambda$}{Lambda} hyperons}

In non-central relativistic heavy-ion collisions, the colliding system has a large orbital angular momentum, which is partially transferred to the created medium. This results in global particle polarization along the initial angular momentum.
This phenomenon is referred to as global spin polarization \cite{Niida2024}.  The global spin polarization of $\Lambda$ hyperons $P_\lmb$ was found and measured in relativistic heavy-ion collisions over a broad range of collision energies from \snn = 3 GeV to 2.76 TeV \cite{Niida2024,STAR:2021beb,lambdapol24gev,STAR:2023nvo}. The data show a trend of increasing $P_\lmb$ with decreasing collision energy. Such energy dependence can be qualitatively explained by theoretical models, such as hydrodynamic and transport models (see recent reviews \cite{Niida2024,Becattini}).
However, it is unclear whether the thermal vorticity of the fluid is still the underlying mechanism for the global polarization of $\Lambda$ hyperons in low-energy collisions. This highlights the importance of collecting new experimental data.
 Here we report on the \MPD \FXT performance analysis of global polarization of
 \lmb-hyperons, based on the analysis of   8$\cdot 10^{7}$ fully reconstructed  UrQMD model events of \XeW collisions  at $\snn = 2.87$~GeV. The default output of the
UrQMD model was modified \cite{kol1,kol2} to include the three-dimensional polarization vector of $\Lambda$
hyperons based on the published results of the global polarization measurements by STAR and HADES experiments, which states strong centrality dependence and no dependence by rapidity and transverse momentum \cite{Niida2024,STAR:2021beb,lambdapol24gev,STAR:2023nvo}.
 The procedure, described in Ref. \cite{global1}, was used  to transfer the hyperon spin polarization signal from the transport code to the final moments distribution of particles after weak decays. This allowed us to investigate the reconstruction of the spin signal within the detector simulation. The global polarization
 observable $P_\lmb$ is defined as~\cite{Niida2024,STAR:2021beb,lambdapol24gev,STAR:2023nvo}
\begin{equation}
P_\lmb = \frac{8}{\pi \alpha_\lmb} \frac{\langle \sin(\Psi_\mathrm{EP} - \phi_{\rm p}^*)\rangle}{ R_1^\mathrm{EP} }.
\label{Eq:1}
\end{equation}
Here $\alpha_\lmb = 0.732 \pm 0.014$~\cite{ParticleDataGroup:2020ssz} is the \lmb decay parameter, $\Psi_\mathrm{EP}$ the first-order
event plane angle from \FHCAL, $\phi_{\rm p}^*$ the azimuthal angle of the proton in the \lmb rest frame and  $R(\Psi_{1}^\mathrm{EP})$  the resolution of the first-order event plane angle, see Section~\ref{eplane} for details. The brackets denote the averaging over all produced \lmb hyperons.
Protons and pions measured in the \TPC were used to reconstruct \lmb  hyperons, which decay via $\lmb\rightarrow \rm{p}$ + $\pim$ with a branching ratio of
63.9\%. The \lmb candidates have been  reconstructed using the invariant mass technique \cite{invfit}.
The reconstruction procedure is identical to that presented in Section ~\ref{lambda_flow} for the anisotropic flow measurements.

\begin{figure*}[h]
\centering
\includegraphics[width=0.48\linewidth]{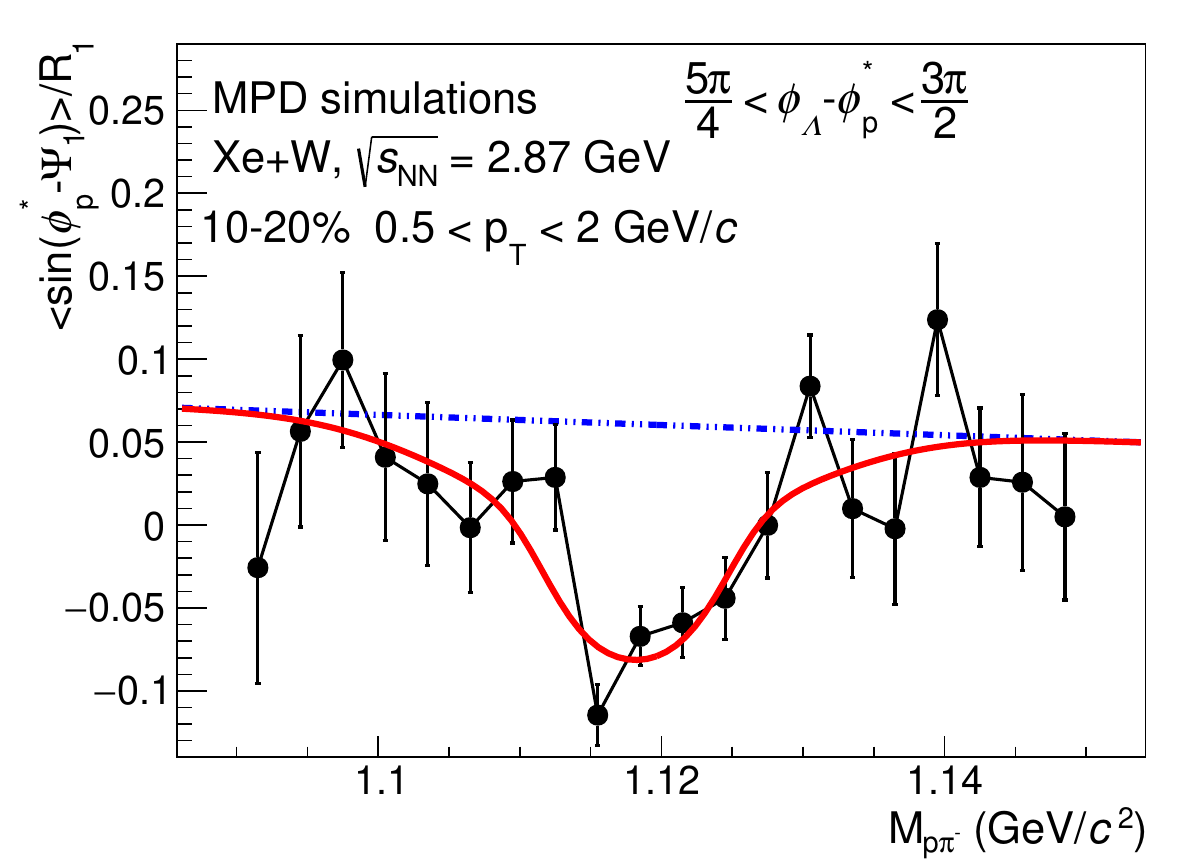}
\includegraphics[width=0.48\linewidth]{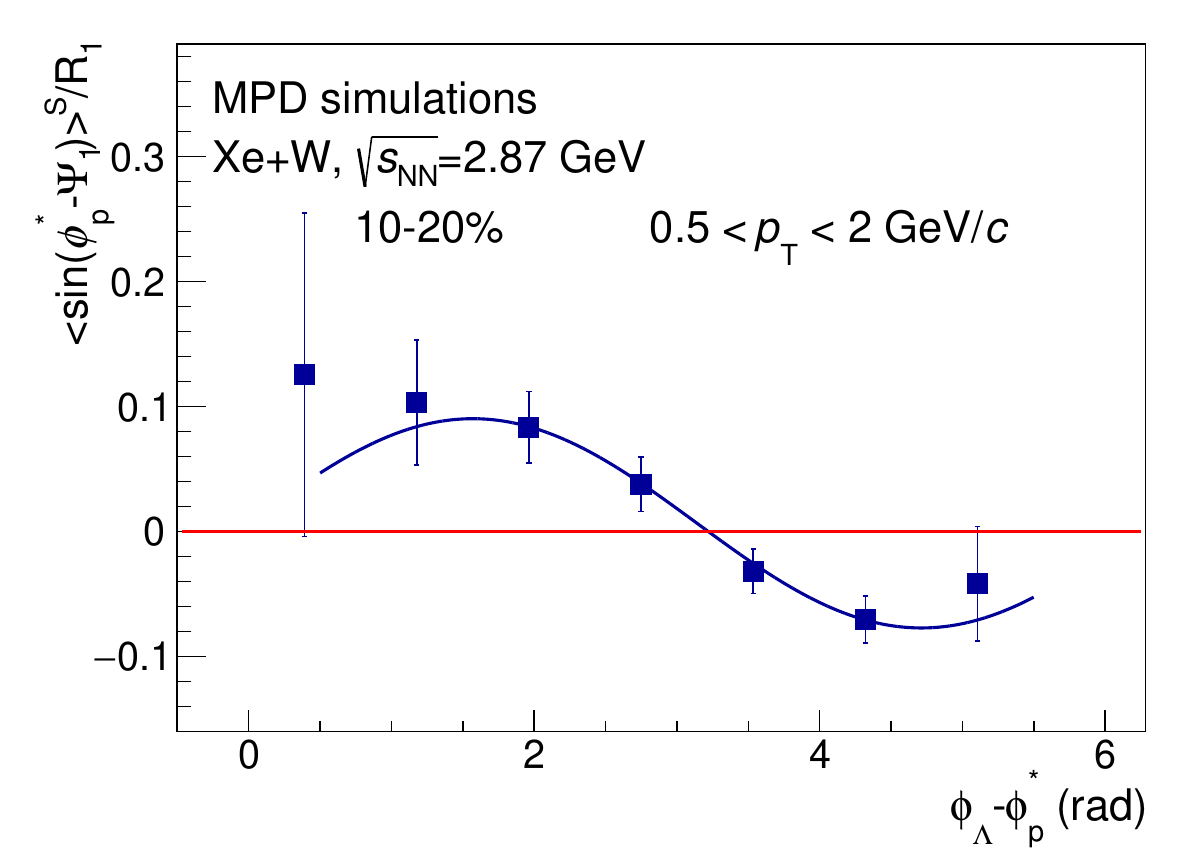}
\caption{$\langle \sin{(\phi_{p}^{*}-\Psi_{1})\rangle/R_{1}}$ as a function of invariant mass in a dedicated $\phi_{\Lambda}-\phi_{p}^*$ interval (left) and the corresponding overall distribution as a function of $\phi_{\Lambda}-\phi_{p}^*$ for 10-20\% central \XeW collisions at \twonine (right). }\label{fig:P-lamb-inv}
\end{figure*}

The STAR Collaboration demonstrated that in a magnetic field
    the daughter tracks following the helical trajectories result in an azimuthally non-uniform acceptance \cite{STAR:2021beb}: a ``right'' decay is one in which $(\vec{p}_{\Lambda} \times \vec{p}_{\rm p}^{*})\cdot \vec{B} >0$ and a ``left'' decay has the opposite sign. In ``left'' decays, the daughter trajectories diverge, while in ``right'' decays they cross in the transverse plane, leading to different reconstruction efficiencies. At the same time, directed flow \(v_1\) modulates the yield of \(\Lambda\) hyperons as a function of their azimuthal angle. For a perfectly symmetric acceptance, the integral of this modulation over rapidity vanishes due to the odd rapidity dependence of \(v_1\). However, in the fixed-target configuration, where the acceptance covers only a limited rapidity range, this integral is non-zero, and the azimuthal angle of \(\Lambda\) becomes positively correlated with the event plane angle \(\Psi_1\). As a result, a sinusoidal contribution proportional to \(\langle \sin{(\phi_{\Lambda}-\phi_p^*)}\rangle \neq 0\) appears in Eq.~\eqref{Eq:1}. The residual bias can be monitored via the quantity \(\sin{(\phi_{\Lambda}-\phi_p^*)}\), and if nonzero, it can be subtracted:
    \begin{eqnarray}
        \frac{8}{\pi\alpha_{\Lambda}}\frac{1}{R_{1}^\mathrm{EP}}\langle \sin{(\Psi_\mathrm{EP}-\phi^*_\mathrm{p})} \rangle^\mathrm{sig}
        = \overline{P}_{\Lambda} + c\sin{(\phi_{\Lambda}-\phi_p^*)},
        \label{eq:nonPol}
    \end{eqnarray}
    where \(c\) quantifies the coupling of directed flow \(v_1\) to the detector acceptance and \(\overline{P}_{\Lambda}\) is the true global polarization signal.
    The acceptance asymmetry is corrected independently in forward ($\ycms>0$) and backward ($\ycms<0$) rapidities,
    and the two estimates are then combined as a weighted average
    $\overline{P}_{\Lambda}=\frac{1}{2}(\overline{P}_{\Lambda}(\ycms>0)+\overline{P}_{\Lambda}(\ycms<0))$.
    This procedure is illustrated in Figure~\ref{fig:P-lamb-inv}, where the global polarization $P_{\Lambda}$ is fitted in a dedicated interval $\phi_{\Lambda}-\phi_{p}^*$ for 10--20\% centrality interval (left) and the overall distribution as a function of $\phi_{\Lambda}-\phi_{p}^*$ is fitted with Eq.~\eqref{eq:nonPol}.

%

\begin{figure*}[h!]
\centering
\includegraphics[width=0.48\linewidth]{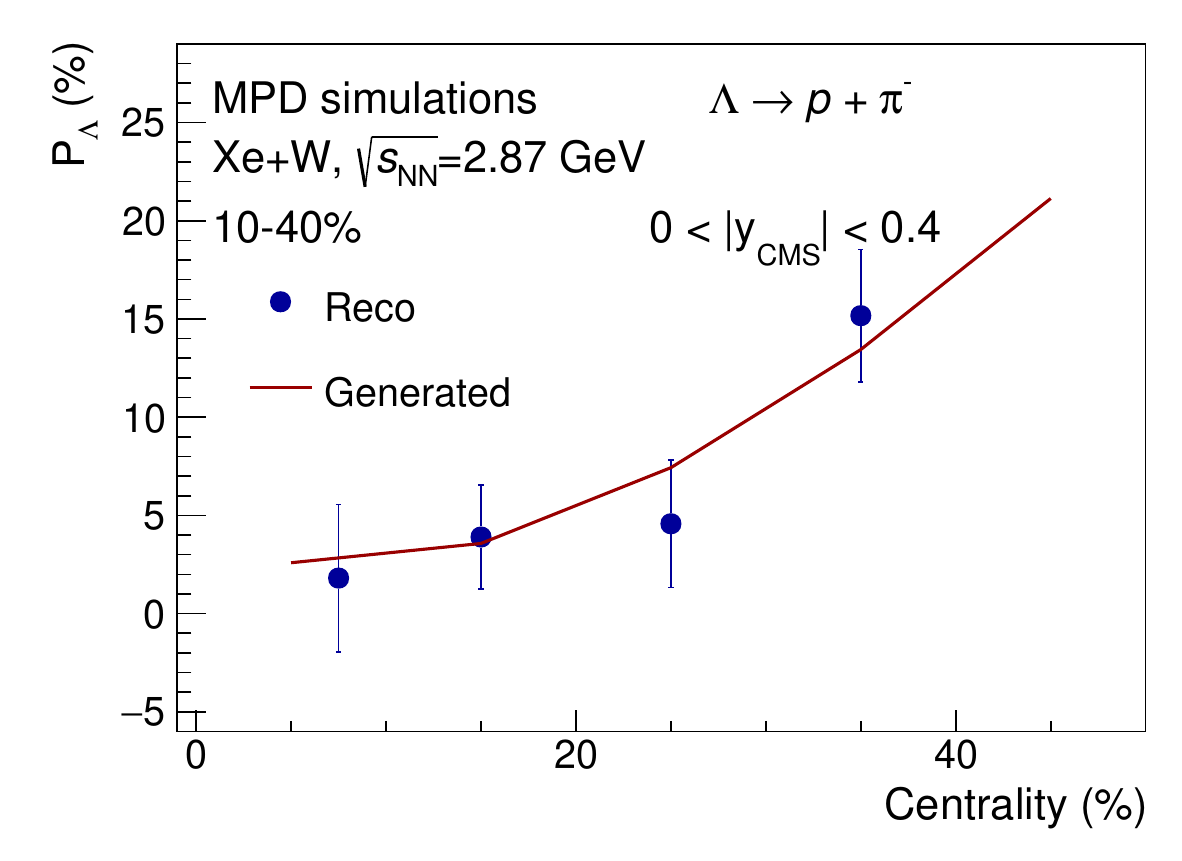}
\includegraphics[width=0.48\linewidth]{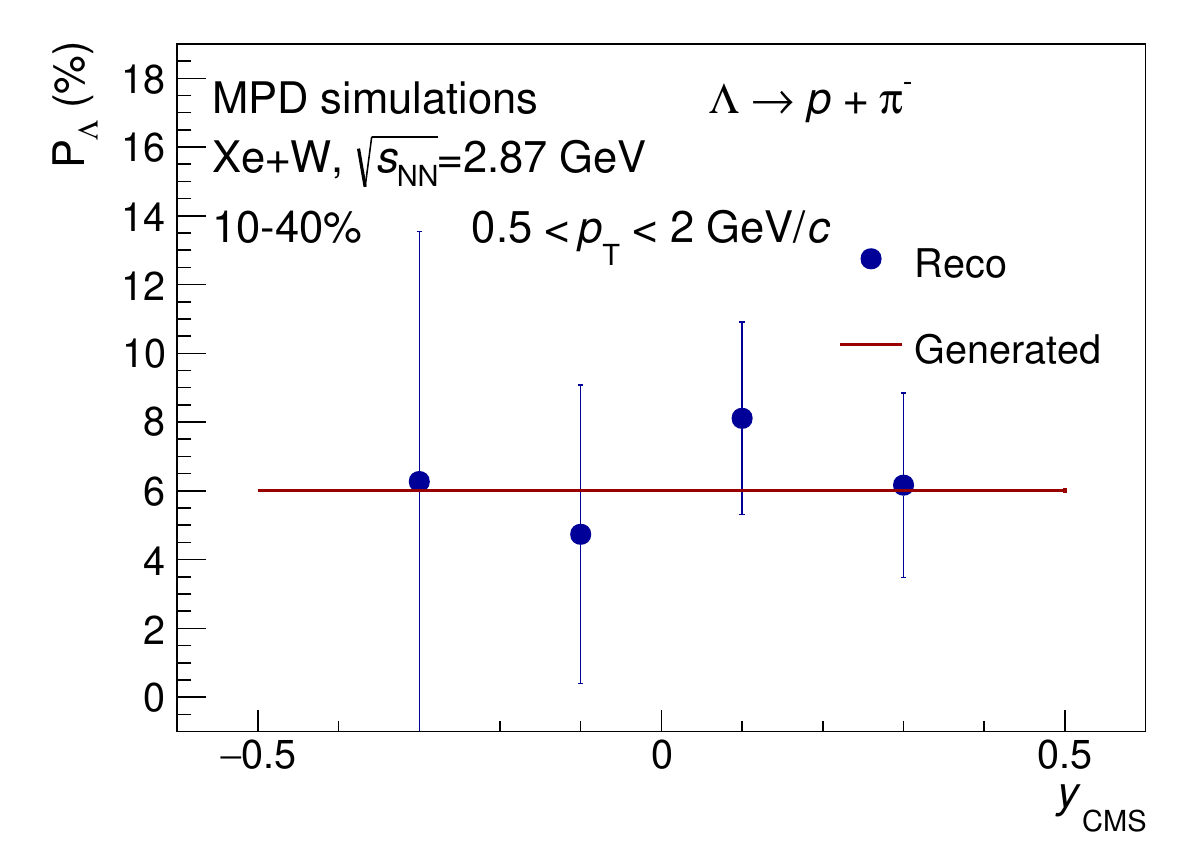}
\caption{Global polarization of $\Lambda$ hyperons $P_{\Lambda}$ as a function of centrality (left) and rapidity $\ycms$ (right). Filled markers show result from the reconstructed data (``Reco'') while the lines represent $v_1$ generated by the  model (``Generated''). }\label{fig:P-lamb-total}
\end{figure*}

    The global polarization of $\Lambda$ hyperons $P_{\Lambda}$ as a function of centrality and center-of-mass rapidity \ycms in $0.5 < \pT < 2$ GeV/c transverse momentum interval is shown in Figure~\ref{fig:P-lamb-total} for \XeW collisions at \twonine.  Markers represent the results from reconstructed data (``Reco'') while the line shows $P_{\Lambda}$ taken directly from the model (``Generated'').
They show overall good agreement between the reconstructed and the model data.  The statistics of 80 M events allow us to perform differential measurements of $\Lambda$
global polarization as a function of centrality and rapidity.
More detailed $\pT$-differential studies as a function of centrality and rapidity will require a larger data sample of about 400-500 M minimum bias events.

\section{Photons and neutral mesons}

Photons in the \MPD can be reconstructed in two ways: in the electromagnetic calorimeter (ECAL) or by reconstruction of the $e^+e^-$ pairs in the tracking system after photon conversion in detector material. Both methods have their peculiarities in the \FXT mode.
The electromagnetic calorimeter of the \MPD experiment has a projective geometry, that is towers point approximately to the nominal collision vertex. In the \FXT mode the vertex is shifted with respect to the nominal position, that results in non-optimal photon incident angles.
Comparing the photon energy resolution in the collider and \FXT modes, one gets a counter-intuitive result: the energy resolution in the \FXT mode is better. This improvement results from two competing effects: a minor degradation of the resolution due to a non-optimal angle of incidence, and a considerable improvement due to the lower multiplicity in the \FXT mode. The position resolution of calorimeter in both modes is approximately the same.

The photon conversion method (PCM) is also modified in the \FXT mode due to a significantly higher material budget and different acceptance of reconstructed tracks in the \TPC. This increased material budget is caused by a longer particle path length in the beam pipe and \TPC walls, as well as the crossing of the central \TPC membrane electrode by a larger fraction of photons.

%
%
%

To ensure high-quality photon candidates, specific selection criteria were applied to the electromagnetic showers. Only clusters with a minimum energy of 100 \MeV, spanning at least two calorimeter towers were considered. Furthermore, the arrival time of the particles was required to be within 1.1 ns from the expected photon arrival time, what approximately corresponds to twice the  characteristic time resolution of the \ECAL ($\sim 500$ ps) implemented in these simulations. To suppress the background from charged particles, a veto cut was implemented: the showers measured in the \ECAL were required to have no matching clusters in the \TOF detector within three standard deviations ($3\sigma$) in both the d$\phi$ and d$z$ directions.

Within PCM approach, $e^+$ and $e^-$ tracks were required to have at least 10 hits in the \TPC and a transverse momentum greater than 50~\MeVc. Electrons and positrons were identified via their specific ionization energy loss (\dEdx) measured in the \TPC by requiring this to be within three standard deviations of the expected signal for electrons $3\sigmatpc(p)$. For particles with a matching hit in the \TOF detector, an additional cut was applied, requiring the measured velocity to match the expected electron velocity within $3\sigmatof(p)$. The identification of conversion pairs was performed using several topological selections: the distance of the closest approach between the two tracks (DCA)  had to be less than $\mathrm{DCA}<1$ cm, and the point where this minimum distance was reached, was considered as a secondary vertex, which was required to be within a radial range of $20<R_\mathrm{conv}<110$~cm from the primary interaction vertex. The angle between the pair plane and the direction of the magnetic field was restricted as $\psi_{ee, B} < 0.35$ radians. To ensure that the photon points back to the interaction point, the angle between the reconstructed photon momentum vector and the line connecting the primary and secondary vertices was required to be less than $\phi_\mathrm{PA}< 0.1$ radians. Finally, the invariant mass of the $e^{+}e^{-}$ pair was constrained to be less than $m_{ee}<50$~\MeVcc. While the PCM typically has lower efficiency, it offers superior spatial and momentum resolution at low and intermediate momenta. The conversion method also provides a very clean sample of photons with a purity exceeding 95\% even for central heavy-ion collisions.

\begin{figure}[h!]
    \centering
    \includegraphics[width=0.48\linewidth]{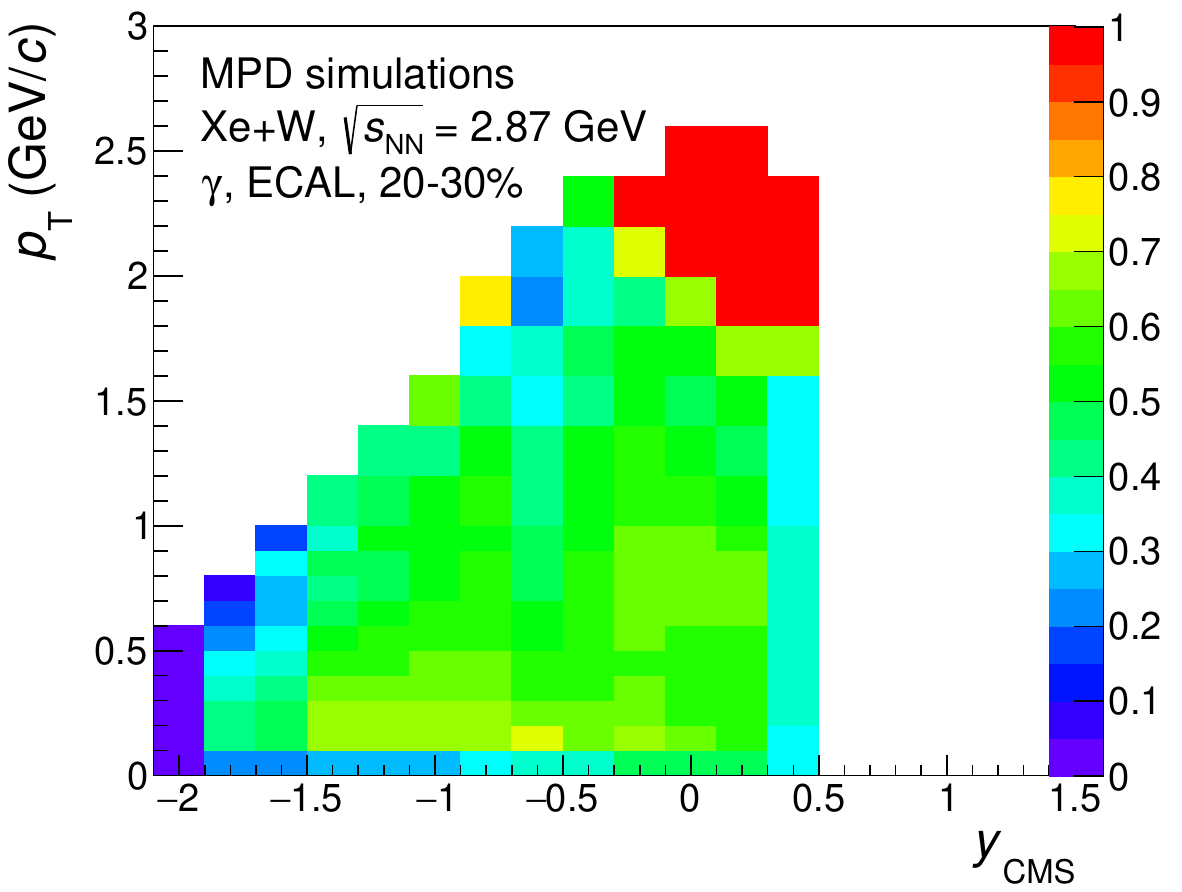}
    \includegraphics[width=0.48\linewidth]{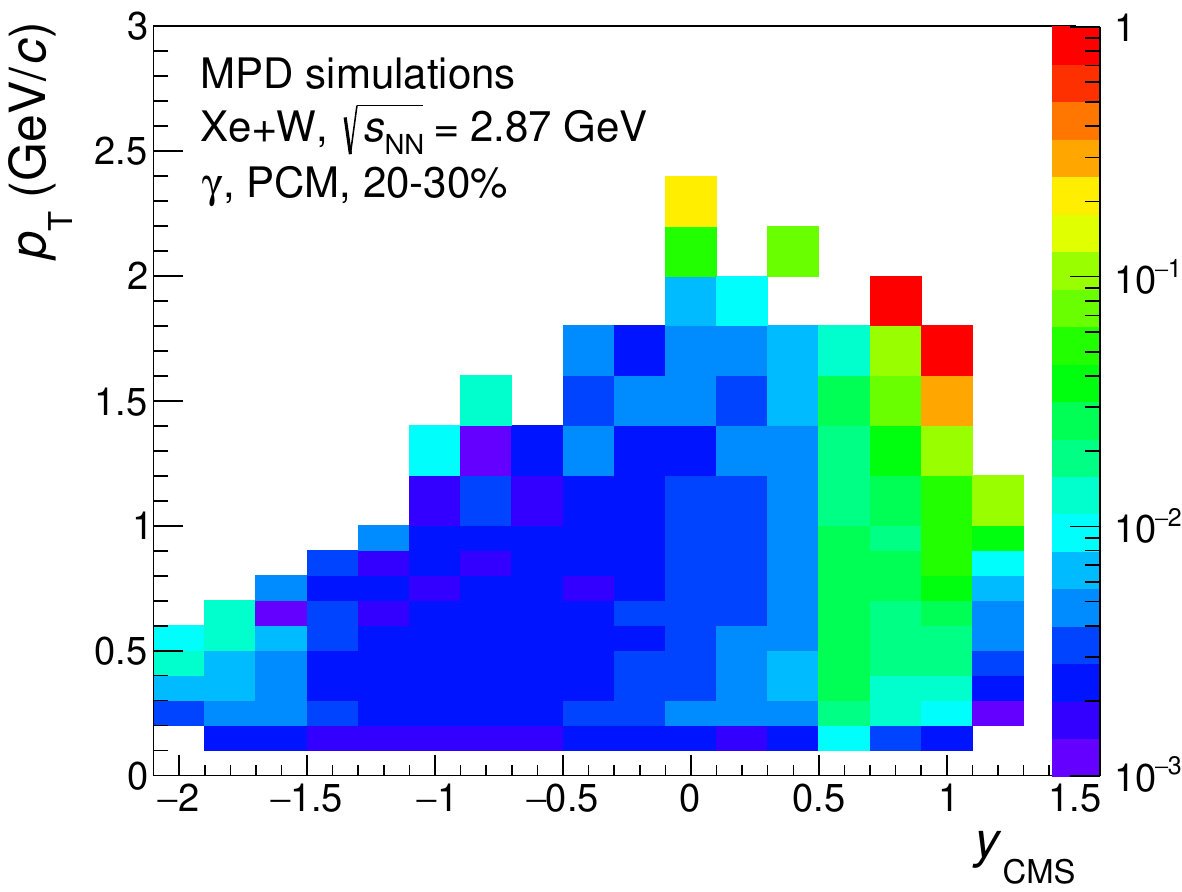}
    \caption{Photon reconstruction efficiency using \ECAL (left) and PCM (right).}
    \label{fig:phot-eff}
\end{figure}

To estimate the phase space coverage of the measurements in the \FXT mode, the photon reconstruction efficiency is calculated in the \ECAL and via the PCM, for \XeW collisions in centrality class 20--30\%, as shown in Figure~\ref{fig:phot-eff}. The calorimeter provides a roughly flat reconstruction efficiency within the rapidity range \(-2 < \ycms < 0.5\), whereas the PCM extends this acceptance up to \(\ycms < 1.2\). The PCM also yields a slightly higher efficiency at forward rapidities, which is consistent with the larger material budget in this region.

\subsection{Light neutral mesons}
Neutral mesons, $\pi^0$ and $\eta$ mesons, can be reconstructed via their two-photon decays. As \MPD provides two methods of photon registration, three methods of neutral meson reconstruction via two-photon invariant mass distribution can be constructed:
ECAL-ECAL (both photons detected in the calorimeter), PCM-PCM (both photons reconstructed via conversion into $e^{+}e^{-}$ pairs), and the hybrid \ECAL-PCM approach.

\begin{figure*}[t!]
\centering
\includegraphics[width=0.49\linewidth]{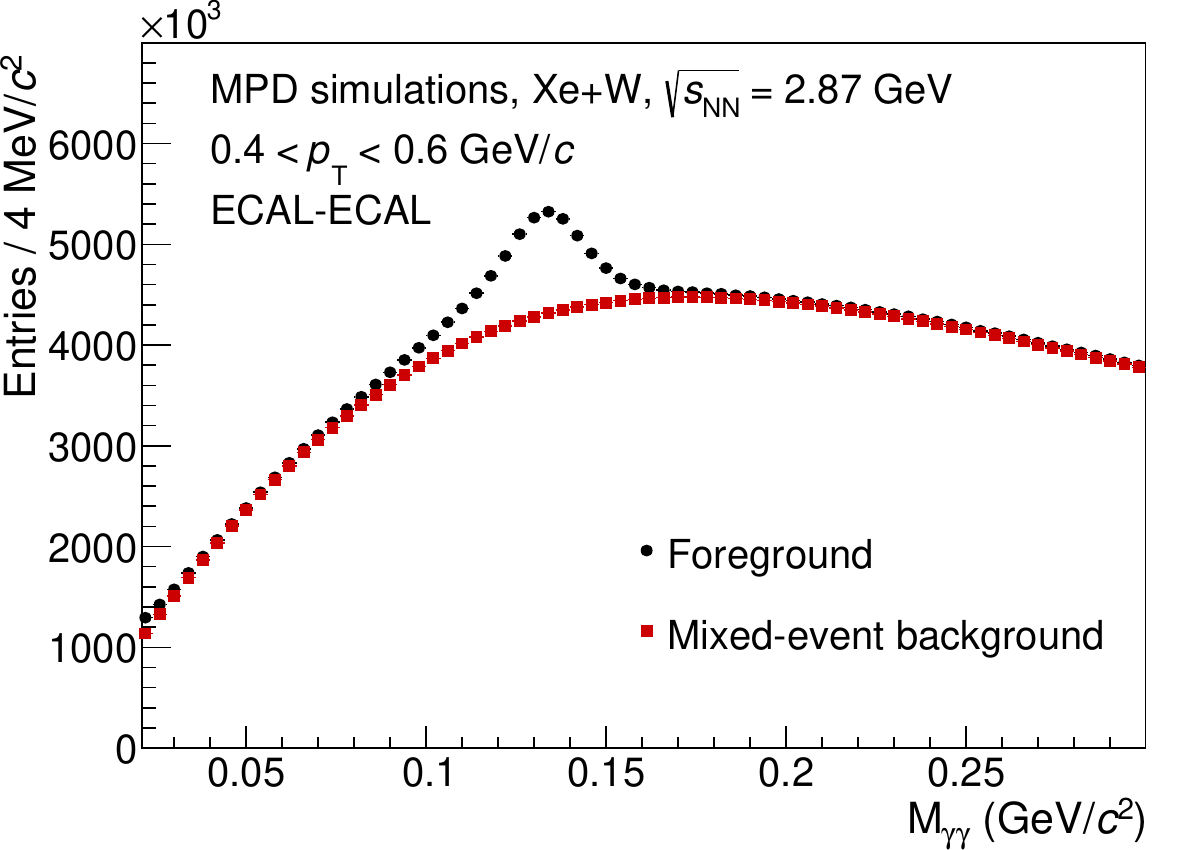}
\includegraphics[width=0.49\linewidth]{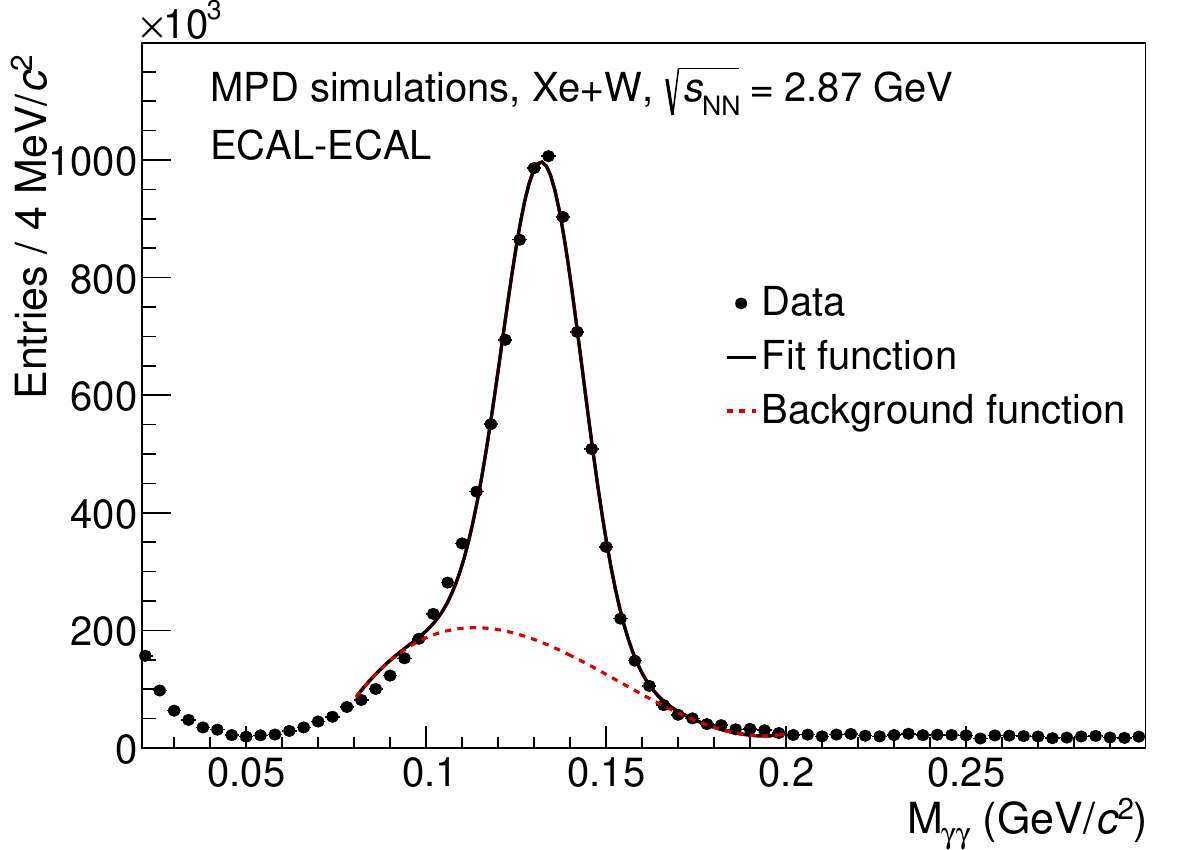}
\includegraphics[width=0.49\linewidth]{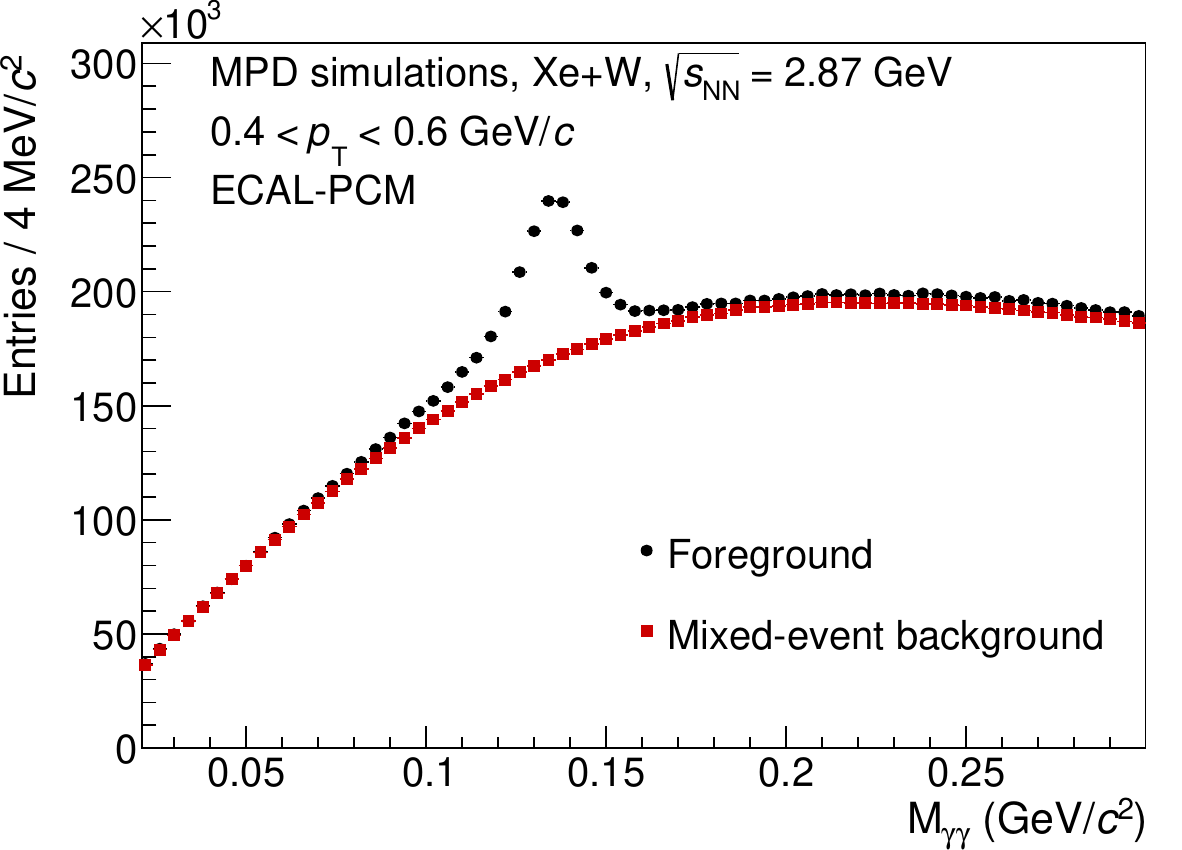}
\includegraphics[width=0.49\linewidth]{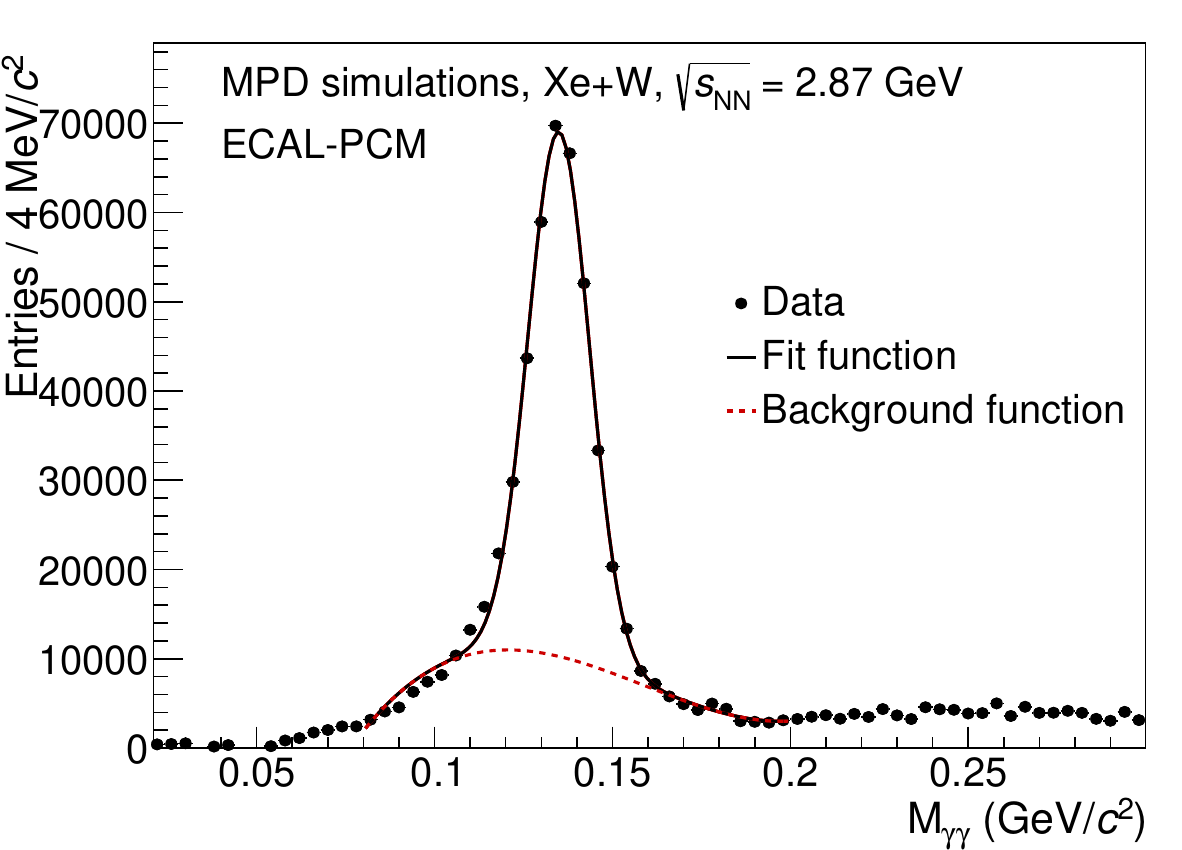}
\includegraphics[width=0.49\linewidth]{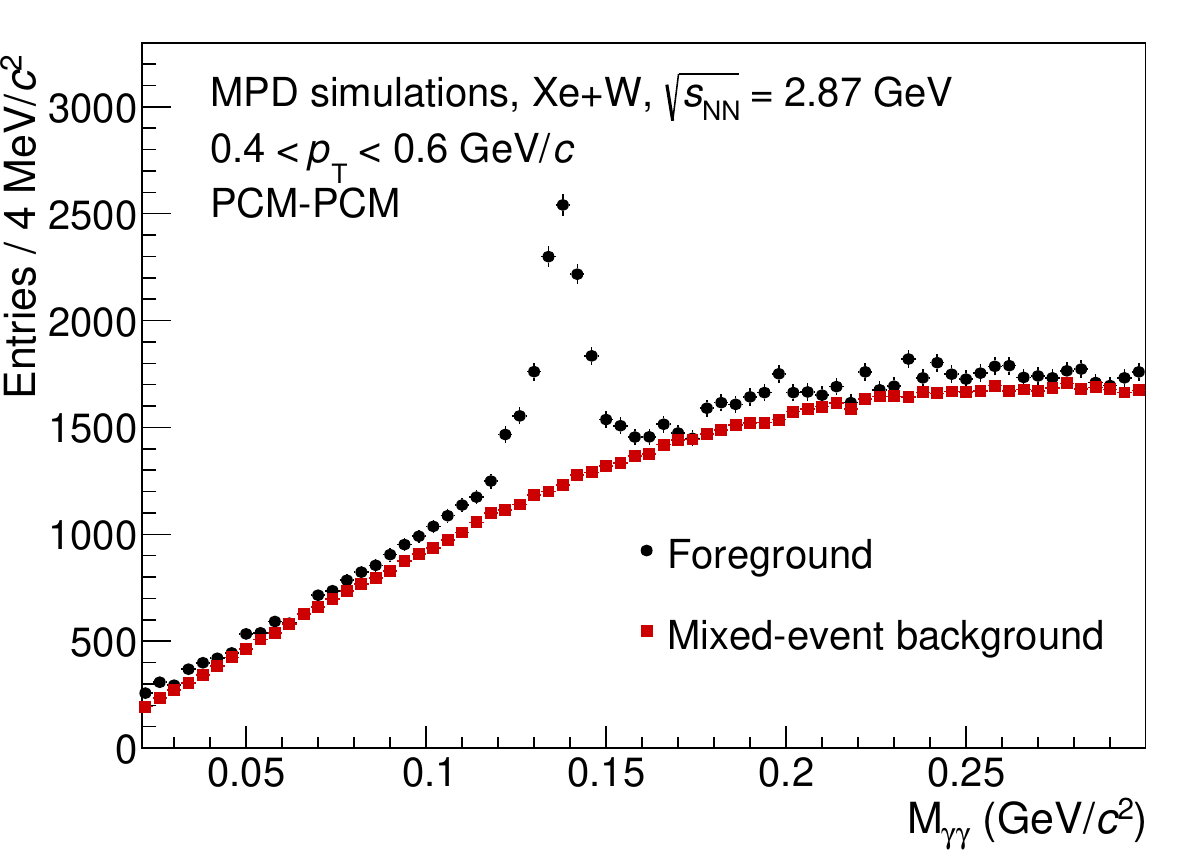}
\includegraphics[width=0.49\linewidth]{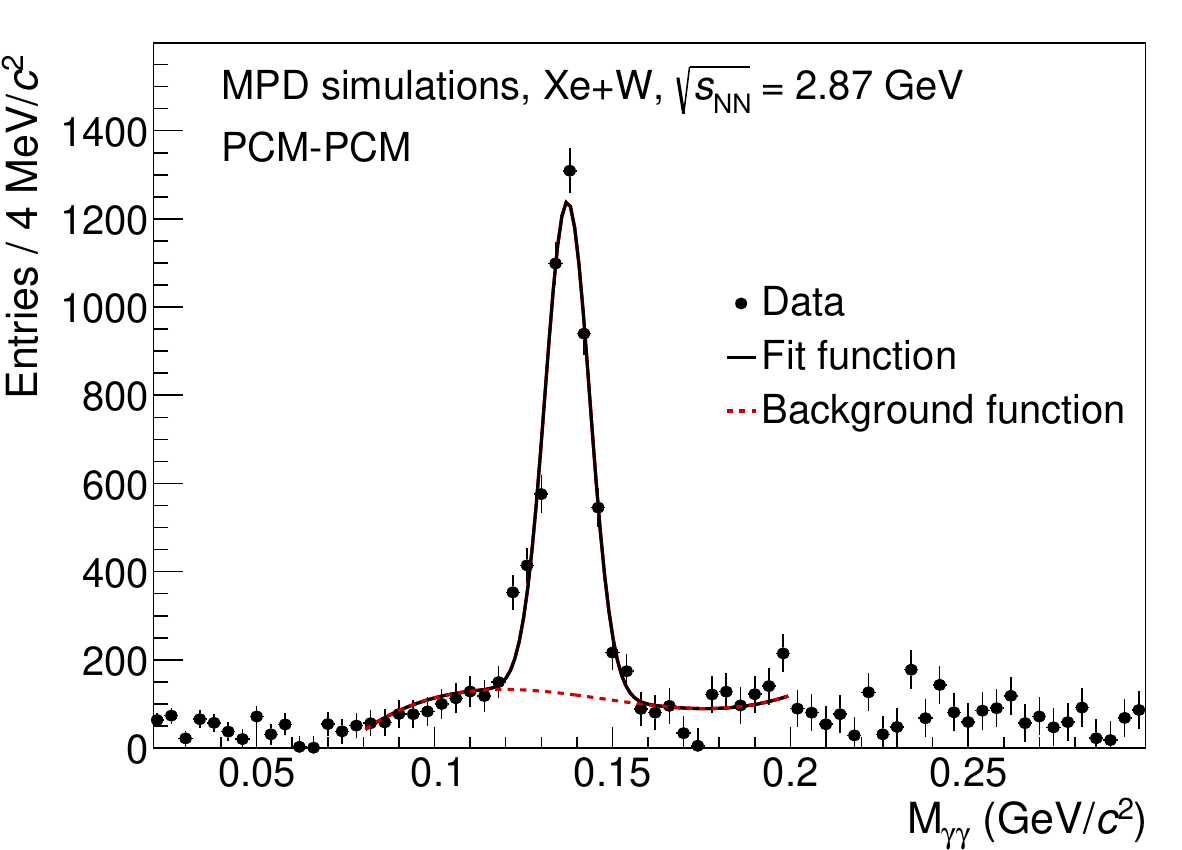}
\caption{Invariant mass distributions for $\gamma\gamma$ pairs in the $\pi^0$ mass region before (left) and after (right) subtraction of the mixed-event background. Solid and dashed red curves in the right plots represent fits to the function described in the text. The plots are for \ECAL-\ECAL (top row), \ECAL-PCM (middle row) and PCM-PCM (bottom row) combinations. Examples are shown for minimum bias \XeW collisions at \twonine
at midrapidity $|\ycms|< 0.5$. }
\label{fig:Minv_pi0}
\end{figure*}

\begin{figure}[t!]
\centering
\includegraphics[width=0.49\linewidth]{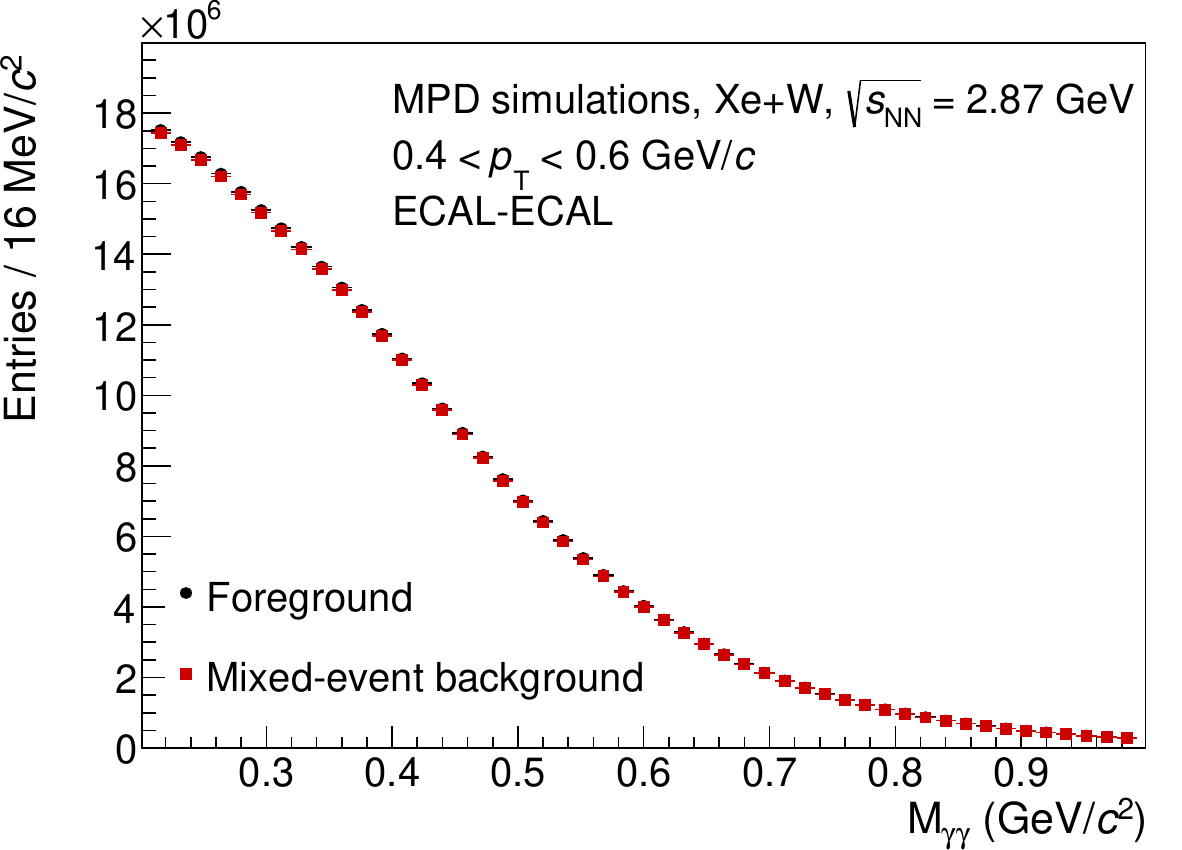}
\includegraphics[width=0.49\linewidth]{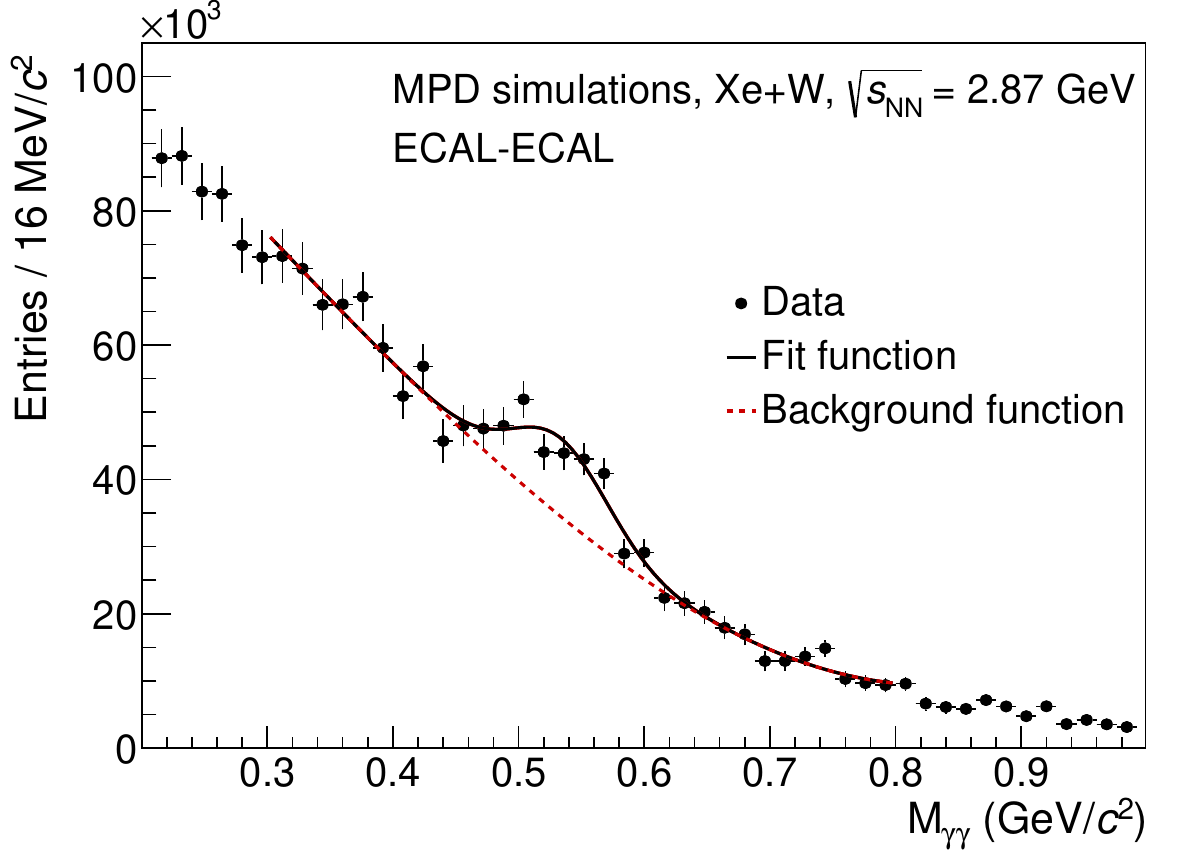}
\caption{Invariant mass distributions for $\gamma\gamma$ pairs in the $\eta$-meson mass region before (left) and after (right) subtraction of the mixed-event background. Solid and dashed red curves in the right plot represent fits to the function described in the text. Examples are shown for minimum bias \XeW collisions at \twonine
at midrapidity $|\ycms|< 0.5$ and \ECAL-\ECAL combinations. }
\label{fig:Minv_eta}
\end{figure}

Figure~\ref{fig:Minv_pi0} presents typical examples of the invariant mass distributions in the $\pi^0$ mass region obtained for various photon pair combinations. The \ECAL-\ECAL method provides the highest statistical significance, but due to the intrinsic energy resolution of the calorimeter and relatively large material budget in front of it, the invariant mass peak is broad and can be distorted in high-multiplicity environment due to cluster splitting and cluster merging. Combined with a modest photon sample purity of the \ECAL method, it results in the lowest signal-to-background ratio among the three techniques.
However, only the \ECAL-\ECAL method provides measurable signals for $\eta$ meson in a centrality integrated data sample for several subsequent \pT bins, see Figure~\ref{fig:Minv_eta}. Conversely, the PCM-PCM method provides the narrowest peaks and the highest signal to background ratio though with significantly lower statistics. The hybrid \ECAL-PCM method serves as an effective compromise, the high precision of the converted photon improves both the mass resolution and the background rejection compared to the purely calorimetric case, while maintaining a higher detection efficiency than PCM-PCM. By comparing these different mass spectra, one can cross-check systematic uncertainties and optimize the extraction of the signal across a wide range of transverse momenta.

The residual background remaining after the subtraction of the combinatorial component exhibits a smooth mass dependence and can be described by a third order polynomial function. The $\pi^{0}$ and $\eta$ meson decay peaks are described using a Gaussian distribution, although the actual reconstructed peak shape may slightly deviate from a pure normal distribution due to photon conversion and cluster overlaps in the high multiplicity environment. In Figures~\ref{fig:Minv_pi0} and \ref{fig:Minv_eta} the black curves represent the total fit and the red dashed lines indicate the polynomial describing the residual background.

\begin{figure*}[b!]
\centering
\includegraphics[width=0.49\linewidth]{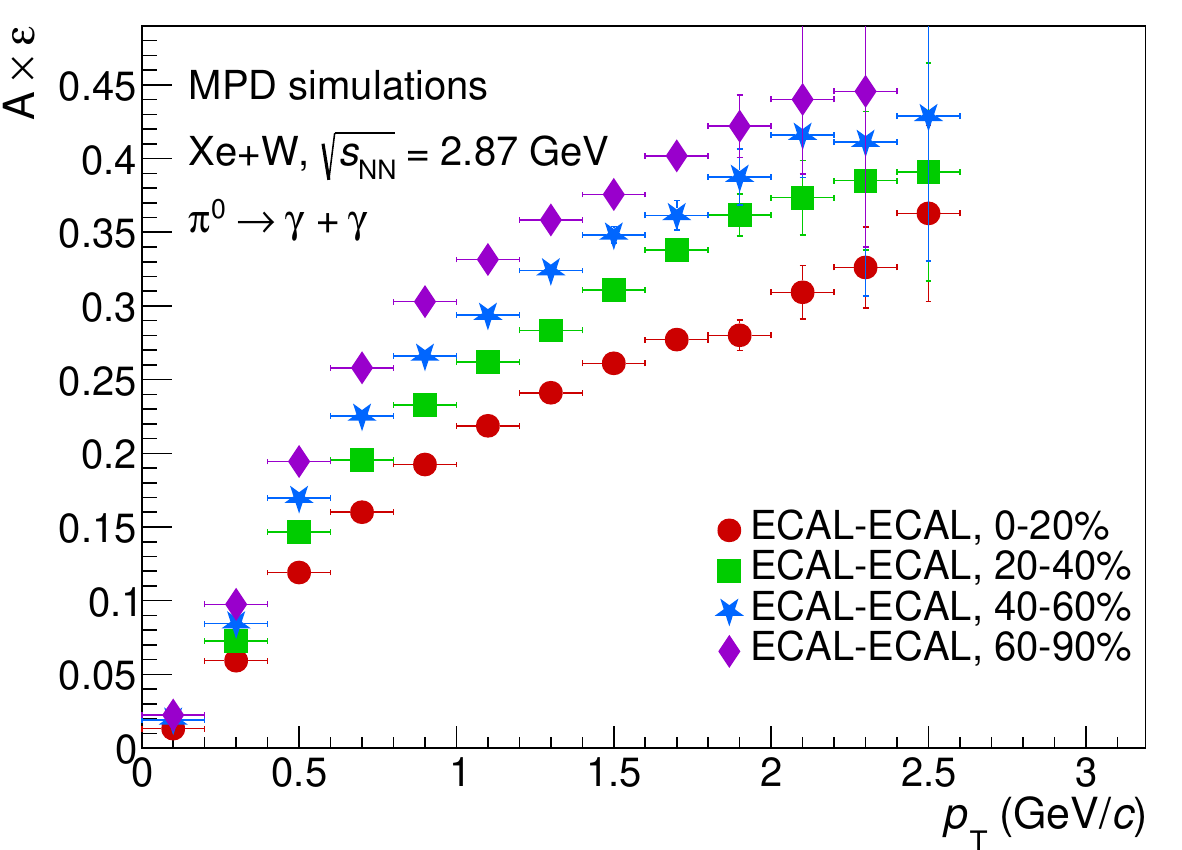}
\includegraphics[width=0.49\linewidth]{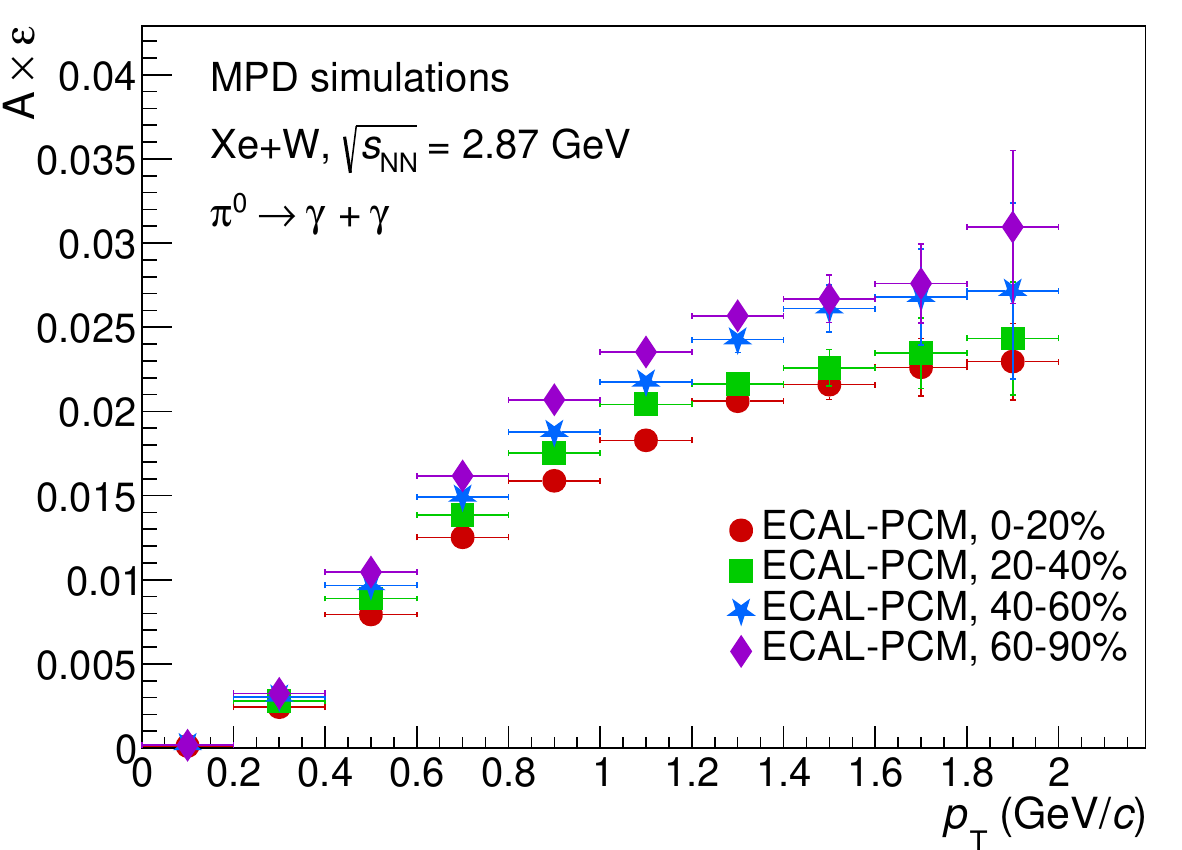}
\includegraphics[width=0.49\linewidth]{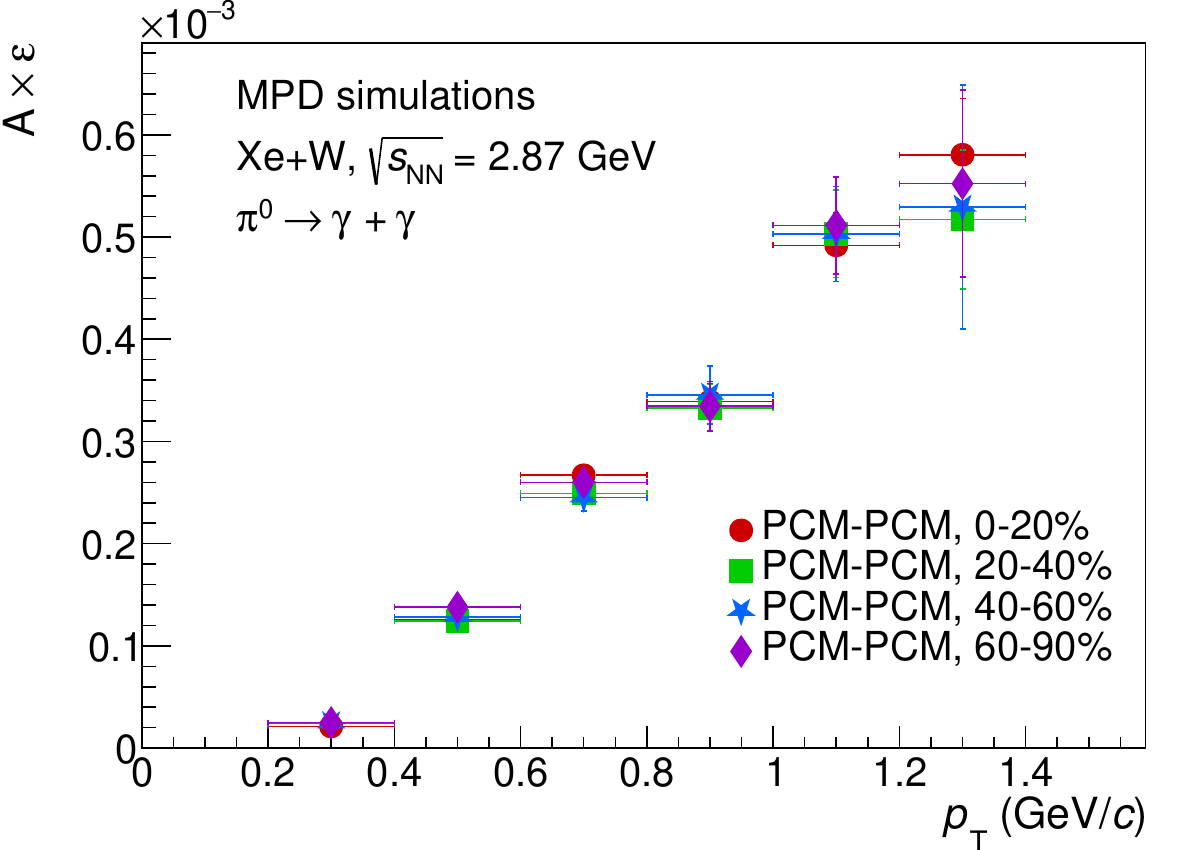}
\includegraphics[width=0.49\linewidth]{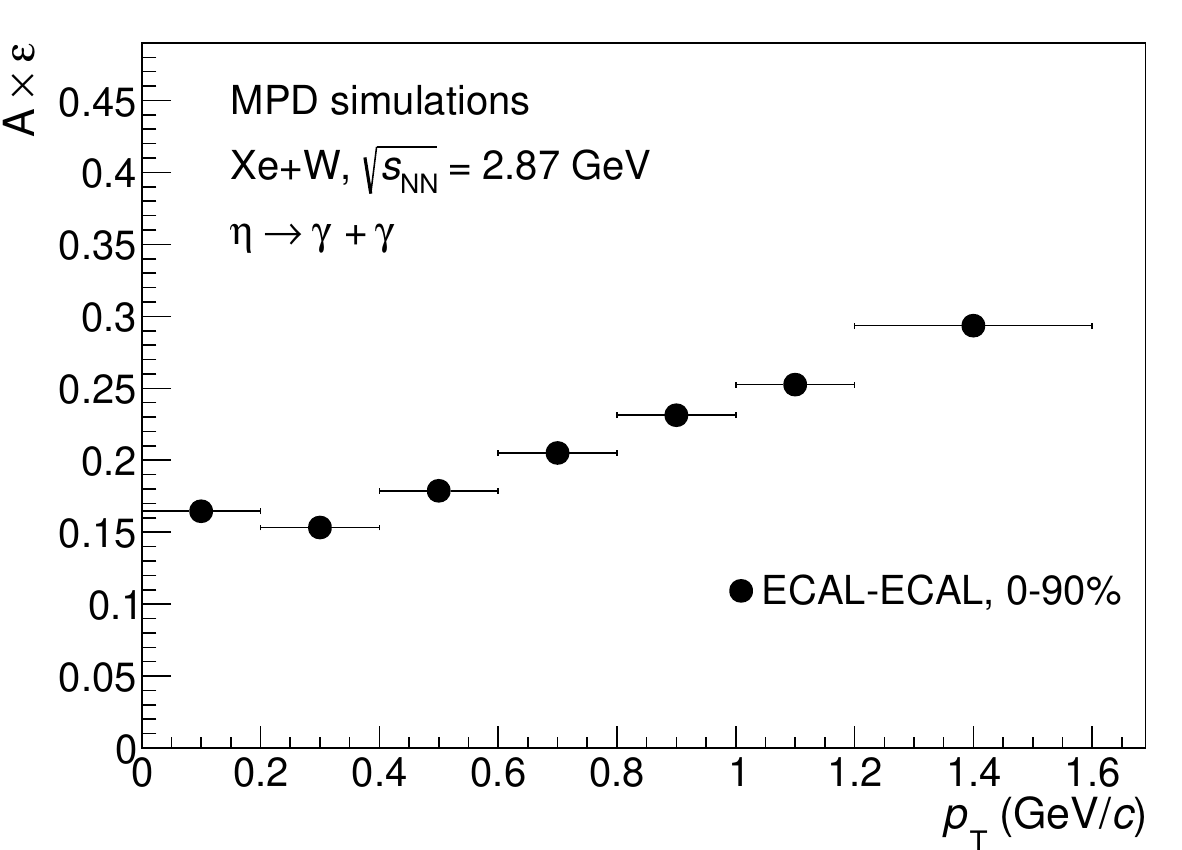}
\caption{Reconstruction efficiency $A\times\varepsilon$ evaluated at midrapidity $|\ycms|< 0.5$ for $\pi^{0}$ and $\eta$ mesons in the $\pi^{0}(\eta) \rightarrow \gamma + \gamma$ decay channel in \XeW collisions at $\sqrt{s_{\rm NN}}=2.87$ GeV.}
\label{fig:Receff_pi0}
\end{figure*}

\begin{figure*}[ht!]
\centering
\includegraphics[width=0.44\linewidth]{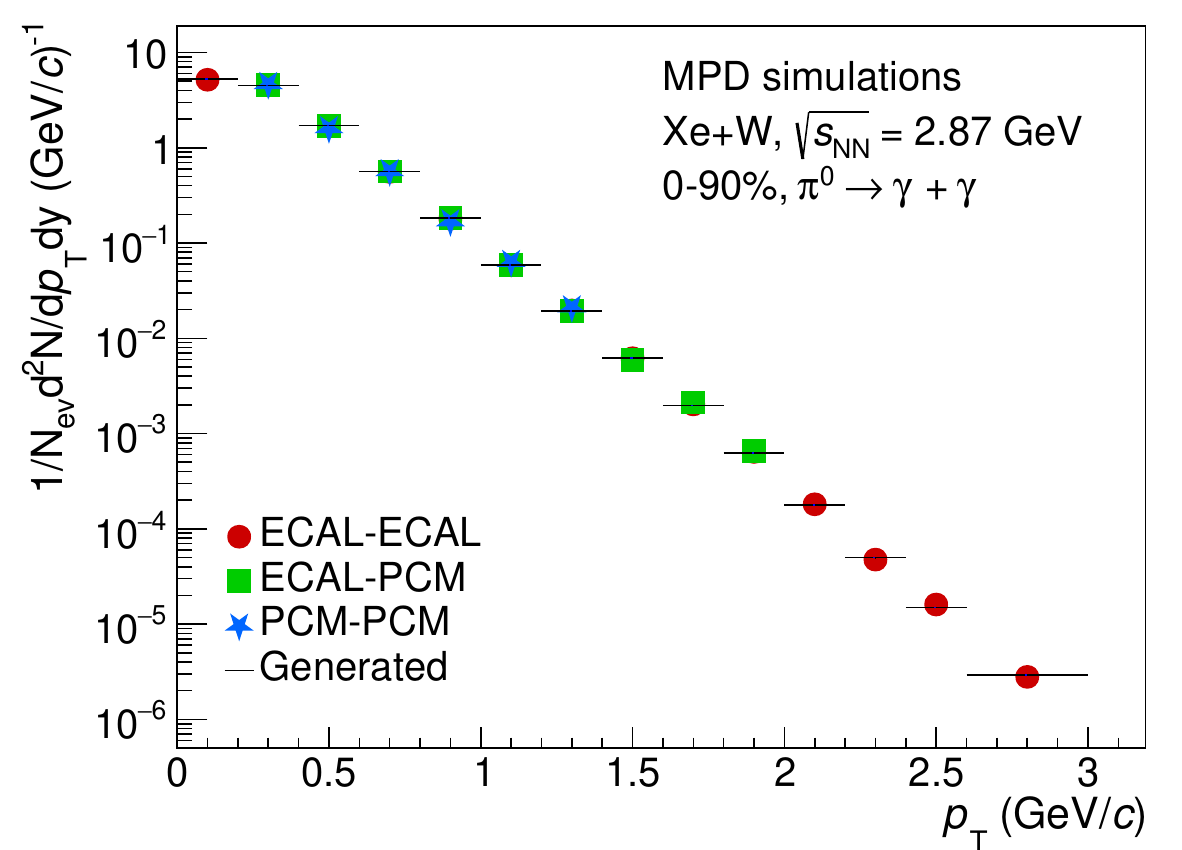}
\includegraphics[width=0.44\linewidth]{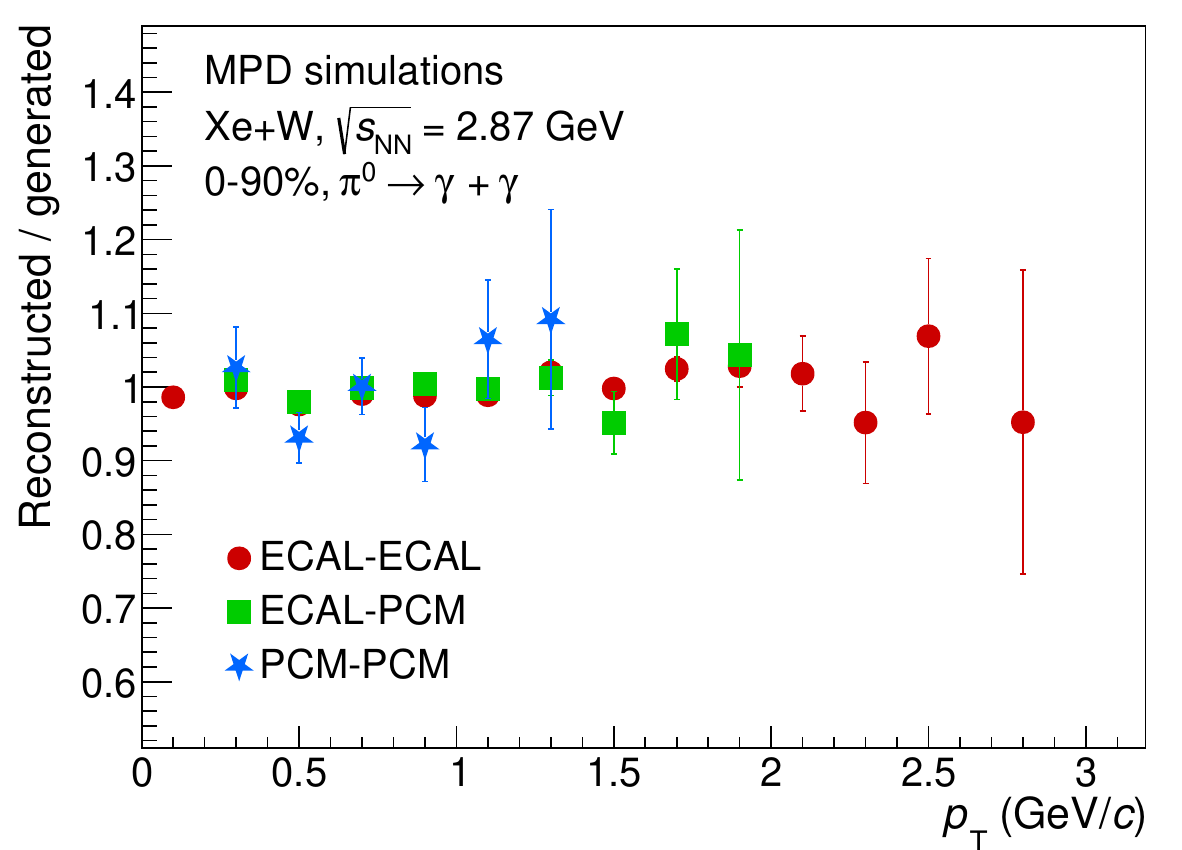}
\includegraphics[width=0.44\linewidth]{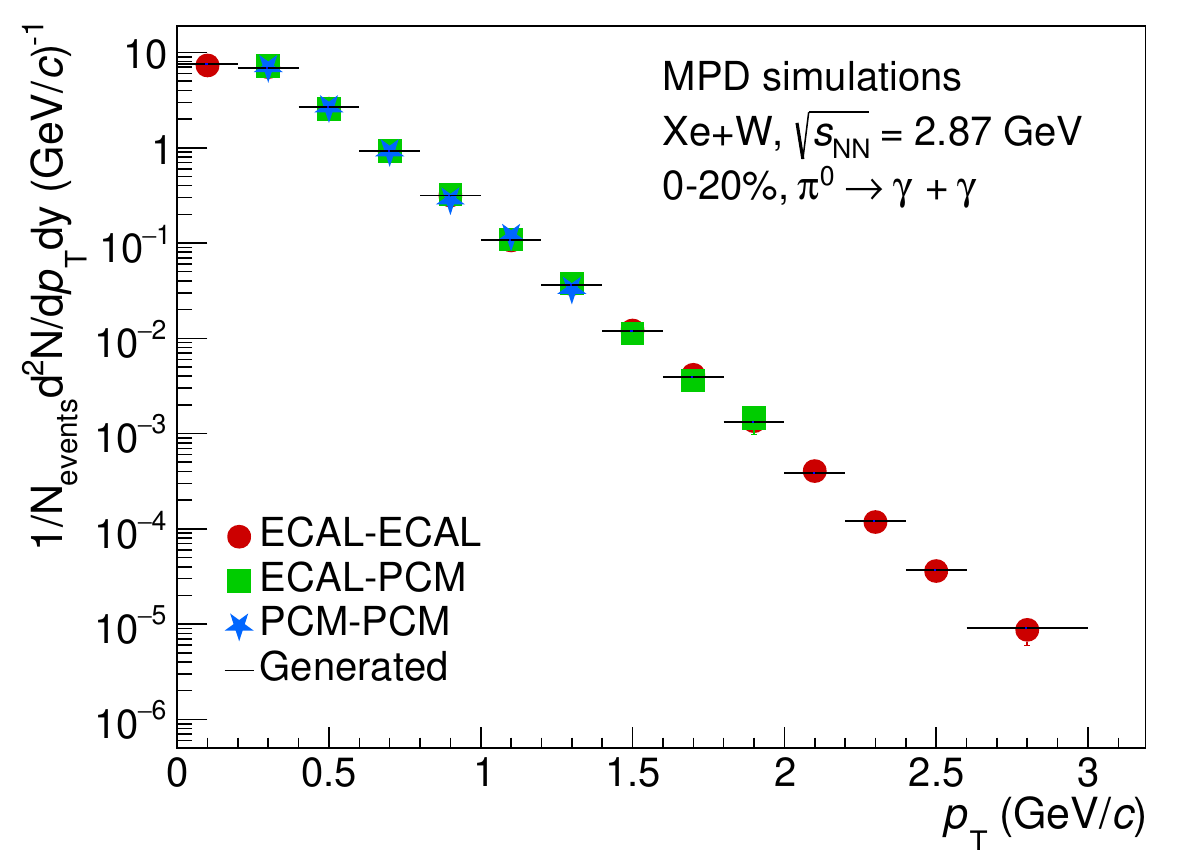}
\includegraphics[width=0.44\linewidth]{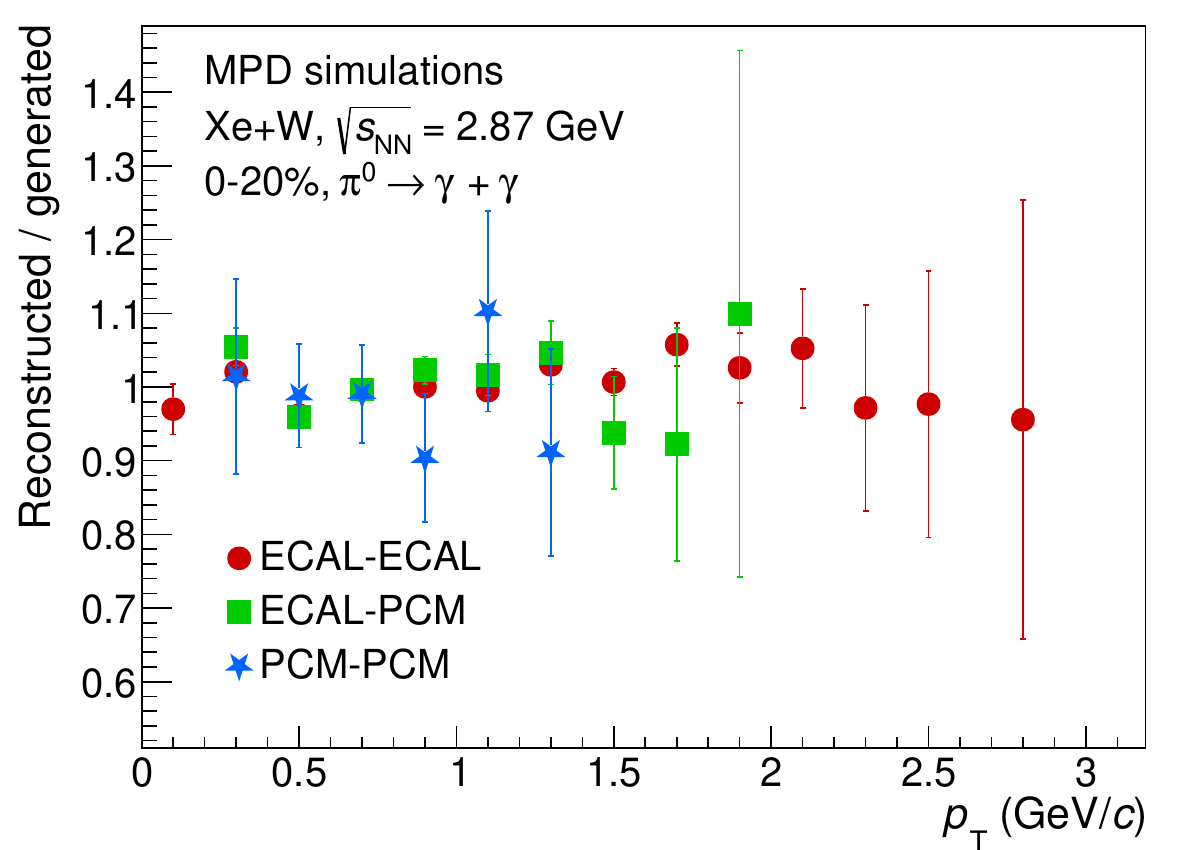}
\includegraphics[width=0.44\linewidth]{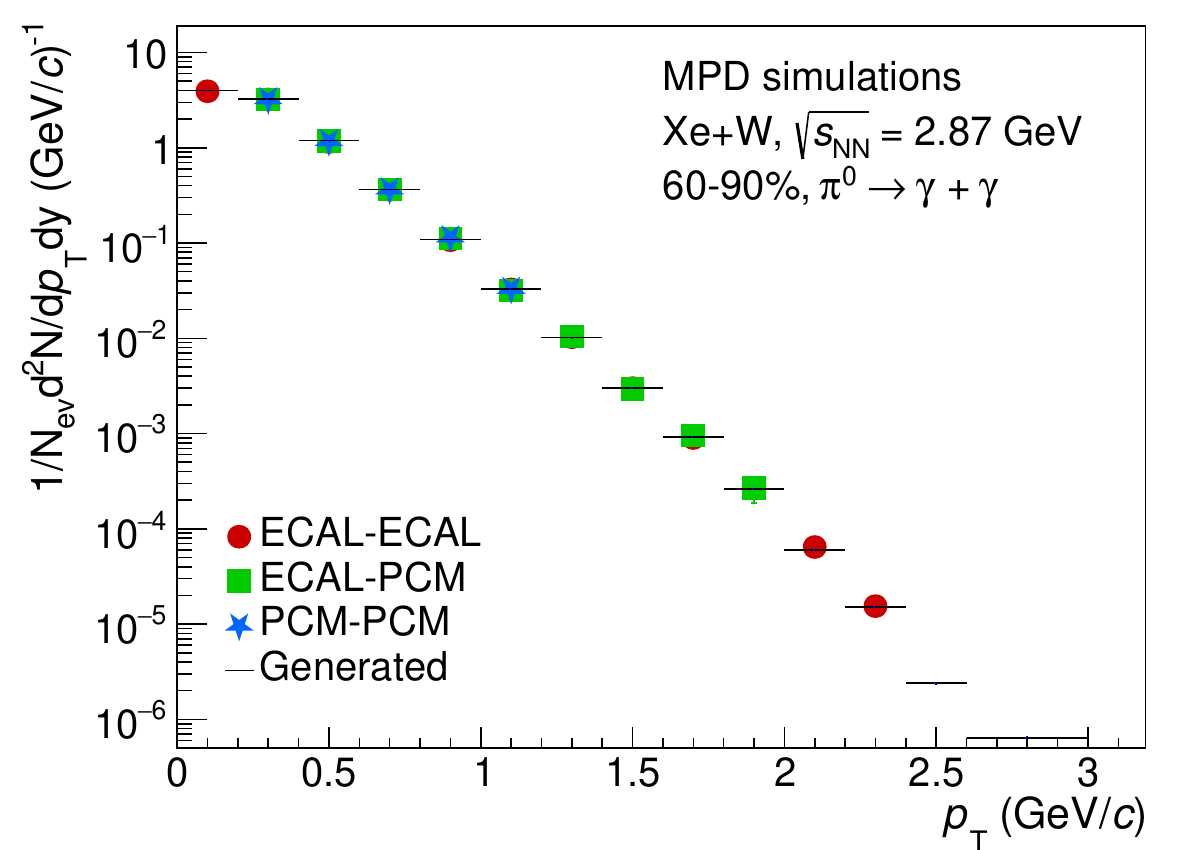}
\includegraphics[width=0.44\linewidth]{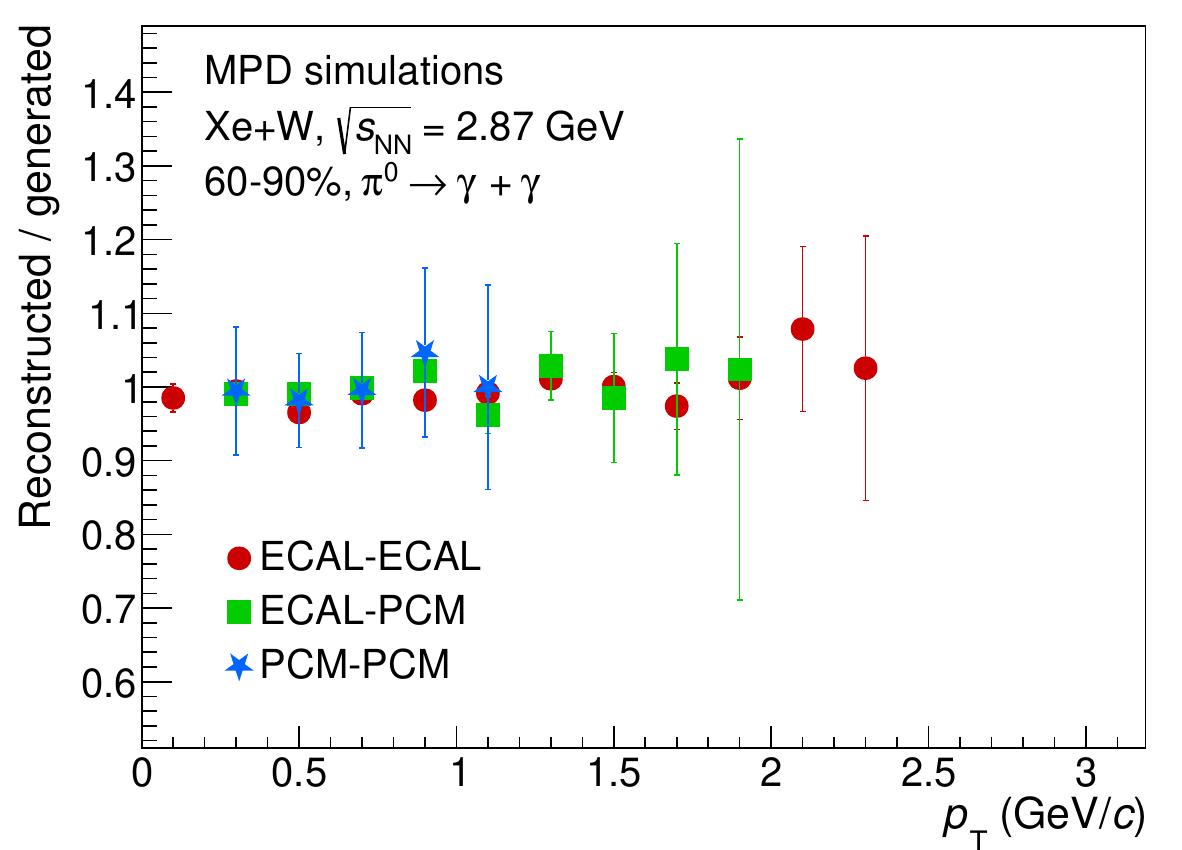}
\includegraphics[width=0.44\linewidth]{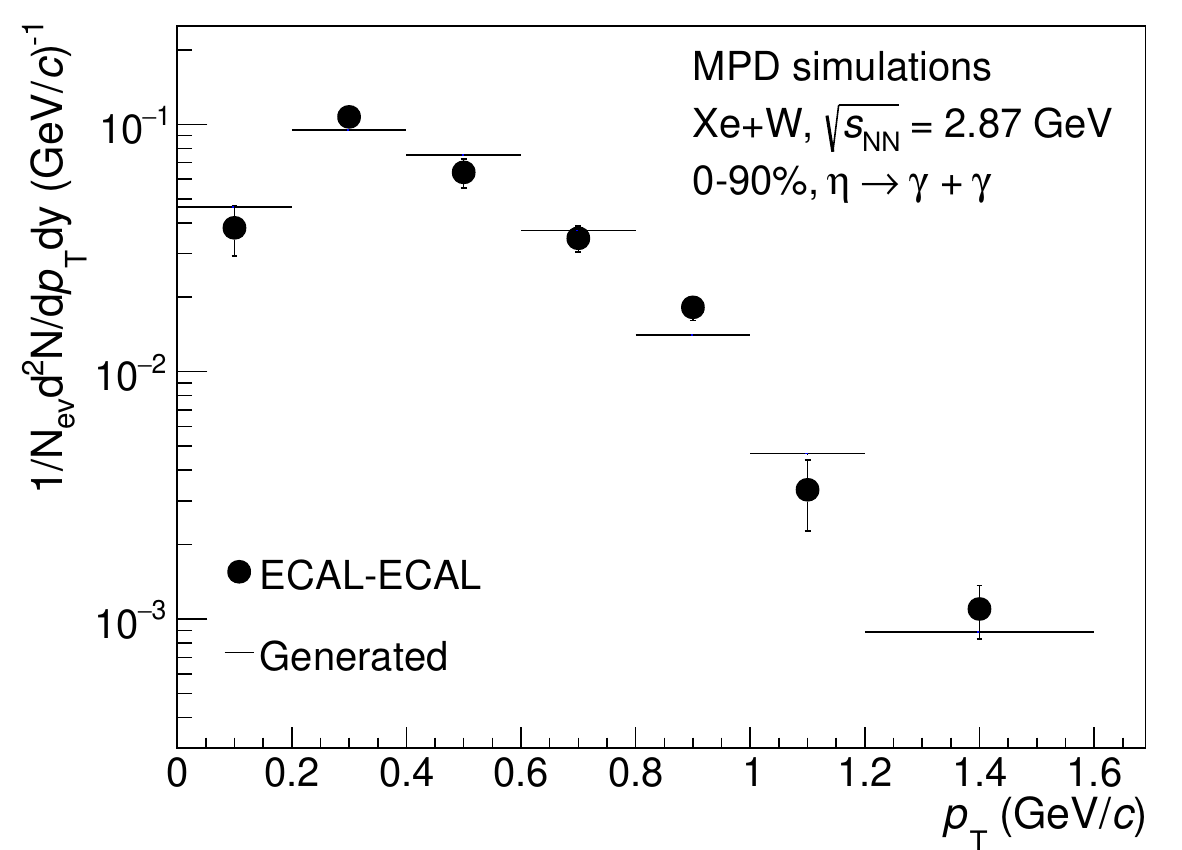}
\includegraphics[width=0.44\linewidth]{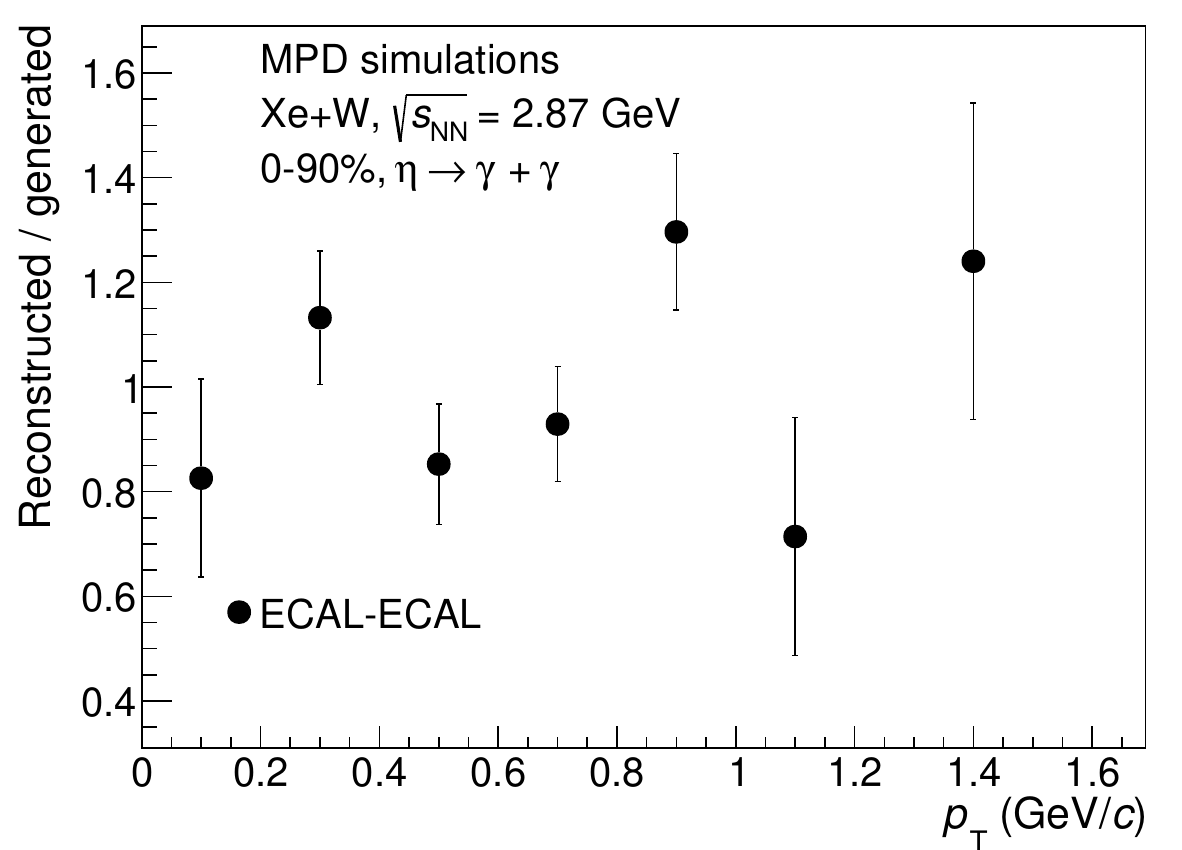}
\caption{Panels on the left show the differential production spectra for $\pi^{0}$ and $\eta$  mesons at midrapidity $|\ycms|< 0.5$ in \XeW collisions at \twonine evaluated using \ECAL-\ECAL, \ECAL-PCM and PCM-PCM (only \ECAL-\ECAL for $\eta$ mesons) techniques. Panels on the right show the ratios of the reconstructed spectra to the generated one. Results are presented for three centrality intervals (0--90\%, 0--20\% and 60--90\%) for $\pi^{0}$ mesons, and for a single combined centrality interval of 0--90\% for $\eta$ mesons. }
\label{fig:Spectra_pi0}
\end{figure*}

The same dataset was employed to determine the reconstruction efficiency for $\pi^{0}$ and $\eta$ mesons. For each \pT and centrality bin, the efficiency, denoted as $A\times\varepsilon$, was defined by the ratio $N_\mathrm{rec}/N_\mathrm{gen}$, where $N_\mathrm{rec}$ represents the raw yield of a meson determined from the invariant mass distributions after all event and cluster or track selection criteria, while $N_\mathrm{gen}$ corresponds to the total number of generated mesons within the same rapidity interval that decay through the same  mode. The $\pi^{0}$ and $\eta$ meson reconstruction efficiencies for the three different approaches are shown in Figure~\ref{fig:Receff_pi0}. As expected, the \ECAL-\ECAL method provides the highest efficiency, followed by \ECAL-PCM, while PCM-PCM yields the lowest efficiency due to the low probability of photon conversion in the detector material. In all cases, the efficiencies increase with the meson transverse momentum and plateau in the momentum range above 1.5--2~\GeVc. The reconstruction efficiency for the \ECAL-\ECAL approach shows a pronounced dependence on the event centrality. This is attributed to a higher probability of mis-association of a \ECAL shower with a \TOF cluster in high-multiplicity (central) events. In contrast, the efficiency for the PCM-PCM approach shows no significant centrality dependence. The \ECAL-PCM variant exhibits an intermediate behaviour in its sensitivity to the collision centrality. Comparing the reconstruction efficiencies in collider (see Figure~44 in \cite{MPD:2025jzd}) and \FXT modes, we observe that the efficiencies are comparable at similar event multiplicities, with minor differences arising from different selection cuts used for the PCM method.

The efficiency-corrected transverse momentum spectra of $\pi^{0}$ and $\eta$ mesons are presented in Figure~\ref{fig:Spectra_pi0} for different centrality intervals in \XeW collisions at $\sqrt{s_{\rm NN}}=2.87$ GeV. The plots display the spectra measured using the three reconstruction techniques alongside with their ratios to the generated input spectrum. As seen from these ratios, the spectra obtained for all three methods are in good agreement with each other and consistent with the generated distribution within statistical uncertainties. While the $\pi^{0}$ production can be successfully measured across all centrality intervals using each technique, the accessible ranges are naturally constrained by the statistical limitations inherent to each method.
Due to statistical limitations, measurements of the $\eta$ meson with a dataset of $10^{8}$ events are feasible only in minimum bias collisions using the \ECAL-\ECAL method. More detailed investigations, including centrality-dependent studies and application of alternative reconstruction techniques, will require significantly higher statistics.

\begin{figure*}[t]
\centering
\includegraphics[width=0.32\linewidth]{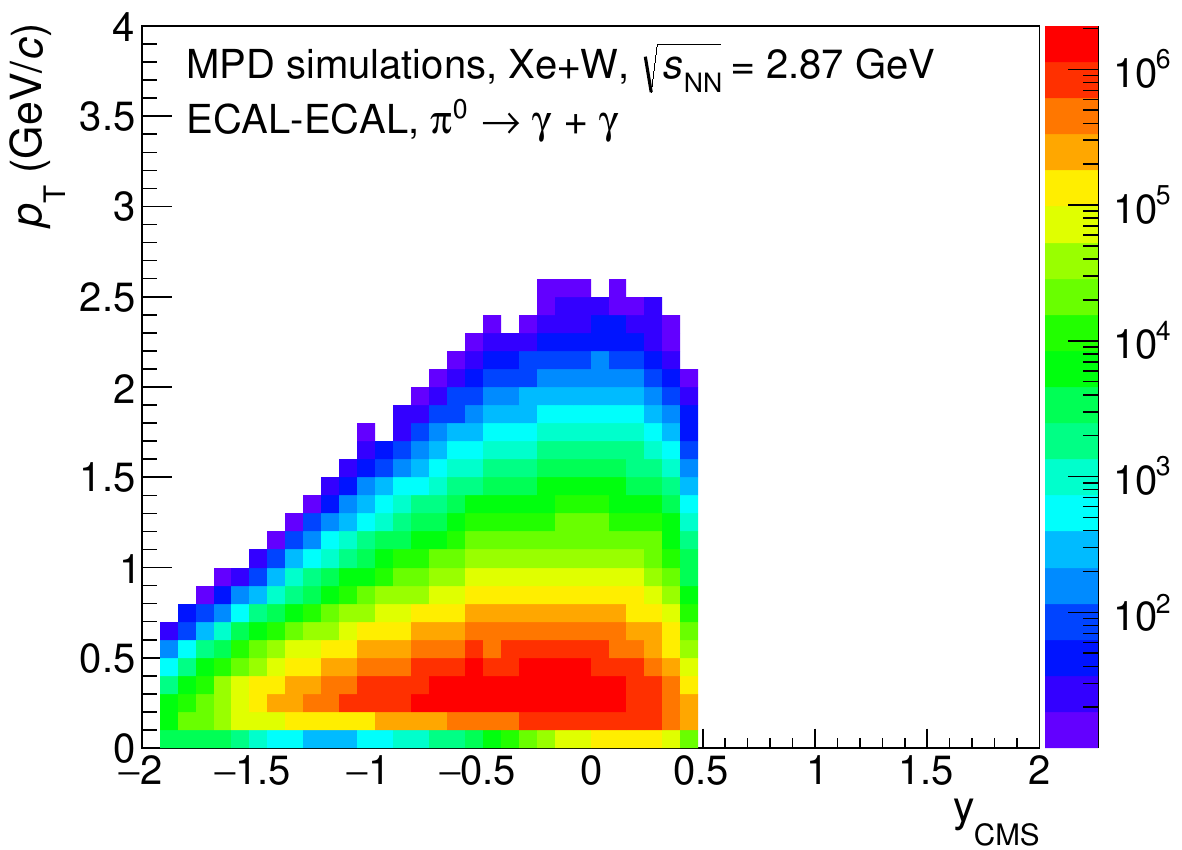}
\includegraphics[width=0.32\linewidth]{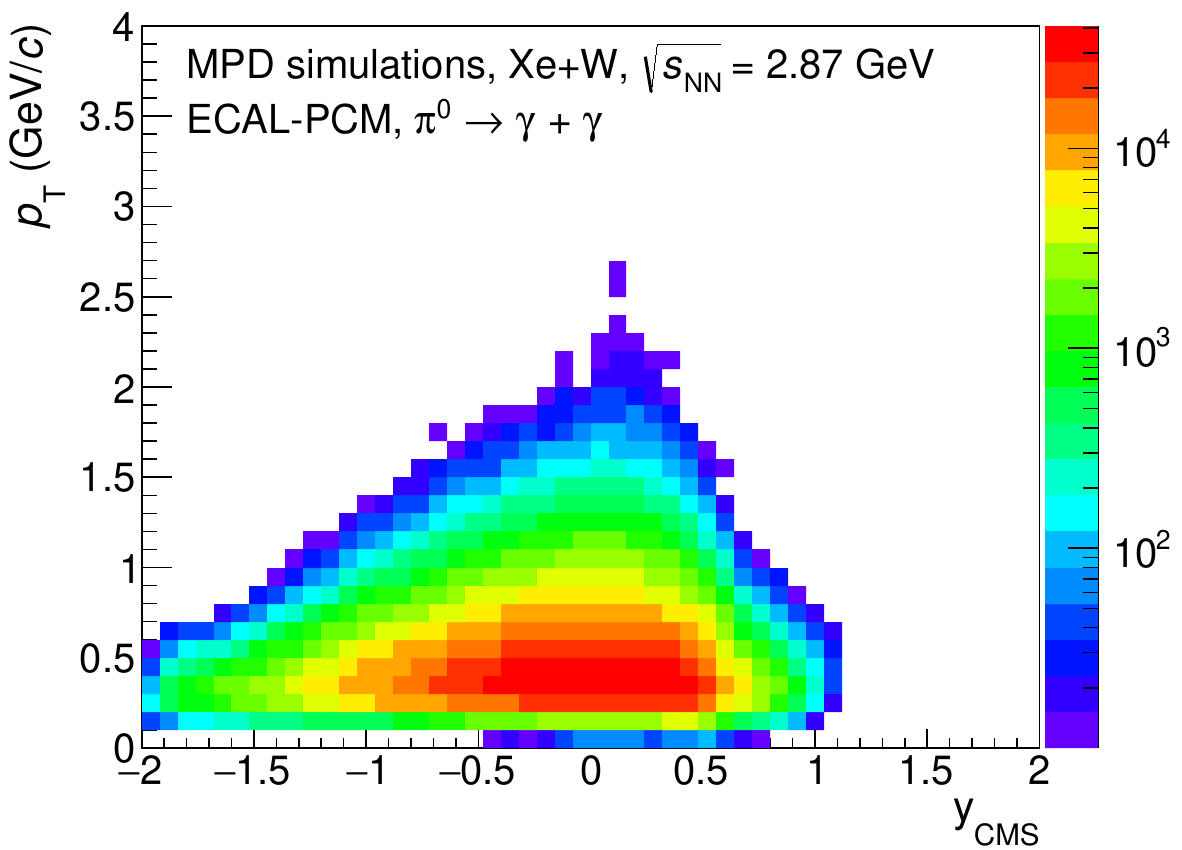}
\includegraphics[width=0.32\linewidth]{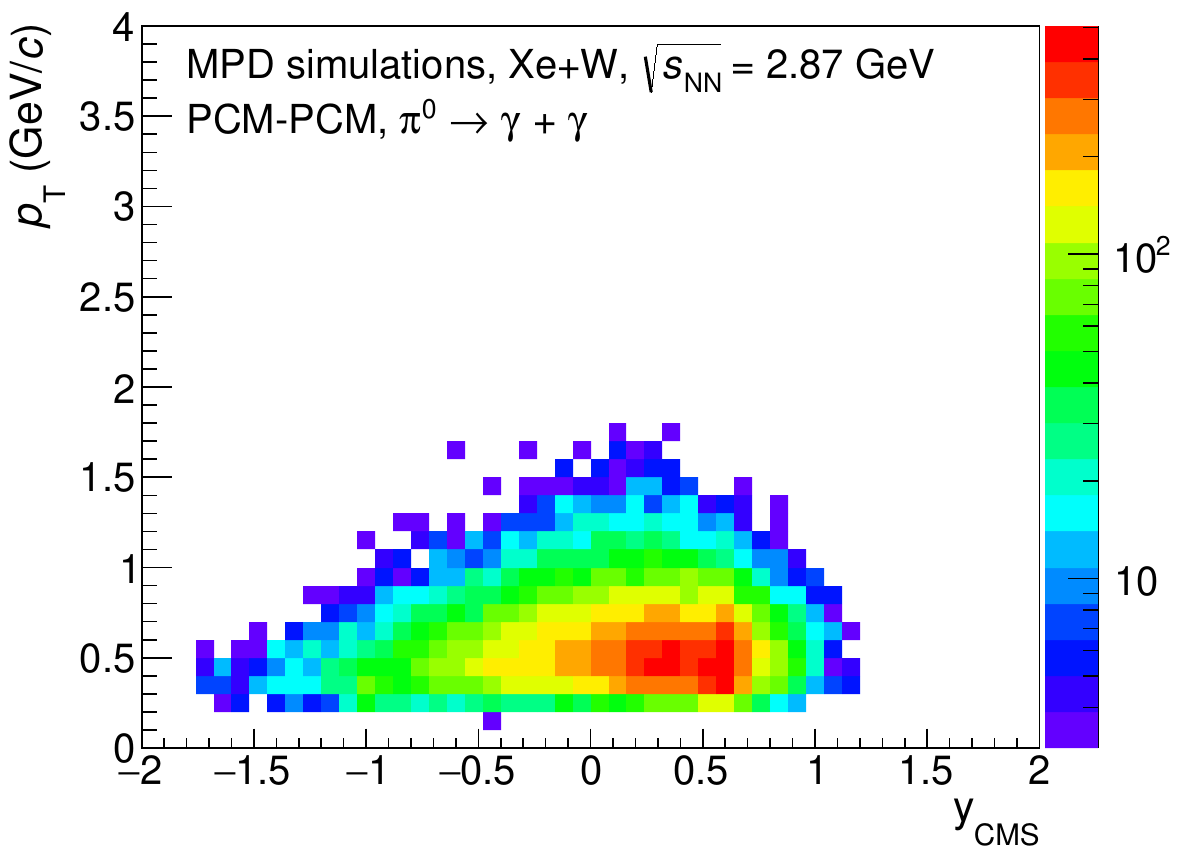}
\caption{Occupancy plots for $\pi^{0}$ mesons reconstructed via \ECAL-\ECAL, \ECAL-PCM, and PCM-PCM photon pairs as a function of transverse momentum and center-of-mass rapidity  $\ycms$. Results are shown for \XeW collisions at $\sqrt{s_{\rm NN}}=2.87$ GeV.}
\label{fig:Occ_pi0}
\end{figure*}

Figure~\ref{fig:Occ_pi0} presents occupancy plots for $\pi^{0}$ mesons reconstructed via \ECAL-\ECAL, \ECAL-PCM, and PCM-PCM photon pairs as a function of transverse momentum and center-of-mass rapidity  $\ycms$. While all analysis methods provide full momentum coverage at midrapidity, they exhibit different acceptance at higher rapidities. By combining these three methods, $\pi^{0}$ meson measurements can be extended to the rapidity range $-2 < \ycms < 1$. The choice between these three reconstruction methods depends on the specific requirements of the physical analysis. The \ECAL-\ECAL approach is indispensable for high-statistics measurements and rare processes at high \pT, despite its sensitivity to event multiplicity. Conversely, the PCM-PCM method, while statistically limited, is the preferred choice for high-precision studies and measurements in the low-momentum region where background rejection and mass resolution are most important. The hybrid \ECAL-PCM method balances these trade-offs, allowing for robust cross-checks and a more comprehensive understanding of $\pi^{0}$ production across different collision systems and centralities.

\subsection{Photon and pion collective flow}

The \MPD allows for the measurement of the directed and elliptic flow of inclusive photons and neutral pions, ultimately enabling the extraction of the direct photon flow, provided that the fraction of direct photons is determined, as done e.g. in the measurements of the PHENIX collaboration \cite{PHENIX:2011oxq}. The anisotropic flow of inclusive photons is reconstructed using the event plane method relative to the projectile spectator symmetry plane determined from the energy deposition in the \FHCAL detector (see Section \ref{eplane}). The neutral pion flow is calculated with the invariant mass fit method described in  Section \ref{lambda_flow}.

\begin{figure}[h]
\centering
\includegraphics[width=0.48\linewidth]{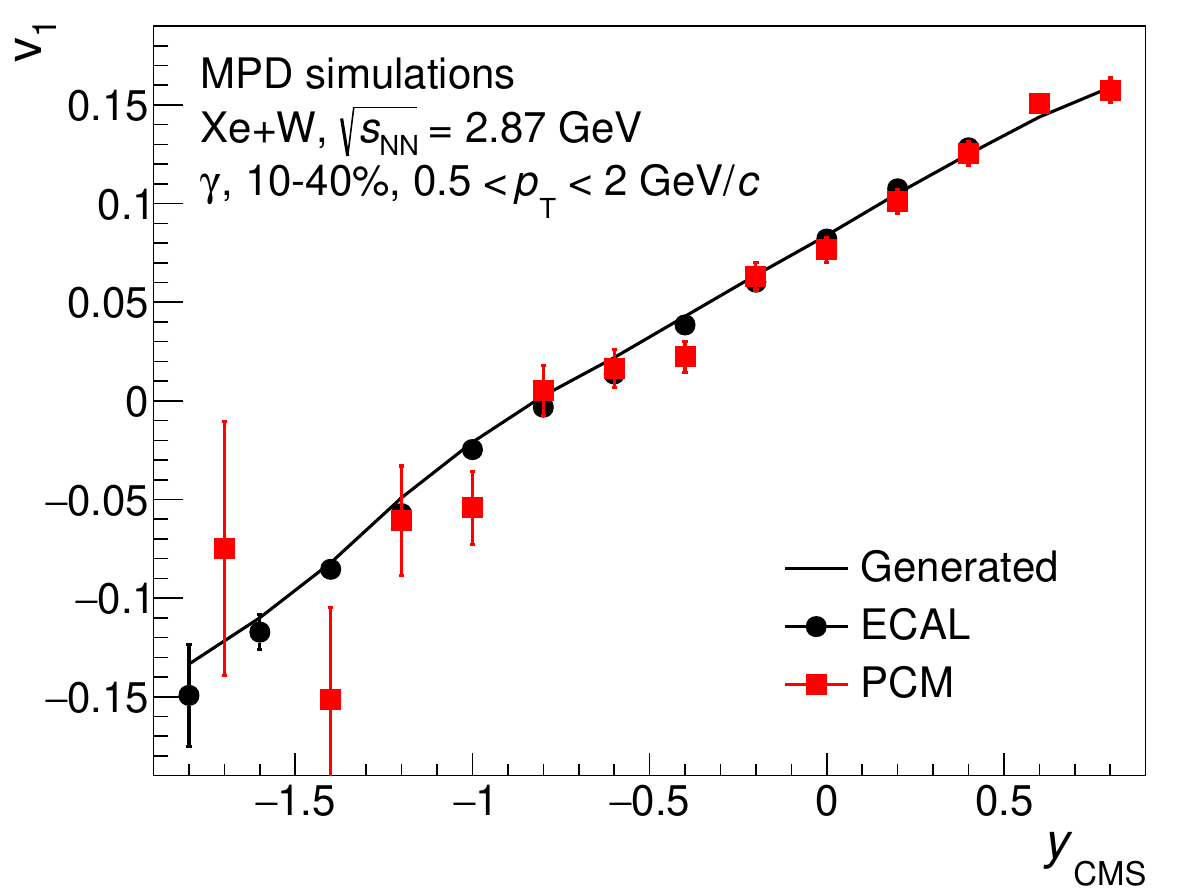}
\includegraphics[width=0.48\linewidth]{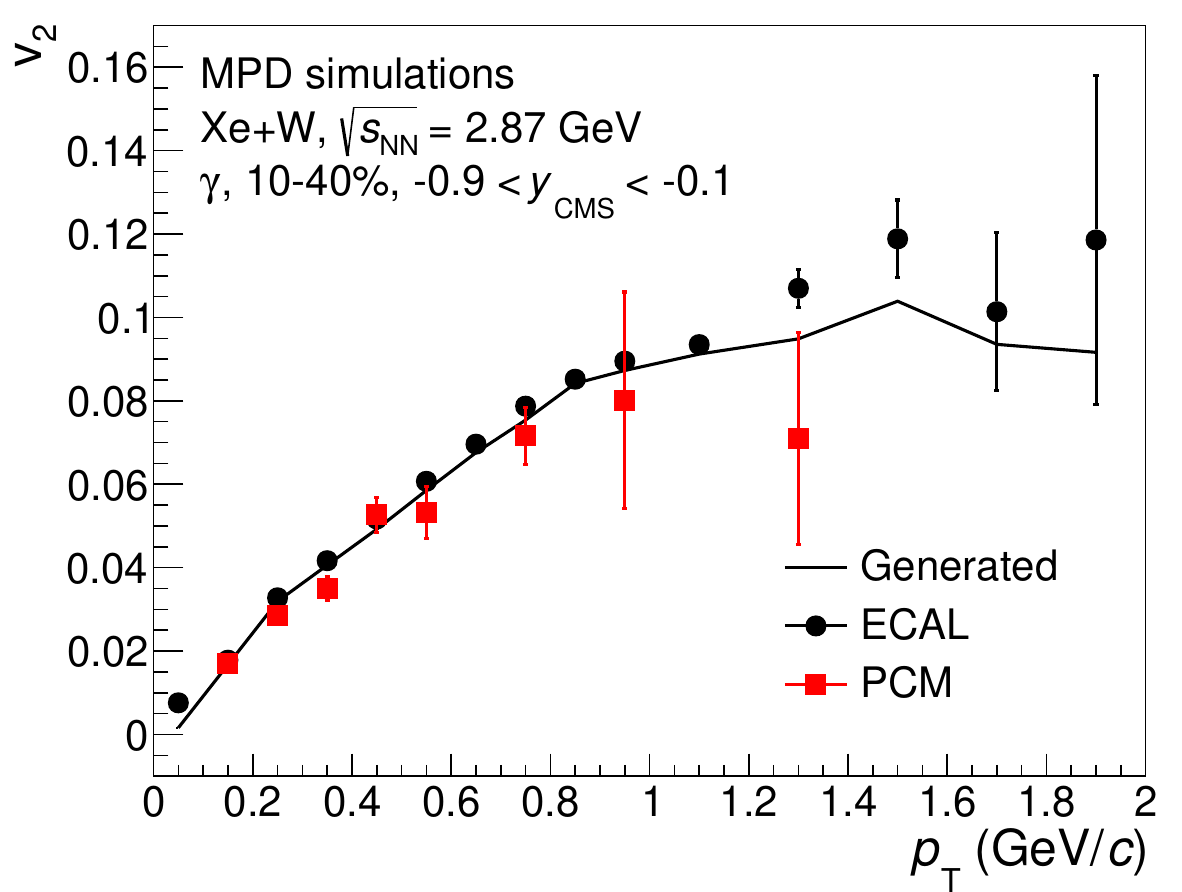}
\caption{(left) The $\pT$-integrated directed flow of inclusive photons as a function of rapidity, measured with \ECAL and PCM and compared with generated signals. (right) Elliptic flow of inclusive photons as a function of $\pT$, measured with \ECAL and PCM and compared to true photon flow.  Results are shown for \XeW collisions at \twonine.}
\label{fig:phot_flow}
\end{figure}

The reconstructed directed and elliptic flow of inclusive photons was compared to the truly generated signals,
see Figure~\ref{fig:phot_flow}.
The inclusive photon directed flow $v_{1}$, integrated over \pT, measured with two methods is presented in the left plot of Figure~\ref{fig:phot_flow}.
The inclusive photon collective flow measured with \ECAL reproduces the generator-level inclusive photon flow in the rapidity range $-1.7 < \ycms < 0.4$. The PCM method also reproduces the generated flow, extending the measurement range up to $\ycms < 0.9$.

The dependence of the elliptic collective flow $v_2$ of inclusive photons on the transverse momentum is presented in Figure~\ref{fig:phot_flow}, right plot.
With the available statistics of 80 M selected events, one can measure the elliptic flow of inclusive photons with reasonable accuracy up to $\pT\sim2$ \GeVc with the \ECAL and up to $\pT\sim 1$ \GeVc with the PCM method. Both methods agree with each other and with the generated inclusive photon flow.

\begin{figure}[h]
\centering
\includegraphics[width=0.48\linewidth]{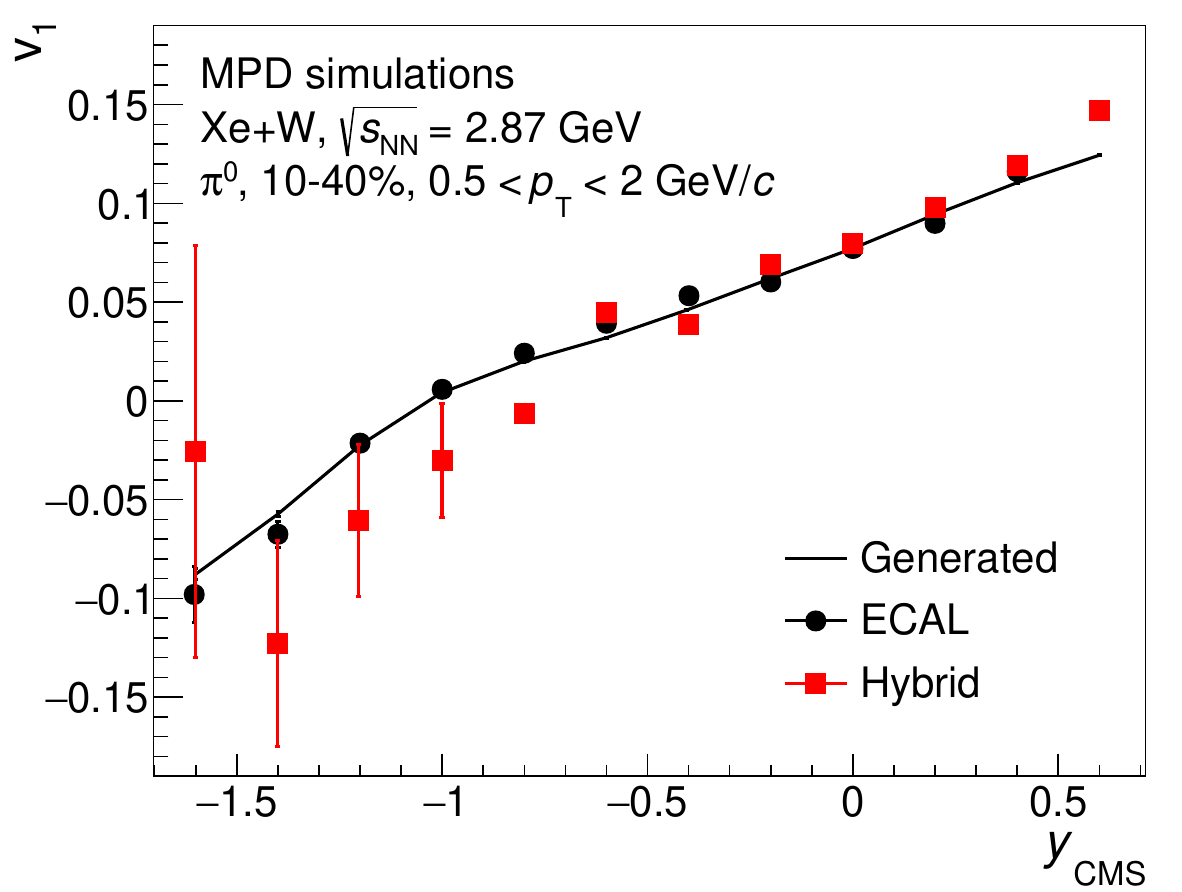}
\includegraphics[width=0.48\linewidth]{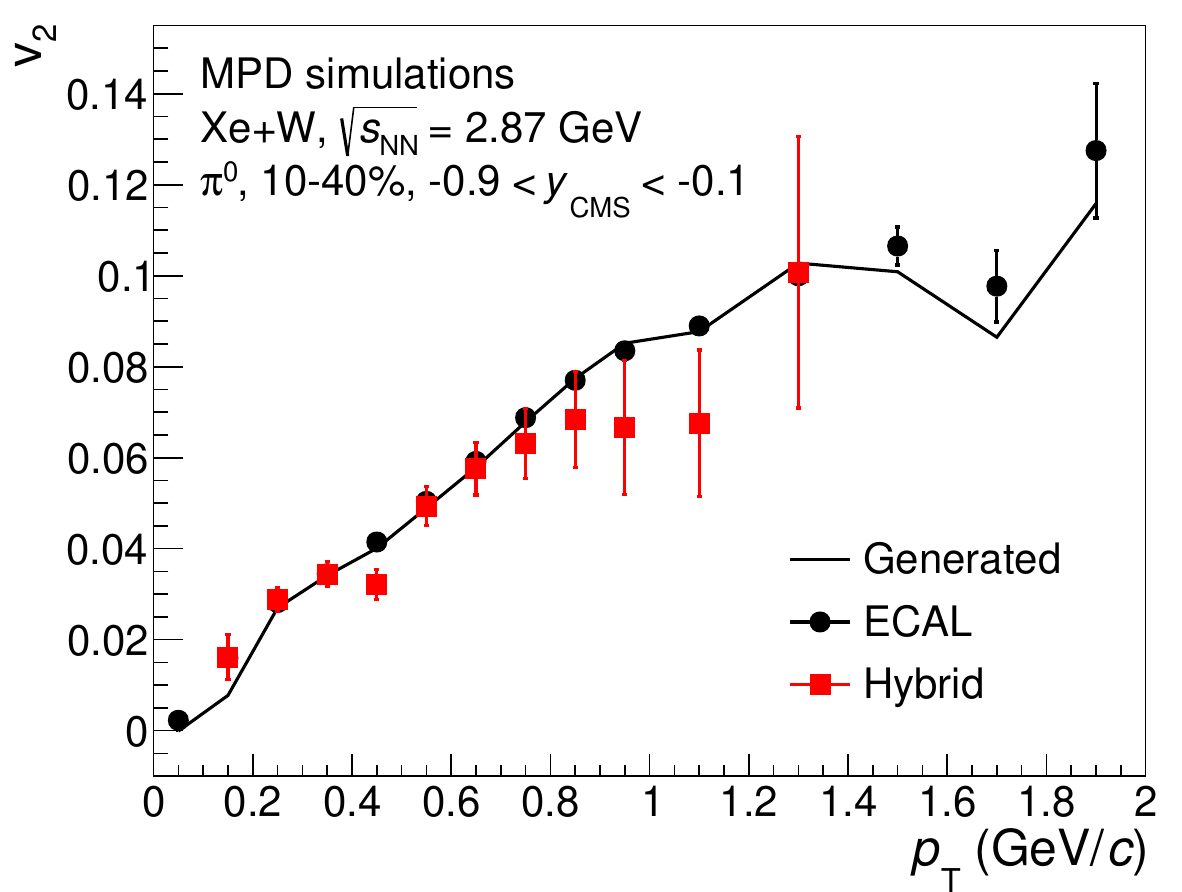}
\caption{(left) The \pT-integrated directed flow of neutral pions as a function of rapidity, measured with \ECAL-\ECAL and \ECAL-PCM and compared with generated signals. (right) Elliptic flow of neutral pions as a function of \pT, measured with \ECAL-\ECAL and \ECAL-PCM and compared to true neutral pion flow.  Results are shown for \XeW collisions at \twonine.}
\label{fig:pi0_flow}
\end{figure}

A comparison of the reconstructed neutral pion collective flow to the generated one is presented in  Figure~\ref{fig:pi0_flow}.
The directed flow $v_{1}$ as a function of $\ycms$ is shown in the left plot and elliptic flow $v_{2}$ as a function of \pT is shown in the right plot.  The \ECAL-\ECAL and \ECAL-PCM (hybrid) methods are used in this analysis, as the PCM-PCM method lacks statistics. The \ECAL and hybrid methods produce consistent results and reproduce the flow of primary generated neutral pions shown by the curve.
Similar to the case of inclusive photons, the collective flow can be measured in the rapidity range $-1.7 < \ycms < 0.4$ with \ECAL-\ECAL method and can be extended with the \ECAL-PCM method up to $\ycms < 0.7$. The analysed statistics of 80 M events after event selection allows for the reconstruction of $v_{2}$ up to $\pT \sim 2$ \GeVc.

\section{Light nuclei}
\label{sec:nuclei}
Light nuclei production is among the most interesting probes accessible with the \MPD. Despite their small binding energies, light nuclei are produced in noticeable amounts in heavy-ion collisions over a broad energy range, from hundreds of \MeV per nucleon up to the LHC regime \cite{ALICE:2015wav}. This makes their origin a longstanding and non-trivial question on which there is still no theoretical consensus. In particular, the main competing scenarios assume either that clusters are formed dynamically during the hadronic evolution through potential interactions, or that they appear only at the late stage of the reaction and are produced by the coalescence of nearby baryons at freeze-out.

In Ref. \cite{Kireyeu:2023spj} the authors demonstrated that the cluster production mechanisms can be distinguished experimentally through transverse-momentum spectra. The currently available data favour the ``potential'' mechanism. However, the  limited experimental coverage at the low-$\pT$ region, where the difference between mechanisms is expected to be the most pronounced, does not yet allow a definitive conclusion to be drawn.
Therefore, precise measurements of light nuclei at low transverse momentum are needed to distinguish between competing theoretical approaches and to improve our understanding of cluster production in baryon-rich matter. The \MPD detector, with its large acceptance and strong particle-identification performance, is well suited for such studies.

Recently, Ref. \cite{Kireyeu:2024hjo} showed how the flow harmonics of light nuclei could serve as a probe for the nuclear matter equation of state. In the present work, we focus on the transverse-momentum spectra and rapidity-density distributions.

For this study, the Parton-Hadron-Quantum-Molecular Dynamics (PHQMD) transport approach \cite{Aichelin:2019tnk} was used as an input model to investigate the feasibility of light-nuclei measurements at low $\pT$ in the \MPD experiment. PHQMD was chosen because it is one of the few available models that includes dynamical cluster formation. A dedicated data set with limited statistics of 15 millions minimum-bias events was produced specifically for this analysis. The generated Monte Carlo events were then processed through a realistic simulation and reconstruction chain within the \mpdroot framework.

As in Section \ref{sec:LightHadron}, particle identification was performed using a combination of \TPC and \TOF information (Method 1). In the \TPC-based analysis, a cluster candidate was identified as a nucleus of a given species if its measured \dEdx value lies within $2\sigmatpc(p)$ of the expected value. However, the candidate was rejected if the measured signal was also compatible with any other particle species within the $3\sigmatpc(p)$ region. For tracks matched by \TOF, an additional $2\sigmatof(p)$
requirement was applied.
In the \TOF-based analysis, a nucleus candidate was required to satisfy both the $2\sigmatpc(p)$ and  $2\sigmatof(p)$ criteria without additional veto cuts. These selection criteria were chosen to ensure a purity of at least 95\% for the identified species.

The final transverse-momentum spectra were obtained by merging the \TPC and \TOF spectra and applying a correction for the reconstruction efficiency.

\begin{figure*}[t]
    \centering
    \includegraphics[width=0.49\linewidth]{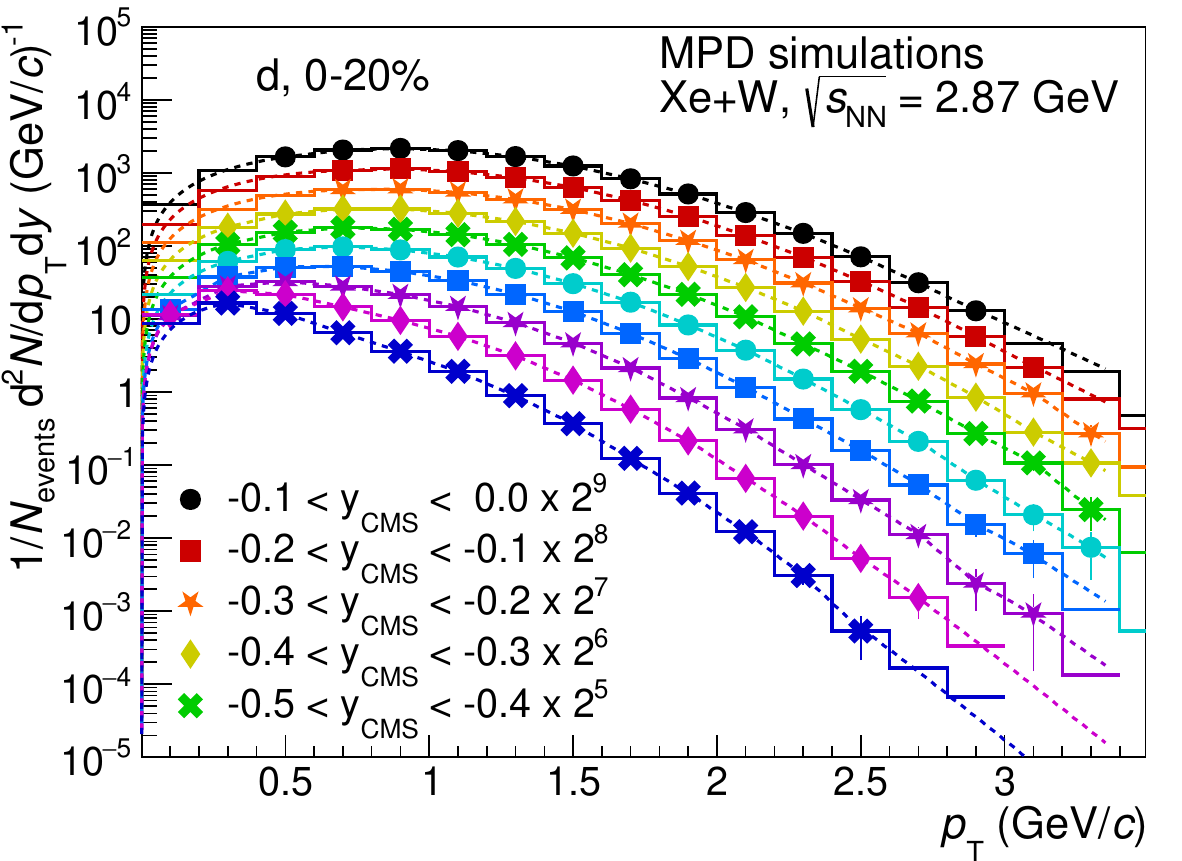}
    \includegraphics[width=0.49\linewidth]{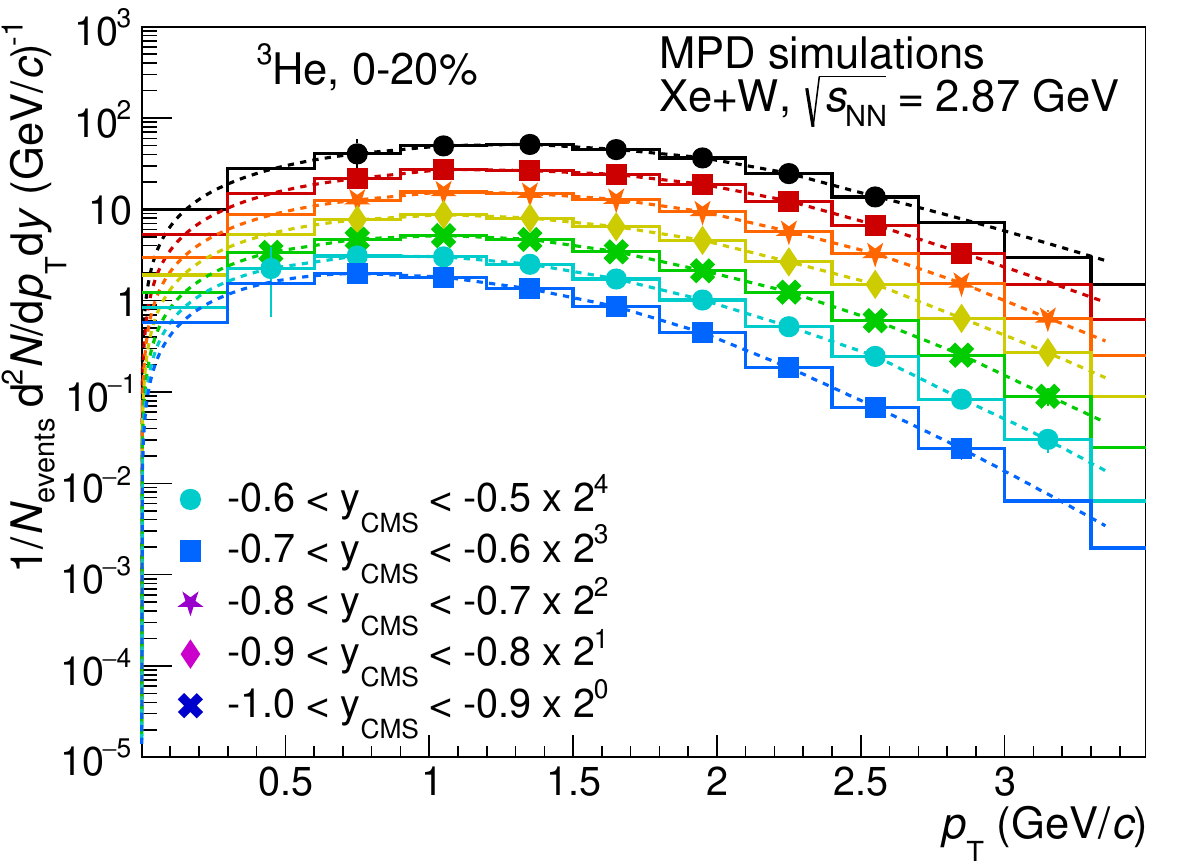}
    \caption{Transverse-momentum spectra of deuterons (left) and helium-3 (right) reconstructed for fixed-target \XeW collisions at \twonine. The generated Monte Carlo spectra are shown by histograms and the efficiency-corrected reconstructed spectra by symbols. The dashed lines show the data-driven interpolation and extrapolation functions described in the text. The spectra are scaled by constant factors for clarity.}
    \label{fig:nuclei:pt_spectra}
\end{figure*}

Figure~\ref{fig:nuclei:pt_spectra} presents the transverse-momentum spectra of deuterons and helium-3 in the 0--20\% event centrality interval. The original Monte Carlo spectra are shown as solid lines, while the reconstructed spectra corrected for the reconstruction efficiency are shown by symbols. A data-driven procedure was used to construct a continuous representation of each reconstructed spectrum. Within the measured \pT interval, adjacent reconstructed points were connected by a log-linear interpolation,
\begin{equation}
f_{\mathrm{interp}}(\pT)=f_i\left(\frac{f_{i+1}}{f_i}\right)^t, \qquad t=\frac{\pT-p_i}{p_{i+1}-p_i},
\end{equation}
for $p_i\leq\pT\leq p_{i+1}$, where $p_i$ is the center of the $i$th transverse-momentum bin and $f_i$ is the corresponding reconstructed spectrum value.

Outside the measured interval, the low- and high-\pT parts were extrapolated using the same exponential dependence on transverse mass but with independently determined local inverse slopes
\begin{equation}
\begin{aligned}
f_{\mathrm{low}}(\pT) &= f_{\min}\frac{\pT}{p_{\min}}\exp\left[-\frac{\mT(\pT)-\mT(p_{\min})}{T_{\mathrm{low}}}\right]
\\
f_{\mathrm{high}}(\pT) &= f_{\mathrm{interp}}(p_0)\frac{\pT}{p_0}\exp\left[-\frac{\mT(\pT)-\mT(p_0)}{T_{\mathrm{high}}}\right].
\end{aligned}
\end{equation}
Here, $\mT(\pT)=\sqrt{\pT^2+m_0^2}$, $p_{\min}$ and $p_{\max}$ are the centers of the first and last measured bins, respectively, $f_{\min}=f_{\mathrm{interp}}(p_{\min})$, and $p_0=0.98p_{\max}$.

The inverse slopes $T_{\mathrm{low}}$ and $T_{\mathrm{high}}$ were determined from weighted linear regressions of $\ln(f_i/p_i)$ as a function of $\mT(p_i)-m_0$, using the reconstructed points adjacent to the corresponding boundary. For deuterons, the first four and last five points were used to determine the low- and high-\pT slopes, respectively. For helium-3, the first three and last three points were used.

The factors $f_{\min}$ and $f_{\mathrm{interp}}(p_0)$ ensure continuity between the interpolated measured region and the extrapolated tails. This boundary matching avoids introducing independent normalization parameters that could not be constrained by data in the unmeasured regions. After constructing the piecewise function $\widetilde{f}(\pT)$, the overall normalization factor $C$ was determined by a one-parameter fit to the reconstructed spectrum
\begin{equation}
f_{\mathrm{fit}}(\pT)=C\,\widetilde{f}(\pT).
\end{equation}

Depending on rapidity, the low-\pT contribution ranges from 0 to 25.2\% for deuterons and from 4.5 to 24.4\% for helium-3. The high-\pT contribution does not exceed 0.075\% and 5.29\%, respectively. Rapidity intervals for which the total extrapolated contribution exceeded 50\% were excluded from the further analysis.

\begin{figure*}[h!]
    \centering
    \includegraphics[width=0.49\linewidth]{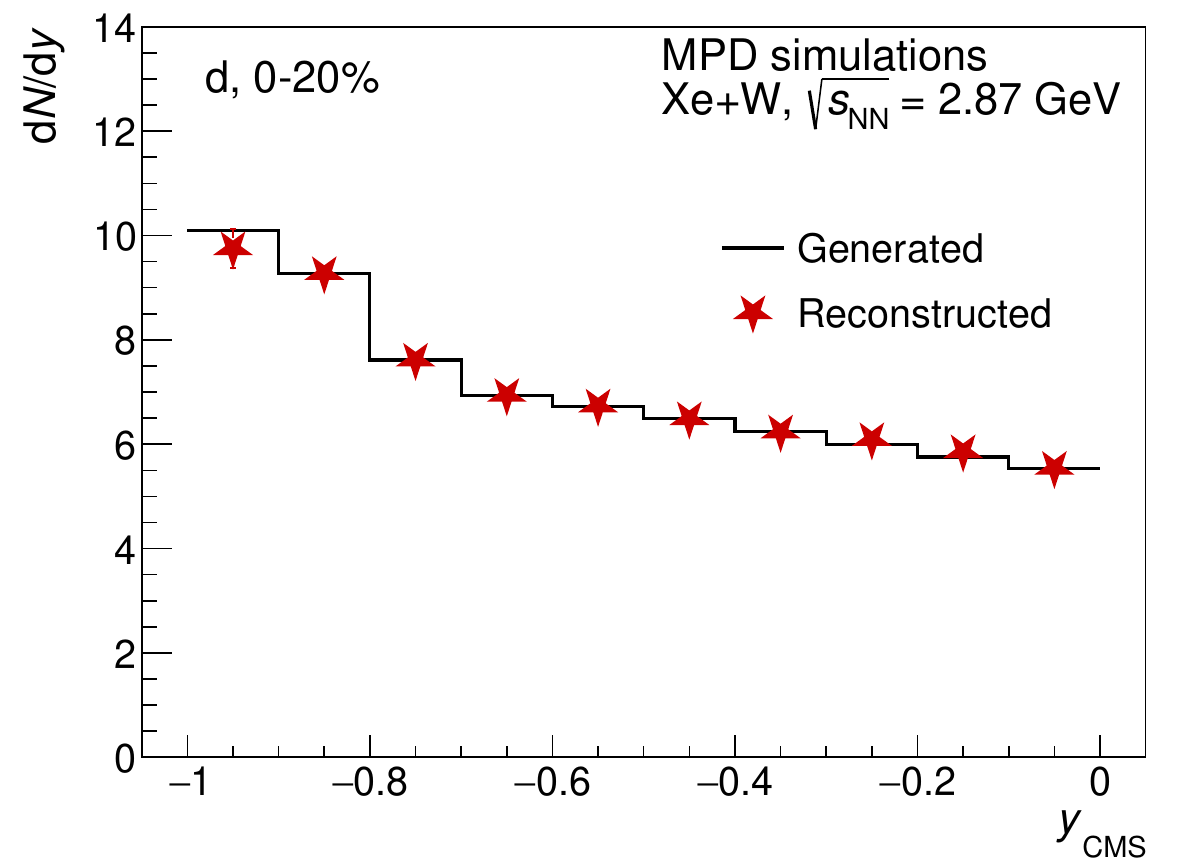}
    \includegraphics[width=0.49\linewidth]{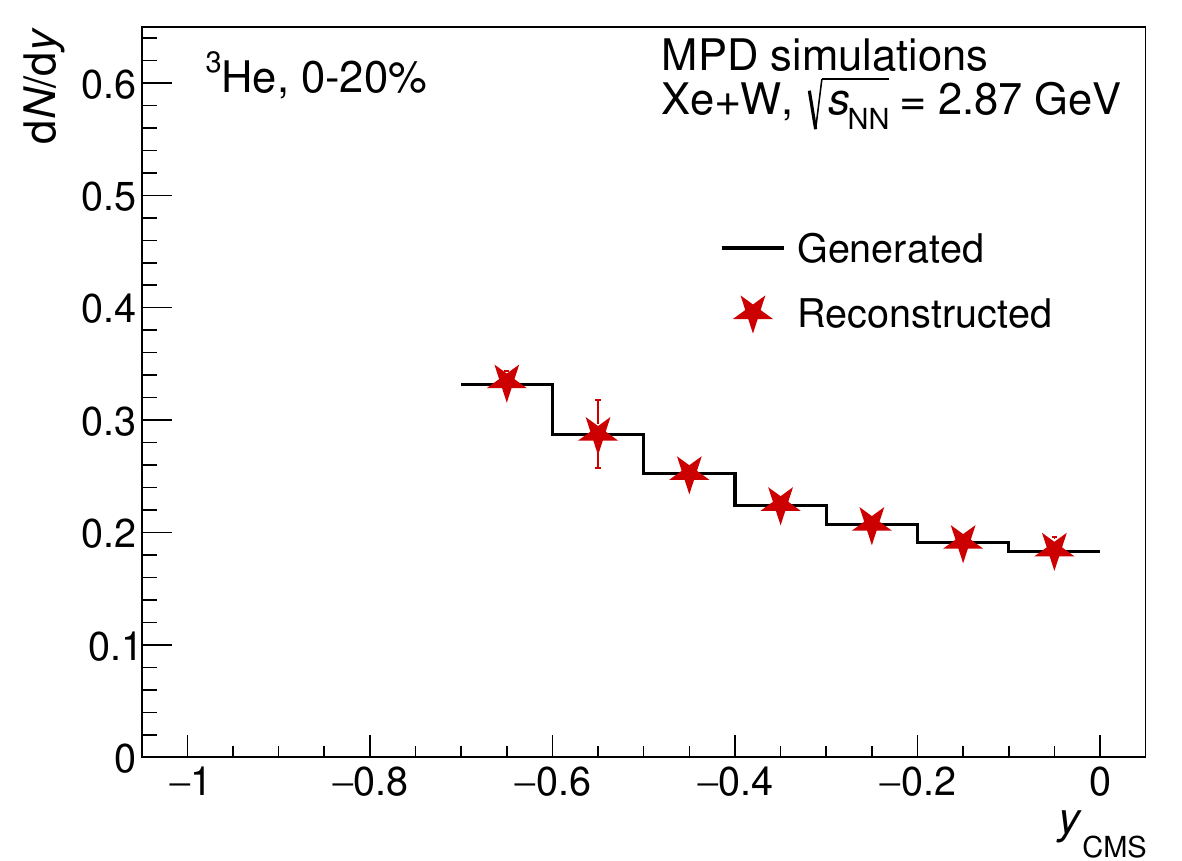}
    \caption{Rapidity density distributions for  deuterons (left) and  $^{3}$He (right).}
    \label{fig:nuclei:dndy_spectra}
\end{figure*}

The rapidity density $\dNdy$, shown for deuterons and helium-3 in Figure~\ref{fig:nuclei:dndy_spectra}, was obtained by integrating the transverse-momentum spectrum
\begin{equation}
\frac{\mathrm{d}N}{\mathrm{d}y} = \int\frac{\mathrm{d}^{2}N}{\mathrm{d}\pT\,\mathrm{d}y} \,\mathrm{d}\pT.
\end{equation}
In the measured region, the integral was evaluated as a sum over the reconstructed transverse-momentum bins
\begin{equation}
\left(\frac{\mathrm{d}N}{\mathrm{d}y}\right)_{\mathrm{meas}}=\sum_i f_i\,\Delta p_i.
\end{equation}
The contributions from the unmeasured low- and high-\pT regions were obtained by integrating the corresponding extrapolation functions.

The statistical uncertainty of the measured contribution was propagated from the bin-by-bin uncertainties. The uncertainties of the extrapolated low- and high-\pT contributions were estimated separately as the absolute differences between the extrapolated and Monte Carlo integrals in the corresponding unmeasured regions. The measured, low-\pT, and high-\pT uncertainty components were added in quadrature.

This analysis demonstrates the capabilities of the \MPD detector in the fixed-target mode to access the low-\pT region as the most sensitive to the underlying light-nuclei production mechanism, and can therefore provide the precise experimental input needed to distinguish between competing theoretical scenarios.

\FloatBarrier
\section{Conclusions}
In this study, we have evaluated the physics performance of the \MPD experimental setup at the NICA collider operating in the fixed-target mode, beyond its primary design as a collider experiment. Specifically, the fixed-target configuration extends the attainable energy range down to $\snn=2.4-3.5$~GeV, effectively bridging the gap between existing experimental programs. The study highlights the high efficiency of the \MPD trigger system, primarily based on the Fast Forward Detector (\FFD) and Forward Hadron Calorimeter (\FHCAL), which ensures reliable event selection across different collision centralities. The analysis provides a comprehensive set of measurements for a wide variety of particle species, including identified light hadrons ($\pi^{\pm}$, K$^{\pm}$, p), neutral mesons ($\pi^{0}, \eta$), and various strange species such as charged and neutral kaons, strange resonances, $\Lambda$ and $\Xi^{-}$ hyperons. Furthermore, the reconstruction of short-lived resonances ($\rho(770)^{0}$, K$^{*}$(892)$^{0,\pm}$, $\phi(1020)$, $\Sigma(1385)^{\pm}$) and light nuclei ($d$, $^3$He) confirms the high precision and tracking efficiency of the setup. The current results provide promising prospects for the measurement of electromagnetic probes such as dielectron and direct photons and the search for the QCD critical point through event-by-event fluctuations of conserved quantities. Beyond particle yields, the study explored angular correlations, specifically the collective flow coefficients $v_{1}$ and $v_{2}$ for identified hadrons, as well as the global polarization of hyperons measured as a function of event centrality and particle momentum and rapidity.

In summary, despite being optimized for collider operations, the \MPD setup proves to be an effective tool for fixed-target experiments. This configuration significantly extends the research program of the \MPD experiment, provides a unique opportunity for cross-experiment comparisons with the BM@N experiment at NICA and joint data analyses with other facilities. This range overlaps with the high-energy measurements of the HADES experiment (GSI), the fixed-target program of STAR (RHIC), and the low-energy scans of NA61/SHINE (SPS). Such synergy is essential for the systematic study of the QCD phase diagram and for verifying the consistency of experimental results in the region of maximum net-baryon density.

\section*{Acknowledgements}
The authors from the Institute of Nuclear Physics, Almaty, Kazakhstan are funded by the Ministry of Science and Higher Education of the Republic of Kazakhstan (grant No. AP23488106).
The authors of the NRNU MEPhI are supported by the Russian Federation Ministry of Science and Higher Education, project “Studying physical phenomena in the micro- and macro-world to develop future technologies” FSWU-2026-0010.
The authors of the National Research Centre "Kurchatov Institute" are supported by a state assignment of the National Research Centre.
The authors from the  Institute for Nuclear Research of the Russian Academy of Sciences are supported by the Russian Federation Ministry of Science and Higher Education, project “Study of the properties of nuclear matter in particle-nucleus interactions and in nucleus-nucleus collisions”, FFWS-2025-0003.
The authors of Peter the Great St.Petersburg Polytechnic University (SPbPU) acknowledge support from the Ministry of Science and Higher Education of the Russian Federation (FSEG-2025-0009).
The authors of Tomsk Polytechnic University acknowledge support from the Ministry of Science and Higher Education of the Russian Federation in part of the Science program (Project No. FSWW-2026-0046).
The authors acknowledge Saint-Petersburg State University for a research project ID: 153212394.
The Mexican Collaboration (MexNICA) thankfully acknowledges support from Secretaria de Ciencia, Humanidades, Tecnología e Innovación (SECIHTI) Grant No. CBF-2025-G-1718; and Dirección General de Asuntos del Personal Académico, UNAM México, Grant No. PAPIIT-AG100826.
We express our sincere gratitude to the computing center and personnel of the Meshcheryakov Laboratory of Information Technologies  of the Joint Institute for Nuclear Research for providing the essential computing infrastructure and technical support
for this research.

\FloatBarrier
\bibliographystyle{ieeetr}
\bibliography{ref.bib}

\end{document}